\pdfoutput=1

\documentclass[binding=0.6cm,twoside,english]{sapthesis}

\usepackage[utf8]{inputenc} %
\usepackage[T1]{fontenc}
\usepackage{textalpha} %
\usepackage{microtype}
\usepackage[dvipsnames]{xcolor}
\usepackage{grffile}
\usepackage{mathtools}
\usepackage{amssymb,amsfonts,dsfont}
\usepackage{amsthm}
\usepackage{nicefrac}
\usepackage{url}
\usepackage{float}
\usepackage{multirow}
\usepackage{algorithm}
\usepackage{algpseudocode}
\usepackage[most]{tcolorbox}

\newtcolorbox{algorithmframe}[1]{%
    enhanced,
    breakable,
    colframe=sapred,
    colback=sapred!12!white,
    colbacktitle=sapred!30!white,
    coltitle=black,
    fonttitle=\bfseries,
    title={Algorithm~\thealgorithm: #1},
    boxrule=0.9pt,
    titlerule=0.9pt,
    arc=3mm,
    outer arc=3mm,
    left=2mm,
    right=2mm,
    top=2mm,
    bottom=2mm,
    before skip=1em,
    after skip=1em
}

\newtcolorbox{mainresultsbox}{%
    enhanced,
    breakable,
    colframe=MidnightBlue,
    colback=MidnightBlue!10!white,
    colbacktitle=MidnightBlue,
    coltitle=white,
    fonttitle=\bfseries,
    title={Main results},
    boxrule=0.9pt,
    titlerule=0.9pt,
    arc=3mm,
    outer arc=3mm,
    left=2mm,
    right=2mm,
    top=2mm,
    bottom=2mm,
    before skip=1em,
    after skip=1em
}

\newenvironment{algorithmbox}[2]{%
    \refstepcounter{algorithm}%
    \label{#1}%
    \addcontentsline{loa}{algorithm}{%
        \protect\numberline{\thealgorithm}#2%
    }%
    \begin{algorithmframe}{#2}%
}{%
    \end{algorithmframe}%
}

\usepackage{physics}
\usepackage{enumitem}
\usepackage{placeins}
\usepackage{comment}
\usepackage{chngcntr}
\usepackage{hyperref}
\usepackage[acronym,toc]{glossaries}
\usepackage[colorinlistoftodos]{todonotes}

\newglossarystyle{abbreviationpages}{%
    \renewcommand*{\glsgroupheading}[1]{}%
    \renewcommand*{\subglossentry}[3]{}%
}

\usepackage{xparse}
\usepackage[dvipsnames]{xcolor}

\usepackage[most]{tcolorbox}
\usepackage{wrapfig}

\definecolor{sapred}{RGB}{130,36,51}

\colorlet{summarybackground}{sapred!8!white}
\colorlet{summarytitle}{sapred!85!black}

\newlength{\rightsummarywidth}
\newtcolorbox{rightsummarybox}[1]{%
    enhanced,
    width=\linewidth,
    colback=summarybackground,
    colframe=summarybackground,
    boxrule=0pt,
    arc=0pt,
    outer arc=0pt,
    left=5mm,
    right=5mm,
    top=4.5mm,
    bottom=5mm,
    boxsep=0pt,
    fontupper=\sffamily\small,
    before upper={%
        \setlength{\parindent}{0pt}%
        \setlength{\parskip}{0.45\baselineskip}%
        {\color{summarytitle}\large\bfseries #1\par}%
    }%
}

\newcommand{\rightsummarytitletext}{Summary}
\newcommand{\rightsummarylines}{}
\newlength{\rightsummarycurwidth}
\newcommand{\rightsummarybody}{}

\pgfkeys{
    /rightsummary/.cd,
    title/.code={\gdef\rightsummarytitletext{#1}},
    lines/.code={\gdef\rightsummarylines{#1}},
    width/.code={\global\rightsummarycurwidth=\dimexpr#1\relax},
}

\newcommand{\insertrightsummary}{%
    \edef\rightsummarywrapbegin{%
        \noexpand\begin{wrapfigure}[\rightsummarylines]%
            {r}{\the\rightsummarycurwidth}%
    }%
    \rightsummarywrapbegin
        \begin{rightsummarybox}{\rightsummarytitletext}%
            \rightsummarybody
        \end{rightsummarybox}%
    \end{wrapfigure}%
    \ignorespaces
}

\NewEnviron{rightsummary}[1][]{%
    \gdef\rightsummarytitletext{Summary}%
    \gdef\rightsummarylines{}%
    \global\rightsummarycurwidth=\rightsummarywidth
    \pgfkeys{/rightsummary/.cd,#1}%
    \global\let\rightsummarybody\BODY
    \aftergroup\insertrightsummary
}

\newcommand{\chaptersummaryfont}{%
    \normalfont
    \large
    \itshape
    \color{gray!75!black}%
}

\NewDocumentCommand{\chapterwithsummary}{o m m}{%
    \IfNoValueTF{#1}
        {\chapter{#2}}
        {\chapter[#1]{#2}}%
    \vspace{-1.2em}
    \begin{center}
        \begin{minipage}{0.82\textwidth}
            {\chaptersummaryfont #3\par}
        \end{minipage}
    \end{center}
    \vspace{1.5em}
}

\newcommand{\partref}[1]{\hyperref[#1]{Part~\ref*{#1}}}
\newcommand{\chapterref}[1]{\hyperref[#1]{Chapter~\ref*{#1}}}
\newcommand{\figureref}[1]{\hyperref[#1]{Figure~\ref*{#1}}}
\newcommand{\appendixref}[1]{\hyperref[#1]{Appendix~\ref*{#1}}}
\newcommand{\algorithmref}[1]{\hyperref[#1]{Algorithm~\ref*{#1}}}
\newcommand{\sectionref}[1]{%
    \hyperref[#1]{\textcolor{sapred}{Section~\ref*{#1}}}%
}

\makeglossaries
\newacronym{ml}{ML}{machine learning}
\newacronym{mc}{MC}{Monte Carlo}
\newacronym{mcmc}{MCMC}{Markov chain Monte Carlo}
\newacronym{mcs}{MCS}{Monte Carlo sweep}
\newacronym{mh}{MH}{Metropolis--Hastings}
\newacronym{mala}{MALA}{Metropolis-adjusted Langevin algorithm}
\newacronym{sa}{SA}{simulated annealing}
\newacronym{pa}{PA}{population annealing}
\newacronym{pt}{PT}{parallel tempering}
\newacronym{MSE}{MSE}{mean squared error}
\newacronym{made}{MADE}{masked autoencoder for distribution estimation}
\newacronym{nade}{NADE}{neural autoregressive distribution estimation}
\newacronym{nn}{NN}{neural network}
\newacronym{gb}{GB}{Gibbs--Boltzmann}
\newacronym{cw}{CW}{Curie--Weiss}
\newacronym{csd}{CSD}{critical slowing down}
\newacronym{csdt}{CSDt}{critical slowing down \textit{in training}}
\newacronym{gd}{GD}{gradient descent}
\newacronym{lmmc}{LMMC}{local Metropolis Monte Carlo}
\newacronym{mplusl}{M+L}{MADE+LMMC}
\newacronym{ou}{OU}{Ornstein--Uhlenbeck}
\newacronym{ode}{ODE}{ordinary differential equation}
\newacronym{sde}{SDE}{stochastic differential equation}
\newacronym{fpe}{FPE}{Fokker--Planck equation}
\newacronym{fft}{FFT}{fast Fourier transform}
\newacronym{ifft}{iFFT}{inverse fast Fourier transform}
\newacronym{uv}{UV}{ultraviolet}
\newacronym{ga}{GA}{global annealing}
\newacronym{kl}{KL}{Kullback--Leibler}
\newacronym{gpu}{GPU}{graphics processing unit}
\newacronym{sat}{SAT}{satisfiability}
\newacronym{unsat}{UNSAT}{unsatisfiability}
\newacronym{sk}{SK}{Sherrington--Kirkpatrick}
\newacronym{ea}{EA}{Edwards--Anderson}
\newacronym{qubo}{QUBO}{quadratic unconstrained binary optimization}
\newacronym{mec}{MEC}{minimum energy configuration}
\newacronym{4N}{4N}{nearest-neighbors neural network}
\newacronym{gnn}{GNN}{graph neural network}
\newacronym{twobo}{TwoBo}{two body}
\newacronym{cnn}{CNN}{convolutional neural network}
\newacronym{acnn}{aCNN}{autoregressive convolutional neural network}

\graphicspath{
    {chapters/introduction/}
    {chapters/models_statistical_mechanics/}
    {chapters/classical_numerical_methods_for_sampling/}
    {chapters/machine_learning_for_sampling/}
    {chapters/CW/}
    {chapters/diffusion/}
    {chapters/demonstrating/}
    {chapters/4N/}
    {chapters/conclusions/}
    {chapters/future_directions/}
}

\AtBeginDocument{%
    \providecommand{\<}{}%
    \renewcommand{\<}{\langle}%
    \providecommand{\>}{}%
    \renewcommand{\>}{\rangle}%
}
\newcommand{\bea}{\begin{eqnarray}}
\newcommand{\eea}{\end{eqnarray}}

\newcommand{\HH}{\mathcal{H}}
\newcommand{\PGB}{P_\text{GB}}

\newcommand{\Nf}{\text{4N}}
\providecommand{\s}{}
\renewcommand{\s}{\sigma}
\newcommand{\bs}{\boldsymbol{\sigma}}
\newcommand{\ff}{\tilde{\varphi}}

\newcommand{\vk}{{\vec{k}}}

\newcommand{\new}[1]{#1}
\newcommand{\changes}[1]{#1}

\definecolor{dukeblue}{RGB}{1,33,105}

\newenvironment{widetext}{\par\medskip}{\par\medskip}

\hypersetup{
    pdftitle  = {Learning to sample: generative models for complex statistical physics systems},
    pdfauthor = {Luca Maria Del Bono},
    colorlinks = true,
    linkcolor = sapred,
    citecolor = sapred,
    urlcolor  = sapred
}

\title{Learning to sample: generative models for complex statistical physics systems}

\author{Luca Maria Del Bono}
\IDnumber{1859689}
\authoremail{lucamaria.delbono@uniroma1.it}

\course{PhD in Physics}
\cycle{XXXIX}

\courseorganizer{
Scuola di dottorato ``Vito Volterra''
}

\advisor{Prof. Federico Ricci-Tersenghi}
\advisor{Prof. Francesco Zamponi}

\AcademicYear{2025/2026}
\copyyear{2026}
\thesistype{PhD Thesis}

\examdate{10 December 2026}
\examiner{Prof. Vittorio Loreto}
\examiner{Prof. Yan V. Fyodorov}
\examiner{Prof. Martin Weigel}

\reviewerlabel{Reviewers}
\reviewer{Prof. Beatriz Seoane}
\reviewer{Prof. Martin Weigel}

\begin{document}

\frontmatter

\maketitle

\dedication{%
\makebox[\textwidth][c]{\footnotesize
\begin{tabular}{@{}l@{\hspace{2.5em}}l@{}}
\textbf{\textup{Ιθάκη}} & \textbf{\textup{Itaca}}\\[0.8em]
Σα βγεις στον πηγαιμό για την Ιθάκη, & Quando ti metterai in viaggio per Itaca,\\
να εύχεσαι νάναι μακρύς ο δρόμος, & augurati che sia lunga la strada,\\
γεμάτος περιπέτειες, γεμάτος γνώσεις. & piena di avventure, piena di conoscenze.\\
Τους Λαιστρυγόνας και τους Κύκλωπας, & I Lestrigoni e i Ciclopi,\\
τον θυμωμένο Ποσειδώνα μη φοβάσαι, & l'irato Poseidone non temere,\\
τέτοια στον δρόμο σου ποτέ σου δεν θα βρεις, & mai troverai cose simili sulla tua strada,\\
αν μέν' η σκέψις σου υψηλή, αν εκλεκτή & se il tuo pensiero resta alto, se un'eletta\\
συγκίνησις το πνεύμα και το σώμα σου αγγίζει. & emozione ti tocca lo spirito e il corpo.\\
Τους Λαιστρυγόνας και τους Κύκλωπας, & I Lestrigoni e i Ciclopi,\\
τον άγριο Ποσειδώνα δεν θα συναντήσεις, & il feroce Poseidone non li incontrerai,\\
αν δεν τους κουβανείς μες στην ψυχή σου, & se non li porti dentro la tua anima,\\
αν η ψυχή σου δεν τους στήνει εμπρός σου. & se la tua anima non te li pone innanzi.\\[0.8em]
Να εύχεσαι νάναι μακρύς ο δρόμος. & Augurati che sia lunga la strada.\\
Πολλά τα καλοκαιρινά πρωιά να είναι & Che siano molti i mattini d'estate\\
που με τι ευχαρίστησι, με τι χαρά & in cui, con quale piacere, con quale gioia,\\
θα μπαίνεις σε λιμένας πρωτοειδωμένους· & entrerai in porti mai visti prima;\\
να σταματήσεις σ' εμπορεία Φοινικικά, & fermati negli empori fenici\\
και τες καλές πραγμάτειες ν' αποκτήσεις, & e acquista le belle mercanzie,\\
σεντέφια και κοράλλια, κεχριμπάρια κ' έβενους, & madreperle e coralli, ambre ed ebani,\\
και ηδονικά μυρωδικά κάθε λογής, & e profumi voluttuosi d'ogni sorta,\\
όσο μπορείς πιο άφθονα ηδονικά μυρωδικά· & quanti più profumi voluttuosi puoi;\\
σε πόλεις Αιγυπτιακές πολλές να πας, & va' in molte città d'Egitto,\\
να μάθεις και να μάθεις απ' τους σπουδασμένους. & a imparare, e imparare ancora, dai dotti.\\[0.8em]
Πάντα στον νου σου νάχεις την Ιθάκη. & Tieni sempre in mente Itaca.\\
Το φθάσιμον εκεί είν' ο προορισμός σου. & Giungervi è il tuo destino.\\
Αλλά μη βιάζεις το ταξείδι διόλου. & Ma non affrettare affatto il viaggio.\\
Καλλίτερα χρόνια πολλά να διαρκέσει· & Meglio che duri molti anni;\\
και γέρος πια ν' αράξεις στο νησί, & e che tu approdi all'isola ormai vecchio,\\
πλούσιος με όσα κέρδισες στον δρόμο, & ricco di quanto hai guadagnato per via,\\
μη προσδοκώντας πλούτη να σε δώσει η Ιθάκη. & senza aspettarti che Itaca ti dia ricchezze.\\[0.8em]
Η Ιθάκη σ' έδωσε τ' ωραίο ταξείδι. & Itaca ti ha dato il bel viaggio.\\
Χωρίς αυτήν δεν θάβγαινες στον δρόμο. & Senza di lei non ti saresti messo in cammino.\\
Άλλα δεν έχει να σε δώσει πια. & Altro non ha da darti ormai.\\[0.8em]
Κι αν πτωχική την βρεις, η Ιθάκη δεν σε γέλασε. & E se la trovi povera, Itaca non ti ha ingannato.\\
Έτσι σοφός που έγινες, με τόση πείρα, & Saggio come sei diventato, con tanta esperienza,\\
ήδη θα το κατάλαβες η Ιθάκες τι σημαίνουν. & avrai già capito che cosa significano le Itache.\\[1.2em]
\multicolumn{2}{r}{\normalsize\normalfont --- Κωνσταντίνος Π. Καβάφης}
\end{tabular}}}

\begin{abstract}

Numerical sampling is a central tool for the study of systems in statistical mechanics, but its computational cost can become prohibitive in the presence of rough energy landscapes. In recent years, however, generative machine learning has emerged as a means of complementing classical Monte Carlo methods by enabling global proposals that can accelerate the exploration of configuration space.

This thesis analyzes the application of generative models to sampling and optimization in statistical mechanics from both analytical and numerical perspectives. First, diffusion models are studied in the large-$n$ Gaussian limit of the $O(n)$ model, an analytically controlled setting in which the exact score and training dynamics can be derived explicitly. This analysis shows how a form of critical slowing down in training can arise in the training dynamics of neural networks and how suitable architectural choices can mitigate this slowdown, giving a first example of how generative models can overcome challenges typical of classical algorithms.

The thesis then considers the setting most commonly encountered in practical applications, in which equilibrium samples are not available in advance. To address this problem, it studies the global annealing procedure (also termed sequential tempering in the literature), in which generative models are progressively retrained along an annealing schedule using samples obtained during the procedure itself and are used to propose global Monte Carlo moves. The procedure is first analyzed for the Curie--Weiss model using a shallow autoregressive architecture, allowing the training dynamics and the interplay between global and classical local moves to be characterized analytically. In particular, it is shown that, once the finite training time of the network is taken into account, local moves become essential for the global annealing procedure to work. The insights gained from this analysis are then tested numerically on the NP-hard problem of optimizing three-dimensional Edwards--Anderson spin glasses by comparing machine-learning-assisted Monte Carlo with classical annealing methods, namely simulated annealing and population annealing, in terms of wall-clock time. It is found that global annealing outperforms simulated annealing at different system sizes, and it outperforms population annealing on larger system sizes.

Finally, the thesis introduces the nearest-neighbors neural network architecture, a sparse autoregressive model designed to exploit the locality of physical interactions. This architecture is able to correctly reproduce the observables of interest while at the same time keeping a clear connection between the number of layers and the correlation length of the system.

Overall, the results of this thesis clarify both the potential and the limitations of generative machine learning for statistical-mechanics simulations, paving the way for a new approach to numerical sampling.

\end{abstract}

\begin{acknowledgments}
I cannot begin this section without thanking Professors Federico Ricci-Tersenghi and Francesco Zamponi. Over these three years, they have been invaluable in guiding and directing my efforts. More importantly, their advice has extended far beyond my research: they have helped me understand what it means to be a researcher, and in doing so have contributed enormously to my growth both as a scientist and as a person. Words can hardly express how much this has meant to me.

I would also like to thank Professors Giulio Biroli and Marylou Gabrié, who hosted me during my visit to the École Normale Supérieure and with whom, together with Professor Patrick Charbonneau, I had the opportunity to work on an amazing research project that has become part of this thesis. I very much hope that we will continue to pursue equally interesting questions in the coming years, during my stay in Paris!

Of course, this page would not be complete without thanking my parents, my aunt, and all my relatives. The challenges of these years have been made much easier by their constant and unwavering support.
 
My high-school teacher Griselda Brancale deserves a special thank-you. She was the person who first sparked my interest in physics and encouraged me to pursue this path. Had I not met her, I would probably not be where I am today, and I will always be deeply grateful to her for that.

My friends also deserve my deepest thanks. You gave me the strength and motivation to keep going and to overcome every obstacle. You have always been by my side, no matter how far apart we may have been physically. As clichéd as it may sound, you truly are the real treasure I found along the way.

Last but not least, I would like to thank my university colleagues. I believe that the motivation we gave one another, and the challenges we set ourselves, were among the greatest teachers we could have had. I learned a great deal from all of you, and I hope that, in some small way, I was able to return the favor. May we continue to meet, challenge, and motivate one another in the years to come.

Ad astra!

\end{acknowledgments}

\tableofcontents
\printglossary[type=\acronymtype,style=abbreviationpages,title=List of abbreviations]

\chapter*{List of publications}
\markboth{List of publications}{}
\phantomsection
\label{cha:publications}
\addcontentsline{toc}{chapter}{List of publications}

\section*{Publications included in this thesis}

The results presented in \partref{part:results} are based on the following publications, all of which were produced during my doctoral studies. Each of them forms the basis of one chapter. The text and figures of these publications have been reused in the corresponding chapters, revised and, where needed, expanded and harmonized with the notation and the background material introduced in \partref{part:background}.

\begin{itemize}
    \item[{[P1]}] L.\,M. Del Bono, G. Biroli, P. Charbonneau, and M. Gabri\'e,\\
    \textit{Critical slowing down in training diffusion models},\\
    \href{https://doi.org/10.1103/yskc-plm7}{PRX Intelligence \textbf{1}, 023026 (2026)}~\cite{del2026critical}.\\
    $\rightarrow$ \chapterref{cha:paper_diffusion}.

    \item[{[P2]}] L.\,M. Del Bono, F. Ricci-Tersenghi, and F. Zamponi,\\
    \textit{Performance of machine-learning-assisted Monte Carlo in sampling from simple statistical physics models},\\
    \href{https://doi.org/10.1103/s1rm-29zx}{Phys. Rev. E \textbf{112}, 045307 (2025)}~\cite{del2025performance}.\\
    $\rightarrow$ \chapterref{cha:paper_cw}.

    \item[{[P3]}] L.\,M. Del Bono, F. Ricci-Tersenghi, and F. Zamponi,\\
    \textit{Demonstrating real advantage of machine-learning-enhanced Monte Carlo for combinatorial optimization},\\
    \href{https://doi.org/10.1073/pnas.2534768123}{Proc. Natl. Acad. Sci. U.S.A. \textbf{123}, e2534768123 (2026)}~\cite{del2025demonstrating}.\\
    $\rightarrow$ \chapterref{cha:paper_optimization}.

    \item[{[P4]}] L.\,M. Del Bono, F. Ricci-Tersenghi, and F. Zamponi,\\
    \textit{Nearest-neighbors neural network architecture for efficient sampling of statistical physics models},\\
    \href{https://doi.org/10.1088/2632-2153/adcdc1}{Mach. Learn.: Sci. Technol. \textbf{6}, 025029 (2025)}~\cite{del2025nearest}.\\
    $\rightarrow$ \chapterref{cha:paper_4N}.
\end{itemize}

\section*{Publications not included in this thesis}

The following works were also produced during my doctoral studies, but are not discussed here, as they fall outside the main topic of this thesis.

\begin{itemize}
    \item[{[P5]}] L.\,M. Del Bono, F. Nicoletti, and F. Ricci-Tersenghi,\\
    \textit{Analytical solution to Heisenberg spin glass models on sparse random graphs and their de Almeida--Thouless line},\\
    \href{https://doi.org/10.1103/PhysRevB.110.184205}{Phys. Rev. B \textbf{110}, 184205 (2024)}~\cite{DelBono2024PRB}.

    \item[{[P6]}] L.\,M. Del Bono, F. Nicoletti, and F. Ricci-Tersenghi,\\
    \textit{The most uniform distribution of points on the sphere},\\
    \href{https://doi.org/10.1371/journal.pone.0313863}{PLoS ONE \textbf{19}, e0313863 (2024)}~\cite{del2024most}.

    \item[{[P7]}] F. D'Amico, D. Bocchi, L.\,M. Del Bono, S. Rossi, and M. Negri,\\
    \textit{Pseudo-likelihood produces associative memories able to generalize, even for asymmetric couplings},\\
    \href{https://doi.org/10.1016/j.physa.2026.131497}{Physica A \textbf{692}, 131497 (2026)}~\cite{d2026pseudo}.

    \item[{[P8]}] S. Bae, D. Bocchi, L.\,M. Del Bono, and L. Leuzzi,\\
    \textit{Learning and testing inverse statistical problems for interacting systems undergoing phase transition},\\
    \href{https://arxiv.org/abs/2507.02574}{arXiv:2507.02574} (2025)~\cite{bae2025learning}.

    \item[{[P9]}] L.\,M. Del Bono, F. Nicoletti, and F. Ricci-Tersenghi,\\
    \textit{Large connectivity expansion of Ising Spin Glasses on random graphs},\\
    \href{https://arxiv.org/abs/2610.38724}{arXiv:2610.38724} (2026)~\cite{del2026large}.
\end{itemize}

\section*{Statement of contribution}

For each of the publications on which \partref{part:results} is based, my contribution is as follows.

\begin{list}{}{%
    \settowidth{\labelwidth}{[P1, P2]}%
    \setlength{\leftmargin}{\labelwidth}%
    \addtolength{\leftmargin}{\labelsep}}
    \item[{[P1, P2]}] I carried out the analytical calculations and the numerical simulations, wrote all the code, produced all the figures, and wrote the manuscripts.

    \item[{[P3]}] I carried out the numerical study, wrote all the code, produced all the figures, and wrote the manuscript.

    \item[{[P4]}] I carried out the numerical study and wrote all the code for the machine-learning part of the work. The parallel tempering code used to generate the training data was adapted from a code by F.~Ricci-Tersenghi. I produced all the figures and wrote the manuscript.
\end{list}

In all four works, the co-authors (G.~Biroli, P.~Charbonneau, and M.~Gabri\'e for [P1]; F.~Ricci-Tersenghi and F.~Zamponi for [P2]--[P4]) contributed theoretical input and guidance on the direction of the research, and revised the manuscripts.

\chapter*{Introduction}
\markboth{Introduction}{}
\phantomsection
\addcontentsline{toc}{chapter}{Introduction}
Drug discovery, materials design, financial markets, protein folding, epidemic spreading, collective behavior, biological and artificial neural networks are just a few of the many areas modeled and studied through the lens of statistical mechanics. Many of the interesting characteristics of the above systems, such as phase transitions, can be described, at least qualitatively, by apparently simple models. However, these models are often extremely challenging to study analytically, and therefore they are often analyzed using electronic computers. Numerical sampling, in general, and Markov chain Monte Carlo methods, in particular, have therefore become a cornerstone of modern scientific inquiry, and are now considered everyday tools in many fields of science.

However, despite the significant progress since the first implementations by Metropolis and collaborators in the 1950s, the computational cost of numerics still remains prohibitive for many systems of interest. This has sparked intense research into developing faster and more efficient algorithms and techniques to carry out these simulations. In extreme cases, such hurdles have even motivated the development of custom-built hardware.
Among the many sampling challenges encountered, few are as formidable as phase transitions---the very source of physical interest for many systems (like ferromagnets and
superconductors)
and an unwelcome feature for most others (like the SAT--UNSAT transition in satisfiability problems and the emergence of spurious memories and catastrophic forgetting in associative memories).

The standard Ising model of ferromagnetism, for instance, exhibits \textit{critical slowing down} upon approaching its disorder-to-order (paramagnetic-to-ferromagnetic) transition temperature.
This slowing down consists of a rapid growth of the autocorrelation time (i.e., the time it takes for simple Monte Carlo schemes to decorrelate configurations) as the critical temperature is approached. In particular, the autocorrelation time diverges in the thermodynamic limit of infinitely large models. This phenomenon appears in a plethora of other models and severely hinders our ability to study their critical behavior, making beating critical slowing down a central challenge in numerical simulations. Although in some cases (like the aforementioned Ising model) clever system-specific schemes can mitigate this slowing down by capturing the growth of the underlying correlation length and thus introducing suitable collective moves, the resulting gains are oftentimes not easily generalizable, limiting the scope of their applicability.

Recent years have, however, opened a promising new route for overcoming sampling difficulties.
Building on remarkable advances in machine-learning methodologies in computer science, biology and chemistry, \emph{generative models} have been developed to sample hard-to-study distributions. After proper training, these schemes can produce configurations (approximately) drawn from the target distribution. They can then be introduced in Monte Carlo schemes as a clever way to propose collective moves.
These approaches have shown promising results in a variety of problems ranging from optimization (i.e., ground state search) of complex systems to sampling of multimodal targets. However, as the field is still in its infancy, many questions remain open, in particular on how these machine-learning-based algorithms perform in hard-to-sample scenarios when compared to classical methods. 

This thesis investigates these questions by studying the application of generative models for the sampling of statistical mechanics models from both an analytical and a numerical point of view. In particular, \partref{part:background} introduces the main systems and sampling methodologies (both classical and machine-learning-based) studied in this work. \partref{part:results} presents the main results, consisting of both analytical computations for chosen simple systems and numerical simulations for more complex ones. Finally, \partref{part:conclusions_perspectives} summarizes the main results and presents possible future directions for research.

Each chapter of \partref{part:results} is based on a co-authored publication~\cite{del2026critical, del2025performance, del2025demonstrating, del2025nearest}. The complete list of these publications, together with the other works produced during the doctoral program but not included in this thesis, is given in the \hyperref[cha:publications]{List of publications} preceding this Introduction, which also contains a statement of the author's contribution to each of the publications on which this thesis is based.

The thesis is organized as follows.

\begin{itemize}
    \item \partref{part:background}: \textbf{Background}
    \begin{itemize}
        \item \chapterref{cha:sm_models}: \textbf{\textit{Models from statistical mechanics}}.\\
        This chapter introduces the Gibbs--Boltzmann distribution and the models from statistical mechanics that serve as benchmarks throughout the thesis. It discusses Ising systems, from the analytically tractable Curie--Weiss model to Edwards--Anderson spin glasses, and the relation between Ising optimization and quadratic unconstrained binary optimization problems. Additionally, it introduces the $O(n)$ model from statistical field theory and its Gaussian $n \to \infty$ limit.

        \item \chapterref{cha:classical_sampling}: \textbf{\textit{Classical numerical methods for sampling}}.\\
        This chapter reviews the classical (non-machine-learning-based) Monte Carlo methods used as a reference point for the rest of the work. Starting from the Metropolis--Hastings algorithm, it introduces simulated annealing, population annealing, and parallel tempering.

        \item \chapterref{cha:ml_sampling}: \textbf{\textit{Machine learning for sampling}}.\\
        This chapter presents the generative-machine-learning tools studied in this thesis. It first describes commonly used generative models, in particular, autoregressive architectures and diffusion models. The way in which these generative models can be used to propose moves for a Monte Carlo scheme in an unbiased way is then discussed. Finally, the chapter discusses strategies for training these generative models when only the unnormalized target distribution is known and no samples are available, as is typically the case in numerical sampling.
    \end{itemize}

    \item \partref{part:results}: \textbf{Results}
    \begin{itemize}
        \item \chapterref{cha:paper_diffusion}: \textbf{\textit{Generative diffusion and critical slowing down: the Gaussian model case}}.\\
        This chapter studies diffusion models in an analytically controlled statistical-field-theory setting, namely the large-$n$ (Gaussian) limit of the $O(n)$ model. The exact score is derived and the training and generation dynamics of a single-layer linear network whose form matches that of the exact score are analyzed. It is then shown how, in this setting, critical slowing down appears in the training of the network, with learning becoming slower as the critical point is approached. Furthermore, the chapter explores how an appropriate degree of overparameterization, achieved via the introduction of additional linear layers in the architecture, can substantially mitigate this slowdown, indicating that diffusion models may, at least in some settings, overcome it and outperform classical algorithms. This chapter is based on \cite{del2026critical}.

        \item \chapterref{cha:paper_cw}: \textbf{\textit{Global annealing on the Curie--Weiss model}}.\\
        This chapter provides an analytically tractable test of the machine-learning-assisted global annealing procedure with a shallow architecture on the Curie--Weiss model. It derives the optimal model parameters and training dynamics, and uses them to study thermalization (as proxied by magnetization first passage time) during the global annealing procedure, highlighting the advantages of adding local Metropolis--Hastings moves to the global annealing procedure. This chapter is based on \cite{del2025performance}.

        \item \chapterref{cha:paper_optimization}: \textbf{\textit{Global annealing for spin glass optimization}}.\\
        This chapter moves from controlled theory to large-scale numerical benchmarking. It compares global annealing with simulated annealing and population annealing for ground state search of three-dimensional Edwards--Anderson spin glasses. It shows under controlled wall-clock comparisons that global learned moves combined with local updates can outperform state-of-the-art classical solvers on large and difficult instances. This chapter is based on \cite{del2025demonstrating}.

        \item \chapterref{cha:paper_4N}: \textbf{\textit{The nearest-neighbors neural network architecture}}.\\
        This chapter introduces the $\Nf$ architecture, a physically motivated sparse autoregressive model designed for locally interacting systems. The number of layers is related to the correlation length of the target model, yielding a scalable architecture with a number of parameters linear in the system size; the chapter benchmarks it on the two-dimensional Edwards--Anderson spin glass and tests its ability to reproduce energies, correlations, and overlap distributions. This chapter is based on \cite{del2025nearest}.
    \end{itemize}

    \item \partref{part:conclusions_perspectives}: \textbf{Conclusions and perspectives}
    \begin{itemize}
        \item \chapterref{cha:conclusions}: \textbf{\textit{Conclusions}}.\\
        This chapter summarizes and reframes the main results of the thesis.

        \item \chapterref{cha:future_directions}: \textbf{\textit{Future directions: where do we go from here?}}\\
        This chapter discusses possible continuations of the work, including extensions to finite-temperature sampling, additional systems, and the usage of more advanced architectures.
    \end{itemize}
\end{itemize}

\glsresetall

\mainmatter

\part{Background}\label{part:background}

\chapterwithsummary{Models from statistical mechanics}{This chapter introduces the main models from statistical mechanics that will be studied in this thesis.}\label{cha:sm_models}
Statistical mechanics, together with quantum mechanics, represents one of the major conceptual innovations in twentieth-century physics \cite{gibbs1902elementary}. It has proved to be an extraordinarily powerful framework, capable of describing ``the interplay of disorder and fluctuations in physical systems from atomic to planetary scales,'' as stated in the motivation for awarding Giorgio Parisi the 2021 Nobel Prize in Physics \cite{NobelPhysics2021}. Indeed, statistical mechanics has been able to address fundamental problems not only in physics but also in a wide range of other disciplines, including biology \cite{ballerini2008interaction,cavagna2010scale,mora2011biological,pesaran2018investigating, anishchenko2018contact, cocco2018inverse, wang2022inference}, ecology \cite{may1972will, tang2014reactivity, roy2020complex}, economics \cite{laloux1999noise,bouchaud2003theory,bury2013market, zhao2018stock}, computer science \cite{mezard2003two, jia2004spin, mezard2002analytic, mezard2002random, braunstein2005survey, lucas2014ising, hopfield1985neural, krauth1989cavity, zhang2025relationship}, and sociology \cite{shumovskaia2021online, corberi2024kinetics}. Many of the concepts and techniques developed within statistical mechanics have become invaluable tools for analyzing complex systems and answering questions arising in otherwise seemingly unrelated fields.

In the best tradition of theoretical physics, one of the main strengths of statistical mechanics lies in its ability to formulate and study simple models that nevertheless display rich behavior and reproduce the phenomenology observed in real systems. The prototypical example is the Ising model, which provides a minimal description of the ferromagnetic--paramagnetic phase transition occurring at the Curie temperature \cite{Acharyya2026} (the model will be discussed in detail below). Over the years, numerous models have been introduced to describe collective phenomena arising in the aforementioned disciplines. Some (arbitrary) examples include voter models, which provide simplified descriptions of opinion formation and electoral dynamics \cite{corberi2024kinetics}, the Vicsek model, which describes the flocking behavior of birds \cite{vicsek1995novel}, and the Kuramoto model, which captures the spontaneous synchronization observed in systems such as populations of flashing fireflies \cite{kuramoto1975international, acebron2005kuramoto}.

This thesis investigates the simulation of selected classes of statistical mechanics models using machine-learning techniques. Given the number of choices available, this Chapter introduces, as a first step, those that will be considered throughout the dissertation, and discusses their theoretical significance, characteristic behavior, and practical applications.

\section{Ising models}

In this thesis, we will consider models that can be described in terms of the \gls{gb} distribution. 
Given a set of $N$ (usually much larger than one) random variables $\bs = \{\s_1,\cdots,\s_N\}$, 
the \gls{gb} distribution is written in the form
\begin{equation}\label{eq:GB_distribution}
    \PGB(\bs) = \frac{e^{-\beta \HH(\bs)}}{\mathcal{Z}(\beta)} \ .
\end{equation}
In statistical physics language,
the normalization constant $\mathcal{Z}(\beta)$ is called the partition function, $\HH(\bs)$ is called
the Hamiltonian 
and $\beta = 1/T$ is the inverse temperature, corresponding to a global rescaling
of~$\HH(\bs)$. Given an observable $\mathfrak{O}(\bs)$, its (canonical) thermal average $\langle \mathfrak{O} \rangle$ is defined as the expectation value with respect to the \gls{gb} distribution
\begin{equation}\label{eq:thermal_average}
    \langle \mathfrak{O} \rangle = \mathbb{E}_{\bs \sim P_\mathrm{GB}}[\mathfrak{O}] = \sum_{\bs} P_\mathrm{GB}(\bs)\mathfrak{O}(\bs),
\end{equation}
where the sum runs over the set of all possible $\bs$.

While Eq.~\eqref{eq:GB_distribution} is simply a trivial definition, i.e., $\HH(\bs) = - \frac1{\beta}\log \PGB(\bs) + \text{const}$,
the central idea of Gibbs--Boltzmann distributions is
that $\HH(\bs)$ is expanded as a sum of few-body interactions. For instance, in the special case of binary (Ising) variables, $\s_i \in \{+1,-1\}$, one can always write
\begin{equation}\label{eq:H_exp}
    \HH(\bs) = - \sum_{i} h_i \sigma_i
    -\sum_{ i<j} J_{ij} \sigma_i \sigma_j 
    - \sum_{i<j<k} J_{ijk} \sigma_i \sigma_j \sigma_k + \cdots
\end{equation}

There are several reasons for expanding the Hamiltonian $\mathcal{H}$ rather than the probability distribution $P$ itself. First, expanding $\mathcal{H}$ and subsequently exponentiating it automatically guarantees the positivity of the resulting statistical weight, independently of the particular form of the expansion. Second, an expansion of the Hamiltonian of the form above is directly connected to the maximum-entropy principle. In particular, maximizing the entropy of the distribution subject to constraints on expectation values of products of up to $k$ distinct variables leads to an exponential-family distribution whose Hamiltonian contains interactions involving up to $k$ variables.

In many applications, the expansion in Eq.~\eqref{eq:H_exp} is truncated to the pairwise terms, thus neglecting higher-order interactions. This leads to a Hamiltonian
\begin{equation}\label{eq:spin_glass_H}
    \HH(\boldsymbol{\sigma}) = - \sum_{i<j} J_{ij} \sigma_i \sigma_j - \sum_i h_i \sigma_i ,
\end{equation}
parametrized by local \changes{external} fields $h_i$ and pairwise couplings $J_{ij}$. The fields $h_i$ act as biases on individual spins, whereas the couplings $J_{ij}$ determine the behavior of pairs of spins. In particular, $J_{ij}>0$ identifies a ferromagnetic interaction, with spins $i$ and $j$ tending to align and thus have the same sign, while $J_{ij}<0$ identifies an antiferromagnetic interaction, with the two spins energetically preferring to have opposite signs. Equation~\eqref{eq:spin_glass_H} is the most general Hamiltonian for Ising spins containing interactions up to pairwise order (since $\sigma_i^2 = 1$ by construction), and we shall refer to it as the \textit{Ising Hamiltonian}. The specific values of the parameters $h_i$ and $J_{ij}$ (for instance, which are nonzero and what signs they have) define the class of models under study and determine their physical properties. These can range from the relatively simple Curie--Weiss model to the much more complex Edwards--Anderson spin glasses. We describe these models below.

\subsection{The Curie--Weiss model}\label{sec:curie_weiss}

The \gls{cw} model is the simplest and best-known model of ferromagnetic phase transitions. It qualitatively describes how ferromagnetic materials, such as iron, cobalt, and nickel, exhibit spontaneous magnetization below a critical temperature $T_c$, known as the Curie temperature, while their spontaneous magnetization vanishes above $T_c$.

In the \gls{cw} model, the state of the system is given by a set of $N$ Ising variables, $\boldsymbol{\sigma}$, with $\sigma_i \in \{+1, -1 \}$ for $i = 1, \dots, N$. The Hamiltonian in the zero-field case reads
\begin{equation}
    \mathcal{H}(\bs) = - \frac{1}{N}\sum_{i<j} \sigma_i \sigma_j,
\end{equation}
i.e., Hamiltonian~\eqref{eq:spin_glass_H} with $h_i = 0$ for all $i$ and $J_{ij} = 1/N$.\footnote{The $1/N$ scaling is chosen in order to make the Hamiltonian extensive in $N$.} It is therefore a ferromagnetic, fully connected model, since $J_{ij} > 0$ for every pair $i \neq j$. Up to an additive constant, the Hamiltonian can be rewritten as
\begin{equation}\label{eq:HCW}
    \mathcal{H}(\bs) =-\frac{N}{2}m^2(\bs) \ ,
\end{equation}
where $m(\bs) = \frac{1}{N}\sum_i \sigma_i$ is the (intensive) magnetization of the system.

\begin{figure}[t]
    \centering
    \includegraphics[width=1\linewidth]{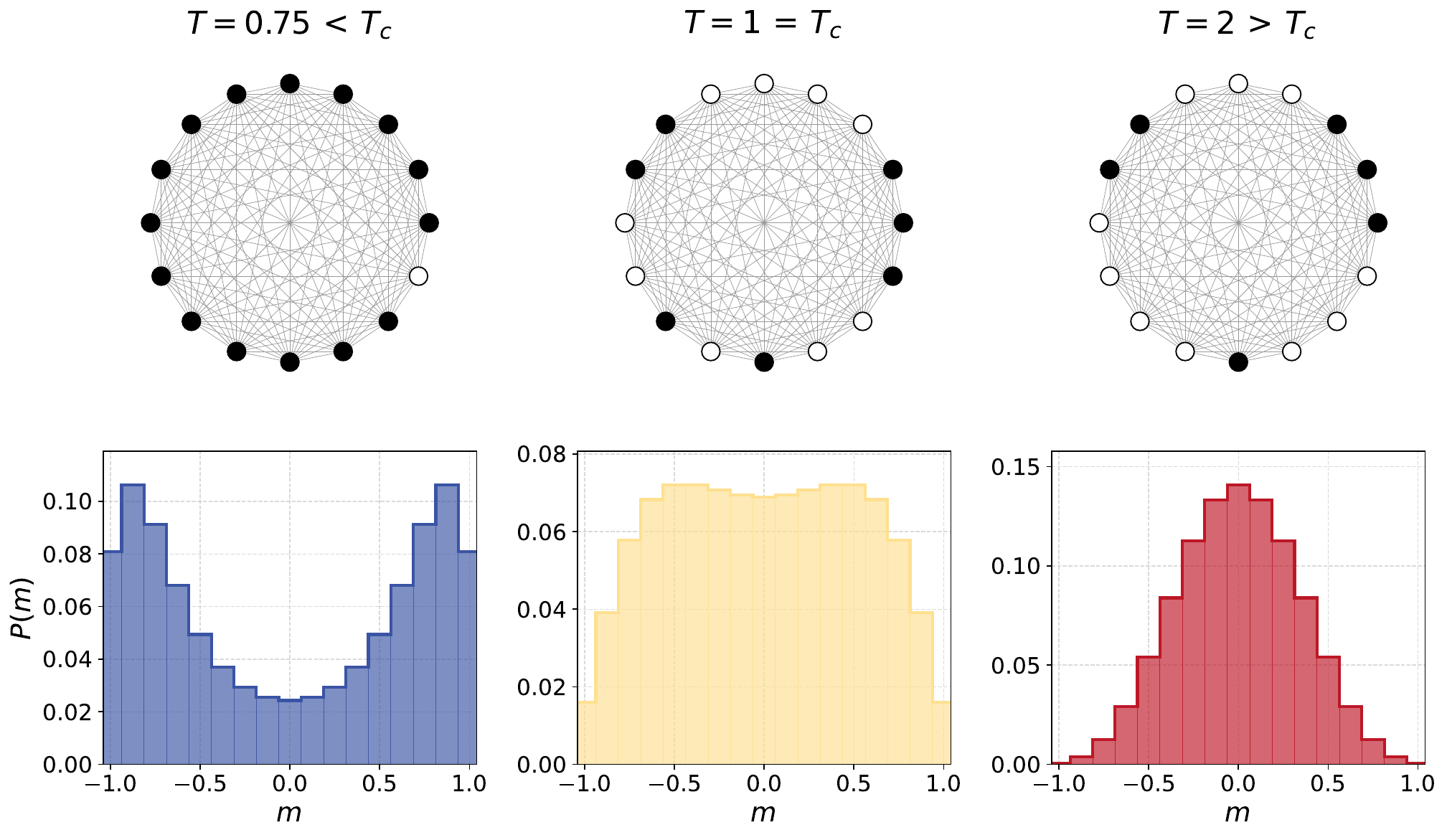}
    \caption{The Curie--Weiss model for $N = 16$ spins at $T = 0.75, 1$, and $2$, respectively below, at, and above the critical temperature of the $N \to \infty$ system. \textbf{Top row:} example equilibrium configurations of the system (black and white dots represent $-1$ and $+1$ spins, respectively, while the lines indicate the all-to-all connections of the system). \textbf{Bottom row:} the probability distribution $P(m)$ of the magnetization $m$. As the temperature decreases from above $T_c$ to below $T_c$, the magnetization distribution changes from having a single peak centered at zero to having two peaks at nonzero magnetizations. This corresponds to the ordering of the system: the spins change from taking approximately random values at high temperature to being predominantly aligned at low temperature.}
    \label{fig:curie_weiss_equilibrium}
\end{figure}

This model captures the ferromagnetic-to-paramagnetic behavior described above. In particular, it undergoes a second-order phase transition in the thermodynamic limit at a critical temperature $T_c = 1$, passing from a disordered paramagnetic phase at $T > 1$ to an ordered ferromagnetic phase at $T < 1$ \new{(see Chapter 2 of \cite{friedli2018statistical} for a pedagogical introduction)}. In the ferromagnetic phase, the model develops a nontrivial spontaneous equilibrium magnetization, which is given by the nonzero solution $m^*$ of the equation
\begin{equation}\label{eq:m_CW}
    m^* = \tanh(\beta m^*),
\end{equation}
and the probability distribution of the magnetization $m$, $P(m)$, passes from being peaked around 0 to being peaked at $\pm m^*$, as shown in \figureref{fig:curie_weiss_equilibrium} for a small system.

Additionally, at the critical temperature, the model exhibits nontrivial critical behavior: in the thermodynamic limit, the magnetic susceptibility diverges, while the specific heat displays a finite discontinuity. Moreover, for numerical simulations based on local updates, the relaxation and autocorrelation times grow near criticality, making the generation of statistically independent samples increasingly expensive. This phenomenon, known as \textit{\gls{csd}}, will be discussed in detail in the next Chapter.

For these reasons, the model provides a particularly useful benchmark for a theoretical analysis of the performance of machine-learning methods in physical simulations. On the one hand, it is simple enough to admit an analytical treatment, at least in certain regimes. On the other hand, it still exhibits nontrivial critical behavior. In particular, the \gls{csd} experienced by conventional local-update Monte Carlo algorithms near the phase transition provides a natural setting in which to compare machine-learning-based sampling methods with classical Monte Carlo techniques.

\subsection{Spin glasses}\label{sec:models_spin_glasses}

\begin{figure}
    \centering
    \begin{tikzpicture}
    \draw
            
            (0,0) node[circle, draw] (1){$+$}
            (0,3) node[circle, draw] (2){$+$}
            (3,3) node[circle, draw] (3){$+$}
            (3,0) node[circle, draw] (4){?}
    
            (-0.8,1.5) node (5){$J_{13}>0$}
            (3.8,1.5)  node (6){$J_{24}<0$}
            (1.5,-0.8) node (7){$J_{34}>0$}
            (1.5,3.8)  node (8){$J_{12}>0$};
    
          \begin{scope}[-]
            \draw [-,very thick] (1) to (2);
            \draw [-,very thick] (2) to (3);
            \draw [-, very thick, dashed] (3) to (4);
            \draw [-,very thick] (4) to (1);
          \end{scope}
    \end{tikzpicture}\caption[Example of a frustrated \textit{plaquette}]{Example of a frustrated \textit{plaquette}. Whatever value is assigned to the fourth spin, there will be one unsatisfied coupling.}\label{fig:frustration}
    \end{figure}
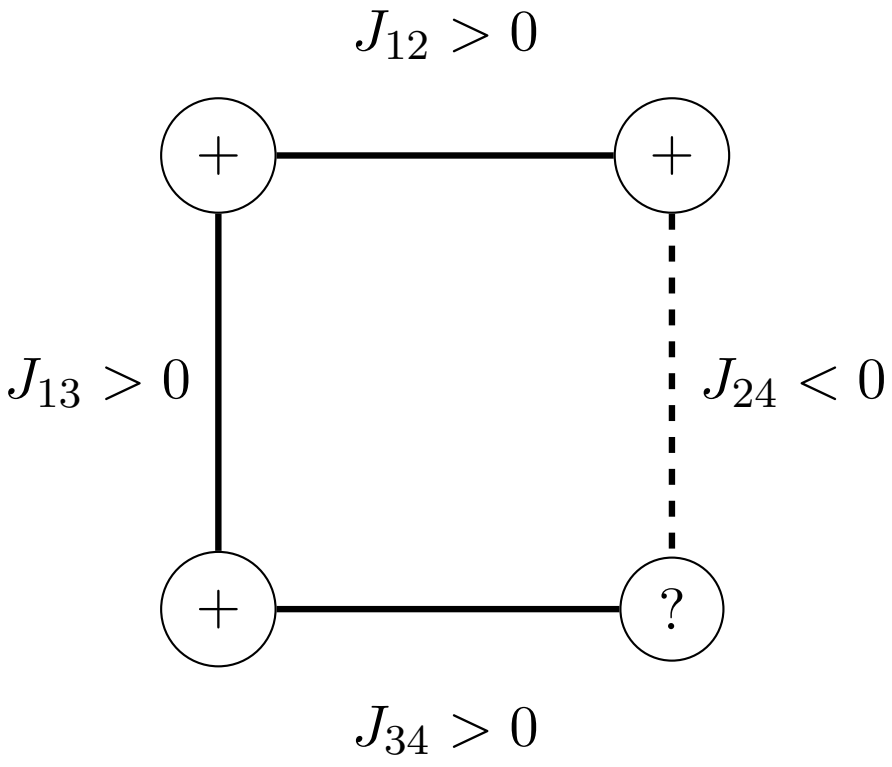

A more complicated model than the \gls{cw} model is obtained by taking the $J_{ij}$ to be quenched random variables with both positive and negative signs, thus making the system \textit{disordered}. Each realization of the $J_{ij}$ defines a different instance of the Hamiltonian \eqref{eq:spin_glass_H}. This disorder introduces \textit{frustration}, as the ferromagnetic ($J_{ij}>0$) and antiferromagnetic ($J_{ij}<0$) couplings compete and make it impossible to satisfy all interactions at once (see \figureref{fig:frustration} for an example). This model describes \textit{spin glasses}, alloys formed by noble metals (such as gold, silver, and copper) diluted with transition-metal ions (such as iron and manganese)\footnote{Additional compounds, such as $\text{CdCr}_{1.7}\text{In}_{0.3}\text{S}_4$, have also been shown to exhibit spin-glass properties.} \cite{binder1986spin}. When cooled sufficiently, spin glasses exhibit strongly out-of-equilibrium dynamics and varied phenomenology, including aging, rejuvenation, and memory \cite{vincent2007ageing}.

Typically, the couplings $J_{ij}$ are taken to be independent random variables drawn either from a Gaussian distribution,
\begin{equation}
    J_{ij} \sim \mathcal{N}(J_0,J^2),
\end{equation}
with mean $J_0$ and variance $J^2$, or from a bimodal distribution,
\begin{equation}
    J_{ij}=J_0+J\epsilon_{ij},
    \qquad
    \mathbb{P}(\epsilon_{ij}=+1)
    =
    \mathbb{P}(\epsilon_{ij}=-1)
    =
    \frac{1}{2},
\end{equation}
where the $\epsilon_{ij}$ are Rademacher random variables. When every pair of spins interacts, with the couplings appropriately rescaled with the system size so that $J_0 = \mathcal{O}(1/N)$ and $ J^2= \mathcal{O}(1/N)$,\footnote{Again, these scalings are chosen in order to make the Hamiltonian extensive in $N$.} one obtains the celebrated \gls{sk} model \cite{sherrington1975solvable}, whose mean-field solution was developed by Parisi through the replica-symmetry-breaking scheme \cite{Parisi1979, Parisi1980a, Parisi1980b, Parisi1983a, Parisi1983b}. By contrast, restricting the interactions to nearest-neighbor pairs on a $d$-dimensional lattice yields the $d$-dimensional \gls{ea} model \cite{edwards1975theory}. In this thesis, we consider the \gls{ea} model in the absence of an external magnetic field, with unbiased Gaussian couplings ($J_0=0$) and unit disorder strength ($J=1$), in both two and three spatial dimensions. 

For integer dimensions greater than or equal to three,\footnote{Studies locate the lower critical dimension between two and three \cite{dahlberg2025spin}.} these models undergo a phase transition identified not by the magnetization, as in the \gls{cw} model, but by the probability distribution of the so-called overlap. The overlap $q$ between two spin configurations, $\boldsymbol{\sigma}^1 = \{ \sigma^1_1, \sigma^1_2, \dots, \sigma^1_N \}$ and $\boldsymbol{\sigma}^2 = \{ \sigma^2_1, \sigma^2_2, \dots, \sigma^2_N \}$, is defined as
\begin{equation}
    q_{12} = \frac{1}{N}\boldsymbol{\sigma}^1 \cdot \boldsymbol{\sigma}^2 = \frac{1}{N} \sum_{i = 1}^N \sigma^1_i \sigma^2_i.
\end{equation}
Its probability distribution $P(q)$ is obtained when the two configurations are drawn independently from the \gls{gb} distribution for the same coupling realization. Above the transition, in the thermodynamic limit and in the absence of an external field, $P(q)$ is a delta distribution centered at zero, but it becomes nontrivial in the spin-glass phase.

These models are interesting not only because of their rich physical behavior, but also because of their computational complexity. Indeed, determining the ground state of an Ising spin glass is an NP-hard problem in $d \geq 3$ \cite{barahona1982computational}. Additionally, finite-temperature sampling is challenging even at moderately low temperatures because of phenomena such as temperature chaos \cite{rizzo2003chaos, fernandez2013temperature}. This has motivated the development of the custom-built Janus hardware (and its successor, Janus II) \cite{belletti2008janus, baity2012reconfigurable, BaityJesi2014} and the ongoing search for better and faster algorithms \cite{wang2020evidence, chilin2026cluster}, since state-of-the-art methods on commercial computers can currently reach sizes of only a few thousand spins. These properties make spin glasses natural benchmarks for the development and evaluation of optimization and sampling algorithms. Their relevance in this context is further strengthened by the direct correspondence between Ising energy minimization and \gls{qubo} problems, a class of discrete optimization problems widely studied in the computer science literature, which we describe in the next Section.

\subsection{QUBO problems: combinatorial optimization}

A wide range of combinatorial optimization problems belongs to the \gls{qubo} class~\cite{boettcher2019}, where one wants to find $\mathbf{x}^* = \operatorname*{arg\,min}_{\mathbf{x}} E(\mathbf{x})$ for
\begin{equation}
    E(\mathbf{x}) =  - \sum_{i < j} Q_{ij} \, x_i x_j - \sum_{i} b_i x_i,
\end{equation}
where $\mathbf{x}=(x_1,\dots,x_N)$ is a set of $N$ Boolean variables, with $x_i \in \{0, 1\}$; $Q_{ij}$ and $b_i$ are constant coefficients.
Optimization over the QUBO class is completely equivalent to the ground-state search for the Ising Hamiltonian~\eqref{eq:spin_glass_H} described above~\cite{lucas2014ising}, i.e., to searching for $\boldsymbol{\sigma}^*$ such that
\begin{equation}\label{eq:argminH}
    \boldsymbol{\sigma}^* = \operatorname*{arg\,min}_{\boldsymbol{\sigma}} \; \HH(\boldsymbol{\sigma})
\end{equation}
under the mapping
\begin{equation}\label{eq:mapping_QUBO}
    x_i=\frac{1+\sigma_i}{2},
    \qquad
    \sigma_i=2x_i-1,
\end{equation}
\begin{equation}
    E(\mathbf{x}(\boldsymbol{\sigma}))
    =
    \HH(\boldsymbol{\sigma})+C,
\end{equation}
with
\begin{equation}
    J_{ij}=\frac{Q_{ij}}{4},
    \qquad
    h_i=\frac{b_i}{2}+\frac{1}{4}\sum_{j\neq i}Q_{ij},
    \qquad
    C=-\frac{1}{4}\sum_{i<j}Q_{ij}-\frac{1}{2}\sum_i b_i,
\end{equation}
with $Q_{ij}$ understood to be symmetric. Since $C$ is independent of the configuration, it does not affect the minimization, and the two problems have corresponding solutions related by \eqref{eq:mapping_QUBO}.

\gls{qubo} problems and, correspondingly, Ising optimization are linked to many tasks, such as graph partitioning, exact cover, set packing, and satisfiability \cite{lucas2014ising,glover2022quantum}. Developing algorithms capable of sampling and/or optimizing such systems is therefore of interest not only in physics but also in many real-world applications.

\section{Field models: from Landau--Ginzburg to the Gaussian model}\label{sec:field_models}

The models presented in the preceding Sections have discrete variables in a discrete space (e.g., a $d$-dimensional lattice). Statistical mechanics, however, also deals with continuous models in continuous space. These models are usually studied using statistical field theory and have proved invaluable for developing techniques such as the renormalization group, for deriving accurate predictions about the critical properties of many systems, and for shedding light on concepts such as universality and multiscale behavior \cite{wilson1974renormalization,hohenberg1977theory,wilson1983renormalization, cavagna2023natural}.

In statistical field theory, the Gibbs--Boltzmann distribution~\eqref{eq:GB_distribution} is written as
\begin{equation}\label{eq:GB}
    P_\mathrm{GB}(\vec{\varphi}) = \frac{1}{\mathcal{Z}}e^{-\mathfrak{S}(\vec{\varphi})},
\end{equation}
where the action $\mathfrak{S}$ plays the role of the Hamiltonian in Eq.~\eqref{eq:GB_distribution} and $\mathcal{Z}=\int \mathcal{D}\vec{\varphi}\,e^{-\mathfrak{S}(\vec\varphi)}$ is the partition function. The action depends on the fields $\vec{\varphi}(\vec{x})$, which are continuous (scalar or multicomponent) variables defined at the points $\vec{x}$ of a $d$-dimensional volume $V$.\footnote{The spatial variable $\vec{x}$ should not be confused with the Boolean vector $\mathbf{x}$ defined in the preceding Section.} As for discrete spins, the average of an observable $\mathfrak{O}$ with respect to \eqref{eq:GB} is denoted by $\langle \mathfrak{O} \rangle$.

As for the Hamiltonian, the specific choice of the action defines the model. In this Section, we describe several choices, starting from the Landau--Ginzburg action and arriving, via a simplifying limit of the $O(n)$ model, to the Gaussian model.

\subsection{The Landau--Ginzburg and $O(n)$ model actions}
For scalar fields, one can write the well-known Landau--Ginzburg action
\begin{equation}
    \label{eq:landau}
    \mathfrak{S}[\varphi]
    =
    \int_V \dd^d x\,
    \left[
        \frac{1}{2}\sum_{\nu=1}^{d}
        \left(\partial_\nu\varphi\right)^2
        +\frac{m^2}{2}\varphi^2
        +\frac{g}{4!}\varphi^4
    \right],
\end{equation}
which is the statistical-field-theory counterpart of the ferromagnetic finite-dimensional Ising model and describes the ferromagnetic--paramagnetic transition. Indeed, $m^2$ and $g>0$ control the model behavior, with the \emph{mass} parameter $m$ playing a role analogous to temperature. Equation~\eqref{eq:landau} was used in Ref.~\cite{wilson1972critical} to derive the critical exponents of the Ising model.

The $n$-component generalization of action~\eqref{eq:landau} is commonly called the $O(n)$ model, and it was first proposed by Eugene Stanley in the late 1960s~\cite{stanley1968dependence} in its lattice version. This continuous-space version has since become a staple of statistical field theory (see, e.g., Refs.~\cite{itzykson1991statistical,ZinnJustin2002,mussardo2020statistical}). Its action reads
\begin{equation}\label{eq:fullaction}
\mathfrak{S}(\vec{\varphi}) = \frac{1}{2} \int_V \dd^d \vec{x}\,\left[
\sum_{\nu=1}^{d}\sum_{a=1}^{n}\bigl(\partial_\nu \varphi_a\bigr)^2
+ m^2 \sum_{a=1}^n \varphi_a^2
+ \frac{g}{2n}\left(\sum_{a=1}^n \varphi_a^2\right)^2
\right],
\end{equation}
where $\vec{\varphi} = \vec{\varphi}(\vec{x})$ is now an $n$-component vector field over the $d$-dimensional volume $V$.

\subsection{The Gaussian model}

In the limit $n\rightarrow\infty$, the $O(n)$ action~\eqref{eq:fullaction} is equivalent to a Gaussian action for a large class of observables (see \chapterref{cha:paper_diffusion} for the computation):
\begin{equation}\label{eq:lambda_action}
\mathfrak{S}_\Lambda(\vec{\varphi}) = \frac{1}{2}\int_V \dd^d \vec{x} \left[ 
 \sum_{\nu=1}^{d}\sum_{a=1}^{n} (\partial_\nu \varphi_a)^2
+ (m^2 + \Lambda g) \sum_{a=1}^{n} \varphi_a^2 
\right],
\end{equation}
with the parameter $\Lambda$ self-consistently determined by
\begin{equation}
\label{eq:lambdadefinition}
\Lambda = 
\frac{1}{(2\pi)^d} \int \dd^d \vec{k} \,
\frac{1}{\vec{k} \cdot \vec{k} + m^2 + \Lambda g},
\end{equation}
as in Ref.~\cite[Eq.~(17.5)]{Fradkin2021} up to some constants in the definition of the action.

This equivalence holds, for example, for all observables involving a finite number of field components.

In this limit, the effective mass, $m_\mathrm{eff}^2 = m^2+\Lambda g$, fully controls the model behavior. In particular, a phase transition takes place at the critical point $m_\mathrm{eff}=0$, and therefore it can be reached from above by sending $m_\mathrm{eff}^2 \to 0$.\footnote{The ferromagnetic phase expected for $m_\mathrm{eff}^2<0$ is unreachable, because the Gaussian $O(n \to\infty)$ model
is then ill-defined.}

Note that, although the condition for criticality is well-defined, it cannot be said \textit{a priori} that there exists a finite $m^2$ such that, upon solving Eq.~\eqref{eq:lambdadefinition}, $m_\text{eff}^2$ vanishes. For example, $d = 1$ yields
\begin{equation}
    m_\text{eff}^2 = m^2+\frac{g}{2}\frac{1}{\sqrt{m_\text{eff}^2}},
\end{equation}
which, for $m_\text{eff}^2 \to 0$, implies a negatively diverging $m^2$, i.e., $m^2 \sim -1/\sqrt{m_\text{eff}^2}$.\footnote{For statistical field-theoretic models, $m^2$ can be negative. The model remains well-defined.} Analogously, after introducing an ultraviolet (UV) cutoff,\footnote{This cutoff amounts to excluding Fourier modes larger than a cutoff value $k_{\max}=\pi/a$, thus setting a minimum distinguishable length scale following the discretization of space in (hyper)cubes of side $a$.} $d = 2$ yields a divergence of the form $m^2 \sim \log{m_\text{eff}^2}$. In other words, no finite-$m$ (i.e., finite-temperature) phase transition takes place in $d \leq 2$, as expected from the Hohenberg--Mermin--Wagner theorem
\cite{mermin1966absence, halperin2019hohenberg}. (For $d \geq 3$, by contrast, a finite-$m^2$ solution always exists.) For convenience, in this thesis, and in particular in \chapterref{cha:paper_diffusion}, we work directly with the Gaussian field theory and use $m_\mathrm{eff}$ as the control parameter in Eq.~\eqref{eq:lambda_action}, thus allowing us to probe criticality by imposing $m_\mathrm{eff} \to 0$ even for $d \leq 2$.

The Gaussian theory of Eqs.~\eqref{eq:lambda_action} and~\eqref{eq:lambdadefinition} has a well-known lattice counterpart. On a lattice, the $O(n)$ model takes the form of Stanley's $n$-vector model~\cite{stanley1968dependence}, in which each site carries an $n$-component spin of fixed length, $|\vec{S}_i|^2 = n$, interacting ferromagnetically with its nearest neighbors. Stanley showed~\cite{stanley1968spherical} that, as $n\to\infty$, the free energy per spin component of this model coincides with that of the spherical model of Berlin and Kac~\cite{berlin1952spherical}. In the latter, each site carries a single real-valued spin $s_i \in \mathbb{R}$, and the $N$ local constraints on the spin length are replaced by a single global one, $\sum_{i=1}^N s_i^2 = N$. In the thermodynamic limit, the constraint can be enforced through a Lagrange multiplier $\mu$, which yields a Gaussian Boltzmann weight, with $\mu$ acting as a mass term that has to be fixed self-consistently by requiring $\langle s_i^2\rangle = 1$.

The same structure underlies Eqs.~\eqref{eq:lambda_action} and~\eqref{eq:lambdadefinition}. The quartic term of Eq.~\eqref{eq:fullaction} acts as a soft version of the fixed-length constraint of the $n$-vector model: for $m^2<0$, it favors configurations with $|\vec{\varphi}(\vec{x})|^2 \approx n|m^2|/g$. For $n\to\infty$, this term is traded for the mass shift $\Lambda g$ in Eq.~\eqref{eq:lambda_action}, where $\Lambda = \langle\varphi_a^2(\vec{x})\rangle$ is the variance of a single field component, as one can check by computing the latter with the Gaussian action~\eqref{eq:lambda_action} itself. Equation~\eqref{eq:lambdadefinition} thus fixes $m_\mathrm{eff}$ self-consistently through the variance of the field, just as the spherical constraint fixes $\mu$ through $\langle s_i^2\rangle$. The analogy becomes sharper in the limit $g\to\infty$ at fixed $m^2/g < 0$, in which the length constraint is enforced strictly. In this limit, a finite $m_\mathrm{eff}$ requires $\Lambda\to|m^2|/g$: the variance of the field is then fixed, as in the spherical model, and Eq.~\eqref{eq:lambdadefinition} becomes an equation for $m_\mathrm{eff}^2$, which plays the role of $\mu$. The Gaussian theory used in this thesis can therefore be regarded as the continuum counterpart of the spherical model, i.e., of the $n\to\infty$ limit of the $O(n)$ model on the lattice. Consistently, the absence of a phase transition for $d\leq 2$ discussed above mirrors the exact solution of the spherical model, which displays a phase transition only for $d>2$~\cite{berlin1952spherical}.

Having introduced the models investigated in this thesis, we now turn to the computational techniques used to study them. Our main objective is to investigate how machine-learning algorithms can accelerate their sampling. The relevant methods are presented in the next two chapters. We first review established state-of-the-art techniques for classical numerical simulations and then introduce the machine-learning approaches employed in this work.

\chapterwithsummary{Classical numerical methods for sampling}{This chapter introduces the main classical algorithms used for Monte Carlo simulations in statistical mechanics.}\label{cha:classical_sampling}
An analytical treatment of statistical-mechanics systems such as those described in \chapterref{cha:sm_models} is usually infeasible, as in the case of the \gls{ea} model.
The development of computers in the last century, however, has given scientists a formidable tool to study these models in a different way.

Since the pioneering work of the Los Alamos and University of Pennsylvania groups \cite{ulam1947statistical, metropolis1949monte, ulam1952random, metropolis1953equation} (see also Refs.~\cite{metropolis1987beginning, roger1987stan} for historical accounts), numerical simulations have become a central tool in many fields of science, particularly in statistical mechanics. Of particular interest here is the work of Ulam and Metropolis, who first proposed the use of stochastic \textit{Monte Carlo} methods, which have since become some of the most widely used numerical techniques in statistical physics.

\begin{figure}[ht]
    \centering
    \includegraphics[width=0.93\linewidth]{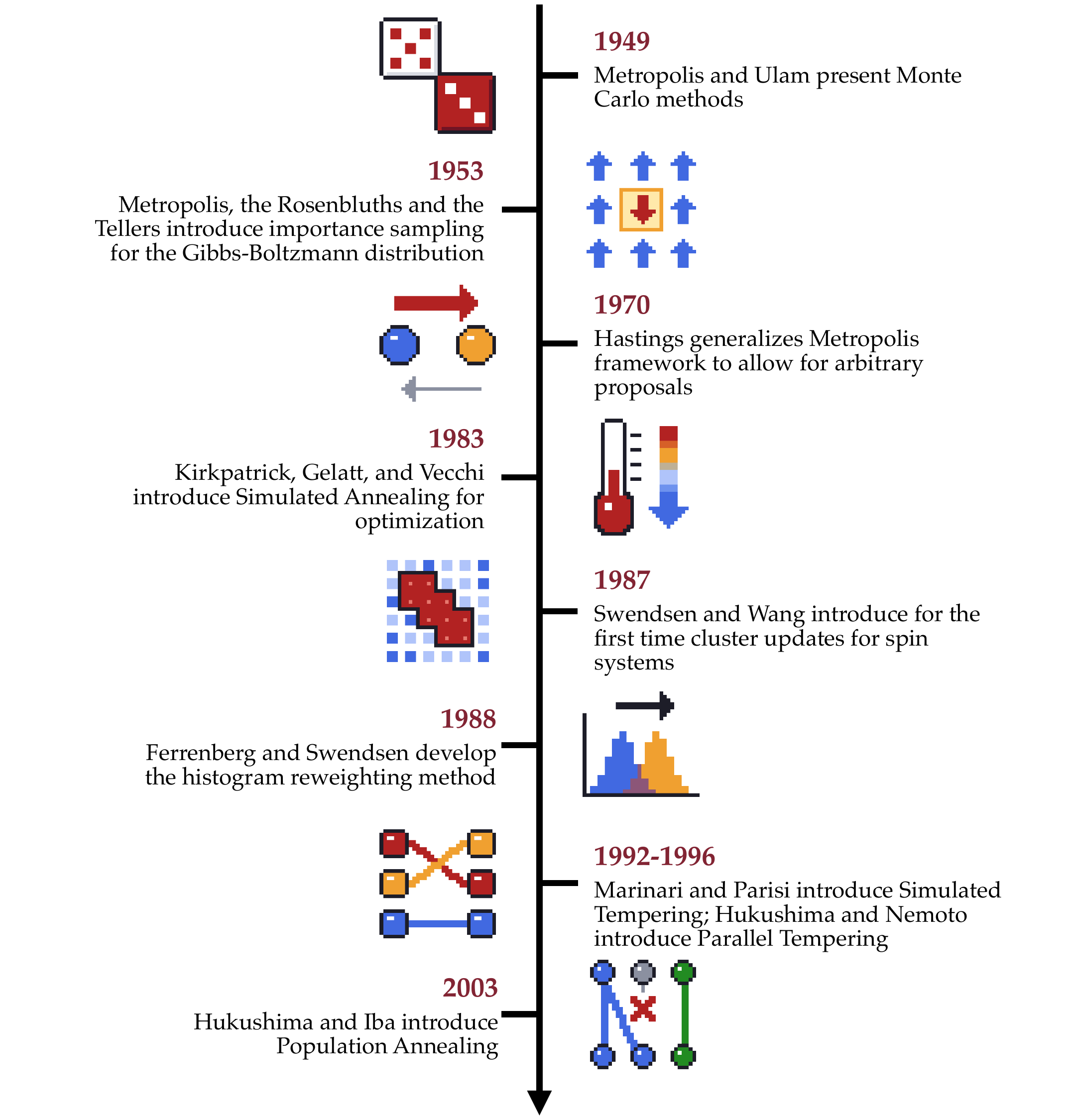}
    \caption{A partial timeline of the history of Monte Carlo methods for the simulation (and optimization) of statistical-mechanics systems, from the 1950s to the early 2000s. Icons illustrate the main idea behind each method.}
    \label{fig:timeline}
\end{figure}

In \figureref{fig:timeline}, we give a brief timeline of the history of the field. In the rest of the chapter, we describe the main algorithms used for \gls{mc} sampling (and optimization) of statistical-physics systems. We start by giving a brief introduction to Markov chains and how they relate to sampling via Markov chain \acrlong{mc}. We then discuss  the Metropolis--Hastings algorithm, the building block of many other schemes, and  several of its  evolutions, in particular simulated annealing, population annealing, and parallel tempering. Additionally, we make a brief \textit{excursus} regarding biased-sampling methods. Finally, we mention the development of Monte Carlo methods for specific classes of models, such as the Swendsen--Wang and Wolff cluster updates.

\section{Monte Carlo methods and Markov chains}\label{sec:background_classical_mc}

The main goal when studying systems such as those described in \chapterref{cha:sm_models} is to compute observables of interest, such as the energy, magnetization, and susceptibility. Because analytical calculations are often infeasible, one turns to numerical methods. Unfortunately, the large number of variables and the resulting high dimensionality usually make direct deterministic evaluation practically impossible, as its computational cost typically scales exponentially with the dimension of the system (the so-called \textit{curse of dimensionality}). Fortunately, a class of stochastic techniques based on (pseudo-)random numbers has been developed to mitigate this problem. These techniques are known as \acrfull{mc} methods.

\subsection{Monte Carlo methods}

\acrlong{mc} methods owe their name to Nicholas Metropolis, who coined the term in the 1940s. The name comes from the famous Monte Carlo casino in Monaco~\cite{metropolis1987beginning}, a byword for games of chance. Indeed, these algorithms use (pseudo-)random numbers to compute quantities of interest.

The first ideas behind Monte Carlo computations date back to the 18th century, in the form of the so-called \textit{Buffon's needle} problem~\cite{buffon1735franccarreau,buffon1777essai}. Buffon computed the probability that a needle dropped at random on a floor marked with equally spaced parallel lines crosses one of them. Laplace later noticed that this result could be used to estimate $\pi$~\cite{laplace1812theorie}. About a century and a half later, Stanislaw Ulam was playing Canfield solitaire while recovering from an illness. He wondered what the probability of winning a game was and, after unsuccessfully trying to compute it with pen and paper, he realized that a more practical approach would be to ``lay it out say one hundred times and simply observe and count the number of successful plays'' (see Ref.~\cite{roger1987stan}). He also realized that this tedious task could be delegated to the electronic computers that were just being developed at that time.

At their heart, modern \gls{mc} methods rest on the same idea. In statistical mechanics, the typical goal is to compute thermal averages, Eq.~\eqref{eq:thermal_average}. Instead of evaluating the high-dimensional sum (or integral) over all configurations, one draws $M$ random (independent) configurations $\bs^{(1)},\dots,\bs^{(M)}$ from the \gls{gb} distribution~\eqref{eq:GB_distribution} and computes the arithmetic mean of the observable:\footnote{Another approach would be to sample configurations e.g. uniformly and then reweight them  to estimate the observables. Due to the high dimensionality of the problem, however, this approach has large variance and is therefore unfeasible.}
\begin{equation}\label{eq:mc_estimator}
    \langle \mathfrak{O} \rangle \simeq \hat{\mathfrak{O}}_M = \frac{1}{M}\sum_{k=1}^{M} \mathfrak{O}\big(\bs^{(k)}\big) \ , \qquad \bs^{(k)} \sim \PGB \ .
\end{equation}
For independent samples, the central limit theorem guarantees that the statistical error of this estimator decreases as $\sqrt{\mathrm{Var}(\mathfrak{O})/M}$, with no exponential dependence on the number of variables: this is how \gls{mc} methods sidestep the curse of dimensionality. However, for most models of interest, no method is known to draw independent samples directly from $\PGB$, whose normalization $\mathcal{Z}(\beta)$ is itself intractable. This problem can be circumvented using Markov chains, as discussed next.

\subsection{Monte Carlo via Markov chains}\label{sec:markov}

The Swiss Army knife of \gls{mc} simulations in statistical mechanics is the class of \gls{mcmc} methods. In conventional \gls{mcmc}, the core idea is to construct a Markov process whose states are the configurations of the physical system and whose stationary probability distribution is the target distribution $P^*$. In statistical-mechanics applications, the target is usually the Gibbs--Boltzmann distribution, $P^* = P_\mathrm{GB}$, given in Eq.~\eqref{eq:GB_distribution}. This condition can be achieved in different ways, and the particular implementation can yield substantial differences in the computational runtime required to correctly estimate the physical observables of interest.

\subsubsection{A brief introduction to Markov chains}

\begin{figure}[t]
    \centering
    \includegraphics[width=1\linewidth]{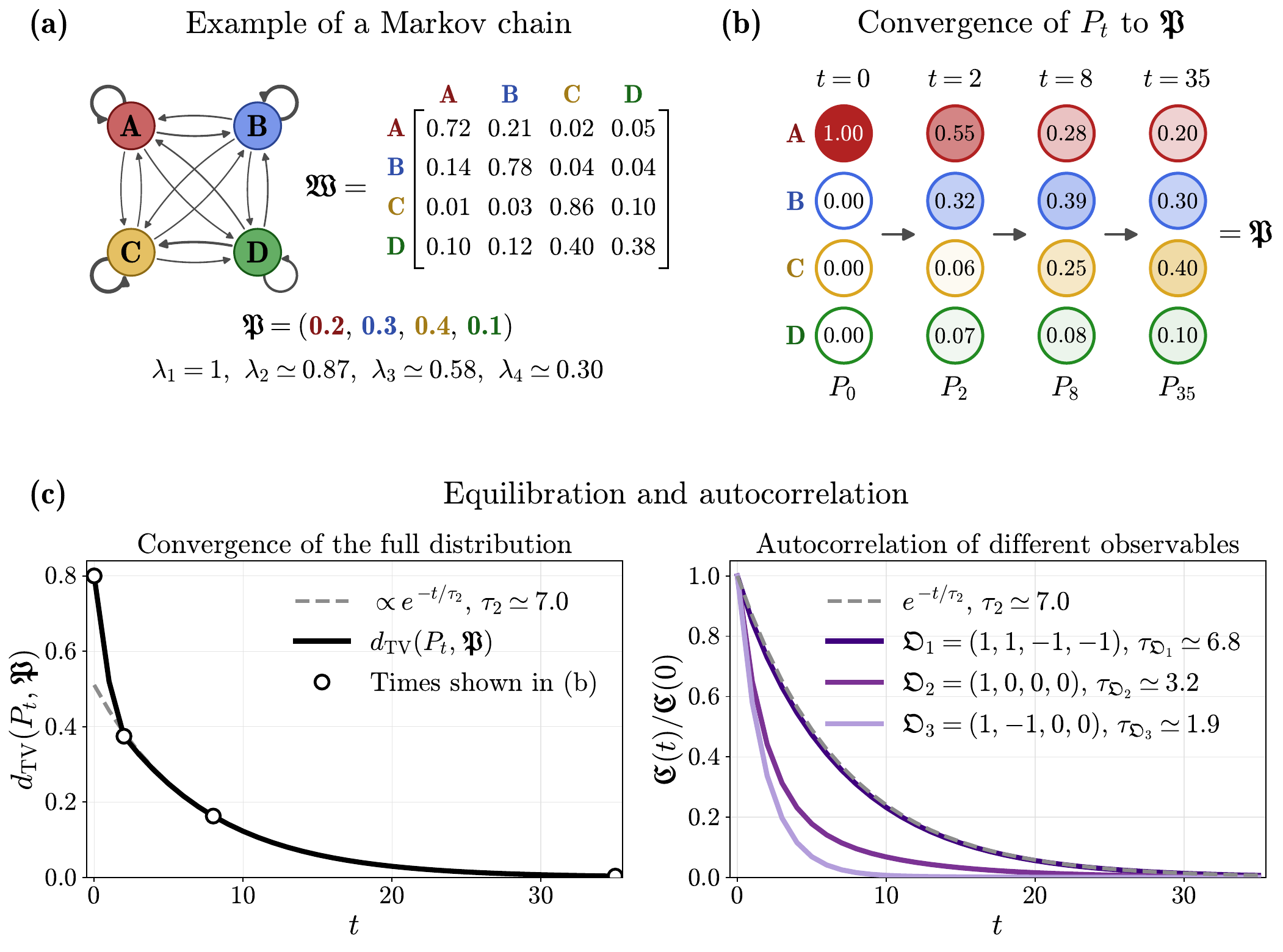}
    \caption{Convergence of a Markov chain, for a four-state chain satisfying detailed balance. \textbf{(a)} Transition graph (arrow width grows with the transition probability), transition matrix $(\mathfrak{W})_{\mathfrak{s},\mathfrak{s}'}=\mathfrak{W}(\mathfrak{s}\to\mathfrak{s}')$, stationary distribution $\mathfrak{P}$, and eigenvalues $\lambda_n$ of $\mathfrak{W}$. \textbf{(b)} Evolution of $P_t$, Eq.~\eqref{eq:markov_chain_evolution}, starting from state A: the shade of each circle is proportional to the probability of the corresponding state; at $t=35$, $P_t$ coincides with $\mathfrak{P}$ to two decimals. \textbf{(c)} \textbf{Left:} total-variation distance $d_\mathrm{TV}(P_t,\mathfrak{P})=\frac{1}{2}\sum_\mathfrak{s}|P_t(\mathfrak{s})-\mathfrak{P}(\mathfrak{s})|$, which at long times decays as $e^{-t/\tau_2}$ (dashed), with $\tau_\mathrm{eq}=\tau_2\simeq7.0$; circles mark the times shown in (b). \textbf{Right:} normalized equilibrium autocorrelation functions, Eq.~\eqref{eq:autocorrelation_mc_stationary}, of three observables (values listed in the order A, B, C, D) with different overlaps with the slowest mode: $\mathfrak{O}_1=(1,1,-1,-1)$, $\tau_{\mathfrak{O}_1}\simeq6.8$; $\mathfrak{O}_2=(1,0,0,0)$, $\tau_{\mathfrak{O}_2}\simeq3.2$; $\mathfrak{O}_3=(1,-1,0,0)$, $\tau_{\mathfrak{O}_3}\simeq1.9$. Dashed: $e^{-t/\tau_2}$.}
    \label{fig:markov_chains_theory}
\end{figure}

A Markov chain is defined as a discrete-time stochastic process, over a set of states, characterized by the Markov property \cite{marinari2023calcolo}. Markovianity means that the probability of passing from state $\mathfrak{s}$ to state $\mathfrak{s}'$ at step $t$ depends only on $\mathfrak{s}$ (and possibly on $t$), but not on the previous history, i.e., on the state of the system at times $t-2$, $t-3$ and so on.\footnote{More generally, any process that depends only on a \textit{finite} number of previous states is equivalent to a Markovian one, as it can be mapped to a process following this definition by a simple redefinition of the states.} Formally, denoting by $\mathfrak{s}^t$ the state of the chain at time $t$, we define the transition probability $\mathfrak{W}_t(\mathfrak{s}^t | \mathfrak{s}^{<t})$ of being in state $\mathfrak{s}^t$ at time $t$ if the chain was in state $\mathfrak{s}^{t-1}$ at time $t-1$, in state $\mathfrak{s}^{t-2}$ at time $t-2$, and so on for all the previous states $\mathfrak{s}^{<t}$. Then, the Markov property is defined by the requirement:
\begin{equation}\label{eq:markov_property}
    \mathfrak{W}_t(\mathfrak{s}^t | \mathfrak{s}^{<t}) = \mathfrak{W}_t(\mathfrak{s}^t | \mathfrak{s}^{t-1}).
\end{equation}
The same concept extends to continuous time, leading to the more general class of Markov processes. To highlight that $\mathfrak{W}_t(\mathfrak{s}^t | \mathfrak{s}^{t-1})$ is a transition probability between the two states, we also denote it by $\mathfrak{W}_t(\mathfrak{s}^{t-1} \to \mathfrak{s}^{t})$. The transition probability $\mathfrak{W}_t$ defines the \textit{stochastic matrix} $(\mathfrak{W}_t)_{\mathfrak{s}, \mathfrak{s}'} = \mathfrak{W}_t(\mathfrak{s} \to \mathfrak{s}')$, i.e., a matrix whose entries are all non-negative and whose rows each sum to one, $\sum_{\mathfrak{s}'} (\mathfrak{W}_t)_{\mathfrak{s}, \mathfrak{s}'} = 1$. An example of a four-state Markov chain with a time-independent stochastic matrix $\mathfrak{W}$ is shown in \figureref{fig:markov_chains_theory}a.

Starting from a state $\mathfrak{s}^0$ at time $0$, the chain evolves stochastically according to $\mathfrak{W}_t$, so that at time $t$ it is in state $\mathfrak{s}$ with probability $P_t(\mathfrak{s})$. More generally, starting from a probability distribution $P_t$ over the states at a given time $t$, $P_{t+1}$ is given by:
\begin{equation}\label{eq:markov_chain_evolution}
    P_{t+1}(\mathfrak{s}') = \sum_{\mathfrak{s}} P_t(\mathfrak{s})\, \mathfrak{W}_{t+1}(\mathfrak{s} \to \mathfrak{s}').
\end{equation}

\subsubsection{Stationary distributions and convergence}

A particularly interesting (and commonly encountered) type of Markov chain is the homogeneous chain, in which the transition probability is independent of time, $\mathfrak{W}_t = \mathfrak{W}$. In this case, one can look for \textit{stationary distributions}, i.e., distributions $\mathfrak{P}$ that are invariant under the evolution of the Markov chain:
\begin{equation}\label{eq:stationary_distribution}
    \mathfrak{P}(\mathfrak{s}') = \sum_{\mathfrak{s}} \mathfrak{P}(\mathfrak{s})\, \mathfrak{W}(\mathfrak{s} \to \mathfrak{s}').
\end{equation}
This condition is known as \textit{global balance}. Distributions satisfying Eq.~\eqref{eq:stationary_distribution} correspond to normalized, non-negative left eigenvectors of $\mathfrak{W}$ with eigenvalue one. In general, the chain has to satisfy some properties in order for $\mathfrak{P}$ to exist. For finite state spaces (such as the space of all possible configurations of an Ising model with $N$ spins), however, the existence of $\mathfrak{P}$ follows from the Perron--Frobenius theorem \cite{seneta2006non}. Moreover, as long as the chain satisfies two additional properties, irreducibility and aperiodicity,\footnote{A chain is \textit{irreducible} if every state can be reached from every other state in a finite number of steps, i.e., if for each pair of states $\mathfrak{s}, \mathfrak{s}'$ there exists $k \geq 1$ such that $(\mathfrak{W}^k)_{\mathfrak{s}, \mathfrak{s}'} > 0$. It is \textit{aperiodic} if, for every state $\mathfrak{s}$, the greatest common divisor of the possible return times to $\mathfrak{s}$, $\{k \geq 1 : (\mathfrak{W}^k)_{\mathfrak{s}, \mathfrak{s}} > 0\}$, is one. For an irreducible chain, a sufficient condition for aperiodicity is that $\mathfrak{W}(\mathfrak{s} \to \mathfrak{s}) > 0$ for at least one state $\mathfrak{s}$. This is typically the case in \gls{mcmc}.} it can be shown that $\mathfrak{P}$ is unique and the process converges to it for $t \to \infty$ \cite{levin2017markov}. An example of convergence of $P_t$ to $\mathfrak{P}$, for the chain of \figureref{fig:markov_chains_theory}a started in state A, is shown in \figureref{fig:markov_chains_theory}b.

This is a powerful property, because it allows us to sample from a target distribution $P^*$: it is sufficient to build an irreducible and aperiodic chain that has $\mathfrak{P} = P^*$ as its stationary distribution, initialize it randomly, wait long enough for $P_t$ to converge (approximately) to $\mathfrak{P}$ (the time this takes is called the \textit{equilibration time}), and then simply record the state the chain is in. After this measurement, one keeps on evolving the Markov chain for a sufficient number of steps so that the state the chain is in is approximately independent of the state it was in when the measurement occurred (the time this takes is called the \textit{autocorrelation time}), takes another measurement, and so on. This is the basic idea behind \gls{mcmc} methods. 

\subsubsection{Detailed balance}

But how can one ensure that the stationary distribution is the desired target $P^*$? The standard approach is to impose a stronger condition than Eq.~\eqref{eq:stationary_distribution}, namely
\begin{equation}\label{eq:detailed_balance}
    P^*(\mathfrak{s})\, \mathfrak{W}(\mathfrak{s} \to \mathfrak{s}') = P^*(\mathfrak{s}')\, \mathfrak{W}(\mathfrak{s}' \to \mathfrak{s}) \qquad \forall\, \mathfrak{s}, \mathfrak{s}',
\end{equation}
which is called \textit{detailed balance}. Summing both sides of Eq.~\eqref{eq:detailed_balance} over $\mathfrak{s}$ and using the normalization of the rows of $\mathfrak{W}$, $\sum_{\mathfrak{s}} \mathfrak{W}(\mathfrak{s}' \to \mathfrak{s}) = 1$, one immediately recovers Eq.~\eqref{eq:stationary_distribution} with $\mathfrak{P} = P^*$: detailed balance implies global balance. Therefore, to obtain $\mathfrak{P} = P^*$, it is sufficient to build an irreducible and aperiodic chain whose transition probabilities satisfy, for every pair of states connected by a nonzero transition probability,
\begin{equation}\label{eq:detailed_balance_ratio}
    \frac{\mathfrak{W}(\mathfrak{s} \to \mathfrak{s}')}{\mathfrak{W}(\mathfrak{s}' \to \mathfrak{s})} = \frac{P^*(\mathfrak{s}')}{P^*(\mathfrak{s})}.
\end{equation}
For the Gibbs--Boltzmann distribution, the right-hand side reads $e^{-\beta[\mathcal{H}(\mathfrak{s}') - \mathcal{H}(\mathfrak{s})]}$. Since only ratios of $P^*$ are involved, the intractable normalization $\mathcal{Z}(\beta)$ cancels out, which is what makes \gls{mcmc} applicable in practice.

How this condition is achieved in practice depends on the specific algorithm. A general tool is the Metropolis--Hastings framework, which we describe in the next Section, after we discuss in more detail equilibration and correlation times.

\subsubsection{Equilibration (thermalization) and autocorrelation times}

Suppose that we have defined a Markov chain that converges to the target distribution. As outlined above, in order to numerically sample using this chain we need to know

\begin{itemize}
    \item the \textit{equilibration} (or, as often called in the context of statistical physics simulations, the \textit{thermalization}) \textit{time}: how long to wait after initialization before we can start sampling from the chain;
    \item the \textit{autocorrelation time}: how long to wait between two measurements so that they are approximately statistically independent.
\end{itemize} 

More formally, the autocorrelation time is defined in terms of statistical correlations of observables of interest. Let $\mathfrak{O}$ be such an observable. Then, its autocorrelation function between times $t$ and $t'$ is defined as:
\begin{equation}\label{eq:autocorrelation_mc}
    \mathfrak{C}(t,t') = \mathbb{E}\big[\mathfrak{O}(\mathfrak{s}^{t})\,\mathfrak{O}(\mathfrak{s}^{t'})\big] - \mathbb{E}\big[\mathfrak{O}(\mathfrak{s}^{t})\big]\,\mathbb{E}\big[\mathfrak{O}(\mathfrak{s}^{t'})\big],
\end{equation}
where $\mathbb{E}$ denotes the average over independent realizations of the Markov chain.
If the system is at equilibrium, then $\mathfrak{C}$ only depends on the time difference $|t'-t|$,
\begin{equation}\label{eq:autocorrelation_mc_stationary}
    \mathfrak{C}(t,t') = \mathfrak{C}(|t'-t|) = \mathbb{E}\big[\mathfrak{O}(\mathfrak{s}^{0})\,\mathfrak{O}(\mathfrak{s}^{|t'-t|})\big] - \langle \mathfrak{O} \rangle^2.
\end{equation}
Then, the autocorrelation time for that observable is the characteristic time over which $\mathfrak{C}$ decays to zero. Operationally, it is defined as the \textit{integrated autocorrelation time} \cite{sokal1997monte},
\begin{equation}\label{eq:tau_int}
    \tau_{\mathfrak{O}} = \frac{1}{2} + \sum_{t=1}^{\infty} \frac{\mathfrak{C}(t)}{\mathfrak{C}(0)},
\end{equation}
which directly controls the statistical error of the estimator~\eqref{eq:mc_estimator} when it is computed from $M$ consecutive (and hence correlated) measurements along an equilibrated chain.  Indeed, for $M \gg \tau_{\mathfrak{O}}$,
\begin{equation}\label{eq:variance_correlated}
    \mathrm{Var}\big(\hat{\mathfrak{O}}_M\big) \simeq 2\tau_{\mathfrak{O}}\,\frac{\mathfrak{C}(0)}{M},
\end{equation}
i.e., $M$ correlated measurements are worth $M/(2\tau_{\mathfrak{O}})$ independent ones.  When the decay of the autocorrelation function is exponential, a frequent case in statistical physics simulations, $\tau_\mathfrak{O}$ essentially coincides with the decay time of the exponential. In this case, measurements taken a few $\tau_\mathfrak{O}$ apart are approximately uncorrelated, so that the statistical error on $\langle\mathfrak{O}\rangle$ can be estimated as for independent samples (see Eq.~\eqref{eq:mc_estimator}). If one is interested in multiple observables, one typically uses the largest $\tau_\mathfrak{O}$.

Thermalization can be defined in terms of the transition matrix $\mathfrak{W}$ of the Markov chain. Again from the Perron--Frobenius theorem \cite{seneta2006non}, for an irreducible and aperiodic chain there is a gap between the largest eigenvalue and the others:
\begin{equation}
    1 = \lambda_1 > |\lambda_2| \geq | \lambda_3| \geq \dots.
\end{equation}
We recall that $\lambda_1$ is associated with the stationary distribution, therefore the eigenvalues $\lambda_n$, $n \geq 2$, are associated with the deviation from stationarity. Indeed, detailed balance, Eq.~\eqref{eq:detailed_balance}, ensures that $\mathfrak{W}$ is diagonalizable, so that the distribution at time $t$ can be expanded on its left eigenvectors $\mathfrak{v}_n$ as
\begin{equation}\label{eq:spectral_expansion}
    P_t = \mathfrak{P} + \sum_{n \geq 2} a_n \lambda_n^t\, \mathfrak{v}_n,
\end{equation}
where the coefficients $a_n$ depend on the initial distribution $P_0$. Each term decays as $|\lambda_n|^t = e^{-t/\tau_n}$, which defines a family of timescales
\begin{equation}
    \tau_n = -\frac{1}{\ln|\lambda_n|}, \qquad n \geq 2,
\end{equation}
which are ordered, $\tau_2 \geq \tau_3 \geq \dots$. Therefore, convergence to the stationary distribution is governed by the largest of these timescales, hence the equilibration time is:
\begin{equation}
    \tau_\mathrm{eq} = \tau_2 = \max_{n \geq 2} \tau_n = -\frac{1}{\ln|\lambda_2|}.
\end{equation}
In practice, thermalization is more delicate to assess. $\mathfrak{W}$ is a large matrix (e.g., a $2^N \times 2^N$ matrix in the case of Ising-spin systems), so one cannot usually compute the eigenvalues directly. Typically, it is assessed by measuring one or more observables of interest at progressively larger times and searching for when they stop evolving. Since a plateau may also correspond to a metastable state, one usually also checks that runs started from different initial conditions converge to the same values. The specific choice of the observables depends on the physical system studied.

Thermalization and autocorrelation times are crucial properties of the Markov chain used for \gls{mc}, because they determine the efficiency of the numerical simulations: the thermalization time should be small in order for the simulation to equilibrate and allow for actual equilibrium sampling; the autocorrelation time should be small to allow for more statistics to be gathered. Notice that the two times are actually related: from the same decomposition of Eq.~\eqref{eq:spectral_expansion}, the correlation function of any observable can be rewritten as a sum of exponentials with timescales $\tau_n$. However, depending on the specific observables of interest, the coefficients in front of some of these exponentials might be zero (or very small), hence the autocorrelation time for those observables will be smaller than the equilibration time, $\tau_{\mathfrak{O}} < \tau_\mathrm{eq}$ (which, apart from a negligible correction, obviously remains an upper bound for the autocorrelation time of \textit{any} observable).

An example of equilibration and autocorrelation times is shown in \figureref{fig:markov_chains_theory}c. In the left panel, the convergence of $P_t$ to the stationary distribution $\mathfrak{P}$, as measured by the total-variation distance $d_\mathrm{TV}(P_t,\mathfrak{P})$,\footnote{The total-variation distance between two distributions $P$ and $Q$ over the same states is $d_\mathrm{TV}(P,Q) = \frac{1}{2}\sum_{\mathfrak{s}} |P(\mathfrak{s}) - Q(\mathfrak{s})|$. It ranges from 0, for identical distributions, to 1, for distributions with disjoint supports.} is regulated by the second largest eigenvalue of the transition matrix $\mathfrak{W}$, $\lambda_2 \simeq 0.87$: at short times the faster modes ($n = 3, 4$) also contribute, but after a few steps $d_\mathrm{TV}$ decays as $e^{-t/\tau_2}$, with $\tau_\mathrm{eq} = \tau_2 \simeq 7.0$. On the other hand, the autocorrelation times of individual observables can be shorter, depending on their decomposition on the eigenvectors of $\mathfrak{W}$, as discussed above. This is illustrated in the right panel of \figureref{fig:markov_chains_theory}c with three observables (we list their values on the states A, B, C, D): $\mathfrak{O}_1 = (1,1,-1,-1)$, which signals which of two groups, A/B or C/D, the chain is in; $\mathfrak{O}_2 = (1,0,0,0)$, the indicator of state A; $\mathfrak{O}_3 = (1,-1,0,0)$, the imbalance between A and B. $\mathfrak{O}_2$ and $\mathfrak{O}_3$ have weaker projections on the eigenvector associated with $\lambda_2$, and therefore shorter autocorrelation times than $\tau_\mathrm{eq}$, at variance with $\mathfrak{O}_1$.

\section{The Metropolis--Hastings framework}

In the standard \gls{mh} formulation of \gls{mcmc} \cite{newman1999monte}, a sequence of Markovian steps is generated by proposing updates of the system configuration. The desired stationary distribution is imposed through the detailed-balance condition, Eq.~\eqref{eq:detailed_balance}. In the following, we denote by $o$ the old (current) configuration and by $n$ the new (proposed) one, so that $\mathfrak{W}(o \to n)$ is the transition probability from $o$ to $n$. Detailed balance is enforced by splitting the transition probability into the probability $q(n\mid o)$ of proposing $n$ given the current configuration $o$ and the probability $\text{Acc}(o \to n)$ of accepting the move:
\begin{equation}
    \mathfrak{W}(o \to n) = \text{Acc}(o \to n) q(n\mid o).
\end{equation}
Then, for arbitrary proposals $q(n\mid o)$, detailed balance is imposed by choosing $\text{Acc}$ as the Metropolis--Hastings acceptance probability
\begin{equation}\label{eq:general_mcmc}
    \text{Acc}(o \to n)
=
\min\left[
1,
\frac{P^*(n)q(o\mid n)}
{P^*(o)q(n\mid o)}
\right].
\end{equation}
One can easily verify that detailed balance is satisfied by the above acceptance probability. This, together with suitable ergodicity conditions, guarantees that the distribution of the chain converges asymptotically to $P^*$.

The above framework is quite general and is independent of the choice of $q$ (as long as ergodicity is guaranteed).

In standard implementations of the algorithm, the target is the \gls{gb} distribution, $P_\mathrm{GB} \propto e^{-\beta \mathcal{H}}$, and the proposed moves are simple. Examples include a small displacement of a particle in a system of continuous particles or a single-spin flip in a system of Ising spins, such as those described in \chapterref{cha:sm_models} \cite{frenkel1997understanding, newman1999monte}. We use the latter case to illustrate the main classical algorithms considered in this thesis.

\subsection{Metropolis--Hastings local moves}\label{sec:mh_localmoves}

A single \gls{mh} local step consists of the following operations, starting from a configuration $\bs$:
\begin{enumerate}
    \item select one spin $i$ at random among the $N$ possible spins of the system;
    \item propose a new configuration by flipping the spin at site $i$, $\sigma_i \rightarrow -\sigma_i$;
    \item calculate the energy difference between the old configuration and the proposed one. In the case of the Hamiltonian \eqref{eq:spin_glass_H}, this energy difference reads
    \begin{equation}
    \Delta E = 2 \sigma_i \left(h_i + \sum_{j \in \partial i} J_{ij}\,\sigma_j\right),
    \end{equation}
    where the sum runs over the interacting neighbors $\partial i$ of site $i$;
    \item accept the move, i.e., set $\bs \gets \bs'$, where $\bs'$ is obtained from $\bs$ by flipping $\sigma_i$, with probability
    \begin{equation}
    \text{Acc}\left[\bs \rightarrow \bs'\right] = \min\left[1, e^{-\beta \Delta E}\right] \, ;
    \end{equation}
    otherwise, reject the move and set $\bs \gets \bs$. This is simply \eqref{eq:general_mcmc}, since $q = 1/N$ if two configurations differ by a single spin and 0 otherwise. In the notation of the preceding Section, $\bs'$ corresponds to the new configuration $n$ and $\bs$ to the old configuration $o$.
\end{enumerate}
$N$ such steps are commonly referred to as a \gls{mcs}. The computational complexity of a \gls{mcs} is $\mathcal{O}(N)$ as long as the energy-difference calculation for each step is $\mathcal{O}(1)$ (e.g., if each spin has only a finite number of interacting neighbors, as in the \gls{ea} model). The local \gls{mc} moves described above can be performed at a fixed inverse temperature $\beta$. In this case, the distribution over all configurations will asymptotically approach the correct Gibbs--Boltzmann distribution, $P_\mathrm{GB}$, at that inverse temperature.

Following the general recipe outlined above, one can therefore sample from $P_\mathrm{GB}$ by initializing the system in a random state and performing local moves until equilibration is reached. A configuration can then be recorded, after which further moves are performed until the Markov chain has sufficiently decorrelated from it (the time required for two sampled configurations to become approximately independent is called the \textit{autocorrelation time}). This process is repeated until sufficient statistics have been collected.

We mention in passing that similar approaches for continuous variables (e.g., the fields of the models described in \sectionref{sec:field_models}) consist of simulating the Langevin equation (see \sectionref{sec:diffusion}) numerically or using the \gls{mala} (which corresponds to combining the Langevin equation with the formalism described in the previous Sections).

\subsection{Key limitations: exponential and critical slowing down}\label{sec:mh_limitations}

The procedure described above is straightforward and very general. However, in practice, it can end up exploring the configuration space very slowly, especially at phase transitions and at low temperatures when the physical system of interest exhibits multiple (metastable) states. These two phenomena are related to \textit{exponential} and \textit{critical slowing down}.

\subsubsection{Exponential slowing down}

Exponential slowing down is caused by the presence of free-energy barriers between coexisting or metastable states. Indeed, the characteristic transition times typically grow exponentially with the free-energy barrier height $\Delta F$ due to Arrhenius-type relations, $\tau_\mathrm{eq} \sim e^{\beta \Delta F}$ \cite{hanggi1990reaction}.

A paradigmatic example is phase coexistence at a first-order phase transition. In this case, passing from one phase to the other through local moves requires the formation of interfaces between the coexisting phases (e.g., between domains with positive and negative magnetization), whose free-energy cost is proportional to their area. For a system of linear size $L$ with periodic boundary conditions, two such interfaces are needed, so that $\Delta F \simeq 2\sigma L^{d-1}$, where $\sigma$ is the interface tension \cite{binder1982monte}, and therefore
\begin{equation}\label{eq:exponential_slowing_down}
    \tau_\mathrm{eq} \sim e^{2\beta\sigma L^{d-1}}.
\end{equation}

Exponential slowing down can also arise in situations in which there is no coexistence, but metastable states (i.e., local, but not global, minima of the free energy in which the dynamics can remain trapped) are present. In this case, the system must first nucleate a sufficiently large droplet of the stable phase. A droplet of radius $R$ costs an interfacial free energy proportional to $\sigma R^{d-1}$, while it gains a bulk free energy proportional to $\Delta f\, R^d$, where $\Delta f > 0$ is the difference between the free-energy densities of the metastable and the stable phase. The competition between these two terms defines a critical radius $R^* \propto \sigma/\Delta f$: smaller droplets tend to shrink, while larger ones grow spontaneously until the stable phase takes over the whole system. The barrier to be overcome is the free-energy cost of the critical droplet,
\begin{equation}\label{eq:nucleation_barrier}
    \Delta F^* \propto \frac{\sigma^d}{(\Delta f)^{d-1}},
\end{equation}
so that the lifetime of the metastable state grows as $\tau \sim e^{\beta \Delta F^*}$ \cite{binder1987theory, rikvold1994metastable}. At variance with the coexistence case of Eq.~\eqref{eq:exponential_slowing_down}, $\Delta F^*$ does not depend on the system size, as long as $L \gg R^*$. The slowing down is now exponential in $(\Delta f)^{-(d-1)}$, and it becomes increasingly severe as the free-energy difference between the two phases is reduced, i.e., as the first-order transition (at which $\Delta f = 0$) is approached. For $L \lesssim R^*$, instead, a critical droplet does not fit in the system: the barrier is then cut off by the system size and becomes of order $\sigma L^{d-1}$, as in Eq.~\eqref{eq:exponential_slowing_down}.

Additionally, for mean-field models, where there is no notion of space and hence of interfaces, the barrier is instead extensive, $\Delta F \propto N$, both for coexistence and metastability. This is the case of the \gls{cw} model, for which, below the critical temperature, passing from the positive to the negative magnetization state requires an exponential time, even in the presence of a field.

Finally, barrier-driven slowing down also arises in disordered systems such as spin glasses (\sectionref{sec:models_spin_glasses}), whose rugged low-temperature free-energy landscape features numerous deep valleys separated by barriers that grow as a power of the system size, leading via $\tau_\mathrm{eq} \sim e^{\beta \Delta F}$ to relaxation times that grow stretched-exponentially or exponentially with volume \cite{mezard1987spin}.

\subsubsection{Critical slowing down}

\Acrfull{csd} is instead a phenomenon related to second-order phase transitions. In \gls{csd}, the autocorrelation time $\tau_{\mathfrak{O}}$ (as well as the equilibration time $\tau_\mathrm{eq}$), and therefore the time required to gather sufficient independent statistics, increases as the critical point of a second-order transition is approached, but in a polynomial, rather than exponential, way. At criticality, the autocorrelation time diverges as $L^z$, where $L$ is the linear dimension of the system and $z$ is the dynamical critical exponent. This scaling follows from the fact that, near criticality, relaxation is dominated by fluctuations on the scale of the correlation length $\xi$, so that the slowest timescale (measured in \glspl{mcs}) scales as
\begin{equation}\label{eq:csd_scaling}
    \tau_\mathrm{eq} \sim \xi^{z}.
\end{equation}
In the thermodynamic limit, $\xi$ diverges at $T_c$, and so does $\tau_\mathrm{eq}$: equivalently, $|\lambda_2| \to 1$ and the spectral gap of $\mathfrak{W}$ closes. In a finite system, instead, the correlation length is cut off by the system size, $\xi \sim L$, which yields the $L^z$ scaling. Since one \gls{mcs} costs $\mathcal{O}(N) = \mathcal{O}(L^d)$ operations and, by Eq.~\eqref{eq:variance_correlated}, $M$ correlated measurements are worth only $M/(2\tau_{\mathfrak{O}})$ independent ones, the computational cost of each effectively independent sample at criticality grows as $L^{d+z}$. This \acrlong{csd} \cite{sokal1997monte} severely hinders the numerical simulation of statistical-mechanical systems near the critical point, preventing simulations from reaching large system sizes.

We point out that both the equilibration and the various autocorrelation times are strongly linked to the properties of the adopted Markov chain. For this reason, and unlike static critical exponents, $z$ depends not only on the universality class but also on the dynamics. Therefore, it depends on the algorithm used to implement the \gls{mcmc}. Indeed, while local updates such as those of \sectionref{sec:mh_localmoves} typically yield $z \approx 2$ \cite{hohenberg1977theory}, the nonlocal moves discussed in \sectionref{sec:cluster_algorithms} can reduce it substantially.

In order to mitigate these problems, modifications of the \gls{mh} algorithm based on annealing and tempering have been introduced, as have system-specific cluster algorithms mentioned above. We discuss the principal methods in the following Sections.

\section{Annealing and tempering methods}\label{sec:annealing_methods}

As discussed in the previous Section, performing moves only at a single temperature can be limiting. A solution is therefore to consider many different temperatures, either sequentially or in parallel. These strategies, known respectively as annealing and tempering, have given rise to several algorithms, the most relevant ones of which are described below.

\subsection{Simulated annealing}\label{sec:classical_sa}

We start with the \gls{sa} algorithm \cite{Kirkpatrick1983}, an optimization algorithm based on \gls{mh} moves. In \gls{sa}, the spins are updated using the \gls{mh} moves described in the preceding Section, but the temperature is progressively lowered during the simulation according to a chosen schedule. As $\beta$ increases, the system tends to reach lower-energy configurations, thus providing an estimate of the ground-state energy. While the original formulation of \gls{sa} evolves only a single configuration of the system at a time, a straightforward generalization evolves a population of $M$ configurations in parallel. This approach is particularly effective when using \glspl{gpu}. The general scheme of \gls{sa} is summarized in \algorithmref{alg:SA}.

\begin{algorithmbox}{alg:SA}{Simulated annealing}
    \begin{algorithmic}[1]
        \State \textbf{Input:} Initial inverse temperature
        $\beta_\text{start}$, final inverse temperature
        $\beta_\text{end}$, inverse-temperature increment $\Delta\beta$,
        number of configurations $M$, and number of
        \glspl{mcs} per temperature $\Theta_l$.
    
        \State \textbf{Initialize:} Set
        $\beta \gets \beta_\text{start}$ and prepare a population
        of $M$ equilibrium configurations at $\beta_\text{start}$.
    
        \While{$\beta < \beta_\text{end}$}
            \State Lower the temperature:
            $\beta \gets \min(\beta + \Delta\beta,\,\beta_\text{end})$
    
            \For{$t=1$ \textbf{to} $\Theta_l$}
                \State Perform one local \gls{mcs} for each of the $M$ configurations in parallel
            \EndFor
        \EndWhile
    \end{algorithmic}
    \end{algorithmbox}

While \gls{sa} is generally more effective than simple \gls{mh} at reaching lower-energy configurations, it does not help equilibrate the system at low $T$. In particular, we emphasize that, since the population is not modified when the temperature is lowered, the population will not be at equilibrium at the lower temperature. Additionally, the few \glspl{mcs} performed at each $T$ are generally not sufficient for the system to equilibrate. For these reasons, \gls{sa} is a fundamentally out-of-equilibrium algorithm, and it usually cannot be used for sampling. Its primary use is optimization: it is better suited to finding ground-state configurations (or approximations thereof) than to sampling from $P_\mathrm{GB}$. A more suitable method for sampling is a modification of \gls{sa} called \gls{pa}, which we describe in the next Section.

\subsection{Population annealing}\label{sec:classical_pa}

\Acrfull{pa} \cite{hukushima2003population, machta2010pa, wang2015comparing, barash2017gpu, weigel2021understanding} follows the same general idea as \gls{sa}, performing many \gls{mh} steps while progressively lowering the temperature, but it introduces a reweighting step at each temperature change. When the inverse temperature is updated from $\beta$ to $\beta'$, each configuration $i$ in the population, with energy $E_i$, is assigned a weight
\begin{equation}
w_i = \exp\!\big[-(\beta' - \beta)\,E_i\big] .
\end{equation}
After normalization, these weights determine the expected number of copies of each configuration in the next population: low-energy configurations are preferentially replicated, allowing information about favorable states to propagate across the population, while high-energy configurations are gradually eliminated. The rationale of the procedure is that, each time the temperature is lowered, the reweighting helps the population remain closer to equilibrium. Additionally, reweighting provides a way to share information among configurations, which is absent in \gls{sa}: if a replica finds a state that was not previously found, the reweighting step allows that replica to be cloned, effectively sharing the new information with other elements of the population. The general scheme of the \gls{pa} procedure is summarized in \algorithmref{alg:PA}.

\begin{algorithmbox}{alg:PA}{Population annealing}
    \begin{algorithmic}[1]
        \State \textbf{Input:} Initial inverse temperature
        $\beta_\text{start}$, final inverse temperature
        $\beta_\text{end}$, inverse-temperature increment $\Delta\beta$,
        number of configurations $M$, and number of
        \glspl{mcs} per temperature $\Theta_l$.
    
        \State \textbf{Initialize:} Set
        $\beta \gets \beta_\text{start}$ and prepare $M$
        equilibrium configurations at inverse temperature $\beta$.
    
        \While{$\beta < \beta_\text{end}$}
            \State Set $\beta' \gets \min(\beta + \Delta\beta,\,\beta_\text{end})$
    
            \State Compute the energies of the $M$ configurations,
            $\{E_i\}_{i=1}^{M}$
    
            \State For each configuration $i$, set
            \begin{equation*}
                w_i \gets
                \exp\!\left[-(\beta'-\beta)E_i\right]
            \end{equation*}
    
            \State Normalize the weights:
            \begin{equation*}
                \widetilde{w}_i
                \gets
                \frac{w_i}{\sum_{j=1}^{M}w_j}
            \end{equation*}
    
            \State Resample $M$ configurations according to the
            normalized weights $\{\widetilde{w}_i\}_{i=1}^{M}$
    
            \For{$\ell=1$ \textbf{to} $\Theta_l$}
                \State Perform one local \gls{mcs} on each of the
                $M$ configurations in parallel at inverse temperature $\beta'$
            \EndFor
    
            \State Set $\beta \gets \beta'$
        \EndWhile
    \end{algorithmic}
    \end{algorithmbox}

There is some freedom in the choice of resampling procedure \cite{gessert2023resampling}. In the implementations used in this thesis, we use multinomial resampling, which is straightforwardly implemented in \texttt{PyTorch} via the \texttt{torch.multinomial} function.

An important consequence of resampling is that it introduces correlations within the population. In particular, the population is organized in \textit{families} of configurations descending from the same ancestor. The \glspl{mcs} performed at each temperature decorrelate these copies only partially, and the population therefore contains fewer effectively independent configurations than its size $M$, and hence has larger statistical errors with respect to $M$ independent samples \cite{wang2015population}. These correlations must therefore be taken into account when computing error bars, as done, e.g., in \cite{weigel2021understanding}.

Moreover, if only a few families survive, the population loses diversity and thus the ability to explore the full configuration space: at low temperatures, most configurations may descend from a handful of ancestors and thus explore only the few valleys of the free-energy landscape in which those ancestors were found, hence introducing systematic biases. The degree of correlation can be monitored through the family entropy
\begin{equation}\label{eq:family_entropy}
    S_f = -\sum_{k} \nu_k \ln \nu_k,
\end{equation}
where $\nu_k$ is the fraction of the population descending from the $k$-th initial configuration, so that $e^{S_f}$ is an effective number of surviving families \cite{wang2015population}. These correlations can be reduced by increasing the number of \glspl{mcs} per temperature step, which decorrelates the copies, or by using more temperatures: smaller steps $\Delta\beta$ make the weights more uniform, so that fewer configurations are duplicated at each resampling step, and increase the total number of \glspl{mcs} performed during the annealing \cite{weigel2021understanding}. Their effect is also reduced by using larger populations, since the effective number of independent configurations grows with $M$ \cite{wang2015population, weigel2021understanding}. Finally, independent runs can be combined through free-energy-weighted averages, which reduces both statistical and systematic errors \cite{machta2010pa, wang2015population}.

The \gls{pa} scheme has proved to be state-of-the-art in both ground-state searches \cite{wang2015comparing} and finite-temperature sampling \cite{wang2020evidence}, especially on \gls{gpu} hardware, which it naturally leverages \cite{barash2017gpu,weigel_population_2017}. Its performance is comparable to that of \gls{pt}, which we describe in the next Section.

\subsection{Parallel tempering}\label{sec:classical_pt}

\Acrfull{pt}, also known as replica-exchange \gls{mc} \cite{hukushima1996exchange}, is another strategy designed to improve equilibration in systems with rough free-energy landscapes \cite{houdayer2001cluster, zhu2015efficient}. Inspired by simulated tempering \cite{marinari1992simulated}, it simulates $N_{\mathrm{temp}}$ replicas of the same system at different inverse temperatures instead of progressively cooling a population as in \gls{sa} or \gls{pa}:
\begin{equation}
\beta_1 < \beta_2 < \cdots < \beta_{N_{\mathrm{temp}}} ,
\end{equation}
where $\beta_1$ corresponds to a temperature high enough that equilibration is easy, while $\beta_{N_\mathrm{temp}}$ is the low-temperature point of interest. Each replica evolves through the local Metropolis moves described above at its own temperature. In addition, one periodically proposes to exchange the configurations of two neighboring replicas in the temperature ladder.

The temperature-swap move proceeds as follows. Consider two replicas $i$ and $i+1$, with configurations $\bs_i$ and $\bs_{i+1}$, energies $E_i = \HH(\bs_i)$ and $E_{i+1}=\HH(\bs_{i+1})$, and inverse temperatures $\beta_i$ and $\beta_{i+1}$. The proposed move exchanges the two configurations, leaving the temperatures fixed. The joint equilibrium distribution of the extended system is
\begin{equation}
P_\mathrm{PT}(\bs_1,\ldots,\bs_{N_{\mathrm{temp}}})
\propto
\prod_{i=1}^{N_{\mathrm{temp}}} e^{-\beta_i \HH(\bs_i)} .
\end{equation}
Imposing detailed balance with respect to this distribution gives the swap acceptance probability
\begin{equation}\label{eq:swap_probability}
p_\mathrm{swap}
=
\min\left[
1,
e^{(\beta_{i+1}-\beta_i)(E_{i+1}-E_i)}
\right] .
\end{equation}
In this way, a configuration can perform a random walk in temperature space: it can escape metastable low-temperature states after being swapped to a higher temperature, decorrelate there through local moves, and later return to a low temperature. \gls{pt} is mainly used for finite-temperature sampling. However, it can also be used to search for ground states. For optimization, the relevant output is again the lowest-energy configuration found during the simulation, typically among the replicas at the largest inverse temperature. The general scheme of \gls{pt} is summarized in \algorithmref{alg:PT}.

The efficiency of the method depends strongly on the choice of temperature ladder, which must provide sufficient overlap between the energy distributions of neighboring replicas. If the temperatures are too far apart, swap moves are rarely accepted; if they are too close, many replicas are required, increasing the computational cost. This is also one disadvantage of \gls{pt}: it requires simulating the entire temperature ladder, which may be wasteful if one is interested only in the lowest temperatures, and the number of temperature replicas typically grows with system size as $\sqrt{N}$ \cite{earl2005parallel}. Additionally, \gls{pt} is also sensitive to the temperature ladder used: it is known that bad equilibration at the lower temperatures actually hinders equilibration at the other temperatures, even the high ones \cite{chilin2026cluster}. This is at variance with the annealing techniques described above, in which, obviously, what happens at a lower temperature cannot influence what happens at a higher one. Finally, \gls{pt} is based on the assumption that the probability distributions at nearby temperatures are similar. This assumption can break down in situations involving first-order phase transitions (where latent heat suppresses energy overlap and thus swap acceptance rates) or \textit{temperature chaos} (where the dominant states reorganize sharply with temperature \cite{fernandez2013temperature}).

\begin{algorithmbox}{alg:PT}{Parallel tempering}
    \begin{algorithmic}[1]
        \State \textbf{Input:} Temperature ladder
        $\{\beta_i\}_{i=1}^{N_{\mathrm{temp}}}$, number of
        \glspl{mcs} between swap attempts $\Theta_l$, number of tempering steps $\Theta_{\mathrm{PT}}$.
    
        \State \textbf{Initialize:} Prepare one configuration
        $\bs_i$ for each inverse temperature $\beta_i$.
    
        \For{$t=1$ \textbf{to} $\Theta_{\mathrm{PT}}$}
            \For{$i=1$ \textbf{to} $N_{\mathrm{temp}}$}
                \For{$\ell=1$ \textbf{to} $\Theta_l$}
                    \State Perform one local \gls{mcs} on $\bs_i$
                    at inverse temperature $\beta_i$
                \EndFor
            \EndFor
    
            \For{each neighboring pair $(i,i+1)$ in the temperature ladder}
                \State Compute the energies
                $E_i \gets \HH(\bs_i)$ and
                $E_{i+1} \gets \HH(\bs_{i+1})$
    
                \State Set
                \begin{equation*}
                    p_{\mathrm{swap}}
                    \gets
                    \min\left[
                        1,
                        \exp\left(
                            (\beta_{i+1}-\beta_i)
                            (E_{i+1}-E_i)
                        \right)
                    \right]
                \end{equation*}
    
                \State Swap $\bs_i$ and $\bs_{i+1}$ with probability
                $p_{\mathrm{swap}}$
            \EndFor
        \EndFor
    \end{algorithmic}
    \end{algorithmbox}

\section{Overcoming free-energy barriers: biased-sampling methods}\label{sec:biased_sampling}

The annealing and tempering methods of the previous Section help the system cross free-energy barriers by changing its temperature. A different family of methods, developed mainly to study first-order transitions and to compute free-energy differences, instead deforms the Gibbs--Boltzmann distribution directly by adding a bias potential that lowers or removes the barriers \cite{torrie1977nonphysical, berg1992multicanonical, laio2002escaping}. While in this thesis we will not work directly with them (as explained below), we give here a brief description for completeness.

The bias $U$ is expressed as a function of a low-dimensional variable $\zeta(\bs)$, called a \textit{reaction coordinate} or \textit{collective variable}, chosen so as to distinguish the states separated by the barriers (e.g., the energy or the magnetization). One then samples from the biased distribution $P_U$ and recovers equilibrium averages by reweighting:
\begin{equation}\label{eq:biased_distribution}
    P_U(\bs) \propto e^{-\beta [\HH(\bs) + U(\zeta(\bs))]}, \qquad
    \langle \mathfrak{O} \rangle = \frac{\bigl\langle \mathfrak{O}\, e^{\beta U(\zeta)} \bigr\rangle_U}{\bigl\langle e^{\beta U(\zeta)} \bigr\rangle_U},
\end{equation}
where $\langle \cdot \rangle_U$ denotes the average with respect to $P_U$. The ideal bias is $U(\zeta) = -F(\zeta)$, where $F(\zeta) = -\beta^{-1}\ln P_\mathrm{GB}(\zeta)$ is the free energy as a function of $\zeta$: the marginal distribution of $\zeta$ then becomes flat, and the system can move along $\zeta$ without having to cross barriers. Since $F(\zeta)$ is not known in advance, the various methods mainly differ in the choice of $\zeta$ and in how the bias is constructed.

In \textit{multicanonical sampling} \cite{berg1991multicanonical, berg1992multicanonical}, $\zeta$ is the energy. Since $P_\mathrm{GB}(E) \propto g(E)\, e^{-\beta E}$, where $g(E)$ is the density of states, the ideal bias corresponds to sampling with weights $P_\mathrm{muca}(\bs) \propto 1/g\bigl(\HH(\bs)\bigr)$, which produce a flat energy histogram. At a temperature-driven first-order transition, mixed-phase configurations, which lie at intermediate energies and are exponentially suppressed in the canonical ensemble, are then visited as often as the pure phases, allowing the system to move freely between them. Moreover, canonical averages at any temperature within the sampled energy range can be obtained from a single simulation through histogram reweighting \cite{ferrenberg1988new}. Since $g(E)$ is not known \textit{a priori}, the multicanonical weights must be determined iteratively. The \textit{Wang--Landau algorithm} \cite{wang2001efficient} provides an efficient way to do so, by updating an estimate of $g(E)$ during the simulation itself until the energy histogram becomes flat.

When the energy does not capture the relevant barriers, other collective variables are used. In \textit{umbrella sampling} \cite{torrie1977nonphysical}, static biases make regions of high free energy accessible, often by splitting the range of $\zeta$ into several windows whose results are then combined by reweighting. In \textit{metadynamics} \cite{laio2002escaping}, the bias is instead built during the simulation by adding positive Gaussians centered on the visited values of $\zeta$. These progressively fill the free-energy minima, pushing the system over the barriers, and at long times the accumulated bias provides an estimate of $-F(\zeta)$. Notice that, since in Wang--Landau sampling and metadynamics the bias changes during the run, these procedures are history-dependent rather than Markov chains with a fixed stationary distribution, so the simplest way to obtain exact reweighting via Eq.~\eqref{eq:biased_distribution} is to freeze the bias in a subsequent production run.

All these methods require a collective variable that captures the slow degrees of freedom: if some barriers lie along directions not described by $\zeta$, flattening $F(\zeta)$ does not remove them. For first-order transitions in clean systems, natural choices such as the magnetization (in ferromagnets below $T_c$) separate the coexisting phases. In disordered systems such as spin glasses, however, the many low-temperature states discussed in \sectionref{sec:mh_limitations} are not distinguished by the energy or by a simple single-replica order parameter, so a suitable collective variable is generally not available. For these systems, methods that do not require a collective variable, such as \gls{pt} and \gls{pa}, are the standard tools; similarly, the generative approach of \sectionref{sec:ml_metastability} does not require a collective variable, but works only provided the model has learned the relevant states. Biased-sampling methods are therefore not considered further in this thesis.

\section{Towards global moves: cluster and nonlocal algorithms}\label{sec:cluster_algorithms}

Although in \sectionref{sec:annealing_methods} we have described the annealing and tempering algorithms algorithms for systems of Ising spins governed by the Hamiltonian in Eq.~\eqref{eq:spin_glass_H} in the canonical ensemble, they are very general and can be applied to many models of interest in statistical mechanics. The general framework is straightforward: to apply these algorithms to a different system, one needs only to choose suitable proposal moves. Therefore, the algorithms can also be extended beyond the canonical ensemble considered here, for example by introducing volume-changing moves in the isothermal--isobaric (NPT) ensemble or particle-insertion and particle-deletion moves, with acceptance probabilities involving the chemical potential, in the grand-canonical ensemble.

Unfortunately, these methods are difficult to apply in practice to many hard-to-sample problems with very long convergence times. Although the more advanced algorithms described above, such as \gls{pa} and \gls{pt}, offer a substantial improvement over the standard \gls{mh} implementation, they still have drawbacks (e.g., \gls{pt} requires simulating an entire temperature ladder, which can be unnecessary if one is interested only in the lowest temperature). Moreover, their application to hard-to-simulate systems remains computationally costly (e.g., for the three-dimensional \gls{ea} model, state-of-the-art implementations reach only moderate system sizes \cite{chilin2026cluster}).

In some cases, these drawbacks can be avoided by using system-specific \textit{global} algorithms that leverage properties of the model under examination to perform nonlocal moves and achieve a significant speedup. Instead of flipping one spin at a time, these methods construct collective moves that update many spins simultaneously.
Examples include the Swendsen--Wang \cite{swendsen1987nonuniversal} and Wolff \cite{wolff_collective_1989} algorithms for the Ising model.

For instance, in the Swendsen--Wang algorithm for the ferromagnetic Ising model, the lattice version of the \gls{cw} model described in \sectionref{sec:curie_weiss}, one first activates a \textit{bond} between each pair of aligned nearest neighbors ($\sigma_i = \sigma_j$) with probability
\begin{equation}\label{eq:fk_bond_probability}
    p = 1 - e^{-2\beta J}
\end{equation}
(where $J$ is the coupling strength), while bonds between anti-aligned neighbors are never activated. The connected components of the resulting graph define \textit{clusters} of spins, and each cluster is then flipped independently with probability $1/2$. The construction is based on the Fortuin--Kasteleyn representation of the Ising model \cite{fortuin1972random}, and it satisfies detailed balance with respect to $P_\mathrm{GB}$ with acceptance one. The Wolff algorithm is a single-cluster variant: a seed spin is chosen at random, a cluster is grown recursively from it by adding aligned neighbors with probability $p$, and the whole cluster is always flipped.

The key property of these clusters is that they reflect the physical correlations of the system: their typical linear size grows with the correlation length $\xi$, and in the ferromagnetic Ising model they percolate exactly at the critical temperature. Therefore, they are able to perform moves that update large parts of the system, and are hence more efficient than local moves: near criticality they drastically reduce \gls{csd}, i.e., the dynamical critical exponent $z$ discussed in \sectionref{sec:mh_limitations}. For the Wolff algorithm, for instance, measurements give $z \approx 0.25$ and $z \approx 0.33$ for the two- and three-dimensional Ising models, respectively \cite{coddington1992empirical, newman1999monte}.\footnote{The exact values slightly vary depending on the study and for the two-dimensional case it was also suggested that the slowing down was only logarithmic.} These values should be compared with $z \approx 2$ for local dynamics. As anticipated in \sectionref{sec:mh_limitations}, the same model, and hence the same universality class, can thus display very different dynamical exponents depending on the algorithm used.

Other algorithms use unphysical moves or extended variable spaces, as in swap Monte Carlo for glass-forming particle models \cite{Ninarello2017}.
The downside of these algorithms is that they cannot generally be transferred from one system to another, meaning that new techniques must be developed specifically for each system of interest. Spin glasses are a clear example. The cluster construction described above can be generalized to them by activating bonds only between neighbors that satisfy their coupling, $J_{ij}\sigma_i\sigma_j > 0$, with probability $1 - e^{-2\beta |J_{ij}|}$. However, because of frustration, these clusters no longer reflect the spin-glass correlations and percolate at temperatures well above the spin-glass transition. As a result, cluster updates of this kind are very inefficient in the temperature range where spin-glass ordering occurs \cite{machta2008percolation}. Houdayer's algorithm \cite{houdayer2001cluster} addresses this in two dimensions by working with two independent replicas at the same temperature: clusters are defined as connected regions of sites where the two replicas disagree, and flipping such a cluster in both replicas leaves their total energy unchanged, so that the move is always accepted. Combined with \gls{pt}, this yields a large speedup for two-dimensional spin glasses; in three dimensions, however, the disagreement regions themselves percolate even at high temperatures, limiting the effectiveness of the standard algorithm. Indeed, at high temperatures the two replicas are uncorrelated and disagree on about half of the sites, a fraction that lies above the site-percolation threshold of the cubic lattice ($\simeq 0.31$) but below that of the square lattice ($\simeq 0.59$). For some systems, including the three-dimensional \gls{ea} model, effective system-specific global moves remain difficult to construct.\footnote{Recent work \cite{chilin2026cluster} has shown that Houdayer moves \cite{houdayer2001cluster}, which were thought to yield advantages only in two dimensions, can also be adapted to three dimensions, and seem to produce a significant computational speedup.} For these reasons, there has been increasing interest in developing algorithms that can perform global moves and are readily transferable to different systems. A promising route is to use machine learning, particularly generative machine learning, to achieve this goal. This approach, which is the main topic of this thesis, is described in \chapterref{cha:ml_sampling}.

\chapterwithsummary{Machine learning for sampling}{This chapter introduces machine-learning-assisted sampling, describing the main architectures and procedures used to enhance Monte Carlo via generative machine learning.}\label{cha:ml_sampling}
Recent years have seen increasing use of machine-learning techniques across many academic disciplines. Following the so-called \textit{machine-learning revolution} \cite{lecun2015deep,dean2018new}, machine learning has been increasingly applied in the sciences, including physics \cite{baldi2014searching, dieleman2015rotation, carrasquilla2017machine, carleo2017solving,shallue2018identifying, raissi2019physics}, biology \cite{ronneberger2015u,lopez2018deep,jumper2021highly}, chemistry \cite{duvenaud2015convolutional, gilmer2017neural, butler2018machine}, and other fields \cite{Carleo2019}. Two notable examples of the importance acquired by machine learning in science are the 2024 Nobel Prizes in Physics and Chemistry. The former was awarded to John J. Hopfield and Geoffrey Hinton ``for foundational discoveries and inventions that enable machine learning with artificial neural networks'' \cite{NobelPhysics2024}; the latter was awarded in part to Demis Hassabis and John Jumper ``for protein structure prediction'' using AlphaFold2 and in part to David Baker ``for computational protein design'' \cite{NobelChemistry2024, NobelChemistry2024_pressrelease}.

These machine-learning techniques have also been recently applied to sampling models of interest, such as those described in \chapterref{cha:sm_models}, with the aim of surpassing or complementing the methods described in \chapterref{cha:classical_sampling}.

\section{Machine learning and simulations}

Some applications of machine learning to sampling use \glspl{nn} to predict the action or energy of a system efficiently, replacing the exact energy calculations required by the algorithms described in \chapterref{cha:classical_sampling} with (depending on the case) much faster approximate calculations \cite{behler2007generalized,zhang2018deep,tzivrailis2025uncertainty}. This approach is particularly applicable to models in which the interactions are nonlocal or complicated and therefore expensive to compute. By contrast, systems such as those described in \chapterref{cha:sm_models}, in which the interactions are local, do not require expensive energy calculations; consequently, their move-acceptance probabilities are easy to compute. For these systems, using \glspl{nn} to compute the energy quickly provides no advantage over classical methods. Instead, the main bottleneck is that local moves do not allow the system to decorrelate sufficiently quickly, particularly near criticality, where \gls{csd} occurs (hence the use of techniques such as the temperature ladder in \acrlong{pt} or the population in \acrlong{pa}). Applications of machine learning to these models have therefore focused mainly on finding effective ways to propose new \textit{global} moves, in which many variables are updated simultaneously. One approach is to train a \gls{nn} to reproduce the target probability distribution approximately. A class of methods known as \textit{generative machine learning} has been developed specifically for this purpose.

\section{Generative machine learning}

Generative machine learning broadly refers to a class of methods designed to learn the underlying probability distribution of a dataset and generate new samples that reproduce its relevant statistical properties. Important examples in computer science include image synthesis and text generation \cite{sordo2025review}. In the former, given a dataset of images, the objective is to generate new samples that resemble the training data, such as images of human faces, bedrooms, or natural scenes, without simply reproducing individual training examples. In the latter, a model learns the statistical structure of natural language and generates new text, either unconditionally or conditioned on preceding text or a user-provided prompt. Other important applications include speech and music synthesis, video and code generation, and the generation of synthetic tabular data.

From a theoretical perspective, the observed data may be regarded as samples drawn from an underlying target distribution $P^*$. The objective of a generative model is then to learn an approximation to $P^*$ from the available data and to generate new samples according to this distribution. This framework applies naturally to statistical physics, where the target distribution can, for instance, be identified with the Gibbs--Boltzmann distribution, $P^*=P_{\mathrm{GB}}$, defined in Eq.~\eqref{eq:GB_distribution}.

Over the years, many techniques have been introduced to tackle the above problems. The main generative architectures include variational autoencoders \cite{kingma2013auto}, generative adversarial networks \cite{goodfellow2014generative}, normalizing flows \cite{rezende2015variational, dinh2016density}, Boltzmann machines \cite{smolensky1986information,hinton2002training,decelle2022equilibrium,decelle2024restricted,bereux2025fast}, autoregressive models \cite{larochelle2011neural,germain2015made}, and diffusion models \cite{SohlDickstein2015,hoDenoisingDiffusionProbabilistic2020, NicholDhariwal2021}. In this thesis, we focus on the latter two classes, which provide conceptually distinct approaches to generative modeling. Autoregressive models represent the joint probability distribution as a product of conditional probabilities and generate samples sequentially, whereas diffusion models learn to reverse a gradual noising process that transforms a simple reference distribution into the target distribution. These two classes of architectures are described in the following Sections.

\subsection{Autoregressive models}\label{sec:autoregressive_architectures}

Autoregressive models are a class of generative models that exploit the chain rule of probability, through which a joint distribution can be written as a product of conditional probabilities. In particular, a target distribution $P^*$ over variables $\vec{x} = (x_1, \dots, x_N)$\footnote{In this Chapter, we use $\vec{x}$ for generic variables and $\bs$ for Ising spins.} can be factorized as
\begin{equation}\label{eq:factored}
    P^*(\vec{x}) = P^*(x_1) \prod_{i = 2}^{N}P^*(x_i \mid x_{<i}),
\end{equation}
where $P^*(x_1)$ is the marginal distribution of the first variable and $P^*(x_i \mid x_{<i})$ is the probability of $x_i$ conditioned on all preceding variables $\{x_j\}_{j=1}^{i-1}$. Although exact, the factorization in Eq.~\eqref{eq:factored} is as intractable as $P^*$ because the conditional probabilities in the product are unknown. Autoregressive models approximate these conditionals using neural networks, $P^*(x_i \mid x_{<i}) \simeq P_\theta(x_i \mid x_{<i})$, where $\theta$ is the set of parameters. An exact representation of a generic distribution over binary variables may require an exponential number of parameters, but in practice the specific parametrization $P_\theta$ is chosen to balance computational cost and sufficient expressivity for the distribution of interest. Knowing a factorized distribution of the form in Eq.~\eqref{eq:factored} makes it possible to generate new data through a procedure called \textit{ancestral sampling}. First, $x_1$ is generated according to $P_\theta(x_1)$. Then, $x_2$ is generated conditionally on $x_1$ according to $P_\theta(x_2\mid x_1)$. Next, $x_3$ is generated conditionally on $x_1$ and $x_2$ according to $P_\theta(x_3\mid x_1,x_2)$, and the procedure is repeated sequentially until all variables have been generated.
Sampling therefore requires $N$ calls to the \gls{nn}. As long as the model is not too large and evaluating each conditional $P_\theta(x_i \mid x_{<i})$ is not too expensive, generation can be performed efficiently. An additional advantage is that autoregressive architectures provide direct access to the probability $P_\theta(\vec{x})$ assigned to a given configuration $\vec{x}$. Access to this probability is crucial for constructing unbiased machine-learning-assisted Monte Carlo algorithms, as discussed in \sectionref{sec:background_ml_assistedmc}.

One particularly powerful type of autoregressive architecture is the decoder-only transformer \cite{vaswani2017attention}, which has become state-of-the-art in text generation and forms the basis of modern commercial large language models. However, its use in statistical-mechanics simulations has remained limited, mainly because of prohibitive training costs, and applications are still under development \cite{bunaiyan2025isingformer, zhong2026scalable,liu2026universal}.

Another widely used architecture is \gls{made} \cite{germain2015made}. It is a feedforward network in which the autoregressive constraint is enforced by fixed masks applied to the weight matrices. Given a chosen ordering of the variables, the masks remove all connections that would allow the output associated with $x_i$ to depend on $x_i$ itself or on any later variable $x_{>i}$. In this way, the \gls{nn} can output the parameters of all the conditional probabilities $P_\theta(x_i\mid x_{<i})$ while respecting the factorization in Eq.~\eqref{eq:factored}.

For binary Ising spin variables, $x_i = \sigma_i \in \{ -1, +1\}$, the output of the network can be interpreted as an effective field that determines the conditional probability of each spin. This can be written as
\begin{equation}
    P_\theta(\sigma_i\mid\boldsymbol{\sigma}_{<i})
    =
    \frac{\exp\left[\sigma_i a_i^\theta(\boldsymbol{\sigma}_{<i})\right]}
    {2\cosh\left[a_i^\theta(\boldsymbol{\sigma}_{<i})\right]} = \operatorname{Sigm}\left [
        2\sigma_i a_i^\theta(\boldsymbol{\sigma}_{<i})
        \right ],
\end{equation}
where $\operatorname{Sigm}$ is the sigmoid activation function, $\operatorname{Sigm}(x) = 1/(1+e^{-x})$, and the masked architecture guarantees that the functions $a_i^\theta$ (parametrized by the weights $\theta$ of the \gls{nn}) depend only on the previous spins $\boldsymbol{\sigma}_{<i}$. In the shallow case, used as a simple architecture in the applications discussed later, the effective field is produced by a single dense autoregressive layer,
\begin{equation}
    a_i^\theta(\boldsymbol{\sigma}_{<i})
    =
    \sum_{j=1}^{i-1} W_{ij}\sigma_j,
\end{equation}
where $W_{ij}$ are the learnable weights of the model. This dense shallow \gls{made} has $\mathcal{O}(N^2)$ parameters. 

\begin{figure}[t]
    \centering
    \includegraphics[width=1\linewidth]{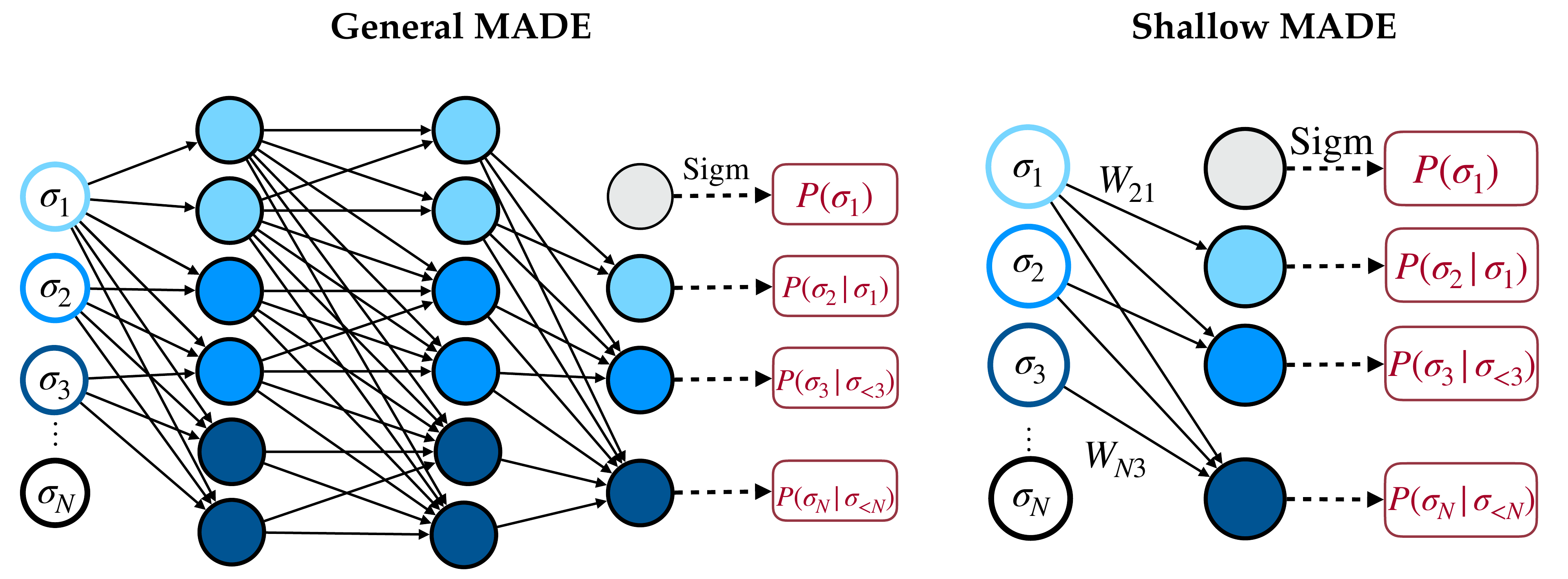}
    \caption{Schematic representation of the general multilayer \gls{made} and the corresponding shallow variant. The autoregressive property is imposed by suitably masking the weights so that each input can influence only nodes of the same or a darker color.}
    \label{fig:made}
\end{figure}

We will use the \gls{made} architecture (and in particular its shallow version just described) as our model of choice for studying systems of Ising spins. A schematic representation of the architecture is shown in \figureref{fig:made}.
Other recently proposed architectures include the following:

\begin{itemize}
    \item In the \gls{nade} architecture \cite{mcnaughton2020boosting}, the input $\boldsymbol{\sigma}_{<i}$ is encoded as a vector $\mathbf{y}_i$ of size $N_h$ using
\begin{equation}
\mathbf{y}_i = \Psi \left( \underline{\underline{A}} \boldsymbol{\sigma}_{<i} + \mathbf{B} \right),
\end{equation}
where $\mathbf{y}_i \in \mathbb{R}^{N_h}$, $\underline{\underline{A}} \in \mathbb{R}^{N_h \times N}$. Here, $\mathbf{B} \in \mathbb{R}^{N_h}$ is the bias vector, and $\Psi$ is an elementwise activation function. The matrix $\underline{\underline{A}}$ and vector $\mathbf{B}$ do not depend on $i$; they are shared across all spins. The information from the hidden layer is then passed to a fully connected output layer:
\begin{equation}
\psi_i = \mathbf{V}_i \cdot \mathbf{y}_i + C_i,
\end{equation}
where $\mathbf{V}_i \in \mathbb{R}^{N_h}$ and $C_i \in \mathbb{R}$. Finally, the output probability is obtained by applying a sigmoid function, $P_\theta(\sigma_i = +1 \mid\boldsymbol{\sigma}_{<i}) = \operatorname{Sigm}(\psi_i)$. The \gls{nade} architecture uses $\mathcal{O}(N N_h)$ parameters. However, the appropriate hidden dimension $N_h$ and its relation to $N$ are not obvious.
For this architecture to work well in practical applications, 
$N_h$ needs to be $\mathcal{O}(N)$,
thus leading to $\mathcal{O}(N^2)$ parameters~\cite{mcnaughton2020boosting}.

\item \gls{acnn} architectures, such as PixelCNN~\cite{van2016conditional,madanchi2024simulations}, combine a \gls{cnn} structure with the autoregressive property. These architectures typically use translationally invariant kernels, which makes them ill-suited to studying disordered models.

\item The \gls{twobo} architecture \cite{biazzo2024sparse} is derived from the observation that, given the \acrlong{gb} distribution in Eq.~\eqref{eq:GB_distribution} and the Hamiltonian in Eq.~\eqref{eq:spin_glass_H}, the conditional probability $P_\mathrm{GB}(\sigma_i=+1\mid\boldsymbol{\sigma}_{<i})$ can be rewritten exactly as \cite{biazzo2023autoregressive}
\begin{equation}\label{eq:twoboP}
P_\mathrm{GB}(\sigma_i=+1\mid\boldsymbol{\sigma}_{<i}) = \operatorname{Sigm}\left( 2\beta h^i_{i} + 2\beta h_i + \rho_i(\boldsymbol{h}^i) \right),
\end{equation}
where $h_i$ is the external field at site $i$, $\rho_i$ is a highly nontrivial function, and the vector
$\boldsymbol{h}^i = ( h^i_i, h^i_{i+1}, \dots, h^i_N )$ 
is defined by
\begin{equation}\label{eq:hilTB}
    h^i_{l} = \sum_{f<i} J_{lf} \sigma_f \quad \text{for} \quad l \geq i.
\end{equation}
Therefore, the \gls{twobo} architecture first computes the vector $\boldsymbol{h}^i$, 
then approximates $\rho_i(\boldsymbol{h}^i)$ using a \gls{nn} (for instance, a multilayer perceptron), and finally computes Eq.~\eqref{eq:twoboP} using a skip connection for the term $2\beta h^i_{i}$ and a sigmoid activation. By construction, in a two-dimensional model with $N=L^2$ variables and nearest-neighbor interactions, only $\mathcal{O}(L)=\mathcal{O}(\sqrt{N})$ of the $h^i_{l}$ are nonzero for a given $i$; see Ref.~\cite[Fig.~1]{biazzo2024sparse}.
Therefore, the \gls{twobo} architecture has
$\mathcal{O}(N^{3/2})$ parameters in the
two-dimensional case.
However, the scaling worsens in higher dimensions $d$ to $\mathcal{O}(N^{(2d-1)/d})$ and becomes the same as that of \gls{made}, namely $\mathcal{O}(N^2)$, for random graphs.
Additionally, although the choice of the $h^i_l$ is mathematically justified, it lacks a clear physical interpretation: the \gls{twobo} architecture accounts for far-away spins whose influence is expected to diminish for large $N$.

\end{itemize}

To summarize, the \gls{nade}, \gls{made}, and \gls{twobo} architectures all require $\mathcal{O}(N^2)$ parameters for generic models defined on random graphs. \gls{twobo} has fewer parameters for models defined on $d$-dimensional lattices, but still requires
$\mathcal{O}(N^{(2d-1)/d}) \gg \mathcal{O}(N)$.
\gls{cnn} architectures with translationally invariant kernels have fewer parameters but are unsuitable for disordered systems; they are usually applied in $d=2$ and remain limited to $d \leq 3$.

\subsection{Diffusion models}\label{sec:diffusion}

Diffusion models are a class of generative models rooted in statistical physics \cite{SohlDickstein2015, hoDenoisingDiffusionProbabilistic2020}. They have gained significant attention in recent years because of their ability to generate high-quality samples from complex distributions and have become state-of-the-art methods for image generation \cite{dhariwal2021diffusion}.

The core idea behind diffusion models is to start from a configuration drawn from an isotropic Gaussian distribution and iteratively denoise it to obtain a sample from the target distribution $P^*$. This is achieved by using \acrlongpl{sde}.

\subsubsection{Stochastic differential equations}

Diffusion models are formulated in terms of \glspl{sde}, which describe Markov processes in continuous time and with continuous states, and can therefore be regarded as the continuous counterpart of the Markov chains discussed in \sectionref{sec:background_classical_mc} \cite{gardiner2009stochastic}. We consider \glspl{sde} of the form
\begin{equation}\label{eq:bg_general_sde}
    \dd \vec{x}_t = \vec{f}(\vec{x}_t, t)\dd t + g(t)\dd \vec{W}_t,
\end{equation}
where $\vec{x}_t \in \mathbb{R}^N$, $\vec{f}$ is the drift, $g(t)$ is a state-independent noise amplitude, and $\vec{W}_t$ is an $N$-dimensional Wiener process, i.e., the continuous-time limit of a random walk, with independent Gaussian increments of zero mean and covariance $\langle \dd W_{t,i}\, \dd W_{t,j}\rangle = \delta_{ij}\dd t$.

Eq.~\eqref{eq:bg_general_sde} is to be understood as the $\dd t \to 0$ limit of the discrete update
\begin{equation}\label{eq:bg_sde_discretization}
\vec{x}_{t+\dd t} = \vec{x}_t + \vec{f}(\vec{x}_t,t)\dd t + g(t)\sqrt{\dd t}\,\vec{z}
\end{equation}
with $\vec{z} \sim \mathcal{N}(0,\mathbb{I})$, in the so-called \textit{Itô convention}.\footnote{Unlike the Itô convention, which evaluates the noise amplitude at the beginning of the time step, the \textit{Stratonovich convention} evaluates it at the midpoint. For the class of \glspl{sde} considered here, for which the noise amplitude does not depend on $\vec{x}_t$, the two conventions actually coincide.}
 Just as Eq.~\eqref{eq:markov_chain_evolution} describes the evolution of the probability distribution of a Markov chain, the probability density $P_t(\vec{x})$ of $\vec{x}_t$ evolves according to the \gls{fpe} \cite{risken1989fokker}
\begin{equation}\label{eq:bg_general_fpe}
    \partial_t P_t(\vec{x}) = -\nabla_{\vec{x}}\cdot\left(\vec{f}(\vec{x},t)P_t(\vec{x})\right) + \frac{g^2(t)}{2}\nabla_{\vec{x}}^2 P_t(\vec{x}).
\end{equation}

Conversely, any equation of the form of Eq.~\eqref{eq:bg_general_fpe}, i.e., with a nonnegative coefficient $g^2(t)/2$ in front of the Laplacian, is the \gls{fpe} of the \gls{sde} in Eq.~\eqref{eq:bg_general_sde} with the corresponding drift and noise amplitude; a negative coefficient, instead, cannot be written as $g^2(t)/2$ and has no such interpretation. In this thesis we deal with three special cases of Eq.~\eqref{eq:bg_general_fpe}. 

\begin{itemize}

\item \textbf{The continuity equation.} First, for $g = 0$ the \gls{fpe} reduces to the continuity equation $\partial_t P_t = -\nabla_{\vec{x}}\cdot(\vec{f} P_t)$, which describes the transport of probability by the deterministic \gls{ode} $\dd \vec{x}_t = \vec{f}(\vec{x}_t,t)\dd t$. 

\item \textbf{The Langevin dynamics.} Second, the choice $\vec{f}(\vec{x},t) = -\nabla_{\vec{x}}\mathfrak{S}(\vec{x})$ and $g(t) = \sqrt{2}$ gives the (overdamped) Langevin equation, and one can check from Eq.~\eqref{eq:bg_general_fpe} that its stationary distribution is the Gibbs--Boltzmann distribution $P_\mathrm{GB} \propto e^{-\mathfrak{S}}$ of Eq.~\eqref{eq:GB}. Langevin dynamics can be thought of as the continuous-variable counterpart of the local Monte Carlo dynamics of \sectionref{sec:mh_localmoves}.

\item \textbf{Ornstein--Uhlenbeck processes.} Last, but not least, $\vec{f}(\vec{x},t) = -\frac{1}{2}\gamma(t)\vec{x}$ and $g(t) = \sqrt{\gamma(t)}$ defines the general class of time-inhomogeneous \gls{ou} processes, which are the backbone of diffusion models. These will be described in detail in the next Section.

\end{itemize}

\subsubsection{Ornstein--Uhlenbeck processes (and their reversal)}

Starting from a data point $\vec{x}_0$ sampled from the target distribution $P^*(\vec{x}_0)$, we evolve it using the \gls{ou} \gls{sde}
\begin{equation}\label{eq:ou_sde}
    \dd \vec{x}_t = -\frac{1}{2}\gamma(t)\vec{x}_t \dd t + \sqrt{\gamma(t)}\dd \vec{W}_t,
\end{equation}
where $\gamma(t) > 0$ is a time-dependent noise schedule and $\dd \vec{W}_t$ is the increment of a Wiener process. The forward process is carried out to a final time $t_{\max}$ and gradually adds noise to the data, driving their distribution toward an isotropic Gaussian as $t$ increases.

\begin{figure}[t]
    \centering
    \includegraphics[width=1\linewidth]{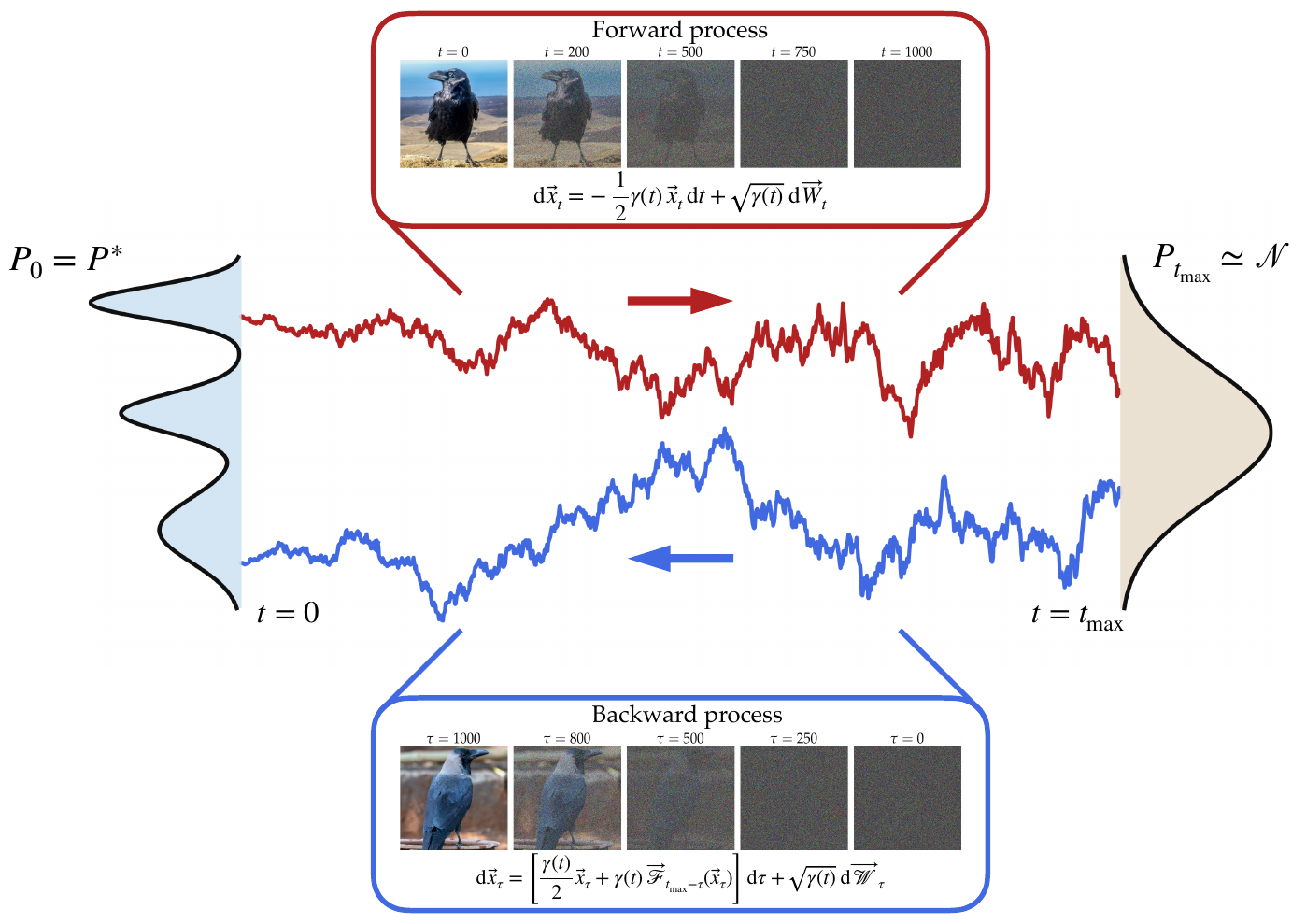}
    \caption{Schematic representation of a diffusion model applied to the task of generating images of crows. The forward \gls{ou} process in Eq.~\eqref{eq:ou_sde} maps samples from the target distribution \(P^*=P_0\) to progressively noisier distributions \(P_t\), reaching an approximately Gaussian distribution \(P_{t_{\max}}\) at time \(t_{\max}\). Generation proceeds in the reverse direction, using the score $\vec{\mathcal{F}}_t$ to denoise samples from \(P_{t_{\max}}\) back toward \(P^*\).}
    \label{fig:bg_diffusion_schematic}
\end{figure}

In particular, the probability distribution $P_t$ at time $t$ is
\begin{equation}\label{eq:bg_diffusion_forward_marginal}
    P_t(\vec{x}) = \int \dd \vec{x}_0\, P_t(\vec{x}\mid\vec{x}_0)P^*(\vec{x}_0)
    = \int \dd \vec{x}_0\, \mathcal{N}\left(\vec{x};\alpha(t)\vec{x}_0,\Delta_t\mathbb{I}\right) P^*(\vec{x}_0),
\end{equation}
where
\begin{equation}\label{eq:bg_diffusion_forward_kernel}
    \alpha(t)=e^{-\frac{1}{2}\int_0^t \gamma(s)\dd s},
    \qquad
    \Delta_t=1-\alpha^2(t),
\end{equation}
$\mathbb{I}$ is the identity matrix and $P_t(\vec{x}\mid\vec{x}_0) = \mathcal{N}\left(\vec{x}; \alpha(t)\vec{x}_0,\Delta_t \mathbb{I}\right)$ is a multivariate Gaussian distribution with mean $\alpha(t)\vec{x}_0$ and covariance $\Delta_t \mathbb{I}$. The expressions of $\alpha(t)$ and $\Delta_t$ both come from the analytical solution of the \gls{sde}, Eq.~\eqref{eq:ou_sde}. In particular, $\alpha(t)$ is the total fraction of the original signal that survives at time $t$ following the instantaneous reductions of signal due to the drift term $-\frac{1}{2}\gamma(t)\vec{x}_t$, while $\Delta_t$ is the added variance due to the insertion of noise $\sqrt{\gamma(t)}\dd \vec{W}_t$.

Anderson \cite{Anderson1982} showed that the reverse of the process in Eq.~\eqref{eq:ou_sde} can be described by another \gls{sde} with a suitably chosen drift. The forward \gls{fpe} associated with the \gls{ou} process in Eq.~\eqref{eq:ou_sde} is, from Eq.~\eqref{eq:bg_general_fpe},
\begin{equation}\label{eq:bg_diffusion_forward_fpe}
    \partial_t P_t(\vec{x})
    =
    \frac{\gamma(t)}{2}\nabla_{\vec{x}}\cdot\left(\vec{x} P_t(\vec{x})\right)
    +\frac{\gamma(t)}{2}\nabla_{\vec{x}}^2P_t(\vec{x}) .
\end{equation}

Therefore, the time-reversed equation, with $\tau = t_{\max}-t$, is
\begin{equation}\label{eq:bg_diffusion_backward_fpe_raw}
    \partial_\tau P_{t_{\max}-\tau}(\vec{x})
    =
    -\frac{\gamma(t)}{2}\nabla_{\vec{x}}\cdot\left(\vec{x} P_{t_{\max}-\tau}(\vec{x})\right)
    -\frac{\gamma(t)}{2}\nabla_{\vec{x}}^2P_{t_{\max}-\tau}(\vec{x}),
\end{equation}
where $t$ still represents the forward time.
There is no obvious way to associate the above equation with an \gls{sde} because of the negative sign in front of the diffusion term: as discussed above, an \gls{fpe} corresponds to an \gls{sde} only if the coefficient of the Laplacian is nonnegative. However, Eq.~\eqref{eq:bg_diffusion_backward_fpe_raw} can be manipulated algebraically and recast as a forward \gls{fpe}. Using the identity $\nabla_{\vec{x}}^2 P = \nabla_{\vec{x}}\cdot\left(P\,\nabla_{\vec{x}}\log P\right)$, valid for any positive density $P$, the diffusion term can be split as
\begin{equation}\label{eq:bg_diffusion_laplacian_split}
    -\frac{\gamma(t)}{2}\nabla_{\vec{x}}^2 P_{t_{\max}-\tau}
    =
    -\gamma(t)\nabla_{\vec{x}}\cdot\left(P_{t_{\max}-\tau}\nabla_{\vec{x}}\log P_{t_{\max}-\tau}\right)
    +\frac{\gamma(t)}{2}\nabla_{\vec{x}}^2 P_{t_{\max}-\tau},
\end{equation}
which gives:
\begin{equation}\label{eq:bg_diffusion_backward_fpe}
    \partial_\tau P_{t_{\max}-\tau}(\vec{x})
    =
    -\nabla_{\vec{x}}\cdot
    \left[
        \left(
            \frac{\gamma(t)}{2}\vec{x}
            +\gamma(t)\nabla_{\vec{x}}\log P_{t_{\max}-\tau}(\vec{x})
        \right)P_{t_{\max}-\tau}(\vec{x})
    \right]
    +\frac{\gamma(t)}{2}\nabla_{\vec{x}}^2P_{t_{\max}-\tau}(\vec{x}).
\end{equation}
The corresponding \gls{sde} is
\begin{equation}\label{eq:bg_diffusion_reverse_sde}
    \dd \vec{x}_\tau
    =
    \left[
        \frac{\gamma(t)}{2}\vec{x}_\tau
        + \gamma(t)\vec{\mathcal{F}}_{t_{\max}-\tau}(\vec{x}_\tau)
    \right]\dd \tau
    +\sqrt{\gamma(t)}\dd {\vec{\mathcal{W}}}_\tau,
    \qquad \tau:0\to t_{\max},
\end{equation}
where ${\vec{\mathcal{W}}}_\tau$ is a Wiener process independent of $\vec{W}_t$ and $\tau$ runs from $0$ to $t_{\max}$.

Compared to the forward \gls{ou} \gls{sde}, the linear drift changes sign and an additional drift term appears, proportional to the \textit{score} $\vec{\mathcal{F}}_t$:
\begin{equation}\label{eq:bg_diffusion_score_drift}
    \vec{\mathcal{F}}_t(\vec{x})=\nabla_{\vec{x}}\log P_t(\vec{x}) .
\end{equation}
The score contains all the information about the target distribution $P^*$. Using Eq.~\eqref{eq:bg_diffusion_score_drift}, one can sample from $P^*$ by drawing an initial sample from $P_{t_{\max}}$ and then simulating the reverse \gls{sde} in Eq.~\eqref{eq:bg_diffusion_reverse_sde}. For sufficiently large $t_{\max}$, $P_{t_{\max}}$ is approximately Gaussian, so this initial sample can be generated easily. Notice that, equivalently, by applying the same identity to the remaining diffusion term, Eq.~\eqref{eq:bg_diffusion_backward_fpe} can be rewritten as
\begin{equation}\label{eq:bg_diffusion_backward_fpe_ode}
    \partial_\tau P_{t_{\max}-\tau}(\vec{x})
    =
    -\nabla_{\vec{x}}\cdot
    \left[
        \left(
            \frac{\gamma(t)}{2}\vec{x}
            +\frac{\gamma(t)}{2}\nabla_{\vec{x}}\log P_{t_{\max}-\tau}(\vec{x})
        \right)P_{t_{\max}-\tau}(\vec{x})
    \right].
\end{equation}
This equation contains no diffusion term: it is a continuity equation, which, as discussed above, describes a deterministic dynamics. The corresponding deterministic \gls{ode}, known as the probability-flow \gls{ode} \cite{songScoreBasedGenerativeModeling2020}, is
\begin{equation}\label{eq:bg_diffusion_reverse_ode}
    \dd \vec{x}_\tau
    =
    \left[
        \frac{\gamma(t)}{2}\vec{x}_\tau
        +\frac{\gamma(t)}{2}\vec{\mathcal{F}}_{t_{\max}-\tau}(\vec{x}_\tau)
    \right]\dd \tau,
    \qquad \tau:0\to t_{\max},
\end{equation}
which can be used as an alternative to the \gls{sde} in Eq.~\eqref{eq:bg_diffusion_reverse_sde} to sample from the target distribution \(P^*\). Indeed, since Eqs.~\eqref{eq:bg_diffusion_backward_fpe} and \eqref{eq:bg_diffusion_backward_fpe_ode} are the same equation written in two different forms, the two dynamics produce the same marginal distributions $P_{t_{\max}-\tau}$ at all times, although individual trajectories differ.

\subsubsection{Learning the score}

Both the \gls{sde} and the \gls{ode} require knowledge of the score \(\vec{\mathcal{F}}_t\), which is generally unavailable for two reasons. First, $P^*$ is usually unknown in computer-science applications (e.g., we do not know what the probability distribution of images of crows is), and only a finite set of samples from it is available. Second, even when \(P^*\) is known, the marginal \(P_t\) is not generally available in closed form. In practice, the score is therefore approximated by a \gls{nn}. We denote the learned score, parametrized by a set of time-dependent weights $\theta_t$,\footnote{In practice, the time dependence is usually supplied through a time embedding rather than through explicitly time-dependent parameters, so that the score depends on $(t, \theta)$ rather than on $(t, \theta_t)$.} by \(\vec{F}_{t,\theta_t}\), using a standard (non-calligraphic) $F$ to distinguish it from the exact score \(\vec{\mathcal{F}}_t\). The starting point is the population score-matching loss
\begin{equation}\label{eq:bg_diffusion_score_matching_population}
    \mathcal{L}_t(\vec{F}_{t,\theta_t})
    =
    \frac{1}{2}\int \dd \vec{x}\, P_t(\vec{x})
    \left\|
        \vec{F}_{t,\theta_t}(\vec{x})
        -\vec{\mathcal{F}}_t(\vec{x})
    \right\|^2 .
\end{equation}
Since $P^*$ is usually unknown, one approximates it using a set of $M$ samples \(\{\vec{x}_0^{\, (i)}\}_{i=1}^M\):
\begin{equation}\label{eq:bg_diffusion_empirical_target}
    P^*(\vec{x}_0)
    \simeq
    \hat{P}^*(\vec{x}_0)
    =
    \frac{1}{M}\sum_{i=1}^M \delta\left(\vec{x}_0-\vec{x}_0^{\, (i)}\right).
\end{equation}
The exact marginal score in Eq.~\eqref{eq:bg_diffusion_score_matching_population} is not directly available. However, once $P^*$ is replaced by $\hat{P}^*$ in the definition of $P_t$, Eq.~\eqref{eq:bg_diffusion_forward_marginal}, the loss in Eq.~\eqref{eq:bg_diffusion_score_matching_population} coincides, up to a parameter-independent constant, with the denoising score-matching loss
\begin{equation}\label{eq:bg_diffusion_dsm_loss}
    \widehat{\mathcal{L}}_t(\vec{F}_{t,\theta_t})
    =
    \frac{1}{2M}\sum_{i=1}^M
    \int \dd \vec{x}_t\,
    P_t(\vec{x}_t\mid\vec{x}_0^{\, (i)})
    \left\|
        \vec{F}_{t,\theta_t}(\vec{x}_t)
        +
        \frac{\vec{x}_t-\alpha(t)\vec{x}_0^{\, (i)}}{\Delta_t}
    \right\|^2 ,
\end{equation}
where we used
\begin{equation}\label{eq:bg_diffusion_conditional_score}
    \nabla_{\vec{x}_t}\log P_t(\vec{x}_t\mid\vec{x}_0)
    =
    -\frac{\vec{x}_t-\alpha(t)\vec{x}_0}{\Delta_t} .
\end{equation}
The two losses therefore have the same minimizer. The advantage of the latter is that the objective can be evaluated without simulating the full stochastic process. Indeed, one can simply consider samples
\begin{equation}\label{eq:bg_diffusion_reparametrization}
    \vec{x}_t^{\, (i)}
    =
    \alpha(t)\vec{x}_0^{\, (i)}
    +\sqrt{\Delta_t}\vec{z},
    \qquad
    \vec{z}\sim\mathcal{N}(0,\mathbb{I}) .
\end{equation}
These samples are distributed according to \(P_t(\vec{x}_t\mid\vec{x}_0^{\, (i)})\), and Eq.~\eqref{eq:bg_diffusion_dsm_loss} becomes
\begin{equation}\label{eq:bg_diffusion_reparametrized_loss}
    \widehat{\mathcal{L}}_t(\vec{F}_{t,\theta_t})
    =
    \frac{1}{2M}\sum_{i=1}^M
    \mathbb{E}_{\vec{z}\sim\mathcal{N}(0,\mathbb{I})}
    \left\|
        \vec{F}_{t,\theta_t}\left(\alpha(t)\vec{x}_0^{\, (i)}+\sqrt{\Delta_t}\vec{z}\right)
        +
        \frac{\vec{z}}{\sqrt{\Delta_t}}
    \right\|^2 .
\end{equation}
The above loss is then minimized with respect to the parameters \(\theta_t\) via gradient descent or one of its variants, using optimizers such as Adam \cite{KingmaBa2015Adam}.

Common choices of neural-network architectures include ResNets and U-Nets. Different choices of the noise schedule $\gamma(t)$ are also possible. For analytical calculations, it is particularly convenient to use the constant schedule $\gamma(t)=2$, which gives, from Eq.~\eqref{eq:bg_diffusion_forward_kernel},
\begin{equation}\label{eq:bg_diffusion_constant_schedule}
    \alpha(t)=e^{-t},
    \qquad
    \Delta_t=1-e^{-2t},
    \qquad
    \vec{x}_t=e^{-t}\vec{x}_0+\sqrt{\Delta_t}\vec{z}.
\end{equation}
This is the choice that we will adopt in this thesis, and in particular in \chapterref{cha:paper_diffusion}.

\section{Machine-learning-assisted Monte Carlo}\label{sec:background_ml_assistedmc}

\subsection{Monte Carlo with generative models}

Generative algorithms can be used to enhance the classical Monte Carlo schemes described in \sectionref{sec:background_classical_mc}. The idea is to use a generative model whose target distribution is $P^*$ (e.g., $P^* = P_\mathrm{GB}$ in statistical-mechanics applications). The model produces new configurations of the physical system, which are used as proposals in the Monte Carlo scheme and accepted or rejected according to the Metropolis--Hastings criterion. Since the generative model produces complete configurations independently, the proposals act as \textit{global moves} that update a large fraction of the system at once. As discussed in \chapterref{cha:classical_sampling}, global moves can significantly accelerate a simulation because they are expected to reduce autocorrelation more rapidly than local moves, which can suffer from slowing-down phenomena. Therefore, this machine-learning-based approach is particularly useful for systems such as spin glasses, for which it is not obvious how to construct global moves using conventional methods.

In practice, the generative model is used in the following way. Given a trained \gls{nn} that generates configurations according to a probability distribution $P_\theta$, one can use it to propose a new configuration $\vec{x}\,' \sim P_\theta$. This proposal is accepted or rejected according to a modified Metropolis--Hastings criterion. Given the old configuration $\vec{x}$, the acceptance probability is
\begin{equation}\label{eq:prob}
    \mathrm{Acc}\left[\vec{x}\to\vec{x}\,'\right]
    =
    \min\left[
        1,
        \frac{
            {P}^*(\vec{x}\,') P_\theta(\vec{x})
        }{
            {P}^*(\vec{x}) P_\theta(\vec{x}\,')
        }
    \right].
\end{equation}
The above acceptance criterion is a special case of Eq.~\eqref{eq:general_mcmc}. It enforces detailed balance and therefore, under suitable ergodicity assumptions, the resulting Markov chain converges to the target distribution \(P^*\). Notice that, again, evaluating Eq.~\eqref{eq:prob} requires knowledge of $P^*$ only up to its normalization.

In order to apply the above scheme, one must be able to compute the probability of a configuration $\vec{x}$ under the generative model, $P_\theta(\vec{x})$. Given Eq.~\eqref{eq:factored}, this is straightforward for autoregressive models. However, this is not trivial for diffusion models, in which computing the probability that a given configuration $\vec{x}$ is generated requires a summation over all possible backward paths and is therefore intractable. One way to implement Metropolis reweighting in this case is to perform Monte Carlo in trajectory space \cite{sanokowski2025scalable, chen2026markov}. Let $\vec{x}_{0:t_{\max}}$ be the current trajectory from time 0 to time $t_{\max}$. The diffusion model proposes a new trajectory $\vec{x}\,'_{0:t_{\max}}$, which is accepted with probability
\begin{equation}\label{eq:bg_diffusion_path_acceptance}
    \mathrm{Acc}\left[\vec{x}_{0:t_{\max}}\to\vec{x}\,'_{0:t_{\max}}\right]
    =
    \min\left[
        1,
        \frac{
            \mathcal{P}^*(\vec{x}\,'_{0:t_{\max}}) \mathcal{P}_\theta(\vec{x}_{0:t_{\max}})
        }{
            \mathcal{P}^*(\vec{x}_{0:t_{\max}}) \mathcal{P}_\theta(\vec{x}\,'_{0:t_{\max}})
        }
    \right],
\end{equation}
where $\mathcal{P}_\theta(\vec{x}_{0:t_{\max}})$ is the probability that the diffusion model proposes the trajectory $\vec{x}_{0:t_{\max}}$, while $\mathcal{P}^*(\vec{x}_{0:t_{\max}})$ is the probability of drawing $\vec{x}_0$ from $P^*$ and then obtaining $\vec{x}_{0:t_{\max}}$ through the forward noising process. Unlike the marginal probability $P_\theta(\vec{x}_0)$ of a specific configuration, the probabilities of the forward and reverse trajectories can be computed exactly. Target configurations are then extracted from the accepted trajectories $\vec{x}_{0:t_{\max}}$ by selecting $\vec{x}_{0}$. A disadvantage of this method is that evaluating the forward and reverse probabilities requires summing many terms, with computational cost $\mathcal{O}(N t_{\max}/\Delta t)$, where $N$ is the dimension of the system and $\Delta t$ is the discretization step of the reverse \gls{ode} or \gls{sde}. This large sum implies that even small errors in the score estimates can produce poorly behaved acceptance probabilities \cite{sanokowski2025scalable}. This issue remains open to this day.

The machine-learning-proposed global moves described above can also be alternated with local moves. As shown in \chapterref{cha:paper_cw} and \chapterref{cha:paper_optimization}, this is particularly important in practical applications.

\subsection{Dealing with coexistence and metastability}\label{sec:ml_metastability}

\begin{figure}[t]
    \centering
    \includegraphics[width=1\linewidth]{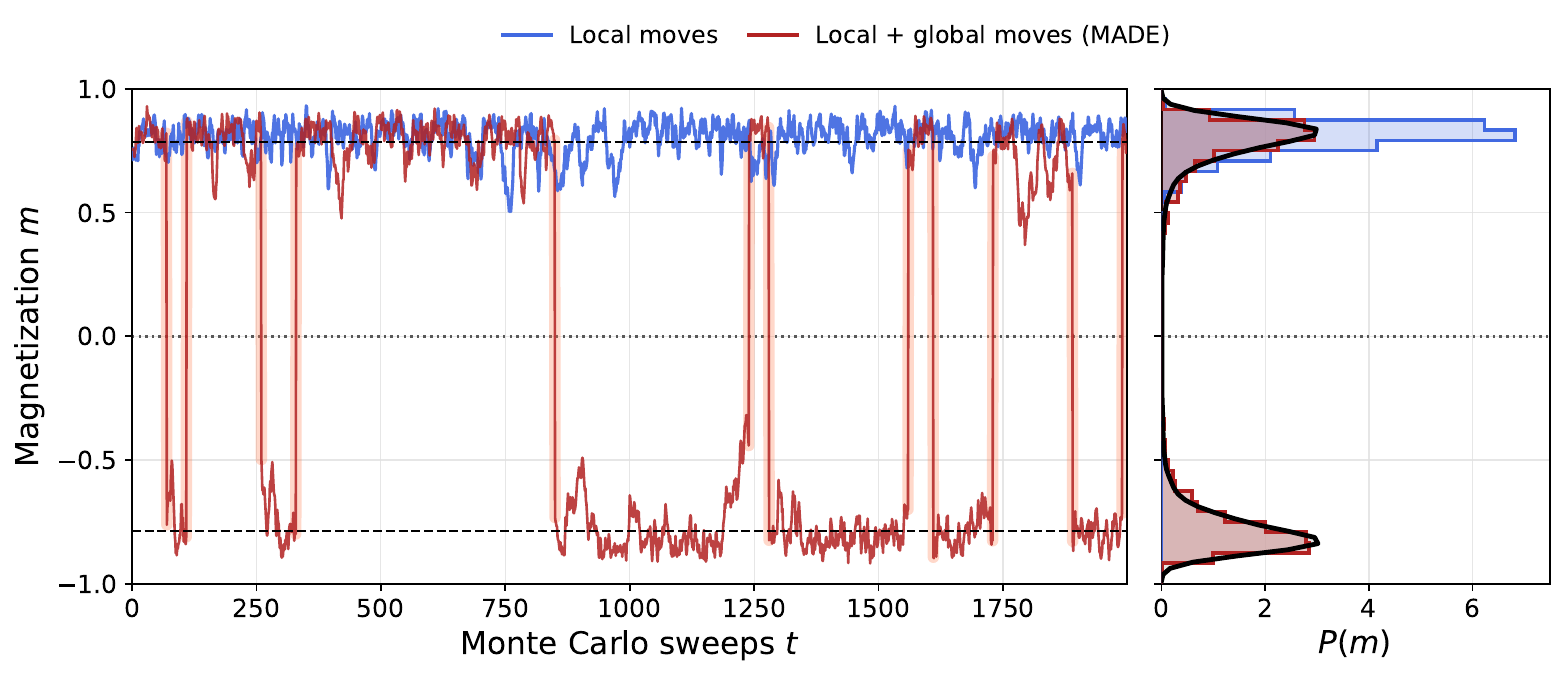}
    \caption[Local vs.\ MADE-assisted dynamics in the 2D Ising model]{%
Magnetization of a 2D Ising model on a $32 \times 32$ lattice at $T=2.2<T_c\simeq2.269$. Two chains, started from the same configuration, are evolved with local Metropolis moves only (blue) and with a global move additionally attempted every 10 local sweeps (red). Global moves are proposed by a \gls{made} trained on equilibrium configurations generated with local Metropolis. \textbf{Left:} $m(t)$. The shaded segments highlight global moves that cross the barrier between the two wells, and the dashed lines mark $\pm\langle|m|\rangle$ at equilibrium. \textbf{Right:} histograms of $m$ along the two trajectories, compared with the equilibrium $P(m)$ (black). The local chain stays trapped in one well, while the global moves let the red chain jump between them and sample both peaks of $P(m)$.}
    \label{fig:ising_local_vs_global}
\end{figure}

Because they can propose moves that update the whole system at once, generative models are particularly well suited to systems exhibiting coexistence and metastability, i.e., the exponential slowing down discussed in \sectionref{sec:mh_limitations}. A local dynamics must cross free-energy barriers through a sequence of small, unlikely steps, which requires a time growing as $e^{\beta\Delta F}$. By contrast, the acceptance probability of a global move, Eq.~\eqref{eq:prob}, depends only on the initial and final configurations, and not on the barrier separating them. Therefore, as long as the generative model assigns nonzero probability to the different states, it can propose moves that cross between them, thus greatly reducing correlation and equilibration times \cite{gabrie2022adaptive}. This is illustrated in \figureref{fig:ising_local_vs_global} in the case of a system exhibiting phase coexistence, the two-dimensional Ising model (i.e., the two-dimensional equivalent of the \gls{cw} model introduced in \sectionref{sec:curie_weiss}) below the critical temperature. As shown in \figureref{fig:ising_local_vs_global} (left panel), the addition of global moves allows jumping between the positive and negative states, so that the equilibrium distribution is correctly sampled (right panel), while local moves are stuck in the positive-magnetization state. A more quantitative example is reported in \sectionref{sec:comparison_vanilla} for the ferromagnetic phase of the \gls{cw} model. However, for this procedure to work, the model needs to have learned the (metastable) states. But how is the network trained in the first place?

\subsection{Training the generative model}\label{sec:ml_training_methods}

The \gls{ml}-assisted \gls{mc} requires a generative model already trained so that $P_\theta \simeq P^*$, in order for the acceptance probabilities not to be too small and for the Monte Carlo to be able to explore all the regions of interest of phase space. Training the model, however, is not straightforward. Indeed, standard data-driven training procedures for generative models rely on the availability of a training dataset. In the context of statistical physics simulations, however, such a set of configurations is not initially available, as obtaining it is the very goal of the sampling. In most cases, one is given only an unnormalized target weight (usually in the form of a Hamiltonian). In particular, the applications considered in this thesis assume only the knowledge of the unnormalized target distribution $P^* = P_\mathrm{GB} \propto e^{-\beta \HH}$, where $\HH$ is the Hamiltonian of the system.

This leads to a chicken-and-egg scenario: one would like to use the generative model to sample from the target distribution, but samples from the target distribution are needed in order to train the model. To see how this problem can be overcome, it is useful to first recall the two main strategies for training a generative model, which differ in the divergence between $P^*$ and $P_\theta$ that is minimized. We illustrate them for models in which the probability of a generated configuration can be evaluated directly, as for autoregressive models, although the procedures can be generalized to diffusion models.
\begin{itemize}
    \item The first approach is maximum-likelihood training, in which one minimizes the direct \gls{kl} divergence (also called \textit{relative entropy}) between the target distribution and the distribution \(P_\theta\) generated by the model:
    \begin{equation}\label{eq:bg_direct_kl}
        D_{\mathrm{KL}}\!\left(P^* \middle\| P_\theta\right)
        =
        \int \dd {\vec{x}} P^*(\vec{x})
        \log\frac{P^*(\vec{x})}{P_\theta(\vec{x})}.
    \end{equation}
    Up to terms independent of $\theta$, this quantity equals the cross-entropy between the two distributions, $-\mathbb{E}_{\vec{x}\sim P^*}\left[\log P_\theta(\vec{x})\right]$. Given a training set of $M$ configurations $\{\vec{x}^{\,(m)}\}_{m=1}^{M}$ sampled from $P^*$, the expectation can be estimated by an empirical average, yielding the loss
    \begin{equation}\label{eq:bg_ml_loss}
        \widehat{\mathcal{L}}(\theta)
        =
        -\frac{1}{M}\sum_{m=1}^{M}\log P_\theta\big(\vec{x}^{\,(m)}\big),
    \end{equation}
    i.e., the negative log-likelihood of the training set under the model. This is the standard way of training generative models in data-driven applications. In the present context, however, it is affected by the chicken-and-egg problem described above, because it requires samples from $P^*$.
    \item The second approach is variational training. The idea behind variational training is that it does not require data from $P^*$, because it tries to minimize the reverse \gls{kl} divergence:
    \begin{equation}\label{eq:bg_inverse_kl}
        \begin{split}
        D_{\mathrm{KL}}\!\left(P_\theta \middle\| P^*\right)
        &=
        \int \dd {\vec{x}} P_\theta(\vec{x})
        \log\frac{P_\theta(\vec{x})}{P^*(\vec{x})}
        \\
        &=
        \mathbb{E}_{\vec{x}\sim P_\theta}
        \left[
            \log P_\theta(\vec{x})
            + \beta \HH(\vec{x})
        \right] + \mathrm{const}.
        \end{split}
    \end{equation}
    The last term is independent of \(\theta\), so the loss can be estimated using samples generated by the model and the form of the Hamiltonian. Specifically, given $M$ configurations $\{\vec{x}^{\,(m)}\}_{m=1}^{M}$ drawn from the model itself, $\vec{x}^{\,(m)} \sim P_\theta$, the expectation in Eq.~\eqref{eq:bg_inverse_kl} can be estimated by an empirical average, yielding, up to the $\theta$-independent constant, the loss
    \begin{equation}\label{eq:bg_variational_loss}
        \widehat{\mathcal{L}}_\mathrm{var}(\theta)
        =
        \frac{1}{M}\sum_{m=1}^{M}
        \left[
            \log P_\theta\big(\vec{x}^{\,(m)}\big)
            + \beta \HH\big(\vec{x}^{\,(m)}\big)
        \right].
    \end{equation}
    At variance with Eq.~\eqref{eq:bg_ml_loss}, the configurations are generated by the model, and therefore have to be drawn anew each time $\theta$ is updated during training. In thermodynamic language, Eq.~\eqref{eq:bg_inverse_kl} corresponds, up to a factor of $\beta$, to the variational free energy of the model. It is well-known that the target \acrlong{gb} distribution minimizes the free energy. Therefore, in statistical mechanics terms the above procedure amounts to choosing an ansatz for the probability distribution through the \gls{nn} architecture and optimizing its parameters $\theta$ to minimize the variational free energy.\footnote{This approach is also of particular interest in quantum settings, where a \gls{nn} may parametrize, for example, the ground-state wavefunction of the system and be trained variationally to minimize its energy.}
\end{itemize}

\begin{figure}[t]
    \centering
    \includegraphics[width=1\linewidth]{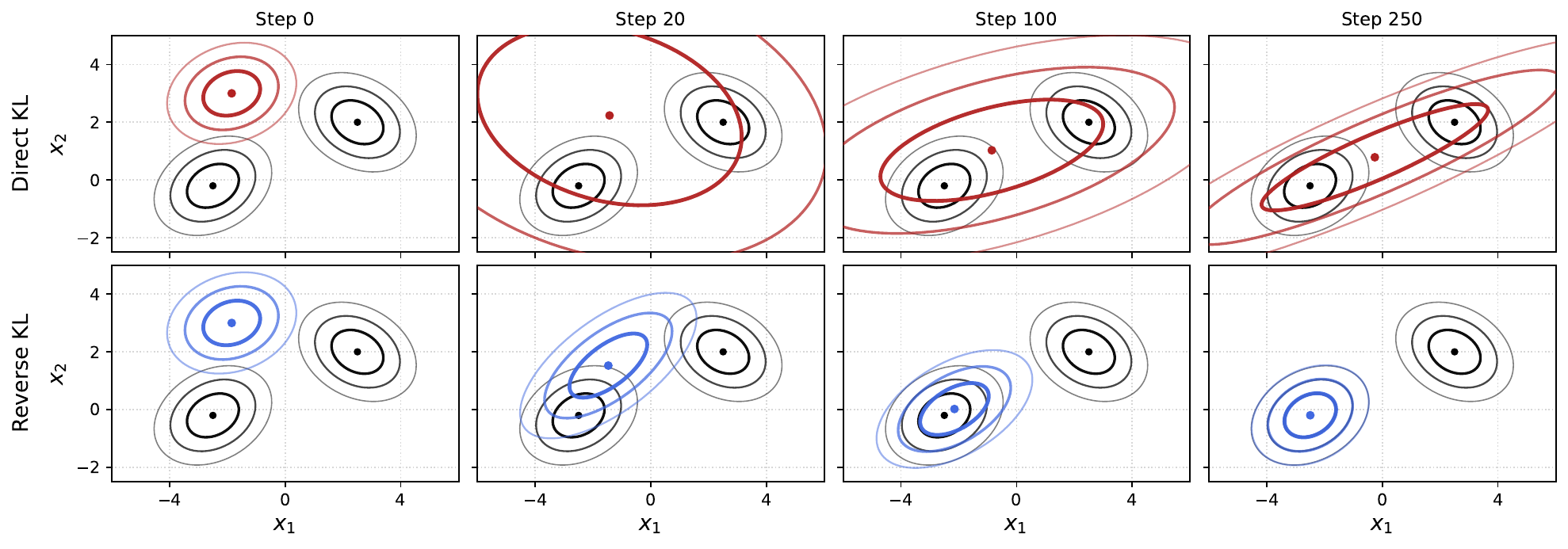}
    \caption{Simple example of training in an underparameterized Gaussian setting. The target distribution (black) is a mixture of two Gaussians. A single Gaussian (colored) is trained to fit the target distribution by minimizing either the direct (\textbf{top row}, red) or reverse (\textbf{bottom row}, blue) \gls{kl} divergence. Different \textbf{columns} correspond to different training steps. The Gaussian trained with the direct \gls{kl} tends to be mode-covering and therefore stretches to cover both peaks of the target distribution. By contrast, the Gaussian trained with the reverse \gls{kl} is mode-seeking and therefore collapses onto a single mode while ignoring the other. The point at the center of each
    Gaussian is its mean, while the three contour lines enclose probabilities of 0.68, 0.95, and 0.997, respectively.}
    \label{fig:kl_direct_vs_inverse}
\end{figure}

From these definitions, the direct \gls{kl} is large when the \gls{nn} assigns low probability to regions to which $P^*$ assigns substantial probability. Models trained with the direct \gls{kl} therefore tend to be \textit{mode-covering}: they try to cover all modes of the distribution, possibly at the expense of assigning nonzero probability to regions where $P^* \simeq 0$. By contrast, the reverse \gls{kl} is large when $P_\theta$ is large where $P^*$ is small. Models trained with the reverse \gls{kl} thus avoid assigning probability to regions where $P^*$ is small, even at the expense of concentrating on only some modes of the distribution: they tend to be \textit{mode-seeking}. These behaviors are illustrated in \figureref{fig:kl_direct_vs_inverse} for a simplified two-dimensional setting, $\vec{x} \in \mathbb{R}^2$, in which a single Gaussian is trained by minimizing either the direct or reverse \gls{kl} divergence relative to a mixture of two Gaussians.\footnote{A similar setting has been studied extensively in Refs.~\cite{soletskyi2025theoretical,foglianiAnnealingVariationalInference2026}.} With the direct \gls{kl} (top row of \figureref{fig:kl_direct_vs_inverse}), the single Gaussian stretches to cover both modes. It assigns nonzero probability to both modes of the target mixture but also assigns substantial probability to the region between them. With the reverse \gls{kl} (bottom row), the Gaussian avoids the region between the two modes but focuses on one mode and ignores the other, thereby collapsing onto a single mode.

Both approaches therefore have advantages and disadvantages. On the one hand, direct-\gls{kl} training tends to cover all modes but can assign spurious nonzero probability to zero-probability regions, and it requires samples from $P^*$. On the other hand, reverse-\gls{kl} training does not require any data and can represent one or more modes accurately, but may neglect others, a phenomenon known as \textit{mode collapse}. The latter problem is particularly significant for sampling: if the \gls{nn} does not cover some of the modes, it never proposes global moves into them, potentially impairing the simulation. By contrast, the spurious probability that a mode-covering model assigns to regions where $P^*\simeq 0$ only lowers the acceptance rate, since proposals falling in these regions are rejected by Eq.~\eqref{eq:prob}. For these reasons, this thesis focuses on maximum-likelihood training. 

Still, one problem persists. How do we train the model when no pre-existing target configurations are available? The solution we adopt is that the training data are generated by the \gls{ga} procedure, which we now describe.

\subsubsection{Global annealing}\label{sec:global_annealing}

The \gls{ga} algorithm, also termed \textit{sequential tempering} when it was first introduced \cite{mcnaughton2020boosting}, is a way to perform maximum-likelihood training without any pre-existing samples from the target distribution. It exploits the fact that, while sampling the \acrlong{gb} distribution is hard at low temperatures, it is easy at high temperatures, where local \gls{mc} equilibrates quickly. The idea is therefore to start at a high temperature, where training data can be produced with standard methods, and to lower the temperature progressively, using at each step the \gls{nn} trained at the previous temperature to equilibrate the training data for the next one.

More precisely, the procedure starts from a population of $M$ configurations at equilibrium at a small inverse temperature $\beta_\text{start}$, prepared using standard Metropolis \gls{mc}. The inverse temperature is then increased in steps $\beta \to \beta' = \beta + \Delta\beta(\beta)$ until the inverse temperature of interest $\beta_\text{end}$ is reached, where $\Delta\beta(\beta)$ is a chosen schedule. Each step consists of the following operations:
\begin{enumerate}
    \item \textbf{Training at $\beta$.} The \gls{nn} is trained by minimizing the loss~\eqref{eq:bg_ml_loss} on the $M$ configurations of the population, which are (approximate) samples from $P_\mathrm{GB}$ at inverse temperature $\beta$. We denote by $\theta_\beta$ the resulting parameters, so that $P_{\theta_\beta}$ approximates $P_\mathrm{GB}$ at $\beta$.
    \item \textbf{Global moves at $\beta'$.} The temperature is lowered to $\beta'$. No samples are available at this temperature, and the \gls{nn} has not been trained on it. Nonetheless, $P_{\theta_\beta}$ can be used as the proposal distribution of the \gls{ml}-assisted \gls{mc} described above, with target $P^* = P_\mathrm{GB}$ at inverse temperature $\beta'$. Each configuration of the population is used as the starting point $\vec{x}$ of a Markov chain at $\beta'$. At each global step, the \gls{nn} generates a new configuration $\vec{x}\,' \sim P_{\theta_\beta}$,\footnote{In the standard version of \gls{ga} considered here, the \gls{nn} is used as is to generate proposals at $\beta'$; more advanced schemes are also possible, such as suitably rescaling its parameters to account for the temperature change.} independently of $\vec{x}$, which is accepted with probability~\eqref{eq:prob}. In the present case, this reads
    \begin{equation}\label{eq:bg_ga_acceptance}
        \mathrm{Acc}\left[\vec{x}\to\vec{x}\,'\right]
        =
        \min\left[
            1,
            e^{-\beta'\left[\HH(\vec{x}\,')-\HH(\vec{x})\right]}\,
            \frac{P_{\theta_\beta}(\vec{x})}{P_{\theta_\beta}(\vec{x}\,')}
        \right].
    \end{equation}
    If the move is accepted, the chain moves to $\vec{x}\,'$; otherwise, it stays in $\vec{x}$. In \algorithmref{alg:GA}, each global move is followed by $\Theta_l$ local \glspl{mcs} at $\beta'$.
    \item \textbf{Update of the population.} After $\Theta_g$ global moves, the final states of the $M$ chains are taken as equilibrium configurations at $\beta'$. They provide the training set for the next step, in which $\beta'$ plays the role of $\beta$.
\end{enumerate}

\begin{figure}[t]
    \centering
    \includegraphics[width=1.0\linewidth]{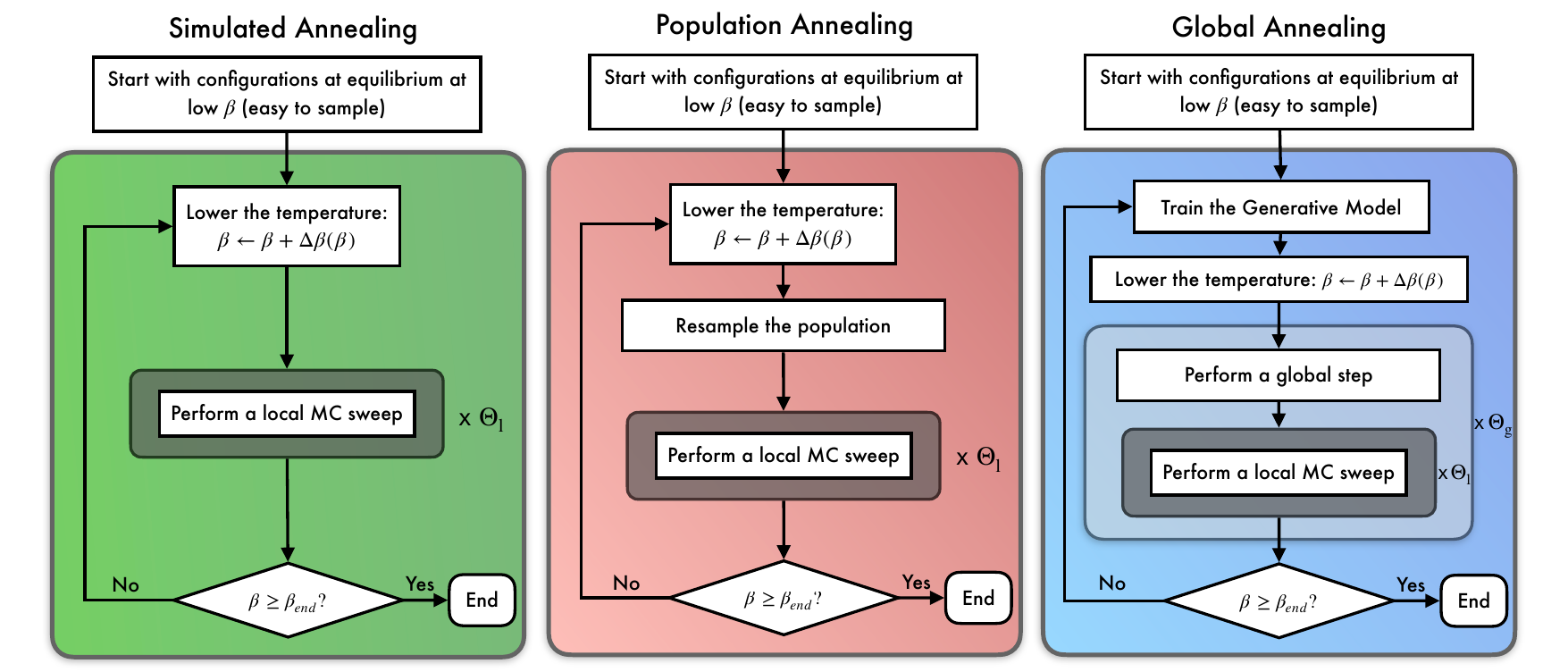}
    \caption{Schematic description of the three annealing algorithms considered in this thesis: the well-known \acrfull{sa} and \acrfull{pa}, described in \sectionref{sec:annealing_methods}, and the machine-learning-assisted \acrfull{ga}. Here, $\Theta_l$ and $\Theta_g$ denote the numbers of local Monte Carlo sweeps and global moves, respectively. At each annealing step, the inverse temperature is updated according to $\beta \gets \beta + \Delta\beta(\beta)$, where $\Delta\beta(\beta)$ is a generally nonconstant inverse-temperature schedule.}
    \label{fig:algorithms_cropped}
\end{figure}

Two features of Eq.~\eqref{eq:bg_ga_acceptance} are worth emphasizing. First, it involves two different temperatures: the Boltzmann weight is evaluated at the new inverse temperature $\beta'$, while the generation probability $P_{\theta_\beta}$ is that of the model trained at $\beta$. Since Eq.~\eqref{eq:bg_ga_acceptance} is a special case of the \gls{mh} acceptance probability~\eqref{eq:general_mcmc}, detailed balance with respect to $P^*$ holds whatever the proposal distribution, provided that $P_{\theta_\beta}$ is nonzero wherever $P^*$ is. The mismatch between $P_{\theta_\beta}$ and $P^*$ therefore does not bias the stationary distribution of the chain, but only lowers the acceptance rate. Second, this acceptance rate remains sizable as long as consecutive temperatures are close. Indeed, if the model is accurate, $P_{\theta_\beta}(\vec{x}) \simeq e^{-\beta\HH(\vec{x})}/\mathcal{Z}(\beta)$, the ratio in Eq.~\eqref{eq:bg_ga_acceptance} becomes
\begin{equation}\label{eq:bg_ga_acceptance_ideal}
    e^{-(\beta'-\beta)\left[\HH(\vec{x}\,')-\HH(\vec{x})\right]},
\end{equation}
which is of order one when $\beta'-\beta$ is small compared to the inverse of the typical energy differences between equilibrium configurations. This is the same factor that appears in the reweighting step of \gls{pa} (\sectionref{sec:classical_pa}), and the condition on the schedule is analogous to that on the temperature ladder of \gls{pt} (\sectionref{sec:classical_pt}): the energy distributions at consecutive temperatures must overlap sufficiently. Moreover, since the population is at equilibrium at the nearby inverse temperature $\beta$, it is already close to equilibrium at $\beta'$, so that a limited number of moves suffices to equilibrate it. In practice, the training at $\beta'$ can be initialized from the parameters $\theta_\beta$, so that only a short retraining is needed at each step (in \chapterref{cha:paper_optimization}, for instance, a single training epoch is performed at each inverse temperature).

Finally, as anticipated, \gls{ga} allows the global moves proposed by the \gls{nn} to be straightforwardly alternated with local Monte Carlo moves, a particularly effective strategy, as shown in \chapterref{cha:paper_cw} and \chapterref{cha:paper_optimization}. The complete procedure is summarized in \algorithmref{alg:GA}.

\begin{algorithmbox}{alg:GA}{Global annealing}
    \begin{algorithmic}[1]
        \State \textbf{Input:} Initial inverse temperature $\beta_{\text{start}}$, final inverse temperature $\beta_{\text{end}}$, inverse-temperature schedule $\Delta\beta(\beta)$, number of configurations~$M$, number of global steps per temperature $\Theta_g$, and number of local \glspl{mcs} per global step $\Theta_l$.
        \State \textbf{Initialize:} Set $\beta \gets \beta_{\text{start}}$ and prepare a set of $M$ equilibrium configurations at $\beta_\text{start}$ (e.g., using standard Metropolis \gls{mc})
        \While{$\beta < \beta_\text{end}$}
            \State Train the \gls{nn} on the $M$ configurations by minimizing Eq.~\eqref{eq:bg_ml_loss}, obtaining the parameters $\theta_\beta$
            \State Lower the temperature: $\beta' \gets \min\!\left[\beta + \Delta\beta(\beta),\,\beta_\text{end}\right]$
            \For{$m=1$ \textbf{to} $M$}
                \State Set the current state $\vec{x}$ to the $m$-th configuration
                \For{$g=1$ \textbf{to} $\Theta_g$}
                    \State Propose a new configuration $\vec{x}\,' \sim P_{\theta_\beta}$ using the \gls{nn} trained at $\beta$
                    \State Accept or reject $\vec{x}\,'$ with probability~\eqref{eq:bg_ga_acceptance}
                    \For{$\ell=1$ \textbf{to} $\Theta_l$}
                        \State Perform one local \gls{mcs} on $\vec{x}$ at inverse temperature $\beta'$
                    \EndFor
                \EndFor
                \State Replace the $m$-th configuration with the final state $\vec{x}$
            \EndFor
            \State Set $\beta \gets \beta'$
        \EndWhile
    \end{algorithmic}
    \end{algorithmbox}

The \gls{ga} algorithm, together with the other two annealing algorithms that we will consider in this thesis, \gls{sa} and \gls{pa}, which we described in \sectionref{sec:annealing_methods}, is summarized in \figureref{fig:algorithms_cropped}. At their core, the three algorithms differ in how the elements of the population interact with each other, and hence in how they approach equilibrium. In \gls{sa}, they do not interact: the configurations evolve independently through local moves and usually do not equilibrate. In \gls{pa}, they interact through the resampling step: configurations that have found low-energy states are copied more often, so that the number of configurations in these states increases and the information on the configuration space propagates to the whole population. Finally, in \gls{ga}, the population is used to train the \gls{nn}, so that information is propagated through the training: the \gls{nn} learns from the whole population and then proposes moves for every configuration. Since these moves can take configurations from one state to another, \gls{ga} can assign the correct weight to each state, provided that the \gls{nn} has learned all of them.

\part{Results}\label{part:results}

\chapterwithsummary{Generative diffusion and critical slowing down: the Gaussian model case}{We analyze diffusion models for the $n \to \infty$, Gaussian limit of the $O(n)$ model, showing how \gls{csd} appears in one-layer score training and how two-layer and Fourier-space architectures can mitigate it. Chapter based on \cite{del2026critical}.}\label{cha:paper_diffusion}

\counterwithout*{figure}{section}
\renewcommand{\thefigure}{\thechapter.\arabic{figure}}

\section{Introduction}

\begin{rightsummary}[title=Technical summary]
    We analyze diffusion models for the Gaussian $O(n\to\infty)$ field theory, where the exact score and its training dynamics can be computed explicitly. A one-layer score network inherits the \acrlong{csd} of local dynamics in the form of a \acrlong{csdt}, while a two-layer parametrization reduces the training-time scaling from $L^2$ to $\log L$. Implementing the convolution in Fourier space keeps score evaluation to $\mathcal{O}(N\log N)$.
\end{rightsummary}

As described in \chapterref{cha:classical_sampling}, the advent of electronic computers in the mid-20th century revolutionized numerical sampling. \Gls{mcmc} methods, in particular, have since become a cornerstone of modern scientific inquiry, and recent years have opened a promising new route for overcoming sampling difficulties through the use of machine learning methods such as those described in \chapterref{cha:ml_sampling}.

Although many practical refinements have been proposed \cite{matthewsContinualRepeatedAnnealed2022a,tanScalableEquilibriumSampling2025, schonle2025efficient}, physical understanding of these approaches remains underdeveloped.
Efforts have thus far mainly focused on capturing the behavior of perfectly trained models by studying the generation dynamics of simple statistical-physics systems \cite{BiroliMezard2023} and the limitations of their generative capabilities for systems with a random first-order transition or inference models with a hard phase \cite{ghio2024sampling}. Work on the training process has mainly been carried out for specific classes of simple statistical-physics models: autoregressive models \cite{del2025performance}, energy-based models in the Gaussian case \cite{aarts2024scalar, catania2025theoretical}, and Gaussian mixture models \cite{soletskyi2025theoretical,foglianiAnnealingVariationalInference2026}.
However, key sampling challenges---such as the treatment of structural heterogeneity and extended spatial correlations---remain unresolved. In particular, \acrlong{csd} remains largely beyond the reach of even the most powerful methods. In cases where progress has been made, such as through special encodings of spatial hierarchies at criticality~\cite{marchand2023}, generalizations are not readily available.

\begin{figure}[th]
    \centering
    \includegraphics[width=0.95\linewidth]{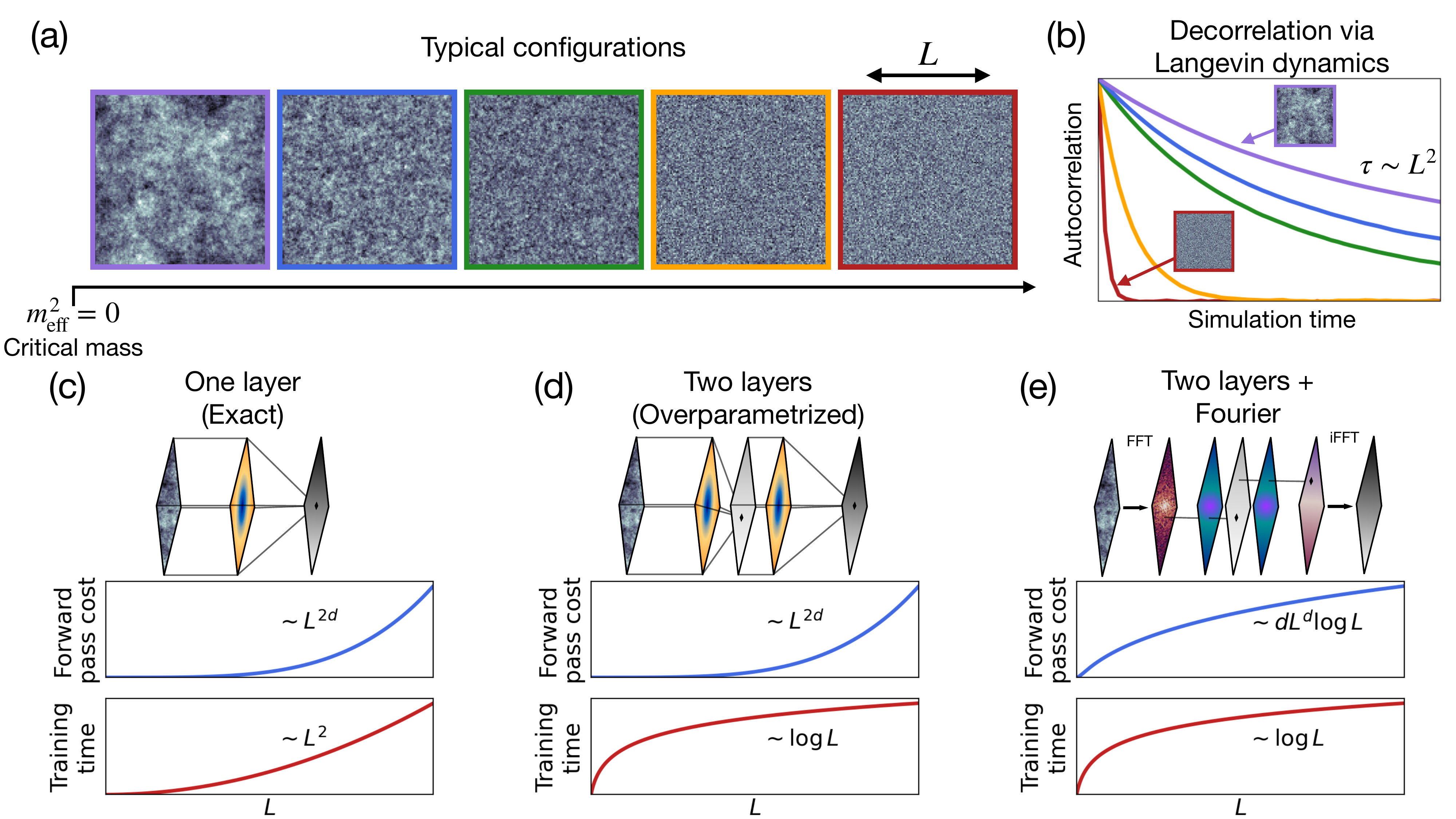}
    \caption{\textbf{Top row: Schematic of the physical setup and \gls{csd}.}
    (a) Equilibrium $d=2$ configurations of one of the field components for systems with an action as in Eq.~\eqref{eq:lambda_action}, shown for different effective masses (frame colors). As $m_{\mathrm{eff}}$ decreases, the correlation length increases, thus giving rise to spatially extended field fluctuations. (b) Time decay of the field autocorrelation function, Eq.~\eqref{eq:autocorrelation}, for the same systems as in (a). As $m_{\mathrm{eff}}$ decreases, the autocorrelation decays increasingly slowly and hence its \textbf{autocorrelation time} $\tau$ increases. At criticality, $\tau\sim L^2$, where $L$ is the linear size of the system. \textbf{Bottom row: Schematic of the main results.} (c) A one-layer network architecture that matches the structure of the exact score exhibits the same $L^2$ slowing down at criticality as simple \gls{mcmc} sampling and Langevin dynamics. (d) By contrast, introducing overparameterization via a second linear layer reduces the time scaling to $\log L$. (e) Fourier-space convolution reduces the number of operations required for the forward pass of the score to $dL^d\log L$. This operation entails applying a fast Fourier transform to the configuration, multiplying by the kernel, and then applying an inverse fast Fourier transform.}
    \label{fig:summary}
\end{figure}

In this Chapter, we obtain physical insight into the ability of diffusion models (\sectionref{sec:diffusion}) to overcome \gls{csd} by studying an archetype from statistical field theory: the $n$-vector model in the large-$n$ limit, $O(n\rightarrow\infty)$ introduced in \sectionref{sec:field_models}. The simplicity of this model brings fairly involved dynamical schemes within analytical reach, thus providing a controlled description of the training dynamics.
Interestingly, this model has a \emph{score function}---the central quantity of diffusion models, as described in \chapterref{cha:ml_sampling}---that is linear, and can therefore be fully represented by a simple, one-layer linear neural network of the same size as the system, $L^d$ in $d$ dimensions.
The main results are summarized in the box below (see also \figureref{fig:summary}).
\begin{mainresultsbox}
\begin{itemize}[leftmargin=*, topsep=0pt]
    \item For a single-linear-layer architecture that perfectly captures the exact score, the training (or learning) dynamics exhibit a new form of \gls{csd}, namely \gls{csdt}.
    For \gls{gd} optimization, the timescale associated with \gls{csdt} scales similarly to the per-spin relaxation time of simple \gls{mcmc} schemes (and standard Langevin dynamics), namely as $L^2$.
    \item An overparameterized architecture---specifically, replacing the single linear layer with two such layers---dramatically reduces the scaling of the training time for gradient descent optimization from $L^2$ to $\log L$. This effect is linked to an effective preconditioning of the training dynamics introduced by the presence of the second layer.
    \item Although the critical regime calls for a score kernel that is inherently nonlocal, an implementation of the above architecture in Fourier space limits the overall computational cost of the forward pass to $N \log N \propto dL^d \log L$ ($N = (L/a)^d$, where $a$ is the lattice spacing used to discretize the system), instead of $N^2 \propto L^{2d}$ for a na\"ive real-space implementation.
\end{itemize}
\end{mainresultsbox}
As a result, in this model, the \gls{csd} affecting Langevin dynamics, which has a total computational cost scaling as $NL^2\propto L^{d+2}$, can be overcome in all dimensions, a clear advance for statistical physics.

This Chapter also sheds light on less well-understood aspects of machine learning. Although linear networks have been extensively studied in both shallow and deep regimes---including convergence~\cite{arora2018convergence, eftekhari2020training}, training dynamics~\cite{saxe2014exact, arora2018optimization, saxe2019mathematical, tarmoun2021implicit, labarriere2024optimization, wang2026analytical}, and implicit bias~\cite{gunasekar2018implicit, gidel2019implicit, varre2023spectral}, even in Gaussian settings~\cite{pierret2025diffusion, merger2025generalization}---the \gls{csd} of their training (and the corresponding generation process) has remained largely unexplored. Leveraging datasets from statistical physics here provides a controlled setting in which to investigate this phenomenon. %

The rest of the Chapter is organized as follows. \sectionref{sec:background} introduces the problem setting. \sectionref{sec:theory} presents the results for the one-layer network architecture. In particular, \sectionref{sec:exact_score} derives the exact score of the model, \sectionref{sec:training} describes the training dynamics under \gls{gd},
and \sectionref{sec:generation} considers the generation dynamics.
\sectionref{sec:twolayers} describes the training dynamics under gradient descent in the two-layer case, and \sectionref{sec:fourier} motivates and assesses the implementation of the score in Fourier space. \sectionref{sec:conclusions} concludes by recapitulating the findings and offering perspectives on future developments.

\section{Overview}\label{sec:background}
In this Chapter, we consider the application of diffusion models (\sectionref{sec:diffusion}) to the $O(n)$ model described in \sectionref{sec:field_models}, in particular in the Gaussian limit $n\to\infty$. Note that because both the physical $O(n)$ model and its diffusion probabilistic counterpart are customarily referred to as \emph{models}, some terminological ambiguity may appear unavoidable at times. We have nevertheless been careful throughout the text to distinguish between the two contexts whenever necessary.

The Gaussian model studied in this Chapter, although simple, still exhibits nontrivial behavior. In particular, it manifests the \gls{csd} phenomenon described in \chapterref{cha:classical_sampling}. As $m_\mathrm{eff}\to 0$, the correlation time increases (see \figureref{fig:summary}); for $m_\mathrm{eff}=0$, it grows with system size and hence diverges in the thermodynamic limit ($V\to\infty$). In particular, for a hypercubic system of side $L$, the characteristic decay time of the correlation function,
\begin{equation}\label{eq:autocorrelation}
    \mathfrak{C}(\mathcal{T})=\frac{1}{V}\int_V \dd^d \vec{x}\;\Big\langle \varphi(\vec{x},\mathcal{T})\,\varphi(\vec{x},0)\Big\rangle,
\end{equation}
diverges as $L^z$, where the \textit{dynamical critical exponent} is $z=2$ for standard local dynamics (such as Langevin dynamics).\footnote{This setup corresponds to \textit{Model A} of Ref.~\cite{hohenberg1977theory}, for which $z=2+\mathcal{O}(\eta_{\mathrm{an}})$, with the \textit{anomalous dimension} $\eta_{\mathrm{an}}=\mathcal{O}(1/n)$. Thus, $z=2$ in the limit $n\to\infty$.}
The \gls{csd} therefore hampers simulation methods based on variants of physical dynamics.
In this Chapter, we investigate whether diffusion models can overcome this limitation and provide an alternative framework for sampling physical systems.

We recall that diffusion models seek to generate data according to a target distribution $P^*(\vec{\varphi})$~\cite{SohlDickstein2015, songScoreBasedGenerativeModeling2020, hoDenoisingDiffusionProbabilistic2020, BiroliMezard2023} by running the reverse-process \gls{ode} from $t_{\max}$ to $t=0$:\footnote{A \gls{sde} approach is also possible. The backward diffusion (denoising) equation is then
\begin{equation}\label{eq:ODEdenoising}
    -\partial_t \vec{\varphi}(\vec{x}, t) = \vec{\varphi}(\vec{x}, t) + 2\vec{\mathcal{F}}_t(\vec{\varphi}(\vec{x}, t)) + \vec{\zeta}(\vec{x}, t),
\end{equation}
where $\vec{\zeta}$ is Gaussian white noise. The analytical treatment of this case is given in \appendixref{app:SDE_treatment}.}
\begin{equation}\label{eq:ode}
    -\partial_t \vec{\varphi}(\vec{x}, t) = \vec{\varphi}(\vec{x}, t) + \vec{\mathcal{F}}_t(\vec{\varphi}(\vec{x}, t)),
\end{equation}
where $\vec{\mathcal{F}}_t(\vec{\varphi})$ is the \textit{score} function,
\begin{equation}\label{eq:score}
\vec{\mathcal{F}}_t(\vec{\varphi}) = \frac{\delta \log P_t(\vec{\varphi})}{\delta \vec{\varphi}(\vec{x})}.
\end{equation}
For the reader's convenience, the equations from \sectionref{sec:diffusion} have been rewritten here using fields $\vec{\varphi}$ as the data and $\vec{x}$ as the spatial position.
If this backward (denoising) process is solved exactly, then one is guaranteed to obtain data sampled from the target probability distribution back at time $t=0$~\cite{Anderson1982}. However, the procedure is affected by multiple sources of error that arise at different stages.
\begin{itemize}
    \item \textbf{Training dynamics.} The error resulting from training the score $\vec{F}_t(\vec{\varphi})$ for a finite time is discussed in \sectionref{sec:theory}. For a one-layer architecture, this contribution dominates because it is affected by \gls{csdt}. This effect also propagates to the generated fields. This error is the main focus of this work.
    \item \textbf{Sample complexity.} The error resulting from the finite size of the training dataset is analyzed in \appendixref{app:discretizations}. Maintaining a fixed relative accuracy in the score (and hence in the generated fields) does not require increasing the dataset size with system size. This contribution is always subdominant.
    \item \textbf{Discretization error.} The error resulting from discretizing Eq.~\eqref{eq:ode} is also analyzed in \appendixref{app:discretizations}. The scaling of this error depends on the choice of numerical integration scheme. A simple Euler scheme suffices to keep the relative error in the generated fields constant. The absolute error then scales proportionally to the linear size of the system and is therefore controlled by increasing the number of integration steps with $L$. Although this scaling is subdominant for a one-layer architecture, it is not subdominant for multilayer architectures. Higher-order integrators can nevertheless markedly reduce it.
\end{itemize}

The error resulting from these approximations can be measured in various ways. Metrics commonly used in computer science and applied mathematics include the Wasserstein distance, the \gls{kl} divergence, and the total variation distance, each computed between the distribution of the generated fields and the target distribution.
Because these metrics act on the full probability distribution, they are broadly applicable. However, they can be difficult---or even impossible---to evaluate in practice, and their connection to physical observables is often not straightforward. In physics, by contrast, error estimates are typically tied to specific observables of interest, such as the action, the energy, the magnetization, or the power spectrum.
An advantage of the Gaussian $O(n\rightarrow\infty)$ model is that it offers an immediate link between a physically meaningful quantity---the covariance matrix of  the generated fields---and the \gls{kl} divergence. When evaluating the error in the distribution of generated fields, we therefore mainly focus on this covariance.
The error in the distribution of generated fields is also related to the error in the score, which is usually more analytically tractable. We will therefore sometimes consider both the total error in the score and the errors in individual Fourier modes. Nevertheless, standard error measures may not properly weight the physically relevant features, so particular attention is paid to this effect. Indeed, while controlling the latter allows one to describe the generation dynamics under an approximate score (\sectionref{sec:generation}), bounding the former does not suffice to guarantee the reproduction of all meaningful physical characteristics of the model (\appendixref{app:local_score}).

\section{One-layer neural network}\label{sec:theory}
The simplicity of the action for the $O(n\rightarrow\infty)$ model, Eq.~\eqref{eq:lambda_action}, allows both the score and the generation process to be extracted, thereby providing important insights into the behavior of the associated diffusion model. In this Section, we first show that the score is linear. As a result, it can be represented exactly by a linear one-layer network. In this setting, we can then study the training dynamics, the different sources of generation error, and how they depend on the distance from the critical point.

In particular, we show that upon training the (approximate) score using gradient descent, the training exhibits a slowing down akin to that of the local dynamics in the limit $m_\mathrm{eff} \to 0$. We additionally show that the error induced by this slowing down propagates to the distribution of generated fields.

\subsection{Computation of the exact score}\label{sec:exact_score}

As can be gleaned from Eq.~\eqref{eq:lambda_action}, the various field components, $\varphi_a$, of the $O(n\to \infty)$ model are effectively decoupled, so considering a single one suffices. Dropping the subscript $a$ to lighten the notation, the resulting probability distribution at time $t$ of the forward diffusion process is (see \appendixref{app:score_computation})
\begin{equation}\label{eq:forward_process_prob}
P_t (\tilde{\varphi}) \propto
\exp\left\{ -\frac{(2\pi)^d}{2}\times\right.
\left. \int \dd^d \vec{k}\,
\left[
\frac{k^2 + m_{\text{eff}}^2}
{\Delta_t\left(k^2 + m_{\text{eff}}^2\right) + e^{-2t}}
\right]\,
\tilde{\varphi}(\vec{k})\,\tilde{\varphi}(-\vec{k})
\right\},
\end{equation}
where $\tilde{\varphi}$ is the Fourier transform of the field $\varphi$ and
$\Delta_t = 1-e^{-2t}$.
The \emph{exact} score in Eq.~\eqref{eq:score} is then
\begin{equation}\label{eq:exact_score}
\mathcal{F}{ _t}(\varphi) =  -\int \dd^d \vec{y} \; \mathcal{S}{ _t}(x,y) \varphi(\vec{y}),
\end{equation}
thus implicitly defining the \emph{exact} \textit{score kernel}
    \begin{gather}\label{eq:sigma}
    \mathcal{S}_t(\vec{x},\vec{y})
    =
    \int \frac{\dd^d \vec{k}}{(2\pi)^d}\,
    \frac{k^2 + m_{\mathrm{eff}}^2}{\Delta_t (k^2 + m_{\mathrm{eff}}^2) + e^{-2t}}\,
    e^{i \vec{k}\cdot(\vec{y}-\vec{x})} \\
    =
    \frac{1}{\Delta_t}\,\delta^{(d)}(\vec{y}-\vec{x})
    -
    \frac{e^{-2t}}{(2\pi)^{d/2}\Delta_t^2}\,
    \left(
    \frac{M_t}{|\vec{y}-\vec{x}|}
    \right)^{\frac{d}{2}-1}
    K_{\frac{d}{2}-1}\!\left(M_t |\vec{y}-\vec{x}|\right),
    \end{gather}
where $M_t^2=m_{\mathrm{eff}}^2+\frac{e^{-2t}}{\Delta_t}$ and $K_\nu$ is the modified Bessel function of the second kind of order $\nu$. $\mathcal{S}_t(\vec{x},\vec{y})$ has a strictly local part (given by the delta function) and a tail part. At short separations, $|\vec{x}-\vec{y}|\ll M_t^{-1}$, the tail part exhibits the standard Yukawa behavior, reducing to a power-law singularity $\mathcal{S}_t(\vec{x},\vec{y})\sim |\vec{x}-\vec{y}|^{-(d-2)}$ for $d>2$ (and to a logarithmic one in $d=2$). By contrast, at large separations, $|\vec{x}-\vec{y}|\gg M_t^{-1}$, the tail part is exponentially suppressed as $\mathcal{S}_t(\vec{x},\vec{y})\sim e^{-M_t |\vec{x}-\vec{y}|}/|\vec{x}-\vec{y}|^{(d-1)/2}$. Note that because $M_t$ diverges for $t \to 0$ and decreases exponentially (to $m_\mathrm{eff}$) as $t$ increases, score truncation is more significant at intermediate forward diffusion times and less so as $t$ increases, especially for $m_\mathrm{eff}^2 = 0$.

As expected for a Gaussian physical model, the score is linear in the fields $\varphi_t$. Moreover, as expected for a translationally invariant model, the score kernel depends only on the spatial separation, $\vec{x}-\vec{y}$. The score is therefore equivalent to a single-channel linear convolutional layer whose kernel size equals the system's linear dimension and whose circular padding keeps the output size equal to the system size.\footnote{Recall that in convolutional networks each output channel is a feature map obtained by its own set of weights; a single channel corresponds to the output having only one scalar-valued field. Padding extends the input beyond its boundaries before convolution; circular padding amounts to wrapping the field periodically.} In addition, the Fourier-space score kernel is diagonal because it depends on a single momentum,
\begin{equation}\label{eq:momentum_kernel}
    \tilde{\mathcal{S}}_t(\vec{k}) =
\frac{k^2 + m^2_{\text{eff}}}{\Delta_t(k^2 + m^2_{\text{eff}}) + e^{-2t}}.
\end{equation}

Note that we first took the limit $n \to \infty$ of the action in Eq.~\eqref{eq:fullaction}, thus obtaining a Gaussian model, and then performed the forward (noising) process to obtain Eq.~\eqref{eq:forward_process_prob}. Doing the opposite---first noising the action in Eq.~\eqref{eq:fullaction} and then taking the limit $n \to \infty$---yields the same result, as shown in \appendixref{sec:check_exchange}.

\subsection{Critical slowing down in training dynamics}\label{sec:training}
As mentioned in \sectionref{sec:diffusion}, in a typical setting the exact score is not known and must be learned from data. This is the procedure we study here. We learn, via gradient descent, an \emph{approximate score} parameterized in the same form as the exact score---namely, a single linear layer whose kernel spans the whole system,
\begin{equation}
\label{eq:approxscore}
F_t(\varphi)= -\int \dd^d \vec{y} \; S_t(\vec{x},\vec{y}) \varphi(\vec{y}).
\end{equation}

In practical numerical implementations, the field theory system itself is discretized on a lattice, and the position vectors $\vec{x}$ thus identify the lattice cells. They therefore play the role of a discrete index, and Eq.~\eqref{eq:approxscore} simply becomes a vector-matrix product:
\begin{equation}
\label{eq:approxscore_discrete}
F_t(\varphi)= - \sum_{\vec{y}} \; S_t(\vec{x},\vec{y}) \varphi(\vec{y}),
\end{equation} 
where now $S_t(\vec{x},\vec{y})$ is an $N \times N$ matrix that parametrizes the score (and includes volume-element terms coming from the discretization of the integral). Then, the resulting parametrized neural kernel has $N^2$ parameters and the total cost of a forward pass is $\mathcal{O}(N^2)$. Using the translational invariance of the system, the number of parameters can be reduced by considering a linear \textit{convolutional} layer, $S_t(\vec{x},\vec{y}) = S_t(\vec{x}-\vec{y})$, which only has $N$ parameters, although the cost of a forward pass remains $\mathcal{O}(N^2)$.\footnote{We will later see in \sectionref{sec:fourier} how the cost of the forward pass can also be reduced.} This is the implementation we will use in the following numerical experiments by using \texttt{PyTorch} standard convolutions with periodic circular padding. In the theory, we keep the form of the general kernel $S_t(\vec{x},\vec{y})$ and only use translational invariance when needed, in order to simplify the derivations, since the main results stay the same in both cases apart from unimportant rescalings.

The resulting trained score can then be evaluated by direct comparison with the exact expression in Eq.~\eqref{eq:sigma}.
Let us first suppose that we have access to the true data distribution, $P_t(\varphi)$, and use these data to train the kernel $S_t(\vec{x},\vec{y})$ of the approximate score, Eq.~\eqref{eq:approxscore}. For this task, we first consider a gradient-flow optimization of $S_t$ based on the score-matching population loss in Eq.~\eqref{eq:bg_diffusion_score_matching_population} for a single field.
Written in terms of the kernels, that loss is
\begin{equation}
\mathcal{L}_t = \frac{1}{2} \int \mathcal{D}\varphi \, P_t(\varphi)
\left\| \int \dd^d \vec{y} \left[ S_t(\vec{x}, \vec{y}) - \mathcal{S}_t(\vec{x}, \vec{y}) \right] \varphi(\vec{y}) \right\|^2,
\end{equation}
and, by definition, under the gradient flow the training kernel evolves as
\begin{equation}
    \frac{\dd S_t(\vec{x}\,', \vec{y}\,')}{\dd \bar{t}} = - \eta \frac{\delta \mathcal{L}_t}{\delta S_t(\vec{x}\,', \vec{y}\,')},
\end{equation}
where $\eta$ is the learning rate and $\bar{t}$ is the \textit{training} time (not to be confused with the \textit{noising} time $t$). We therefore obtain the (operator) equation
\begin{equation} \label{eq:operator_equation}
\frac{\dd S_t}{\dd \bar{t}} = -{\eta}(S_t - \mathcal{S}_t) C_t,
\end{equation}
expressed using the two-point correlation function
\begin{equation}
C_t(\vec{x}, \vec{y}\,)=\langle \varphi(\vec{x}) \varphi(\vec{y}\,) \rangle_t ,
\end{equation}
where $\langle \cdot \rangle_t$ denotes averaging over $P_t$.
Starting from a completely untrained kernel, $S_{t}(\bar{t}=0) = 0$, the solution to Eq.~\eqref{eq:operator_equation} is
\begin{equation} \label{eq:solution_score_full}
S_t(\bar{t}) = \mathcal{S}_{t} \left(1 - e^{-{\eta}C_t\bar{t}} \right).
\end{equation}
The timescales $\tau_t$ that control the training of the kernel are therefore set by the inverse of the eigenvalues $\tilde{C}_t$ of $C_t$, which, because $C_t$ is translationally invariant, can be obtained from its Fourier transform,\footnote{Indeed, they are simply related by a factor $(2 \pi)^d$ arising from the Fourier transform convention chosen.} and the field correlation in Fourier space,
\begin{equation}
    \langle \tilde{\varphi}(\vec{k})\tilde{\varphi}(\vec{q})\rangle_t = \frac{\delta^{(d)}(\vec{k}+\vec{q})}{(2\pi)^d}\tilde{C}_t(\vec{k}),
\end{equation}
for which one finds
\begin{equation}
\label{eq:solution_score}
\tilde{C}_t(\vec{k}) = \frac{\Delta_t(\vec{k}^2 + m_{\text{eff}}^2) + e^{-2t}}{\vec{k}^2 + m_{\text{eff}}^2},
\end{equation}
and the corresponding timescales
\begin{equation}\label{eq:timescale_momentum}
\tau_t(\vec{k}) = \frac{\vec{k}^2 + m_{\text{eff}}^2}{\Delta_t(\vec{k}^2 + m_{\text{eff}}^2) + e^{-2t}}.
\end{equation}
Note that in the limit of long noising times, all timescales tend to unity,
\begin{equation}
    \lim_{t\rightarrow\infty} \tau_t(\vec{k})=1,
\end{equation}
and hence the trained kernel converges to the exact one on all spatial scales concurrently. In the short-noising-time limit, by contrast, training timescales are more broadly distributed,
\begin{align}\label{eq:char_time}
\lim_{t \to 0} \tau_t(\vec{k}) = \vec{k}^2 + m_{\text{eff}}^2.
\end{align}
{These $t \to 0$ timescales exactly match, mode-by-mode, the inverse autocorrelation timescales of the Langevin dynamics.}
{The smallest training timescale is therefore the one associated with the smallest momentum $k_{\mathrm{min}} = |\vec{k}_{\mathrm{min}}|$:}
\begin{equation}
    {\tau_{\min} = k_{\mathrm{min}}^2 + m_{\text{eff}}^{2}.}
\end{equation}

\begin{figure}[t]
    \centering
    \includegraphics[width=0.5\columnwidth]{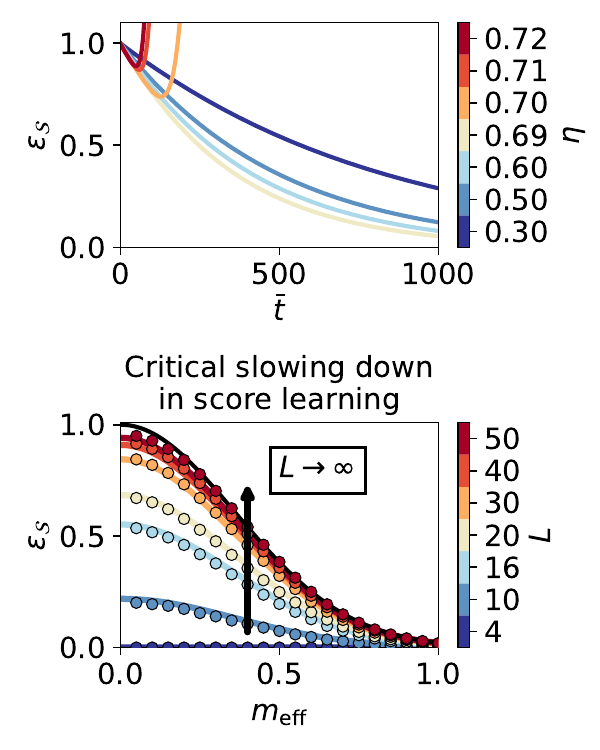}
    \caption{\textbf{Top:} Relative error in the trained score kernel, ${\varepsilon_{\mathcal{S}}}$, Eq.~\eqref{eq:relative_error_score}, {as a function of training time $\bar{t}$ (measured in epochs)} under gradient descent evolution for $k_{\min} = 2\pi/L$ with $L=20$ and {effective mass} $m_\text{eff} = 1/2$. The evolution eventually becomes uncontrolled if $\eta>\eta_\mathrm{max}=2(k_{\min}^2+m_\mathrm{eff}^2) = 0.697$. \textbf{Bottom}: Same quantity (colored data points) as a function of $m_\text{eff}$ for different system sizes $L$ at fixed training time $\bar{t} = 500$. The learning rate is taken to be near the largest possible one,  $\eta_L = 2 f\left( m_{\mathrm{eff}}^2 + \left( {2\pi}/{L} \right)^2 \right)$ with $f = 0.95$.
    Theoretical predictions (colored {full} lines) take the form ${\varepsilon_{\mathcal{S}}} = e^{-\bar{t}/\tau_L^\text{eff}}$ with $ \tau_L^\text{eff} = \frac{m_\text{eff}^2+({\pi}/{a})^{2}}{2f(m_\text{eff}^2 + ({2\pi}/{L})^{2})}$, including for $L \to \infty$     (black {full}  line). The agreement between theory and numerics is near quantitative. \textbf{Setting:} $d=1$, $a = 0.5$, noising time $t = 10^{-4}$, and training dataset size $M = 10^5$.}
    \label{fig:csd_one}
\end{figure}

Upon discretizing the gradient flow so as to obtain a practical gradient descent scheme, algorithmic convergence requires using a sufficiently small time step or, equivalently,  a sufficiently small learning rate $\eta$. Classical results from {one-dimensional} convex optimization prescribe {an optimal learning rate $\eta_\mathrm{opt} \simeq \tau$ and maximum learning rate for convergence $\eta \lesssim 2 \tau$} (see, e.g., \cite{Saad2003} and \cite[Eq.~(18)]{mehta2019high}) {for a single mode with timescale $\tau$}. {In our multi-dimensional linear case, the maximum possible learning rate {$\eta_\mathrm{max}$} is set by the smallest timescale across all modes, $\eta < 2 \tau_{\min} = \eta_\mathrm{max}$}.\footnote{{The optimal learning rate $\eta_\mathrm{opt}$ in the minimax-optimal sense, on the other hand, is given by \cite{nesterov2013introductory}
\begin{equation}
    \eta_\mathrm{opt} = \frac{2}{\tau_{\min}^{-1} + \tau_{\max}^{-1}}.
\end{equation}
Because $\eta_\mathrm{max}/2\leq \eta_\mathrm{opt} \leq \eta_\mathrm{max}$, the optimal learning rate has the same scaling as the maximum learning rate. Moreover, the two almost coincide for large $L$ and small $m_\mathrm{eff}^2$ because then $\tau_{\min} \ll \tau_{\max}$.}} Larger learning rates lead to the divergence of the relative error of the trained score,
\begin{equation}\label{eq:relative_error_score}
    {\varepsilon_{\mathcal{S}}} = \frac{\sum_{x,y}|S(x,y)-\mathcal{S}(x,y)|}{\sum_{x,y}|\mathcal{S}(x,y)|},
\end{equation}
as the training time grows (see \figureref{fig:csd_one}). For $\eta = \eta_{\mathrm{max}}$, at small noising times, $t \simeq 0$,  %
the effective training time $\tau^\text{eff}(\vec{k})$ taken to learn mode $\vec{k}$ is therefore given by
\begin{equation}\label{eq:eff_timescale}
    \tau^\text{eff}(\vec{k})= {\frac{\tau(\vec{k})}{\eta_{\mathrm{max}}}= \frac{\tau(\vec{k})}{2\tau_{\min}}= \frac{m_\text{eff}^2 + \vec{k}^2}{2 (m_\text{eff}^2+k_{\mathrm{min}}^2)}}.
\end{equation}

The smallest training timescale, which is associated with the smallest momentum $k_{\min} = 0$, leads to a divergence of the effective timescale for every $k = |\vec{k}| > 0$ as $1/m_{\mathrm{eff}}^2$. In other words, when the range $(k_\mathrm{min},k_\mathrm{max})$ results in a ratio of timescales $\tau^{\mathrm{eff}}(k_\mathrm{max})/\tau^{\mathrm{eff}}(k_\mathrm{min})$ that diverges, gradient descent is no longer possible on all $k$ scales at once. This divergence of the training timescale is a first form of \gls{csdt}. However, %
because the zero mode, which corresponds to the mean of the configurations, can be learned separately, we can set it to zero without loss of generality.\footnote{Analogously, we could consider the natural size-dependent infrared cutoff in the statistical-field-theory sense.} For a system of finite linear size $L$, the smallest training timescale is then associated with the mode $|\vec{k}|=2 \pi/L$, which gives
\begin{equation}
\tau_{\min} = (2\pi/L)^2 + m_{\text{eff}}^{2}.
\end{equation}
As a result, at $m_\mathrm{{eff}}^2 = 0$ the effective time is finite but scales as $\tau^\text{eff} \sim L^2$ for any $k = \mathcal{O}(1)$. \footnote{Notice that, because the subsequent $k$ modes scale as $1/L$, removing the mode $k = 2\pi/L$ does not cure the diverging behavior of the effective training time, at variance with the $k = 0$ mode. The $L^2$ scaling is robust against this type of operations.}

Recalling from \sectionref{sec:background} that the dynamical critical exponent for Langevin dynamics for this model is $z=2$, we find that the critical scaling of the training timescale is therefore the same as for the \gls{csd} of local dynamics. In other words, in the critical regime the standard approach to training the score kernel is no more efficient than standard sampling schemes. We term this phenomenon, namely an increase in the training timescale approaching criticality, \acrfull{csdt}. 

The diverging effective training time implies that for a constant training time---such as fixing the amount of computational resources devoted to training the score kernel---the training procedure worsens as the system size increases (see \figureref{fig:csd_one}).\footnote{Here and in all the numerical experiments, although the system is defined on a discretized lattice of lattice spacing $a$, we use the continuum dispersion relation and associate each Fourier mode with the inverse variance $k^2+m_{\mathrm{eff}}^2$, rather than with its lattice counterpart $\widehat{k}^{\,2}+m_{\mathrm{eff}}^2$, where
$
\widehat{k}^{\,2} =
\frac{4}{a^2}\sum_{\mu=1}^{d}
\sin^2\left(\frac{a k_\mu}{2}\right).
$
We make this choice to facilitate a direct comparison with the corresponding continuum theory. No qualitative change is expected when using the discrete symbols, as the low-momentum modes that control the critical behavior are approximately the same.} Interestingly, this behavior is consistent with what has been reported in both practical applications and theoretical studies of comparable systems \cite{deldebbio2021, del2025performance}, thus highlighting the general hardness of training statistical physics models upon approaching their critical temperature.\footnote{The nonmonotonic behavior reported in Ref.~\cite[Fig.~4]{deldebbio2021} in the ferromagnetic phase is here inaccessible because $m_\mathrm{eff}^2\geq 0$ for the Gaussian $O(n\rightarrow\infty)$ model (see \sectionref{sec:field_models}).}

We have checked that similar difficulties arise for other optimization algorithms. For instance, (optimally tuned) momentum improves the scaling of the effective training time to $L$, as expected from classical optimization theory \cite{Polyak1964}, thus weakening albeit not eliminating the \gls{csdt}. By contrast, more advanced algorithms like Adagrad \cite{Duchi2011Adagrad} or Adam \cite{KingmaBa2015Adam} altogether fail to converge to the exact kernel score---in this simple convex case---when optimization is carried out in real space (see \appendixref{app:addit_figures}), as previously reported \cite{Reddi2018AdamConvergence}. Therefore, although the precise scaling depends on the choice of algorithm, an effective \gls{csdt} persists even when considering optimization schemes more advanced than gradient descent.

{Note that the above discussion is clearly agnostic to the choice of the physical dynamics one uses to simulate the system. The training time only depends on (i) the machine-learning choices of optimization procedure and score architecture, and (ii), crucially, the equilibrium measure of the physical system of interest. For example, if instead of using classical Langevin dynamics one used conserved-order-parameter dynamics (i.e., \textit{Model B} of Ref.~\cite{hohenberg1977theory}), then the dynamical critical exponent would be $z = 4$. But because standard Langevin dynamics  (\textit{Model A}) and Model B share the same equilibrium measure, the critical scaling of the score training would be the same for both cases.}

\subsection{Generation (denoising) with infinite data but imperfect score}\label{sec:generation}
We now consider whether the quality of the distribution of generated fields is also affected by the \gls{csdt}, and to what degree. To do so, we consider the denoising (backward diffusion) of the fields in Fourier space for three different cases: (1) the \emph{exact score} $\mathcal{F}_t$, Eq.~\eqref{eq:score}, which is the exact reverse process of the noising (forward diffusion) equation, Eq.~\eqref{eq:ou_sde}; (2) the \emph{approximate score from a fixed training time} $\bar{t}$, which corresponds to considering, for each diffusion time $t$, a score trained up to $\bar{t}$; (3) the \emph{approximate score from a fixed relative error} $\bar\varepsilon$, which corresponds to considering, for each diffusion time $t$, a score $F_t = (1-\bar{\varepsilon})\mathcal{F}_t$ trained so as to reach $\bar{\varepsilon}$ relative error to the true score.

\subsubsection{Exact score}\label{sec:generation_exact_score}

For the exact score in Eq.~\eqref{eq:exact_score}, with the Fourier-space kernel in Eq.~\eqref{eq:momentum_kernel}, we find that the denoising process in Eq.~\eqref{eq:ode} becomes
\begin{equation}\label{eq:diffusion_ode_exact}
    \partial_t \tilde{\varphi}^*(\vec{k}, t) = -\tilde{\varphi}^*(\vec{k}, t) \left [1-\frac{\vec{k}\cdot \vec{k}+m_\text{eff}^2}{\Delta_t(\vec{k}\cdot \vec{k}+m_\text{eff}^2)+e^{-2t}}\right ],
\end{equation}
where, in this Section, we use $\tilde\varphi^*$ to denote the field obtained from the exact backward diffusion equation and $k=|\vec{k}|$. Equation~\eqref{eq:diffusion_ode_exact} can be integrated exactly, yielding
\begin{equation}\label{eq:solution_backward}
    \tilde{\varphi}^*(\vec{k}, t;t_\mathrm{max}) = \frac{
 \sqrt{e^{-2t} + \Delta_{t} \, (\vec{k} \cdot \vec{k}+m_\text{eff}^2)}
}{
\sqrt{e^{-2t_{\max}}+ \Delta_{t_{\max}} \, (\vec{k} \cdot \vec{k}+m_\text{eff}^2)}
}\tilde{\varphi}^*(\vec{k}, t_{\max}),
\end{equation}
where $\tilde{\varphi}^*(\vec{k}, t_{\max})$ is the starting field generated at the maximum diffusion time $t_{\max}$ according to $P_{t_\mathrm{max}}$.
Taking the limit ${t_{\max} \to \infty}$ and starting with a white-noise field $\tilde{\varphi}^*(\vec{k}, \infty)$ gives
\begin{align}
\label{eq:exact-score-denoising-field-infinite-time}
\tilde{\varphi}^*(\vec{k}, t;\infty)  &=
\lim_{t_\mathrm{max}\rightarrow\infty}\tilde{\varphi}^*(\vec{k}, t;t_\mathrm{max}) \nonumber \\
&= \frac{
 \sqrt{e^{-2t}+ \Delta_{t} \, (\vec{k} \cdot \vec{k}+m_\text{eff}^2)}
}{
\sqrt{\vec{k} \cdot \vec{k}+m_\text{eff}^2}
}\tilde{\varphi}^*(\vec{k}, \infty),
\end{align}
which is exactly distributed according to $P_t$. Therefore, the process remains Gaussian at all times with the variance of the Fourier components matching Eq.~\eqref{eq:forward_process_prob}.
More importantly, starting from an isotropic normal distribution at $t_\mathrm{max} < \infty$ introduces only an exponentially small error for all $m_\mathrm{eff}$.

\subsubsection{Approximate score from a fixed training time $\bar{t}$}\label{sec:generation_fixed_training_score}

For the approximate score $S_t$ trained for a time $\bar{t}$ with learning rate $\eta$---as given by Eq.~\eqref{eq:solution_score_full}---the generation dynamics Eq.~\eqref{eq:diffusion_ode_exact} becomes
\begin{equation}\label{eq:diffusion_ode_approx}
    \partial_t \tilde{\varphi}(\vec{k}, t)
    = -\tilde{\varphi}(\vec{k}, t)
    \left[
    1-\frac{\vec{k}\cdot\vec{k}+m_\text{eff}^2}
    {\Delta_t(\vec{k}\cdot\vec{k}+m_\text{eff}^2)+e^{-2t}}
    \left(1-e^{-\frac{\eta\bar{t}}{\tau_t(\vec{k})}}\right)
    \right].
\end{equation}
where $\tau_t(\vec{k})$ is given by Eq.~\eqref{eq:timescale_momentum}.
For $\tilde \varphi^*(\vec{k}, t_{\max})$ the starting field generated at the maximum diffusion time $t_{\max}$, this dynamics can be explicitly integrated to give
\begin{equation}\label{eq:solution_fixed_training_time}
\begin{multlined}
\tilde{\varphi}(\vec{k}, t; t_{\max})
=\exp\!\Biggl\{
\tfrac12\,e^{-\eta\bar{t}}
\Biggl[
\operatorname{Ei}\!\Bigl(
e^{-2t}\,\eta\bar{t}\,
\frac{k^2+m_\mathrm{eff}^2-1}{k^2+m_\mathrm{eff}^2}
\Bigr)
\\[2pt]
-\operatorname{Ei}\!\Bigl(
e^{-2t_{\max}}\,\eta\bar{t}\,
\frac{k^2+m_\mathrm{eff}^2-1}{k^2+m_\mathrm{eff}^2}
\Bigr)
\\[2pt]
+e^{\eta\bar{t}}
\Biggl(
-\operatorname{Ei}\!\Bigl(
\eta\bar{t}\left[
e^{-2t}\frac{k^2+m_\mathrm{eff}^2-1}{k^2+m_\mathrm{eff}^2}-1
\right]
\Bigr)
\\[2pt]
+\operatorname{Ei}\!\Bigl(
\eta\bar{t}\left[
e^{-2t_{\max}}\frac{k^2+m_\mathrm{eff}^2-1}{k^2+m_\mathrm{eff}^2}-1
\right]
\Bigr)
\Biggr)
\Biggr]
\Biggr\}
\,\tilde{\varphi}^*(\vec{k}, t; t_{\max}) \,,
\end{multlined}
\end{equation}
where $\tilde{\varphi}^*$ is given by Eq.~\eqref{eq:solution_backward} and $\mathrm{Ei}(x)$ is the exponential integral,
\begin{equation}
    \operatorname{Ei}(x) = - \operatorname{PV} \int_{-x}^{\infty} \frac{e^{-u}}{u} \, \dd u
\quad \text{for } x \neq 0.
\end{equation}
As expected, this expression reduces to Eq.~\eqref{eq:solution_backward} in the limit $\bar{t} \to \infty$.

\subsubsection{Approximate score from a fixed error $\bar{\varepsilon}$}\label{sec:generation_fixed_error_score}
If instead of fixing the training time $\bar{t}$ one fixes the error $\bar{\varepsilon}$ made in training the score, $S_t = \mathcal{S}_t (1-\bar{\varepsilon})$, Eq.~\eqref{eq:diffusion_ode_exact} becomes
\begin{equation}\label{eq:solution_fixed_error}
    \partial_t \tilde{\varphi}(\vec{k}, t) = -\tilde{\varphi}(\vec{k}, t) \left [1-\frac{\vec{k}\cdot \vec{k}+m_\text{eff}^2}{\Delta_t(\vec{k}\cdot \vec{k}+m_\text{eff}^2)+e^{-2t}}\left(1-\bar{\varepsilon}\right)\right ],
\end{equation}
which for the same initial condition gives
\begin{equation}\label{eq:fixed_error}
\tilde{\varphi}(\vec{k}, t;t_\mathrm{max}) =
\shoveleft{\frac{e^{-\bar{\varepsilon}t}}{e^{-\bar{\varepsilon}t_{\max}}}
\left(
\frac{
 e^{-2t} + \Delta_{t}\,(\vec{k}\cdot\vec{k}+m_\text{eff}^2)
}{
 e^{-2t_{\max}} + \Delta_{t_{\max}}\,(\vec{k}\cdot\vec{k}+m_\text{eff}^2)
}
\right)^{\frac{1-\bar{\varepsilon}}{2}}
\,\tilde{\varphi}(\vec{k}, t_{\max}).}
\end{equation}
Here again, this expression reduces to Eq.~\eqref{eq:solution_backward} for $\bar{\varepsilon} \to 0$.

\begin{figure}
    \centering
    \includegraphics[width=0.5\columnwidth]{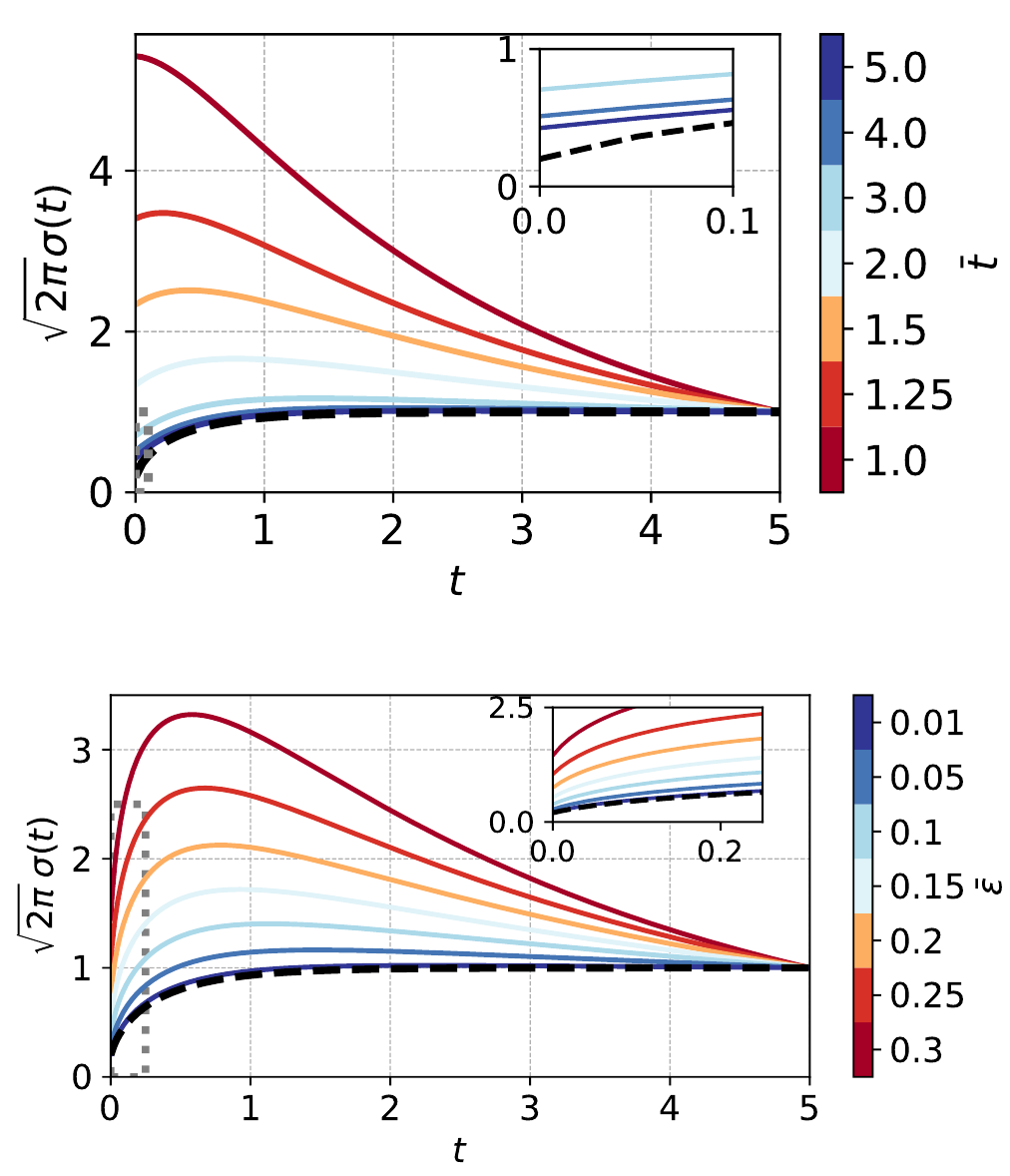}
    \caption{Standard deviation $\sigma(t)$ of the Fourier components of the fields from approximate (colored lines) and exact (Eq.~\eqref{eq:solution_backward}; dashed black lines) generation (denoising) dynamics for: (\textbf{top}) a fixed training time $\bar{t}$,  Eq.~\eqref{eq:solution_fixed_training_time}, and (\textbf{bottom}) a fixed relative score error $\bar{\varepsilon}$, Eq.~\eqref{eq:solution_fixed_error}. (insets) Enlarged low-$t$ region.     \textbf{Setting:} $d = 1$, $k = 5$, $m_\mathrm{eff} = 0.2$, $t_{\max} = 5$.}\label{fig:std_trained_time_and_error}
\end{figure}

\figureref{fig:std_trained_time_and_error} illustrates the behavior of Eq.~\eqref{eq:solution_fixed_training_time} (for finite $\bar{t}$) and Eq.~\eqref{eq:fixed_error} (for finite $\bar{\varepsilon}$). In both cases, deviations from ideality monotonically increase the variance after complete denoising, at $t=0$. For small $\bar{t}$ or large $\bar{\varepsilon}$, however, the denoising evolution of the variance is nonmonotonic. The trained score kernel becomes larger or smaller than 1 as $t$ varies---as determined by the exact score kernel growing as $t$ decreases (when $k^2 +m_\mathrm{eff}^2 >1$)---while the relative error grows less quickly or stays constant. In other words, the overshoot reflects the trained score not correctly counterbalancing the exponential growth from the reverse Ornstein--Uhlenbeck term $\varphi$.

\subsection{Generation (denoising) error}\label{sec:error_generation}

The results of \sectionref{sec:generation} allow an overall evaluation of the generation error. Because the fields remain Gaussian throughout the reverse diffusion process, they are also Gaussian at generation time, $t = 0$; because the mean is zero (for a linear score without a bias), the distribution of the fields generated by the backward diffusion (denoising) process is completely characterized by its covariance. Consequently, the difference between the generated and exact covariances provides a natural measure of generation error. We quantify this error by considering the Frobenius error in the reconstructed covariance matrix $C$ for a fixed training time $\bar{t}$, starting from Eq.~\eqref{eq:solution_fixed_training_time}:
\begin{equation}\label{eq:error_covariance}
    \varepsilon_C(\bar{t}, L) \;=\; \frac{\left\|\,C_{\mathrm{gen}}(\bar{t}, L) - C_*(L)\,\right\|_F}{\left\|\,C_*(L)\,\right\|_F},
\end{equation}
where $C_*$ and $C_{\mathrm{gen}}(\bar{t})$ are the covariance matrices estimated from data sampled from the target distribution $P^*$ and from data generated by the diffusion model trained for $\bar{t}$ epochs, respectively, and $||\cdot||_F$ denotes the Frobenius norm.

One can expand the evolution of the fields in Eq.~\eqref{eq:solution_fixed_training_time} for $m_\mathrm{eff} = 0$, $t = 0$ (generation time), $t_\mathrm{max} \gg 1$, and $\eta\bar{t} \approx 0$. To leading order, the typical relative error in the estimate of the standard deviations in reciprocal space scales as $e^{-\eta\bar{t}t_\mathrm{max}} \sim e^{-{\bar{t}t_\mathrm{max}}/{L^2}}$ when $\eta$ scales as the maximal learning rate, $\eta\sim L^{-2}$ (see \sectionref{sec:training}). Put differently, the \gls{csdt} is reflected in a larger difference between the covariance matrix of the generated data and that of the true data distribution.

\begin{figure}[t!]
    \centering
    \includegraphics[width=1\linewidth]{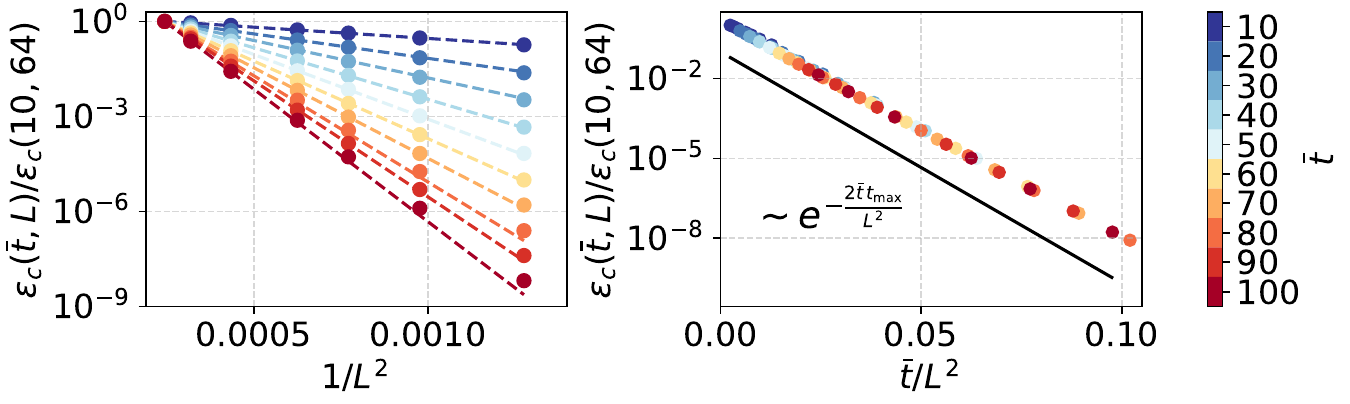}
    \caption{\Gls{csd} in configuration generation. \textbf{Left:} System-size dependence of the Frobenius error of the covariance matrix, $\varepsilon_C$ from Eq.~\eqref{eq:error_covariance}, scaled by its value at $L=64$ (points), for different training times. Results are fitted to the form $Ae^{-C/L^2}$ (dotted lines). \textbf{Right:} The same results (but now rescaled by the $L = 64$, $\bar{t} = 10$ point) as a function of $\bar{t}/L^2$. The ensuing collapse follows the predicted scaling $\sim e^{-2\bar{t}t_{\mathrm{max}}/L^2}$ (black curve). Small discrepancies are due to the various approximations. \textbf{Setting:} $d=2$, $m_\mathrm{eff}=10^{-5}$, $t_{\mathrm{max}} = 100$ and $a=1$.}
    \label{fig:curves_frob_analytical}
\end{figure}

This prediction can be tested in several ways. We first test it by generating fields in reciprocal space from Eq.~\eqref{eq:solution_fixed_training_time}, inverse-Fourier transforming them, and then comparing the empirical covariance with the exact one. \figureref{fig:curves_frob_analytical} shows the Frobenius error, Eq.~\eqref{eq:error_covariance}, as a function of system size, together with exponential fits of the form $Ae^{-C/L^2}$. In all cases, $C \simeq 2t_{\max} \bar{t}$. A similar trend applies to other error estimates, as shown for the Wasserstein-1 error of the probability distribution of the fields in \appendixref{app:addit_figures}. We can also compare errors in the generated distribution with known bounds. In particular, Ref.~\cite[Thm.~1]{benton2024error} gives that the Wasserstein-2 error for the $k$-th mode obeys, for a fixed error $\bar{\varepsilon}$,
\begin{equation}\label{eq:wasserstein_bound}
W_{2}(k)
\le
|\bar{\varepsilon}|
\sqrt{\frac{t_{\max}}{2}\log A_k}\,
\exp\!\left(\int_0^{t_{\max}} L_k(t)\, \dd t\right),
\end{equation}
where $L_k(t)$ is the Lipschitz constant
\begin{equation}
L_k(t)
=
\left|
-1 + (1-\bar{\varepsilon})\,
\frac{k^2 + m_{\mathrm{eff}}^2}{e^{-2t} + \Delta_t(k^2 + m_{\mathrm{eff}}^2)}
\right| .
\end{equation}
In our case, we obtain
\begin{equation}\label{eq:exact_wasserstein}
W_{2}(k)
=
e^{t_{\max}} A_k^{-1/2}
\left| A_k^{\bar{\varepsilon}/2} - 1 \right|,
\end{equation}
where $A_k = 1 + \left(e^{2t_{\max}} - 1\right) (k^2 + m_{\mathrm{eff}}^2)$. As expected, this error is always less than or equal to that in Eq.~\eqref{eq:wasserstein_bound}. However, because the \gls{ode} case has been studied less extensively than the \gls{sde} case, the associated bounds are expected to be relatively weak, as they are here.

\subsection{Summary}\label{sec:summary_onelayer}
For a one-layer network, in the limit $m_\mathrm{eff} \to 0$, \gls{csdt} affects the gradient-descent training of the score. This effect directly leads to imperfect denoising (generation) dynamics, which in turn lead to the same scaling of the error in the final generated distribution of fields as the error in the score training. Although these results have been derived for an infinite number of training configurations and by analytically solving the generation dynamics, neither the use of a finite dataset nor the discretization of the generation dynamics changes the scaling of the resulting error (see \appendixref{app:discretizations}). In the one-layer case, the error in the score approximation therefore dominates other effects.

Note that the above analysis could be extended to the case in which the exact score is not linear, but is learned using a linear form. In this scenario, the linear score will not learn the exact one, but will instead learn the best linear approximation, which can be written in terms of the covariance of the data. The same reasoning on the training timescales can therefore be applied to this general case as well by simply taking into account the covariance matrix of the true data distribution. Specifically, it can be shown that in this case Eq.~\eqref{eq:operator_equation} governs the evolution of $S_t$ toward $C_t^{-1}$. Therefore, near a non-Gaussian critical fixed point, where $\tilde{C}_0(\vec{k}) \sim k^{-(2-\eta_{\mathrm{an}})}$ (with $\eta_{\mathrm{an}}$ denoting the anomalous dimension of the field), learning the linear part of the score with a one-layer network will exhibit \gls{csdt}. In this case, the effective training time will scale as $\tau^{\mathrm{eff}} \sim L^{2-\eta_{\mathrm{an}}}$. Notably, this exponent differs in general from the physical dynamical critical exponent $z$, further underscoring that \gls{csdt} is controlled by static equilibrium correlations rather than by the physical dynamics, as previously stated. Of course, a purely linear score cannot capture the higher-order connected correlations of a non-Gaussian target distribution; capturing them requires nonlinear parameterizations of the score (see \sectionref{sec:conclusions}).

\section{Two-layer neural network}\label{sec:twolayers}

\begin{figure}
    \centering
    \includegraphics[width=\linewidth]{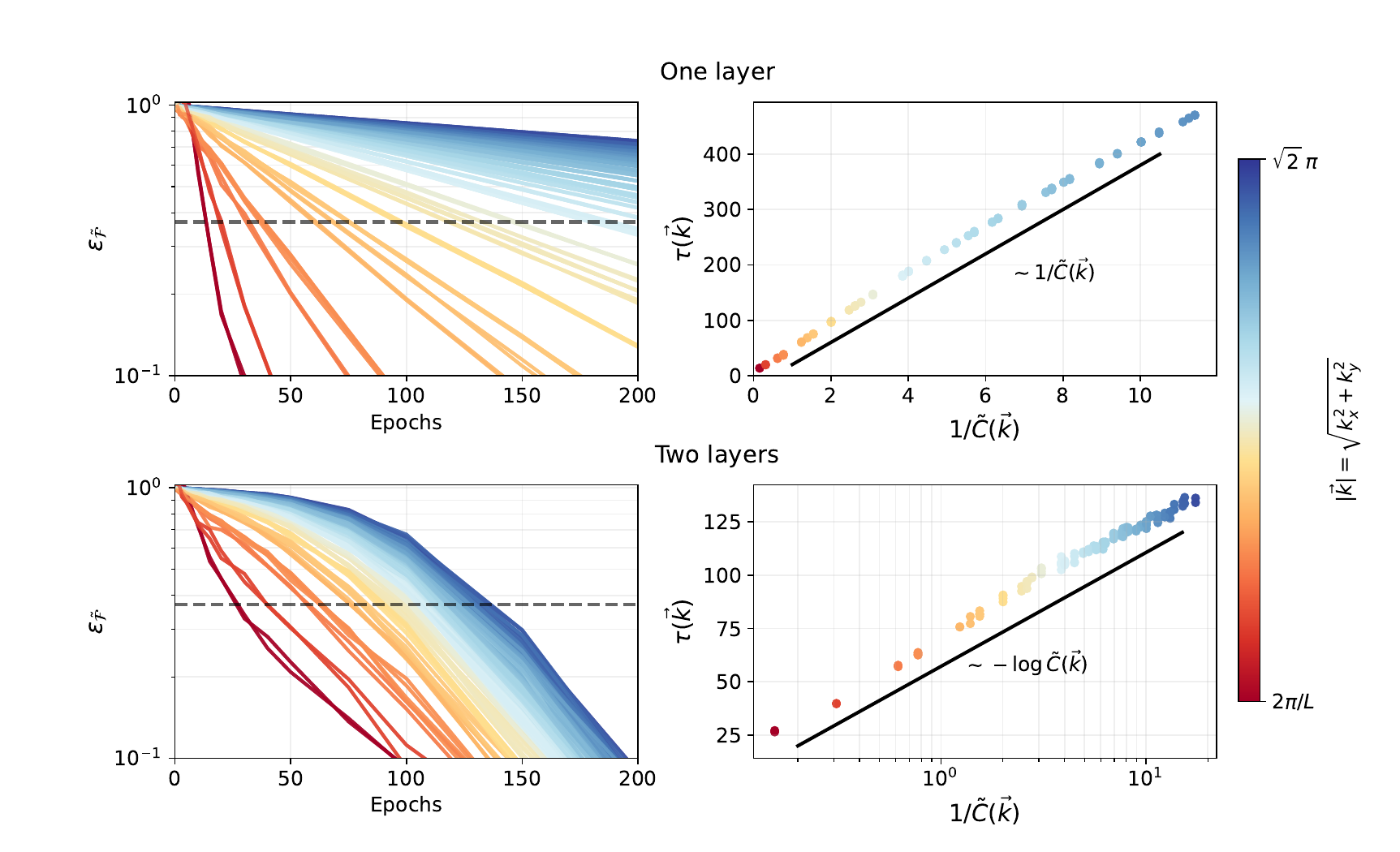}
    \caption{Error analysis for the one-layer network architecture (\textbf{top row}) and the two-layer architecture with independent layers (\textbf{bottom row}). \textbf{Left column:} Relative error in the real part of the score, $\varepsilon_{\widetilde{\mathcal F}}(\vec{k})$ (Eq.~\eqref{eq:fourier_score_error}), for different Fourier modes as a function of training time. The dashed black lines correspond to an error $e^{-1} \simeq 0.37$. \textbf{Right column:} Characteristic decay time $\tau(\vec{k})$ of the covariance eigenvalue for different modes, $\widetilde C(\vec{k}) = 1/k^{2}$. In the one-layer case, the decay time scales linearly with the inverse covariance eigenvalue; in the two-layer case, that scaling is logarithmic, as indicated by the solid black reference lines. \textbf{Setting:} $d=2$, $m_\mathrm{eff} = 0$, $a = 1$, $t = 0.01$, $L = 16$, with $\eta = 0.01$ (top) and $\eta = 0.005$ (bottom). The optimization is performed using gradient descent over 1024 training configurations, and the average is taken over 500 simulations. Part of the diffusion-model framework (e.g., the integration algorithm) was adapted from Ref.~\cite{wang2024diffusion}, using standard \texttt{PyTorch} convolutions.}
    \label{fig:1vs2layers_sim}
\end{figure}

A key motivation for overparameterized networks is their potential to accelerate learning. Here, we investigate whether this acceleration can alleviate the \gls{csdt} identified in \sectionref{sec:theory}. To do so, we model the score with a minimal overparameterized architecture: a network composed of two linear convolutional layers (i.e., without activation functions), each with a kernel spanning the entire system. Because both layers are linear and capture the full range of the exact score in Eq.~\eqref{eq:exact_score}, this model has the same functional expressivity as the one-layer network considered in \sectionref{sec:theory}. We find, however, that gradient-descent training on this overparameterized architecture leads to markedly improved convergence.

\subsection{Gradient-descent dynamics}
Consider an overparameterized linear score $F^{\mathrm{ov}}_{t}$ modeled via two translationally invariant kernels, $S^{(1)}_{t}$ and $S^{(2)}_{t}$,
\begin{equation}
F^{\mathrm{ov}}_{t}[\varphi](\vec{x})
= -\int \dd^d \vec{z}\,\dd^d \vec{y}\;
S^{(2)}_{t}(\vec{x},\vec{z})\,S^{(1)}_{t}(\vec{z},\vec{y})\,\varphi(\vec{y}).
\end{equation}
The corresponding gradient flow equations are then
\begin{align}
\frac{\dd S^{(1)}_{t}}{\dd \bar{t}}
&= -\eta\,\big(S^{(2)}_{t}\big)^{\dagger}\Big(S^{(2)}_{t}S^{(1)}_{t}\,C_{t}-\mathbb{I}\Big)\\
\frac{\dd S^{(2)}_{t}}{\dd \bar{t}}
&= -\eta\,\Big(S^{(2)}_{t}S^{(1)}_{t}\,C_{t}-\mathbb{I}\Big)\,\big(S^{(1)}_{t}\big)^{\dagger},
\end{align}
where the identity matrix $\mathbb{I}$ follows from Eqs. \eqref{eq:momentum_kernel} and \eqref{eq:solution_score}, which give  \(\mathcal{S}_{t}=C_{t}^{-1}\). (See also \cite[Eq.~(8)]{BiroliMezard2023} and \appendixref{app:score_computation} for details.) In Fourier space, these expressions diagonalize, and the evolution of each mode is described by a pair of coupled differential equations (assuming the Fourier modes are real),
\begin{align}
\frac{\dd \tilde{S}^{(1)}_{t}(\vec{k})}{\dd \bar{t}}
&= -\eta\,\tilde{S}^{(2)}_{t}(\vec{k})
\left(\tilde{S}^{(2)}_{t}(\vec{k})\,\tilde{S}^{(1)}_{t}(\vec{k})\,\tilde C_{t}(\vec{k})-1\right),\\
\frac{\dd \tilde{S}^{(2)}_{t}(\vec{k})}{\dd \bar{t}}
&= -\eta\,
\left(\tilde{S}^{(2)}_{t}(\vec{k})\,\tilde{S}^{(1)}_{t}(\vec{k})\,\tilde C_{t}(\vec{k})-1\right)
\tilde{S}^{(1)}_{t}(\vec{k}),
\end{align}
which have a fixed point at \(\tilde{S}^{(2)}_{t}(\vec{k})\,\tilde{S}^{(1)}_{t}(\vec{k})\,\tilde C_{t}(\vec{k})=1\), i.e., \(S^{(2)}_{t}S^{(1)}_{t}\to \mathcal{S}_{t}\). Note that given the overparameterized nature of this setup, no unique expression determines the optimal $\tilde{S}^{(1)}_{t}$ and $\tilde{S}^{(2)}_{t}$ separately; multiple choices equivalently minimize the loss function.

Interestingly, this dynamics is closely related to that studied in Ref.~\cite{saxe2014exact}, but differs in one key respect. In that work, training inputs are whitened, so that the input covariance matrix is the identity, while the input--output correlation is a general matrix. By contrast, in our setting the input--output correlation is fixed to the identity by construction, whereas the input covariance matrix is nontrivial. This distinction reflects the underlying structure of the two models: whitening the inputs is a generic preprocessing step that can almost always be carried out; the identity input--output correlation arises specifically from the Gaussian structure of diffusion models.

\subsection{Simplified case}\label{sec:simple_case}

To elucidate the behavior of the two-layer architecture, we first consider a simplified version of the above coupled equations. As in Ref.~\cite{saxe2014exact}, we assume that the two layers are equal at initialization and therefore remain equal at all subsequent times, as can easily be shown.

Dropping the \(\vec{k}\) and $t$ dependencies, \(s=\tilde{S}_t^{(1)}(\vec{k})=\tilde{S}_t^{(2)}(\vec{k})\) and setting \(c=\tilde C_t(\vec{k})>0\) reduce the dynamics of each mode to\footnote{Notice that if, instead of initializing the two layers to be equal, we repeated a single layer twice, we would obtain an additional factor of 2. This factor can, however, be absorbed into the learning rate without changing the following discussion.}
\begin{equation}\label{eq:gf_single_twice}
{\dot{{s}}=\eta\, s\,(1-c\, s^{2}).}
\end{equation}
Setting {\(u(\bar{t})=s(\bar{t})^2\)} gives the logistic equation
\begin{equation}\label{eq:logistic}
\dot u=2\eta \,u\,(1-cu),
\end{equation}
with solution for \(u_0=s(0)^2\)
\begin{equation}
u({\bar{t}})=\frac{u_0\,e^{2\eta \bar{t}}}{1-cu_0+cu_0\,e^{2\eta \bar{t}}},
\end{equation}
and therefore
\begin{equation}
s({\bar{t}})=\operatorname{sgn}(s(0))\,
\sqrt{\frac{u_0\,e^{2\eta \bar{t}}}{1-cu_0+cu_0\,e^{2\eta \bar{t}}}}.
\end{equation}
Note that the eigenvalue \(c=\tilde C_t(\vec{k})\) does not appear inside the exponential factor, unlike in the one-layer evolution, Eq.~\eqref{eq:solution_score_full}, where the rate is proportional to \(c\). Consequently, for fixed initialization, reaching a prescribed accuracy takes a time that depends logarithmically rather than linearly on \(c\). The spread of effective training times across Fourier modes is therefore controlled by the ratio of logarithms of the extreme values of \(\tilde C_t(\vec{k})\). Additionally, convergence of gradient descent with $\eta = \mathcal{O}(1)$ requires a small initialization, $cu_0 = \mathcal{O}(1)$; otherwise, one needs $\eta \lesssim 1/(cu_0)$, which leads to the same unfavorable behavior as in the one-layer case. This condition can be achieved for all modes by taking $s(\bar{t}=0)=\mathcal{O}(1/L)$ (see also the next Section for a discussion of initialization), which leads to an overall training time scaling as $\log L$, as announced.

\subsection{General case}
We now consider the more general case in which the two layers differ at initialization. The treatment is then more involved, but the solution can still be written in closed form. Unlike Ref.~\cite{saxe2014exact}, we give the expression without transforming to hyperbolic coordinates.

For a fixed mode \(\vec{k}\), let
\begin{equation*}
c = \tilde C(\vec{k})>0,\qquad 
s_1(\bar{t})= \tilde{S}^{(1)}_t,\qquad
s_2(\bar{t})= \tilde{S}^{(2)}_t,
\end{equation*}
and define the layer mismatch parameters
\begin{equation*}
d_0:= s_1^2(0)-s_2^2(0),\qquad \delta:=|d_0|,\qquad \alpha:=\frac{\delta}{2}.
\end{equation*}
By defining the product
\begin{equation}
u(\bar{t}):=s_1(\bar{t})s_2(\bar{t}),
\qquad u_0:=u(0),
\end{equation}
and
\begin{equation}
\kappa:=c\alpha=\frac{c\delta}{2},
\qquad
A:=\sqrt{1+\kappa^2}
=\sqrt{1+\frac{c^2 d_0^2}{4}},
\end{equation}
we obtain that the solution is described by the following set of equations:
\begin{equation}
\label{eq:twolayerset}
\begin{aligned}
& q_0=\frac{u_0}{\sqrt{u_0^2+\alpha^2}+\alpha},\\[2mm]
& R_0=\frac{q_0+\kappa-A}{q_0+\kappa+A},\\[2mm]
& R(\bar{t})=R_0\,e^{-2A\eta \bar{t}},\\[2mm]
& q(\bar{t})=\frac{(A-\kappa)+(A+\kappa)R(\bar{t})}{1-R(\bar{t})},\\[2mm]
& u(\bar{t})=\frac{\delta\,q(\bar{t})}{1-q(\bar{t})^2}.
\end{aligned}
\end{equation}
For notational convenience, we here wrote the solution as a set of equations, but note that one \textit{need not} solve them recursively, because each only depends on the previous one.

From Eqs.~\eqref{eq:twolayerset}, we find that the exponential part of the convergence is controlled by \(A\eta\), so that the characteristic decay time is
$\tau(\vec{k})\sim 1/(\eta A)$.
Therefore, as long as the product $c^2d_0^2$ is at most $\mathcal{O}(1)$, the dependence of the timescale on $L$ does not become polynomial. Because the maximum $c$ scales as $L^2$, the above equation requires $d_0 \lesssim 1/L^2$---a condition also required to maintain a learning rate of $\mathcal{O}(1)$. A sufficient condition is to take $s_1$ and $s_2$ to be of order $1/L$. %
By contrast, standard machine-learning initialization schemes for weights, such as Kaiming initialization~\cite{he2015}, keep $s_1$ and $s_2$ of order one. This choice becomes increasingly problematic for learning as the system size increases.
Following this prescription, one finds that the typical time to learn all the modes scales logarithmically in $L$, as announced. However, in practice, fairly large systems need to be considered for the effect to be observed (see \figureref{fig:1vs2layers_sim}). %

\subsection{Numerical validation}
To contrast the one-layer and two-layer network architectures in practice, we consider their behavior for a $d=2$ system. \figureref{fig:1vs2layers_sim} depicts the reciprocal space score kernel error
\begin{equation}\label{eq:fourier_score_error}
\varepsilon_{\widetilde{\mathcal F}}(\vec{k})
=
\left(
\frac{\overline{\left|\widetilde{F}_t^{\mathrm{ov}}[\varphi_t](\vec{k})-\widetilde{\mathcal F}_t[\varphi_t](\vec{k})\right|^2}}
{\overline{\left|\widetilde{\mathcal F}_t[\varphi_t](\vec{k})\right|^2}}
\right)^{1/2},
\end{equation}
where, for each Fourier mode, the overbar denotes the empirical average over a set of configurations $\varphi_t \sim P_t$, and
\begin{equation}
    \widetilde{\mathcal F}_t[\varphi](\vec{k}) = -\tilde{\mathcal{S}}_t(\vec{k})\tilde{\varphi}(\vec{k}),
\end{equation}
with an analogous expression for $\widetilde{F}_t^{\mathrm{ov}}[\varphi_t](\vec{k})$. We here consider the total score rather than the score kernel because it is the quantity directly measurable in neural networks. Moreover, given the overparameterized nature of the network, the score of an individual layer is not uniquely defined.
As expected, the characteristic decay time of the error with training epoch grows as $1/\tilde{C}(\vec{k})$  for a one-layer network and as $-\log\tilde{C}(\vec{k})$ for the two-layer one. As a result, the spread of the training dynamics of the different modes is markedly smaller in the two-layer case. As expected, the same holds for the simplified case, as shown in \appendixref{app:addit_figures}.

\subsection{Beyond two layers}\label{sec:beyond_two_layers}

Can further overparameterization be even more beneficial? To explore this question, we consider the simplified case from \sectionref{sec:simple_case}, with all layers equal at initialization and at subsequent times, following Ref.~\cite{saxe2014exact}. For $N_\ell$ trainable layers, we define the quantity $u=s^{N_\ell}$. Equation~\eqref{eq:logistic} then becomes
\begin{equation}
    \dot{u}=\eta N_\ell u^{2-\frac{2}{N_\ell}}(1-cu).
\end{equation}
Repeating the above analysis, we get that for local convergence to be attained a learning rate $\mathcal{O}(L^0)$ suffices. However, this scaling requires that the layers be suitably initialized with
\begin{equation}
    s_0 \sim L^{-\frac{2}{N_\ell}}.
\end{equation}
Additionally, the training times $\tau_\mathrm{eff}$ then scale as\footnote{This result corresponds to the typical timescale of growth from a small initialization and exponential convergence around the linearized fixed point.}
\begin{equation}
    \tau_\mathrm{eff} \sim L^{2-\frac{4}{N_\ell}}.
\end{equation}
The initialization condition for convergence therefore becomes weaker as the number of layers increases and tends to the standard machine learning initializations, $\mathcal{O}(1)$, as $N_\ell\to\infty$.
For any $N_\ell>2$, however, this yields a \emph{worse} scaling than the two-layer case---even ignoring the additional computational cost of handling $N_\ell$ layers. In particular, for $N_\ell\geq3$, the training time again becomes a power of $L$, losing the logarithmic improvement of the two-layer case. The scaling further worsens as $N_\ell$ increases. In particular, it tends to $L^2$, the same scaling as in the one-layer case, for $N_\ell\to\infty$.

The intuitive reasoning is that adding more than two layers flattens the loss landscape too much near the origin, making the training dynamics unnecessarily slow. Indeed, far from the fixed point $s^*=c^{-1/N_\ell}$, that is, for $cs^{N_\ell}\ll1$, we have
\begin{equation}
    \dot s\simeq \eta s^{N_\ell-1} \Rightarrow \frac{\dot s}{s} \simeq \eta s^{N_\ell-2}.
\end{equation}
Therefore, for two layers the fractional growth rate is independent of how small the weights are. On the other hand, for three layers or more, the growth rate itself becomes small when $s$ is small, as is the case at initialization, thus yielding less efficient training dynamics. The training time is then dominated by the escape from the small-$s$ region, so that, starting from $s_0 \sim L^{-2/N_\ell}$ and recalling that $\eta = \mathcal{O}(L^0)$ suffices here,
\begin{equation}
    \tau_\mathrm{eff} \sim \frac{1}{\eta}\int_{s_0}^{\mathcal{O}(1)} \frac{\dd s}{s^{N_\ell-1}} \sim \frac{s_0^{2-N_\ell}}{\eta\,(N_\ell-2)} \sim L^{2-\frac{4}{N_\ell}},
\end{equation}
whereas for $N_\ell=2$ the same integral gives $\tau_\mathrm{eff} \sim \eta^{-1}\log(1/s_0) \sim \log L$, thus recovering the scalings quoted above.

The slower dynamics of networks with more than two layers was already observed in Ref.~\cite{saxe2014exact}. In that case, however, the single-layer model converges faster than its two-layer counterpart, whereas in our case the $N_\ell=2$ architecture is theoretically optimal---at least in the balanced case. For the imbalanced case, the situation is less clear: because the equations become progressively intractable as the number of layers increases, no definitive answers have yet been obtained~\cite{arora2018optimization, min2023convergence}. In any case, we restrict our analysis to $N_\ell=2$, %
which suffices to reduce the training-time slowing down from a power law to a logarithm in $L$. Little more than a prefactor improvement could then be expected. %

\subsection{Summary}\label{eq:summary}
The addition of a linear layer to the minimal network considered in \sectionref{sec:theory} qualitatively alters the training dynamics. Most notably, the scaling of the effective training time is reduced from $L^2$ to $\log L$, thereby overcoming the \gls{csdt}. By the same argument as in \sectionref{sec:summary_onelayer}, this two-layer linear dynamics, and with it the reduction of the training time to $\mathcal{O}(\log L)$, carries over directly to learning the best linear approximation of the score, of kernel $C_t^{-1}$, for a general non-Gaussian distribution.

This picture is consistent with the use of overparameterization in linear models as a form of effective preconditioning~\cite{arora2018optimization, labarriere2024optimization}. {By  %
implicitly transforming the training directions, which makes the optimization problem easier to solve}, the training is accelerated in certain regimes~\cite{tarmoun2021implicit}. It nevertheless contrasts with observations in Ref.~\cite{rahaman2019spectral}, where a stronger separation of timescales is required to learn different modes, including in nonlinear networks, and with Ref.~\cite{saxe2014exact}, where the timescale grows linearly (rather than logarithmically) with the eigenvalues. In both cases, the differing input--output structure is responsible for the discrepancy. {A related difference appears with respect to \cite{wang2026analytical}. In that case, however, the origin of the different scaling follows from the choice of parametrization: in our work the network directly parametrizes the score; Ref.~\cite{wang2026analytical} considers a denoiser parametrization.}

Although the use of a two-layer architecture eliminates the \gls{csdt}, each score estimate requires more operations than is needed for the classical Langevin dynamics. Convolutional neural networks whose kernel spans the whole system (such as those characterized by the analytical study of the previous Sections) require $\mathcal{O}(N^2)$ operations for each forward pass (recall $N=(L/a)^d$); Langevin dynamics, by contrast, only requires $\mathcal{O}(NL^2)$ at criticality (and $\mathcal{O}(N)$ away from it). Unfortunately, the divergence of the correlation length at criticality does not allow one to use a local score to limit the number of parameters, see \appendixref{app:local_score}. Therefore, from the point of view of computational complexity, which is the main focus of this work, it remains unclear whether a two-layer architecture could ever be beneficial. We address---and solve---this problem in the next Section.

\section{Fourier-space implementation of the convolution}\label{sec:fourier}

In this Section, to overcome the remaining issue of computational complexity, we introduce a Fourier implementation of the convolution. More specifically, we leverage the well-known property that convolutions become multiplications in Fourier space. Although the neural network is parameterized by the same number ($N$) of parameters as a classical convolutional layer, each parameter appears in only one multiplication. The total cost of the convolution in Fourier space is therefore $\mathcal{O}(N)$, subdominant to the cost of the Fourier transform, $\mathcal{O}(N\log N)$, which thus dominates the cost of evaluating the score. The total cost is therefore much smaller than that of a convolutional-neural-network call, which is $\mathcal{O}(N^2)$.

Because the diffusion process here takes place in real space, we proceed as follows: for each score evaluation, we first transform the input to Fourier space via a \gls{fft}; we then apply the layer(s) by simple multiplication in Fourier space; finally, we convert the output to real space via the \gls{ifft} (see \figureref{fig:summary}e). The computational cost of the \gls{fft}/\gls{ifft} is $\mathcal{O}(N\log N) = \mathcal{O}(dL^d\log L)$, thus coinciding with the complexity of the entire score evaluation. %

\begin{figure}[t]
    \centering
    \includegraphics[width=0.6\linewidth]{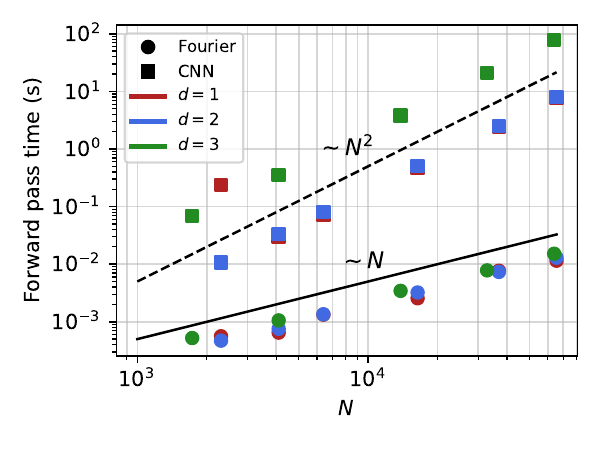}
    \caption{Forward-pass time of a two-layer convolutional network implemented in \texttt{PyTorch} (squares) compared with that of our Fourier-space implementation (circles). The comparison is performed on batches of 1024 samples for increasing system sizes $L$ ($a=1$) and spatial dimensions $d=1$ (red), 2 (blue), and 3 (green). Expected scalings $\sim N$ (solid line) and $\sim N^2$ (dashed line) are included. The $\log L$ correction to the Fourier-space scaling is not observed over this range of system sizes. Wall times refer to runs on an NVIDIA Tesla V100-SXM2-32GB \gls{gpu}.}
    \label{fig:timescale_cnn_fourier}
\end{figure}

This scaling is verified in \figureref{fig:timescale_cnn_fourier}, where the forward-pass time of a two-layer convolutional network implemented in \texttt{PyTorch} is compared with that of our Fourier-space implementation. As expected, the Fourier-based network is faster than its real-space convolutional counterpart and scales more efficiently with $N = (L/a)^d$.

As an additional validation of the architecture, we generate configurations using a nonstandard procedure. Standard neural-network architectures for score modeling typically incorporate the diffusion time through a time embedding, allowing a single network to represent the score at all diffusion times. By contrast, to directly implement the theory developed in the previous Sections, we employ a separate network at each fixed diffusion time $t$, with each network trained independently. The diffusion time is therefore not provided as an input to the network. Nevertheless, because our linear model has a small number of parameters and can be trained rapidly, the additional computational overhead associated with training independent networks at different times remains manageable. The diffusion-time interval runs from $t_{\max}=5$ down to $t_{\min}=10^{-4}$ and is discretized into 3000 time points. %
Each model has weights initialized as Gaussian random variables with zero mean and standard deviation $1/L$ and is trained by gradient descent on a dataset of size $M=4096$, using a learning rate $\eta=0.025$.\footnote{This learning rate is smaller than the maximum learning rate compatible with convergence. Moreover, it was chosen by taking into account the residual plateau in the score error due to the interplay between $\eta$ and finite $M$ (the training-dataset size) used in this Section. Indeed, quick numerical tests suggest that the residual score error scales as $\sqrt{\eta/M}$, independently of $L$, and therefore does not influence the critical-slowing-down discussion.} The backward diffusion equation is integrated numerically using a fourth-order Runge--Kutta scheme with 1500 integration steps.\footnote{The number of integration steps is half the number of trained models because each Runge--Kutta step also requires evaluating the score at the midpoint of the corresponding time interval.}

\begin{figure}
    \centering
    \includegraphics[width=1\linewidth]{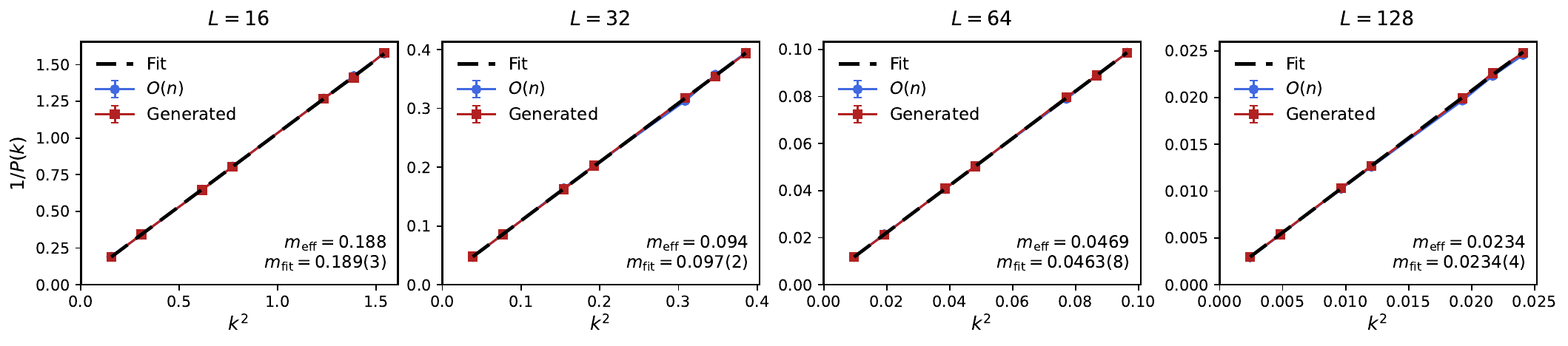}
    \caption{Low-$k$ regime of the power spectrum for real (blue) and generated (red) configurations. Fits to the latter using Eq.~\eqref{eq:fitPk} provide fitted masses, $m_{\mathrm{fit}}$, in quantitative agreement with the expected values, $m_\mathrm{eff} = 3/L$. \textbf{Setting:} $d=2$, $a=1$, 20000 configurations.}
    \label{fig:masses_fits}
\end{figure}

We first consider systems of sizes $L=16,\,32,\,64$ and $128$, with progressively smaller effective masses, $m_{\mathrm{eff}}=3/L$. We use 175, 200, 225, and 250 training epochs for $L=16,\,32,\, 64,$ and $128$, respectively, increasing the number of epochs linearly for each doubling of the system size, in conformity with the $\log L$ scaling of \sectionref{sec:twolayers}. %
For both the target and generated ensembles, the averaged power spectrum,
\begin{equation}\label{eq:powerspectrum}
 P(k)=\langle |\tilde{\varphi}(\vec{k})|^2\rangle,
\end{equation}
at low $k$ is shown in \figureref{fig:masses_fits}. Fits to
\begin{equation}
\label{eq:fitPk}
P(k)\simeq A/(k^2+m_{\mathrm{eff}}^2),
\end{equation}
provide an independent estimate of the effective mass. %
Results are numerically indistinguishable from target values, thus showing that the generated configurations correctly reproduce the system behavior upon approaching criticality.

\begin{figure}
    \centering
    \includegraphics[width=1\linewidth]{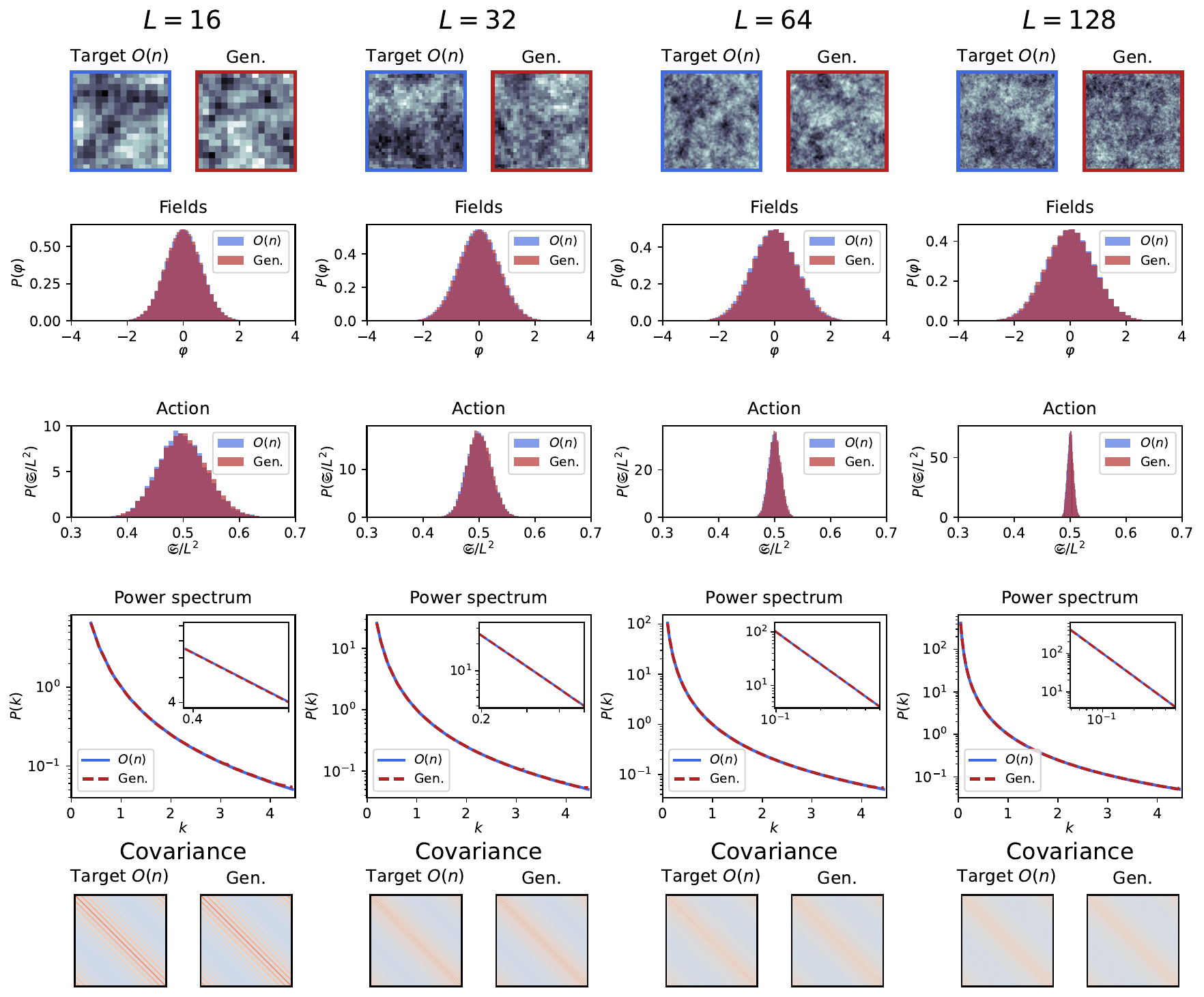}
    \caption{Generated configurations at $m_\mathrm{eff}=0$ of the $O(n)$ model in the limit $n\rightarrow\infty$ for $L=16, 32, 64, 128$. \textbf{Top row:} Sample configurations drawn using Eq.~\eqref{eq:GB} (blue frames) and generated via the diffusion model (red frames). \textbf{Middle rows:} Comparison between real and generated configurations of the distribution of a single field component, $P(\varphi)\propto e^{-\varphi^2/[2\sigma^2(L)]}$, where the variance $\sigma^2(L)$ depends only weakly on $L$; the action $\mathfrak{S}$, Eq.~\eqref{eq:lambda_action}; and the power spectrum, $P(k)=\langle|\tilde{\varphi}(\vec{k})|^2\rangle_{|\vec{k}|=k}$ (the inset corresponds to a zoom-in in the low-$k$ region in log-log scale). \textbf{Bottom row:} Covariance matrices of the real and generated distributions. All observables were computed using 20000 configurations. \textbf{Setting:} $d=2$, $m_\mathrm{eff}=0$, and $a=1$.}
    \label{fig:complete}
\end{figure}

We next consider several observables measured on similarly generated configurations at $m_{\mathrm{eff}}=0$ in \figureref{fig:complete}. %
In short, results from generated configurations are indistinguishable from theoretical expectations.

\section{Discussion}\label{sec:conclusions}

We have investigated diffusion models as generative tools for configurations of the $O(n)$ model in the limit $n \to \infty$, where it becomes Gaussian and analytically tractable. In this setting, the exact score admits a closed-form expression that can be represented by a particularly simple neural network architecture, thus placing the training dynamics of diffusion models on firm theoretical ground. Within this controlled framework, a clear picture emerges: as the system approaches criticality, training the score becomes increasingly difficult, exhibiting a pronounced slowing down in training (\gls{csdt}) that mirrors the \gls{csd} of a standard local dynamics. This effect also impacts generation, with errors in the learned score propagating to the sampling process and leading to the same characteristic scaling behavior. In this sense, the diffusion model faithfully inherits the dynamical bottlenecks of the physical system it is trained to reproduce.

This behavior, however, is \emph{not} universal across architectures. In particular, overparameterizing the score network through the introduction of a second linear layer fundamentally alters the training dynamics, leading to a much more favorable scaling of the training time. The training dynamics then become well-conditioned. However, while neural networks can mitigate \gls{csd} relative to standard simulation methods, they introduce a computational overhead that could, in principle, neutralize those benefits or even increase the overall computational complexity. To address this limitation, we demonstrate that an architecture in which convolutions are implemented in Fourier space provides favorable overall scaling of the computational complexity.

Taken together, these results provide a coherent picture of how architectural choices interact with the intrinsic dynamics of diffusion models. They show that while \gls{csd} is a natural consequence of the underlying physical structure, it is not an unavoidable limitation: appropriate parameterizations can eliminate its impact on training and generation.

These results also open up a number of research directions. The formal analysis could be extended beyond the Gaussian $O(n\rightarrow\infty)$ model studied here. For instance, one could consider the $\varphi^4$ theory in Eq.~\eqref{eq:landau} or finite-$n$ models by expanding perturbatively around the Gaussian limit, or tackle other systems for which the exact score is known, such as the Curie--Weiss model, thus extending the analysis of Ref.~\cite{BiroliMezard2023} to the training process. Studying these systems, in which, at variance with the case studied here, it is possible to explore the ferromagnetic phase, would allow an investigation of the behavior of diffusion models under symmetry breaking. This would also make it possible to investigate the interplay between training and speciation times~\cite{biroli2024dynamical}. Studying a broader array of models could further provide currently lacking physical intuition into why overparameterization with two layers proves so useful in the setting studied here.

More specifically, moving away from the Gaussian case raises the question of how much of the observed phenomenology survives in non-Gaussian settings. On the one hand, as noted in \sectionref{sec:summary_onelayer}, the ill-conditioning of the two-point correlation function across spatial scales persists at any continuous phase transition (with deviations from the Gaussian setting modifying the critical power law via the anomalous dimension). Thus, \gls{csdt} persists when single-layer linear models are used on these distributions (and, correspondingly, is overcome by two-layer linear models). On the other hand, as soon as the target distribution is non-Gaussian, the exact score ceases to be linear, so the mechanism described in this Chapter does not carry over exactly. For these distributions, linear networks are no longer sufficiently expressive, and nonlinear scores are therefore required. 

Introducing nonlinearities qualitatively complicates the training dynamics: activation functions mix different Fourier modes under gradient descent, breaking the exact mode-by-mode decoupling exploited here and making the loss landscape more nonconvex. Nonetheless, because the broad spread of input covariance eigenvalues across spatial scales still enters the gradients and local curvature of the loss, standard gradient-based training of generic nonlinear networks is expected to suffer from a form of \gls{csdt} near criticality. Additionally, empirical evidence for normalizing flows on the $\varphi^4$ model~\cite{deldebbio2021} suggests that \gls{csdt} persists in this scenario. However, a proper description of the phenomenon remains to be understood. Its characterization, as well as an answer to whether overparameterization and the addition of multiple layers can help to remove any such \gls{csdt}, will be the subject of future work.

Strategies for weakening the \gls{csd} through a suitable choice of architecture could also be explored. While our Fourier architecture is simply a clever way of representing convolutions whose kernel spans the whole system, the usage of Fourier space could be extended beyond this simple setup. The theoretical analysis suggests that faster training could be achieved in Fourier space, thus providing additional weight to earlier suggestions to this effect \cite{Tivnan2023FourierDiffusion, masuki2025generative, chang2025flow}. Working in Fourier space could leverage strategies that are not available in real space, including the physics of the renormalization group \cite{masuki2025generative, singha2025multilevel}.
A more aggressive numerical approach could be to leverage existing insights to sample more complex models at criticality directly.

Finally, throughout this Chapter we have assumed that a training dataset sampled from the target distribution is available. In most sampling applications of interest, however, one only knows the energy function, and obtaining such a dataset is precisely the goal of the simulation. As discussed in \sectionref{sec:ml_training_methods}, this chicken-and-egg problem can be addressed through \acrlong{ga}. For this reason, in \chapterref{cha:paper_cw} we study \gls{ga} analytically. Since \gls{ga} relies on the \gls{mh} acceptance of the configurations proposed by the network, which requires evaluating the probability that the generative model assigns to each of them, autoregressive architectures, for which this probability is directly accessible, are better suited to this task than diffusion models. We therefore turn to the shallow \gls{made} architecture and apply it to the Curie--Weiss model.

\section*{Code availability}
The code and data for this Chapter are the companion material for Ref.~\cite{del2026critical} and are available at the Duke Research Data Repository \cite{duke_diffusion}.

\chapterwithsummary{Global annealing on the Curie--Weiss model}{We study analytically the application of the shallow \gls{made} architecture and \gls{ga} procedure to the Curie--Weiss model. Chapter based on \cite{del2025performance}.}\label{cha:paper_cw}
\section{Introduction}

\begin{rightsummary}[title=Technical summary]
    We study the \acrfull{ga} algorithm analytically for the Curie--Weiss model using a shallow autoregressive MADE. We derive the optimal network parameters and their training dynamics, and we analyze one step of \gls{ga} across the critical point. We show that \gls{csd} appears in the training process and that, once finite training costs are included, global neural-network moves are most effective when combined with local Monte Carlo updates.
\end{rightsummary}

As we discussed in \chapterref{cha:sm_models}, obtaining configurations of hard-to-sample systems, such as spin glasses, amorphous solids and proteins, is a challenging task with both theoretical and practical applications \cite{mezard1987spin, 10.23943/princeton/9780691147338.003.0007, charbonneau2023spin}. In the previous Chapter, we showed that a suitable choice of architecture can prevent critical slowing down from affecting the training of a generative model, in a setting in which a dataset of equilibrium configurations was available. We now turn to the more realistic case in which only the Hamiltonian is known, and study how the model can be trained in this setting through the \gls{ga} procedure.

We recall that the goal is to sample independent and identically distributed configurations from
the \gls{gb} distribution \eqref{eq:GB_distribution}, which we rewrite here for convenience:

\begin{equation}
    \PGB(\bs) = \frac{e^{-\beta \HH(\bs)}}{\mathcal{Z}(\beta)}
\end{equation}

\noindent where $\bs = \{\s_1,\dots,\s_N\}$ is a set of \new{$N$} Ising spins. In this Chapter, we will consider as our model of reference the \acrfull{cw} model that we introduced in \sectionref{sec:curie_weiss}.

We will use the \gls{cw} model as a benchmark for the \gls{ga} procedure described in \sectionref{sec:ml_training_methods}. We recall that in \gls{ga}, a set of $M$ configurations is progressively cooled to lower temperatures. At each step, starting from $M$ equilibrated configurations, a new series of configurations is generated using a neural network at a slightly lower temperature. The new configurations are equilibrated at the lower temperature, and the neural network is then retrained using the new equilibrated configurations as the starting point for the next step. \new{Since the neural network produces entirely new configurations, the annealing procedure includes moves that can, in principle, update all the spins. Hence, the term \textit{global}, to distinguish the updates from the single-variable local updates used for the local \acrfull{mh} moves of \sectionref{sec:mh_localmoves}.}
The original implementation of \gls{ga} \cite{mcnaughton2020boosting} did not include the local steps and relied only on global moves (akin to an importance sampling) to equilibrate the newly generated configurations. While this procedure is exact if the thermalization is carried out for long enough times, in practice the time taken to achieve equilibrium can be very long, due to imperfections in the training procedure, lack of expressivity of the generative model, and so on.

The work of Gabrié \textit{et al.} \cite{gabrie2022adaptive} has highlighted the importance of alternating global, \gls{nn}-assisted moves and standard local \gls{mc} moves. In \cite{gabrie2022adaptive}, the authors study the convergence properties of a \gls{nn}-assisted \gls{mc} procedure to a target distribution. They provide numerical examples and analytical computations highlighting the faster convergence to the target distribution when local moves are alternated with the \gls{nn}-based global ones. However, at variance with the standard \gls{ga} procedure, in Ref.~\cite{gabrie2022adaptive} no annealing in temperature is performed.
The additional empirical evidence presented in subsequent studies~\cite{hunt2024accelerating, mehdi2024enhanced} underscores the need for physical intuition and a clear theoretical framework, both of which remain elusive in the context of the \gls{ga} procedure.

\subsection{\new{Summary of results and outline of the Chapter}}

In this Chapter, we analyze the \gls{ga} procedure in an analytically treatable setting, specifically when it is performed using an autoregressive shallow  \gls{made} architecture and is applied to the simulation of the \gls{cw} model. In our analysis, \new{we support the claim that local moves are necessary also in the context of \gls{ga}}. \new{In particular, we focus on a single step of the \gls{ga} procedure starting from the critical temperature of the model. This choice is motivated by the fact that in the \gls{cw} model, this is the hardest temperature to work at, because the free energy at zero magnetization becomes locally flat (with vanishing first and second derivatives), which slows down equilibration. Immediately below, a pitchfork bifurcation happens, and two new states (the states with positive and negative magnetizations) appear. Being able to bypass the \gls{csd} and correctly identify and follow the new states that appear upon lowering the temperature is generally the bottleneck in any annealing procedure; therefore, testing the \gls{ga} at the critical temperature provides a good indication of the efficiency of the whole procedure.}

\new{More generally, this is an important first step towards understanding more complex systems, such as spin glasses, random optimization problems, and neural networks, in which flat directions in the (free) energy landscape play a very important role in the dynamical slowing down, especially in the low temperature region where a large number of states coexist \cite{cugliandolo1993analytical,ricci2010being,montanari2004cooling,folena2020rethinking,baldassi2021unveiling,ly2025optimization}.}

The main results are summarized in the box below.
\begin{mainresultsbox}
    \begin{itemize}[leftmargin=*, topsep=0pt]
        \item We give a full analytical description of the
        \new{shallow} \gls{made} architecture
        \new{(\sectionref{sec:optimal_weights}: Eq.~\eqref{eq:optimal_weights_simplified}
        and \figureref{fig:Jl_diffbeta})}
        and of its training dynamics
        \new{(\sectionref{sec:training_dynamics}:
        Eq.~\eqref{eq:training_solution} and
        \figureref{fig:comparison_approximation})}
        for the \gls{cw} model, both for finite system sizes
        and in the thermodynamic limit.
    
        \item We show that a phenomenon akin to \gls{csd}
        occurs in learning at the critical temperature of the model
        \new{(\sectionref{sec:training_dynamics}:
        Eq.~\eqref{eq:learning_rate})}, once again highlighting the
        special role played by this temperature as the bottleneck
        of the annealing procedure. This phenomenon mirrors the \gls{csdt} of \chapterref{cha:paper_diffusion}.
    
        \item \new{We study one step of the \gls{ga} procedure when
        lowering the temperature starting from the critical point.
        We show \new{(\sectionref{sec:perfectly_trained}:
        \figureref{fig:FPT_diffB})} that a perfectly trained network
        does not require local moves as long as the temperature step
        is sufficiently small, namely, if it scales as the inverse
        square root of the system size. Instead, local moves become
        beneficial when a finite training time is taken into account
        \new{(\sectionref{sec:non_perfectly_trained}:
        \figureref{fig:ratios_trainingtime})}.}
    
        \item We characterize the effectiveness of the \gls{ga}
        procedure relative to standard \gls{lmmc} in terms of
        first-passage times in magnetization space
        \new{(\sectionref{sec:comparison_vanilla}:
        \figureref{fig:com_vanilla})}.
    \end{itemize}
    \end{mainresultsbox}

In particular, this Chapter extends some of the results in Ref.~\cite{ciarella2023machine}, in which the shallow \gls{made} architecture was only studied in the $N \to \infty$ limit. Although an exact architecture for sampling according to the \gls{gb} distribution can be constructed~\cite{biazzo2023autoregressive}, we focus here on a shallow \gls{made} because it can be treated analytically also in the training \new{process. Since training plays a crucial role in practical applications involving complex systems with unknown exact parameters, studying the shallow \gls{made} architecture allows us to better control and analyze a setting that closely resembles real-world scenarios.}

This Chapter is organized as follows. In \sectionref{sec:made_description} we give a description of the shallow \gls{made} architecture applied to the \gls{cw} model. In particular, we first describe the simplified autoregressive model used in this Chapter (\sectionref{sec:made_descr}) and compute the optimal weights (\sectionref{sec:optimal_weights} and \sectionref{sec:thermodynamic}), and then characterize the training dynamics of the network under gradient flow (\sectionref{sec:training_dynamics}). In \sectionref{sec:first_passage_times_analysis}, we show how to compute the first-passage times in magnetization space for the different algorithms, and we use this in \sectionref{sec:results_cw} to compare the performance of the algorithms. We first consider \gls{ga} with a fully trained machine, with and without local \gls{mc} steps (\sectionref{sec:perfectly_trained}); then, we study how the scenario changes when one takes into account a finite training time (\sectionref{sec:non_perfectly_trained}); additionally we compare \gls{ga} with vanilla local \gls{mh} \gls{mc} (\sectionref{sec:comparison_vanilla}). In \sectionref{sec:away_criticality} we briefly discuss what happens away from criticality, in the paramagnetic and ferromagnetic phases.  Finally, in \sectionref{sec:conclusions_cw} we draw the conclusions for the Chapter.

\section{The MADE architecture for the Curie--Weiss model}
\label{sec:made_description}

\subsection{Definition of the architecture}\label{sec:made_descr}

We consider as our architecture of choice the shallow \gls{made}~\cite{germain2015made} considered in Ref.~\cite{ciarella2023machine} and described in \chapterref{cha:ml_sampling}. For clarity, we drop the subscript $\theta$ in the following.

We recall that the shallow \gls{made} we are considering parametrizes the probability as $P(\s_1)=1/2$ and, for $i>1$,
\begin{equation}
    P(\sigma_i \mid \bs_{<i}) = \frac{\exp\left( \sum_{j=1}^{i-1} W_{i\new{j}} \sigma_i \sigma_j \right)}{2 \cosh\left( \sum_{j=1}^{i-1} W_{ij} \sigma_j \right)}
\end{equation}
\new{where $W_{ij}$ are learnable weights. We make a further simplification, motivated by permutation invariance of the original model, that the weights are shared across each row, so that $W_{ij} = J_{i}$ and}
\begin{equation}
    \new{P(\sigma_i \mid \bs_{<i}) = \frac{\exp\left( \sum_{j=1}^{i-1} J_i \sigma_i \sigma_j \right)}{2 \cosh\left( \sum_{j=1}^{i-1} J_i \sigma_j \right)} = \frac{\exp(J_i \sigma_i M_{<i})}{2 \cosh(J_i M_{<i})},}
\end{equation}
where $M_{<i}(\boldsymbol{\sigma}_{<i}) = \sum_{j=1}^{i-1} \sigma_j$. This architecture corresponds to a \gls{nn} with a \new{single dense autoregressive} layer with shared \new{per-row} weights \new{(i.e., all the weights for each row are the same, so that, in practice, for each conditional probability one sums the previous input variables and then multiplies the sum by a single learnable weight)}, followed by a softmax activation function, and is fully specified by a set of $N-1$ weights $\underline{J} = (J_2,\cdots,J_N)$, \new{that is, a number of parameters linear in the system size}. \new{This setup differs from what is usually applied in deep learning, in which networks have a large number of parameters, a feature that seems to be connected to their ability to be trained to reach good generalization even in situations in which the loss is strongly nonconvex (the interested reader can refer to \cite{baldassi2021unveiling, ly2025optimization} and references therein). While the shallow \gls{made} architecture cannot leverage the properties of deep \glspl{nn}, the problem at hand is simple enough that this architecture is adequate~\cite{ciarella2023machine}.} \new{Moreover, as explained in \chapterref{cha:ml_sampling}, the best set of parameters of the model can be found by maximizing the likelihood of the training data and for this shallow \gls{made} applied to the \gls{cw} model this optimization can be written down explicitly, as we do in the next Section.}

\subsection{Optimal values of the weights}\label{sec:optimal_weights}

\begin{figure}[t]
    \centering
    \includegraphics[width=1\linewidth]{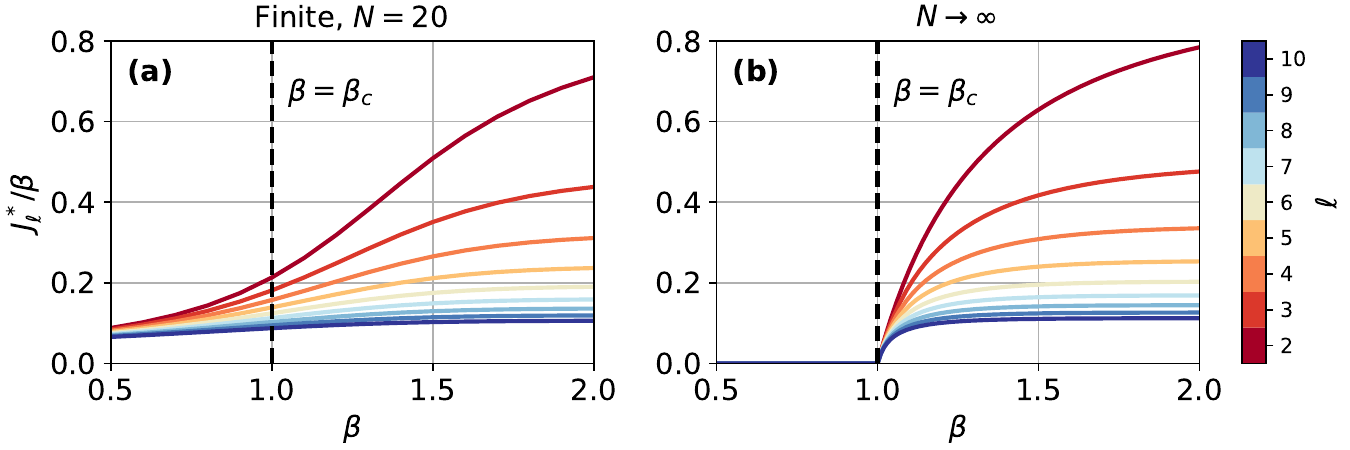}
    \caption{Behavior of the optimal couplings $J_\ell^*/\ell$ as a function of $\beta$ for $\ell \leq 10$. (a) Finite $N$, ($N = 20$), obtained solving Eq.~\eqref{eq:optimal_weights}. (b) Infinite $N$, obtained solving Eq.~\eqref{eq:optimal_weights_Ninf}.}
    \label{fig:Jl_diffbeta}
\end{figure}

In order to analyze the \gls{made} architecture described in \sectionref{sec:made_description}, let us start by introducing the cross entropy $S_c$ between $P_\text{GB}$ and $P_\text{MADE}$ for a set of weights $\underline{J}$, 
\begin{equation}\label{eq:KL_loss}
\begin{split}
    S_c(\underline{J}) &= - \sum_{\{\boldsymbol{\sigma}\}} P_\text{GB}(\boldsymbol{\sigma}) \log P_\text{MADE}(\boldsymbol{\sigma}) 
= - \sum_{\{\boldsymbol{\sigma}\}} P_\text{GB}(\boldsymbol{\sigma}) 
\log\left[ \frac12 \prod_{i=2}^N P(\sigma_i \mid \boldsymbol{\sigma}_{<i})\right] \\
&= N \log 2 - \sum_{i=2}^N
\sum_{\{\boldsymbol{\sigma}\}} P_\text{GB}(\boldsymbol{\sigma})
\left\{ J_i \sigma_i M_{<i} - \log[  \cosh(J_i M_{<i})]   \right\} \ .
\end{split}
\end{equation}
The sum over $\boldsymbol{\sigma}$ runs over all $2^N$ possible configurations of the system. 
Minimizing the cross entropy with respect to the $\ell$-th coupling $J_\ell$ yields:
\begin{equation}\label{eq:zero_gradient}
    \sum_{\{\boldsymbol{\sigma}\}} P_\text{GB}(\boldsymbol{\sigma}) \, M_{<\ell} \sigma_\ell = \sum_{\{\boldsymbol{\sigma}\}} P_\text{GB}(\boldsymbol{\sigma}) \, M_{<\ell} \tanh(J_\ell M_{<\ell}) \ .
\end{equation}
In the \gls{cw} model, the sum over the $2^N$ spin configurations can be reduced to a polynomial sum by rewriting
the \gls{gb} distribution $P_\text{GB}$ in Eq.~\eqref{eq:GB_distribution} with the \gls{cw} Hamiltonian in Eq.~\eqref{eq:HCW} via a Hubbard--Stratonovich transformation as:
\begin{equation}\label{eq:PGB_HS}
    P_\text{GB}(\boldsymbol{\sigma}) = \frac{1}{\hat{\mathcal{Z}}(\beta)}\int \dd h \, e^{-\frac{N h^2}{2\beta}} e^{h \sum_i \sigma_i} \ ,
\end{equation}
where $\hat{\mathcal{Z}}(\beta) = \mathcal{Z}(\beta)\sqrt{\frac{2 \pi \beta}{N}}$ is the new normalizing constant. Inserting this expression in Eq.~\eqref{eq:zero_gradient} one finds:\footnote{\new{The result follows from explicitly computing the sums over the spins $\geq \ell$ while rewriting the sums over spins $< \ell$ in terms of sums over the possible magnetizations.}}
\begin{equation}\label{eq:optimal_weights}
    \int \dd h \, e^{-\frac{N h^2}{2 \beta}} \sinh(h) \cosh^{N-\ell}(h) \, \Sigma_1(h)
    = \int \dd h \, e^{-\frac{N h^2}{2 \beta}} \cosh^{N-\ell+1}(h) \, \Sigma_2(h, J_\ell) \ ,
\end{equation}
where
\begin{equation}
    \Sigma_1(h) = \sum_{\substack{M = -(\ell-1) \\ M +=2}}^{\ell-1} \binom{\ell-1}{\frac{\ell - 1 - M}{2}} e^{h M } M
\end{equation}
and
\begin{equation}
    \Sigma_2(h, J_\ell) = \sum_{\substack{M = -(\ell-1) \\ M +=2}}^{\ell-1} \binom{\ell-1}{\frac{\ell - 1 - M}{2}} e^{h M} M \tanh(J_\ell M) \ ,
\end{equation}
and the magnetization $M$ increases in steps of 2 in the sums.
Note that with some manipulations, Eq.~\eqref{eq:optimal_weights}
can be simplified to\footnote{\new{The simplification comes from the fact that the sum that defines $\Sigma_1$ can be computed explicitly and yields:}
\begin{equation*}
    \new{\Sigma_1(h) = \sum_{\substack{M = -(\ell-1) \\ M +=2}}^{\ell-1} \binom{\ell-1}{\frac{\ell - 1 - M}{2}} e^{h M } M = \sum_{k=0}^{\ell-1}\binom{\ell-1}{k}e^{h(\ell-1-2k)}(\ell-1-2k) = 2^{\ell-1}(\ell-1)\cosh^{\ell-2}(h)\sinh(h).}
\end{equation*}
}
\begin{equation}\label{eq:optimal_weights_simplified}
    2^{\ell-1}(\ell-1)\int \dd h \, e^{-\frac{N h^2}{2 \beta}} \sinh^2(h) \cosh^{N-2}(h)
    = \int \dd h \, e^{-\frac{N h^2}{2 \beta}} \cosh^{N-\ell+1}(h) \, \Sigma_2(h, J_\ell) \ .
\end{equation}
The latter equations involve a single integral and a sum over a linear number of terms in $N$, and can thus be solved numerically to find the optimal values of the weights $J_\ell$. An example of the behavior of $J_\ell$ as a function of $\beta$ is shown in \figureref{fig:Jl_diffbeta}a.

\subsection{Thermodynamic limit}\label{sec:thermodynamic}

In the $N \to \infty$ limit the integrals over $h$ can be evaluated using the Laplace method, and Eq.~\eqref{eq:optimal_weights} reduces to
\begin{equation}\label{eq:optimal_weights_Ninf}
    \Sigma_2(h^*, J_\ell) = \Sigma_1(h^*) \tanh(h^*)\ ,
\end{equation}
where $h^*$ is the solution of the saddle-point equation
\begin{equation}\label{eq:hstar}
    h^* = \beta \tanh(h^*) \ .
\end{equation}
Notice that we can consider just the positive solution for $h^*$, since taking into account the negative one simply yields additional factors of two on both sides of the equations.
These results match the equations derived in Ref.~\cite{ciarella2023machine} for the $N \to \infty$ limit. 
An example of the behavior of the weights in the infinite-$N$ limit is shown in \figureref{fig:Jl_diffbeta}b.

\begin{figure}
    \centering
    \includegraphics[width=1\linewidth]{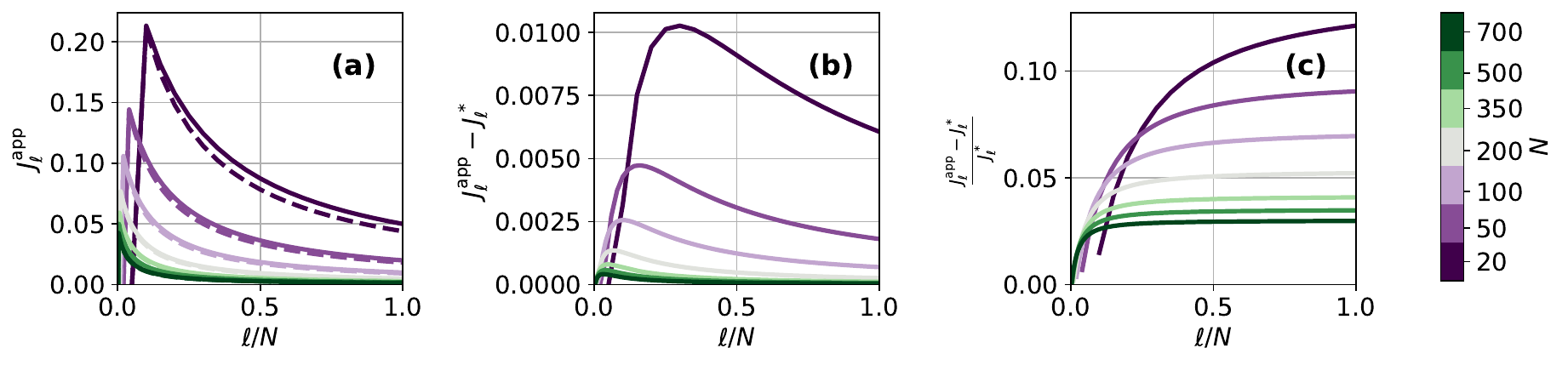}
    \caption{Comparison \new{at $\beta = \beta_c = 1$} of the approximated couplings $J^\text{app}_\ell$ as found by solving Eq.~\eqref{eq:small_Jl} with the exact ones. (a) $J^\text{app}_\ell$ (dashed) compared with the exact $J^*_\ell$ (full). (b) Absolute error $J^*_\ell-J^\text{app}_\ell$. 
    (c) Relative error $(J^*_\ell-J^\text{app}_\ell)/J^*_\ell$.}
    \label{fig:approximation}
\end{figure}

For $\beta \leq \beta_c = 1$,
Eq.~\eqref{eq:hstar} only admits the $h^* = 0$ solution. As a consequence, $J_\ell = 0$ $\forall \ell$, i.e., for $N \to \infty$ all the weights vanish. We can then try a small $J_\ell$ approximation of Eq.~\eqref{eq:optimal_weights} at finite $N$. At first order, this yields the equation:
\begin{equation}\label{eq:small_Jl}
    J^\text{app}_\ell = \frac{\int_{-\infty}^{\infty} \exp\left(-\frac{N}{2\beta} h^2\right) \cosh^{N-2}(h) \sinh^2(h)  \, \dd h}{\int_{-\infty}^{\infty} \exp\left(-\frac{N}{2\beta} h^2\right) \cosh^{N-2} (h)\left( (\ell-2)\sinh(h)^2 + \cosh(h)^2 \right ) \, \dd h} .
\end{equation}
A comparison between the approximated weights and the exact ones is shown in \figureref{fig:approximation}.
In the following Section, we study how the weights of the model are learned during training.

\subsection{Training dynamics}\label{sec:training_dynamics}

We now describe the training dynamics of the network. We give an analytical description by writing the \gls{gd} equations in terms of the full \gls{gb} distribution, corresponding to training on an infinitely large dataset. These results are compared with numerical simulations performed on large but finite datasets of equilibrated configurations, using a \texttt{PyTorch} implementation of the \gls{made}, trained on the empirical binary cross entropy with full batch \gls{gd}. This comparison allows us to show that the theory correctly explains the behavior observed in the simulations, which are performed in a more realistic setting than one with access to the full distribution, namely, maximum-likelihood training on a finite dataset, as is done in \gls{ga}. In this way, the comparison bridges theory and numerics.

We consider a \gls{gd} training dynamics, taking as a loss the cross entropy defined in Eq.~\eqref{eq:KL_loss}. Then, the update rule of the parameters can be written as:
\begin{equation}\label{eq:update_weights}
    J_\ell^{(t+1)} = J_\ell^{(t)}-\eta_\ell\nabla_\ell S_c(\underline{J}^{(t)}) \ ,
\end{equation}
where $\eta_\ell$ is the learning rate for the $\ell-$th weight and the gradient is:
\begin{equation}
    \begin{aligned}
    \nabla_\ell S_c(\underline{J})
    &=
    \frac{2^{N-\ell}}{\mathcal{Z}(\beta)}
    \sqrt{\frac{2N}{\pi\beta}}
    \int_{-\infty}^{\infty} \dd h\,
    e^{-\frac{Nh^2}{2\beta}}
    \cosh(h)^{N-\ell}
    \\
    &\quad\times
    \sum_{\substack{M=-(\ell-1) \\ M\,{+}{=}\,2}}^{\ell-1}
    \binom{\ell-1}{\frac{\ell-1-M}{2}}
    e^{hM}M
    \left[
    \cosh(h)\tanh(J_\ell M)-\sinh(h)
    \right] \, .
    \end{aligned}
    \end{equation}
Note that because the cross entropy is a sum of terms, each involving a single weight, the gradient $\nabla_\ell S_c(\underline{J})$ depends only
on $J_\ell$ and the gradient descent dynamics of different weights are decoupled.

\begin{figure}[t]
    \centering
    \begin{tikzpicture}
        \node[anchor=south west, inner sep=0] (img) {\includegraphics[width=0.7\linewidth]{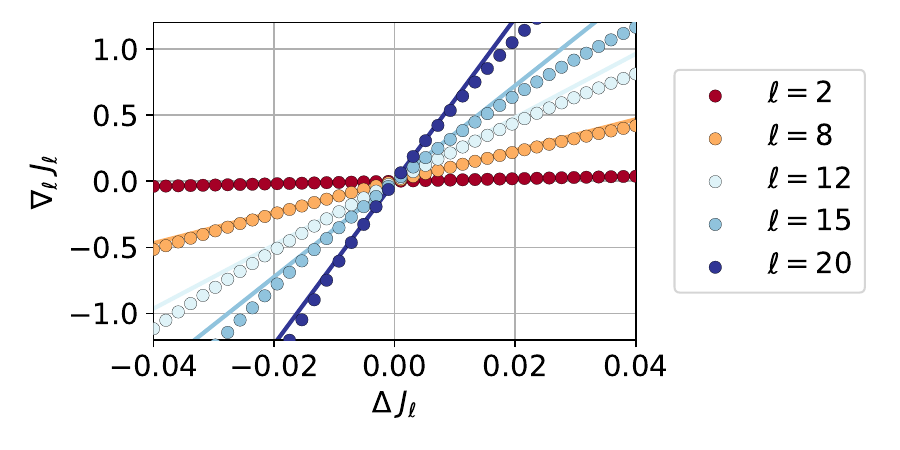}};
        \begin{scope}[x={(img.south east)}, y={(img.north west)}]
            \fill[white] (0.025,0.50) rectangle (0.073,0.70);
            \node[rotate=90, inner sep=0, font=\footnotesize] at (0.049,0.594) {\sffamily $\nabla_{\ell}\,\textit{S}_{\textit{c}}$};
        \end{scope}
    \end{tikzpicture}
    \caption{Comparison between the gradients obtained by linearizing around the optimal solution $J_\ell^*$ (full lines) and the gradients computed using \texttt{PyTorch} backpropagation on a large dataset (data points) as a function of the distance from the optimal couplings, $\Delta J_\ell = J_\ell-J^*_\ell$. Details: $N = 20$ spins, $\beta = 1$, the dataset is made of $5 \cdot 10^6$ configurations obtained by starting at infinite temperature and then performing 30 \gls{mcs} at $\beta = 1$.}
    \label{fig:gradients}
\end{figure}

In the continuous time limit (gradient flow), Eq.~\eqref{eq:update_weights} reads:
\begin{equation}\label{eq_GD_continuous}
    \dot{J}_\ell = -\eta_\ell \nabla_\ell  S_c(\underline{J}) \ .
\end{equation}
The gradient can be linearized around the solution $J_\ell^*$ of Eq.~\eqref{eq:optimal_weights}, yielding:
\begin{equation}\label{eq:linearized_Jstar}
    \dot{J}_\ell = -\eta_\ell \Delta J_\ell\mathrm{H}_\ell(J^*_\ell)  \ ,
\end{equation}
where $\Delta J_\ell = J_\ell-J^*_\ell$ is the difference with respect to the optimal couplings and $\mathrm{H}_\ell$ is the second derivative of the cross
entropy, given by:
\begin{equation}\label{eq:Hessian_Jstar}
\mathrm{H}_\ell(J_\ell) = \frac{2^{N - \ell}}{\mathcal{Z}(\beta)} 
\int_{-\infty}^{\infty} \dd h \, 
e^{-\frac{N h^2}{2 \beta}} 
\sqrt{\frac{2 N}{\pi \beta}} \, 
\cosh(h)^{N - \ell + 1}
\sum_{\substack{M = -(\ell - 1) \\ M += 2}}^{\ell - 1} 
\binom{\ell - 1}{\frac{\ell - 1 - M}{2}} 
e^{h M} \, M^2 \, \text{sech}^2(J_\ell M) \ .
\end{equation}
A comparison between the linearized gradient and the true gradient is shown in \figureref{fig:gradients}, highlighting the very good agreement between the two. 

\begin{figure}[t]
    \centering
    \includegraphics[width=0.6\linewidth]{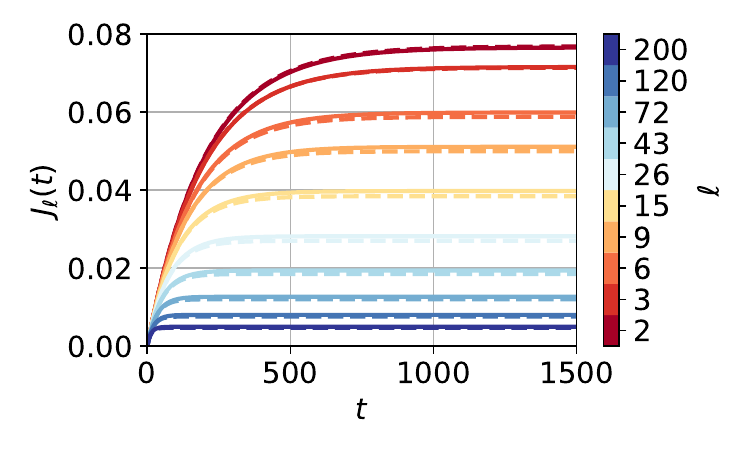}
    \caption{Comparison between the training of the weights obtained by the approximation in Eq.~\eqref{eq:training_solution} (full lines) and the training performed numerically using \texttt{PyTorch} over a large dataset. Details: $N = 200$ spins, $\beta = 1$, the dataset is made of $5 \cdot 10^6$ configurations obtained by starting at infinite temperature and then performing 30 \gls{mcs} at $\beta = 1$, learning rate $\eta_\ell = 1/[N(\ell-1)]$.}
    \label{fig:comparison_approximation}
\end{figure}

Unfortunately, this approach is not easily tractable analytically. Instead, for $\beta \leq \beta_c=1$, we can consider the small $J^*_\ell$ approximation and linearize around zero. By linearizing Eq.~\eqref{eq_GD_continuous} (in the small $J^*_\ell$ approximation), one finds:
\begin{equation}
    \dot{J}_\ell = \eta_\ell \left [ \< M_{<\ell}\sigma_\ell \>- \mathrm{H}_\ell(0)J_\ell \right] = \eta_\ell \left [ (\ell-1) c_N- \mathrm{H}_\ell(0)J_\ell \right] \ ,
\end{equation}
where $\mathrm{H}_\ell(0)$ has now the simple form:
\begin{equation}
    \mathrm{H}_\ell(0) = (\ell-1) \left [ 1+(\ell-2)c_N\right],
\end{equation}
and $c_N$ is the two-spin correlation function $c_N = \<\sigma_i \sigma_j\>$, $i \neq j$ between any two different spins,
\begin{equation}
    c_N = \<\sigma_i \sigma_j\> = \frac{\displaystyle \int_{-\infty}^{\infty} e^{-\frac{N h^2}{2\beta}} \sinh^2(h) \cosh^{N-2}(h) \, \dd h}
     {\displaystyle \int_{-\infty}^{\infty} e^{-\frac{N h^2}{2\beta}} \cosh^N(h) \, \dd h} \ ,
\end{equation}
which decays as $1/N$ for $T > 1$ and as $1/\sqrt{N}$ at $T = 1$.
The latter approximation allows for the training dynamics to be solved explicitly:
\begin{equation}\label{eq:training_solution}
J_\ell(t) = c_N \tau_\ell(\ell-1)\left [1-e^{-\frac{\eta_\ell t}{\tau_\ell}} \right] \ ,
\end{equation}
where the characteristic time $\tau_\ell$ is simply the inverse of the Hessian, $\tau_\ell = 1/\mathrm{H}_\ell(0)$, and $\eta_\ell$ is the learning rate. Notice that the prefactor $J^\text{app}_\ell = c_N \tau_\ell(\ell-1) = c_N/(1+(\ell-2)c_N)$ corresponds exactly to the small $J_\ell$ approximation derived in Eq.~\eqref{eq:small_Jl}.
While this argument can probably be made more rigorous, e.g. using the Polyak–Łojasiewicz inequality, we instead verify the correctness of this assumption numerically in \figureref{fig:comparison_approximation}, finding an excellent agreement between the exact and approximate solutions.

\begin{figure}[t]
    \centering
    \includegraphics[width=1\linewidth]{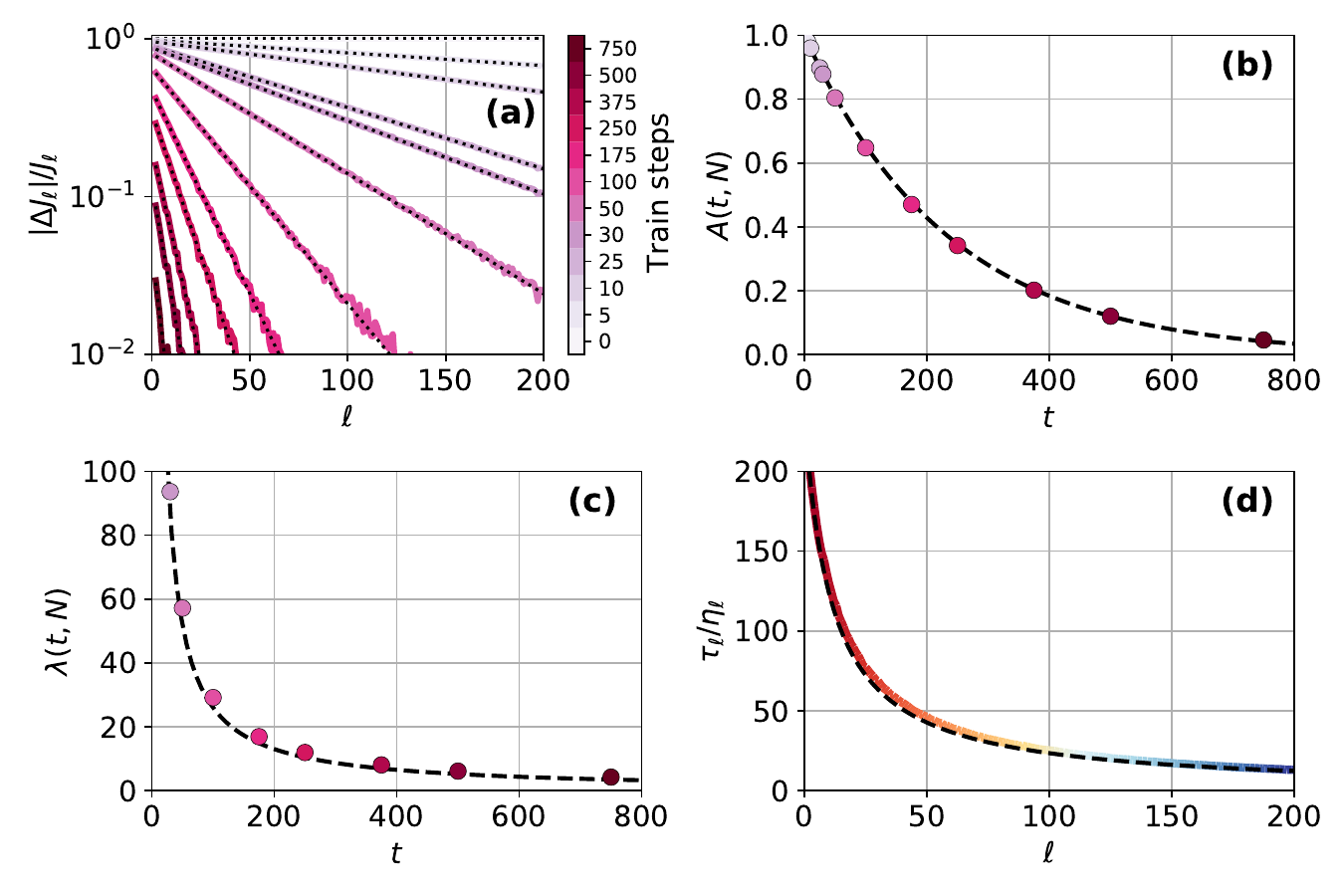}
    \caption{Comparison between theory and numerical results for different quantities. The data used come from the same training of \figureref{fig:comparison_approximation}.
    (a) Relative error $|\Delta J_{\ell}|/J_{\ell}$ plotted as a function of $\ell$, together with an exponential fit  to the form $Ae^{-\frac{\ell}{\lambda}}$ (dashed black lines). (b,c) The values of the fitted parameters $A$ and $\lambda$ (data points) are compared with those derived from the theory (dashed black lines). (d) The effective timescale $\hat\tau_\ell =\tau_\ell/\eta_\ell$, obtained fitting the relative error as $\frac{|\Delta J_\ell|}{J_\ell} = e^{-\frac{t}{\hat\tau_\ell}}$, is compared to the prediction from the theory.}
    \label{fig:different_quantities}
\end{figure}

Equation \eqref{eq:training_solution} allows us to predict several important trends:
\begin{itemize}
    \item the relative error vanishes exponentially in time, as $\frac{|\Delta J_\ell|}{J_\ell^\mathrm{app}} = e^{-\frac{\eta_\ell t}{\tau_\ell}}$;
    \item if $\eta_\ell = 1/[N(\ell-1)]$, a choice of the learning rate that guarantees convergence (see the following discussion) and comes from our \texttt{PyTorch} implementation of the network, then 
    $\frac{|\Delta J_\ell|}{J^\mathrm{app}_\ell} = e^{ - \frac{1+(\ell-2)c_N}{N} t }=
    A(t, N)e^{-\frac{\ell }{\lambda(t,N)}}$, where $\log A(t, N) = \frac{t}{N}(2c_N-1)$ and $\lambda(t, N) = \frac{N}{t c_N}$; hence, the relative error also vanishes exponentially in $\ell$ at fixed time;
    \item again, if $\eta_\ell = 1/[N(\ell-1)]$, then the effective time scale is $\hat\tau_\ell = \frac{\tau_\ell}{\eta_\ell}  =\frac{N}{1+(\ell-2)c_N}$.
\end{itemize}
These predictions are verified in \figureref{fig:different_quantities}.

Notice that Eq.~\eqref{eq:training_solution} requires one to specify the learning rate $\eta_\ell$ for weight $\ell$. From a discretization of the gradient flow Eq.~\eqref{eq_GD_continuous}, noticing that in \gls{gd} one performs a single discrete step at each time so that the minimum increment in $t$ is one, it follows that the learning rate must be taken as
\begin{equation}\label{eq:prescription_LR}
    \eta_\ell \sim \tau_\ell = 1/\mathrm{H}_\ell(0) \ .
\end{equation}
This result matches the known one for convex optimization problems~\cite{mehta2019high}. Indeed, this choice allows one to learn all the weights in a time $\mathcal{O}(1)$. However, this requires the knowledge of the Hessian, which is not usually known, and the choice in Eq.~\eqref{eq:prescription_LR} is therefore unrealistic. 

\begin{figure}
    \centering
    \includegraphics[width=0.6\linewidth]{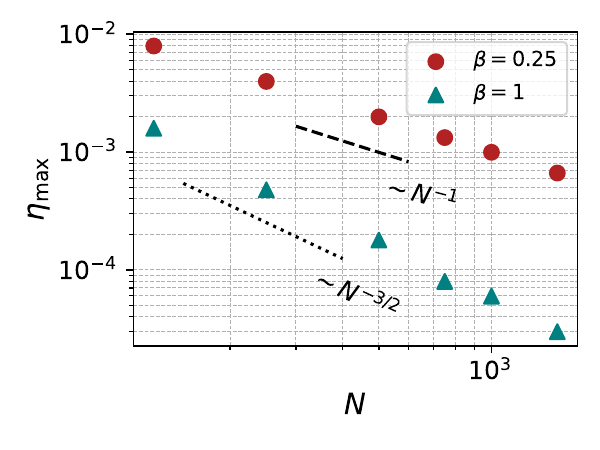}
    \caption{Maximum learning rate $\eta_{\max}$ as a function of system size $N$ at high temperature ($\beta = 0.25$) and at criticality ($\beta = 1$). The black segments highlight the scaling laws. The maximum learning rate is estimated by evaluating \gls{gd} convergence as follows: we start from zero couplings, perform two numerical \gls{gd} steps (using 50\,000 equilibrium configurations), and check whether the couplings remain positive (negative couplings after two \gls{gd} steps indicate that \gls{gd} does not converge). We then perform a bisection search to find the largest learning rate that still allows convergence.}
    \label{fig:maxeta_vs_N}
\end{figure}

In a more realistic implementation (at least for simple \gls{gd} optimization), which we therefore consider in the following, one would use a single learning rate $\eta$ for all the weights. Then, the prescription for smooth convergence in Eq.~\eqref{eq:prescription_LR} becomes
\begin{equation}\label{eq:learning_rate}
    \eta \leq \tau_N \sim \frac{1}{c_NN^2} \ ,
\end{equation}
because the learning rate must be smaller than the smallest timescale in order for all the weights to be able to converge. At the critical temperature $T = T_c$, since $c_N \sim\frac{1}{\sqrt{N}}$ (see, for instance, Ref.~\cite[Eq.~23]{deger2020lee}), 
we need $\eta \sim N^{-\frac{3}{2}}$, which is the learning rate we will consider in the following. Notice that, since the slowest timescale (corresponding to $\ell = 2$) is of order 1, the effective timescale to learn all the weights goes as $N^\frac{3}{2}$. On the other hand, for $T > T_c$ (that is, when we are no longer in the critical regime), $c_N \sim \frac{1}{N}$ and therefore the maximum learning rate that can be chosen goes as $\eta \sim \frac{1}{N}$, so that the timescale to learn all the weights is $\mathcal{O}(N)$ (see \figureref{fig:maxeta_vs_N}). Therefore, at criticality, proper training requires an additional factor $\sqrt{N}$ in training time. This factor is exactly the same that appears due to \gls{csd} (with exactly the same dynamical critical exponent) when performing the \gls{mh} Monte Carlo described in \sectionref{sec:mh_localmoves} \cite{bierkens2017piecewise}. So, in this setting, the hardness of sampling at criticality is instead transferred to the training.\footnote{Notice that we can rewrite the scaling of the learning rate around the critical temperature using a scaling function. In particular, we can write $\eta = N^{-3/2}f(\sqrt{N}\Delta T)$, where $\Delta T = T-T_c$, $f(0) = 1$ and $f(x) \sim x$ for $x \to \infty$. Therefore, the effect of criticality can be felt inside a window of size $1/\sqrt{N}$. As we will see in \sectionref{sec:perfectly_trained}, this is the natural scaling of the temperature steps in the annealing procedure, so one cannot avoid the critical region by simply taking a larger temperature step.} The mechanism that causes this slowing down in training is exactly the same described in \chapterref{cha:paper_diffusion}. It is interesting to see that the same effect arises for two different kinds of generative model applied to two different systems. However, as described in the previous Chapter, the generality of the phenomenon is still an open question.

We conclude this Section by expanding on the behavior away from criticality. In the paramagnetic phase, the couplings are small and vanishing in the thermodynamic limit, so the above analysis applies. Below the critical temperature, the optimal couplings $J^*_\ell$ do not vanish as $N \to \infty$ (see \figureref{fig:Jl_diffbeta}b), so the global linearization around $J_\ell = 0$ no longer holds. Still, one can linearize the dynamics close to the new optimum, $J^*_\ell(\beta)$. Indeed, in the context of \gls{ga} the network is not trained from scratch at each temperature, but is initialized at the weights learned at the previous inverse temperature. Thus, for a sufficiently small temperature step one can assume that the training dynamics is in the linearized regime.

In the ferromagnetic phase, $c_N \to (m^*)^2 = \mathcal{O}(1)$ and the Hessian at the optimum scales as $\mathrm{H}_\ell(J^*_\ell) \simeq (\ell - 1)^2 (m^*)^2\big[1 - (m^*)^2\big]$. Consequently, plain \gls{gd} with a single scalar learning rate requires $\eta \lesssim N^{-2}$, consistent with Eq.~\eqref{eq:learning_rate}, and the slowest weight ($\ell = 2$) converges in a time $\mathcal{O}(N^2)$, compared with $\mathcal{O}(N^{3/2})$ at $T_c$ and $\mathcal{O}(N)$ above $T_c$. Hence, with plain \gls{gd}, training becomes increasingly expensive as one enters the ordered phase. This additional cost, however, is due to the coexistence of the two states in the training data, which makes $c_N$ of order one, rather than to (critical) fluctuations. We expect therefore that it can be removed by a simple modification of the architecture, namely a mixture of two \glspl{made}, one for each state, each with biases and with inputs centered on the mean of the corresponding state, $M_{<\ell} - \< M_{<\ell} \>_\pm$. The timescales are then set by the connected correlations within each state, so that the training time is again $\mathcal{O}(N)$ in both the paramagnetic and ferromagnetic phases, while it remains $\mathcal{O}(N^{3/2})$ at criticality.

\section{Analysis of the first passage times}\label{sec:first_passage_times_analysis}

We are interested in the time taken by the system to generate a configuration of a given (absolute) magnetization. Therefore, we can consider the dynamics of the model in the space of (intensive) magnetizations, which can be described in terms of a simple one-dimensional Markov chain. Then, we consider the time required by the chain to first reach a magnetization equal to or greater (\new{possibly} in modulus) than a target magnetization. At fixed $\beta$, we take as the target magnetization the equilibrium magnetization, i.e., the solution $m^*$ of Eq.~\eqref{eq:m_CW}.

\new{We start by noting that} the average first-transition times $\tau_{m \to m^*}$ for going from a magnetization $m$ to a magnetization $m^*$ can be obtained using the set of self-consistent equations \cite{hunter2018computation}:
\begin{equation}\label{eq:first_passage}
    \tau_{m \to m^*} = 1 + \sum_{\hat{m} \neq m^*} \mathfrak{W}(m \to \hat{m}) \tau_{\hat{m} \to m^*}, \; \; \; \; \; m \neq m^* \ .
\end{equation}
If we call $\boldsymbol{\tau}$ the vector of the average first passage times (excluding the first passage time $m^* \to m^*$) and $\mathfrak{W}_{\setminus m^*}$ the matrix of the transition probabilities with the row and column corresponding to $m^*$ removed, we can rewrite the system in matrix form as:
\begin{equation}\label{eq:vectimes}
    (\mathbb{I}-\mathfrak{W}_{\setminus m^*}) \boldsymbol{\tau} = \mathbf{1} \ ,
\end{equation}
where $\mathbb{I}$ is the identity matrix and $\mathbf{1}$ is the vector of all ones. In practice, since we are interested in reaching magnetizations \new{$m \geq m^*$}, Eq.~\eqref{eq:first_passage} reduces to 
\begin{equation}\label{eq:transition_times}
    \tau_{m \to m^*} = 1 + \sum_{\hat{m} < m^*} \mathfrak{W}(m \to \hat{m}) \tau_{\hat{m} \to m^*} \ , \; \; \; \; \; m \neq m^* \ ,
\end{equation}
and therefore the size of the matrix that needs to be effectively inverted is smaller. \new{We will use signed magnetizations for the comparison with standard \gls{lmmc} in \sectionref{sec:comparison_vanilla}. In \sectionref{sec:perfectly_trained} and \sectionref{sec:non_perfectly_trained} we will use the absolute values instead. Equation \eqref{eq:transition_times} stays the same but in terms of absolute magnetizations $|m|$ instead of signed magnetizations $m$.}  \new{The  transition matrix in \eqref{eq:transition_times} is then further reduced by looking at the space of absolute magnetizations and, therefore, at the transition times to reach $|m| \geq |m^*|$}.

Notice that, if the matrix $\mathbb{I}-\mathfrak{W}_{\setminus m^*}$ is tridiagonal (as is the case for local single-spin-flip algorithms), Eq.~\eqref{eq:vectimes} can be solved in linear time, either by inverting the matrix \cite{usmani1994inversion, da2007eigenvalues}, or using Thomas' algorithm \cite{thomas1949elliptic, tian2024swpts}.

We point out that, as an alternative to the described procedure, one could also evaluate the equilibration time by looking at the second largest eigenvalue of the probability transition matrix (see \sectionref{sec:markov}). The advantage of looking at first passage times, however, is that if $m$ is not too large, one can work with an effective matrix that is smaller than the original one, thus making the computation easier. Moreover, first passage times starting from $m=0$ are closely related to the quantity relevant for \gls{ga}, namely the time needed to reach the new equilibrium state starting from configurations equilibrated at the previous temperature, whereas the equilibration time, as measured in terms of the second largest eigenvalue, is determined by the slowest-relaxing initial condition. We therefore use first passage times for the analysis in this Chapter. Other relaxation times are discussed in \appendixref{app:paper_cw}.

\begin{figure}[t]
    \centering
    \includegraphics[width=0.6\linewidth]{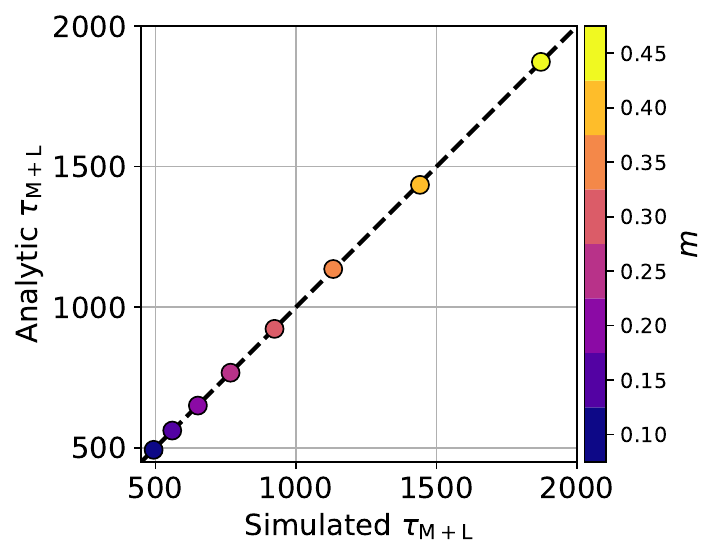}
    \caption{Comparison between the first-passage times \new{required for the procedure that alternates a global \gls{made} move and a local \gls{mcs}} to reach magnetization $m$ starting from zero magnetization, $\tau_\mathrm{M+L}$ \new{(where \gls{mplusl} denotes the combined dynamics)}. The values computed analytically are plotted versus those obtained numerically. Data are for $N = 200$ and $\beta = 1.1$. The averages are performed over $5 \cdot 10^4$ runs. Both times were multiplied by $2N$ to take into account the computational complexity of each move.}
    \label{fig:example_FPT}
\end{figure}

We consider three \gls{mc} schemes, in which:
\begin{itemize}
    \item only \gls{made} global steps are performed;
    \item only \gls{lmmc} steps are performed;
    \item a \gls{made} step is followed by one or more \gls{lmmc} sweeps.
\end{itemize}
We refer to the last scheme as \gls{mplusl}.
An example of a comparison of the first passage times obtained by the \new{analytical} procedure described above and those obtained by performing a simulation in the case in which a \gls{made} step is followed by one \gls{lmmc} sweep is shown in \figureref{fig:example_FPT}. \new{Just for this plot, we did not fix the target magnetization as the equilibrium one, but instead fixed $\beta=1.1$ and considered different values of $m$. We stress that it is possible to reach magnetizations larger than the equilibrium one since we are considering a finite-size system, so that the probability of reaching an arbitrarily large magnetization by a random fluctuation is always non-zero.}

The transition matrices obtained in the three cases are described in the following Sections.

\subsection{Local Metropolis Monte Carlo}

We recall from \sectionref{sec:mh_localmoves} that for the single-spin-flip Metropolis \gls{mc} one selects one spin at random and flips it with probability \eqref{eq:metropolis}:
\begin{equation}\label{eq:metropolis}
    \text{Acc}\left[\boldsymbol{\sigma} \rightarrow \boldsymbol{\sigma}'\right] = \min\left[1, e^{-\beta \Delta E}\right] \ .
\end{equation}
Let us consider a configuration with magnetization $m$ and suppose one randomly selects a spin $\sigma$. The change in energy if the spin is flipped is:
\begin{equation}\label{eq:diff_energy}
    \Delta E = -2\left(\frac{1}{N}-\sigma m \right) \ .
\end{equation}
If $m = 0$, $\Delta E < 0$ and the move is always accepted. When $|m| > 0$ and one selects a spin at random, the probability of it having a sign opposite to $m$ is $\frac{1-|m|}{2}$ (and that of having the same sign is $\frac{1+|m|}{2}$). Using this and equations \eqref{eq:metropolis} and \eqref{eq:diff_energy}, we can write the transition probability of the Markov chain, keeping in mind that, since the dynamic is local, jumps in magnetization only occur between configurations separated by $\Delta m = 2/N$:
\begin{equation}
    \begin{aligned}
    &\mathfrak{W}(m \to m') =
    \\
    &\begin{cases}
    \mathfrak{W}(m \to m - \frac{2}{N}) = \frac{1 + m}{2} \min[1, \exp\left( -2\beta \left( m - \frac{1}{N} \right) \right)], \\
    \mathfrak{W}(m \to m +\frac{2}{N}) = \frac{1 - m}{2} \min[1, \exp\left( 2\beta \left( m + \frac{1}{N} \right) \right)], \\
    \mathfrak{W}(m \to m) = 1-\frac{1 + m}{2} \min[1, \exp\left( -2\beta \left( m - \frac{1}{N} \right) \right)]-\frac{1 - m}{2} \min[1, \exp\left( 2\beta \left( m + \frac{1}{N} \right) \right)].
    \end{cases}
    \end{aligned}
    \end{equation}
Analogously, the transition matrix in the space of absolute magnetizations $|m|$ is:
\begin{equation}\label{eq:MarkovChain}
\mathfrak{W}(|m| \to |m'|) = 
\begin{cases}
\mathfrak{W}(0 \to \frac{2}{N}) = 1, & \text{for } |m| = 0, \\
\begin{cases}
\mathfrak{W}(|m| \to |m| + \frac{2}{N}) = \frac{1 - |m|}{2}, \\
\mathfrak{W}(|m| \to |m| - \frac{2}{N}) = \frac{1 + |m|}{2} e^{-2 \beta (|m| - \frac{1}{N})}, \\
\mathfrak{W}(|m| \to |m|) = 1 - \left( \frac{1 - |m|}{2} + \frac{1 + |m|}{2} e^{-2 \beta (|m| - \frac{1}{N})} \right),
\end{cases}
& \text{for } |m| > 0, \\
\mathfrak{W}(|m| \to |m'|) = 0, & \mathrm{otherwise}.
\end{cases}
\end{equation}
Interestingly, taking the $N \to \infty$ limit and requiring the probabilities of increasing and decreasing the magnetization to be equal yields:
\begin{equation}
    \frac{1 + |m|}{2} e^{-2 \beta |m|} = \frac{1 - |m|}{2} 
    \qquad \Leftrightarrow
    \qquad 
    |m| = \tanh \beta |m| \ ,
\end{equation}
which is the correct equation for the equilibrium magnetization in the \gls{cw} model, Eq.~\eqref{eq:m_CW}.

\subsection{MADE}

The transition matrix in the case of the \gls{made} can be written as:
\begin{equation}\label{eq:MarkovChainGlobal}
\mathfrak{W}(|m| \to |m'|) = 
\begin{cases}
p_\text{MADE}(|m'|) \min\left(1, \frac{\Omega(|m'|)\, p_\text{MADE}(|m|)}{\Omega(|m|)\, p_\text{MADE}(|m'|)} e^{\frac{\beta N}{2}(|m'|^2 - |m|^2)}\right)\ , & |m| \neq |m'| \ , \\
1 - \sum_{|m''| \neq |m|} \mathfrak{W}(|m| \to |m''|)\ , & |m| = |m'|\ ,
\end{cases}
\end{equation}
where $\Omega(|m|)$ is the degeneracy of state $|m|$ and $p_\text{MADE}(|m|)$ is the probability that the \gls{made} generates a configuration of magnetization $|m|$. The whole probability distribution can be computed in a time $\mathcal{O}(N^2)$ given the weights. The transition matrix for the signed magnetizations is similar and can be computed analogously.

\subsection{MADE and local Metropolis}

Finally, if we consider a global step followed by $k$ \gls{mcs}, the transition matrix $\mathfrak{W}_\text{M+L}$ will be simply given by the product
\begin{equation}
    \mathfrak{W}_\text{M+L} = \mathfrak{W}_\text{M}\mathfrak{W}_\text{L}^{kN},
\end{equation}
where $\mathfrak{W}_\text{L}$ and $\mathfrak{W}_\text{M}$ are the transition matrices defined in the previous Sections for the \gls{lmmc} and \gls{made}, respectively. In the following, we will always take $k = 1$ for simplicity.

In \sectionref{sec:results_cw}, we compare the first passage times for the different methods to determine which procedure is the fastest to reach the target magnetization.

\section{Application to global annealing}\label{sec:results_cw}

In order to assess the relevance of adding \gls{lmmc} to global \gls{nn}-assisted moves, we consider the following setting, which corresponds to a single temperature jump in the \gls{ga} procedure. 
We suppose that a \gls{nn} has been trained (either perfectly or not) at the critical temperature $T_c$ of the model, where the spontaneous magnetization is still zero.
Then, we want to use the \gls{nn} to perform
\gls{nn}-assisted \gls{mc} at a temperature $T<T_c$ below the critical temperature, at which
$m^* \neq 0$.
We compare the dynamics with global \gls{made} moves only (indicated by M for \gls{made}) with the dynamics with global \gls{made} moves and \gls{lmmc} (indicated by \gls{mplusl}),
and compare the time it takes for the two dynamics to reach 
equilibrium, i.e., to reach $m^*$.

\subsection{Perfectly trained MADE}\label{sec:perfectly_trained}

We first consider a perfectly trained \gls{made}, i.e., a \gls{made} with weights given by the solution to Eq.~\eqref{eq:optimal_weights} at the critical temperature $\beta_c=1$ (we recall that these weights are non-zero at finite $N$).
We then evaluate the times required to reach the absolute equilibrium magnetization $|m^*|$ given by Eq.~\eqref{eq:m_CW} at inverse temperature $\beta\geq \beta_c$ (i.e., below the critical temperature) starting from zero magnetization,  and we consider the ratio
\begin{equation}\label{eq:R}
    R = \frac{2 \tau_\text{M+L}}{\tau_\text{M}} \ ,
\end{equation}
where $\tau_\text{M}$ and $\tau_\text{M+L}$ are the average first passage times for the two procedures and the factor two takes into account the fact that performing both a global move and a \gls{mcs} takes approximately twice the number of operations as performing just a global move. Hence, $R>1$ indicates that the \gls{made} by itself is more efficient than \gls{mplusl}, while $R<1$ indicates that adding local moves is beneficial.

\begin{figure}[b]
    \centering
    \includegraphics[width=1\linewidth]{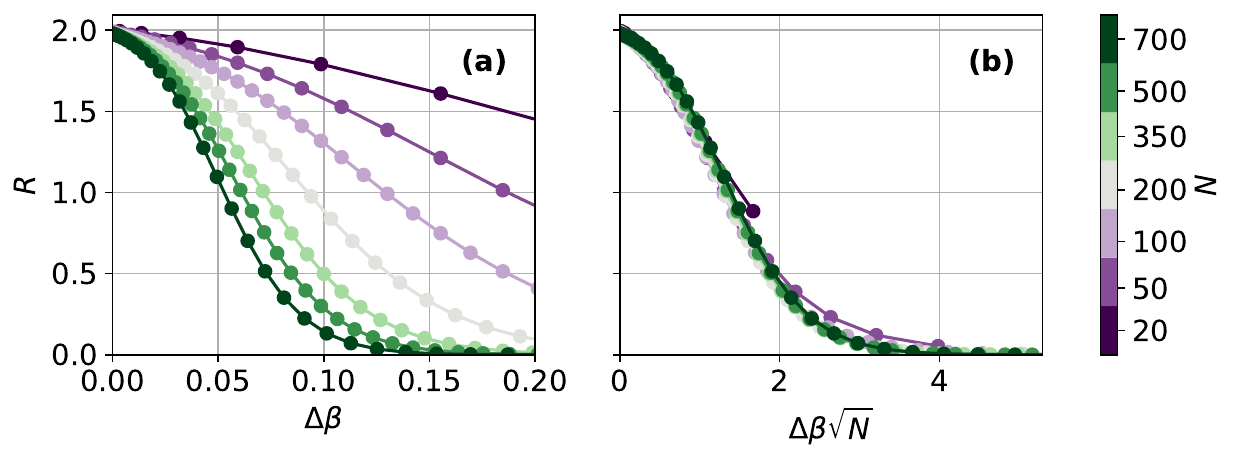}
    \caption{Ratio $R$ of first passage times as a function of $\Delta \beta = \beta -\beta_c$ (a) and of $\Delta \beta \sqrt{N}$ (b).}
    \label{fig:FPT_diffB}
\end{figure}

We first show in \figureref{fig:FPT_diffB} the results for different $\beta$. The curves start at $R = 2$ for $\Delta \beta = \beta - \beta_c \simeq 0$, signaling that the perfectly trained \gls{nn} is good enough to generate the target magnetization even on its own, without the need for local \gls{mc} steps. Because the \gls{nn} is good enough to generate configurations with the desired magnetization, adding \gls{lmmc} on top of the global moves only adds to the computational time. Upon increasing $\Delta \beta$, as the machine is used at temperatures that are further away from the one at which it was trained, $R$ drops and it becomes increasingly necessary to add \gls{lmmc}. The transition between these two regimes, however, moves to lower $\Delta \beta$ as $N$ increases. In particular, as shown in \figureref{fig:FPT_diffB}b, the curves collapse when plotted as a function of $\Delta \beta \sqrt{N}$. Therefore, as long as the temperature step is chosen as $\Delta\beta = b/\sqrt{N}$ with $b$ small enough, a typical annealing schedule in practical applications, adding \gls{mc} moves is actually not helpful. However, already for $b \gtrsim 1.5$ (which is not an uncommon choice), the \gls{lmmc} clearly improves the performance of the \gls{made}.
Moreover, this analysis does not take into account the (non-negligible) computational cost of training the \gls{made}. Considering also the training time, the scenario changes, as we show in the following Section.

\subsection{Partially trained MADE}\label{sec:non_perfectly_trained}

We now turn to the case in which the \gls{made} is not already pre-trained and all the weights are initialized to zero.  This setting introduces a tradeoff in the training time: on the one hand, longer training is computationally more expensive; on the other hand, untrained weights make the performance worse (e.g. at initialization all weights are zero and the \gls{made} simply extracts one configuration uniformly at random from the $2^N$ possible ones).
While it is unclear, \textit{a priori}, which is the optimal training time $t$,  we can track the evolution of the weights as a function of the number of training steps using Eq.~\eqref{eq:training_solution} and compute the average first passage times as in the previous Section.
Following the discussion in \sectionref{sec:training_dynamics}, we fix the learning rate $\eta = N^{-\frac{3}{2}}$. 

\begin{figure}
    \centering
    \includegraphics[width=1\linewidth]{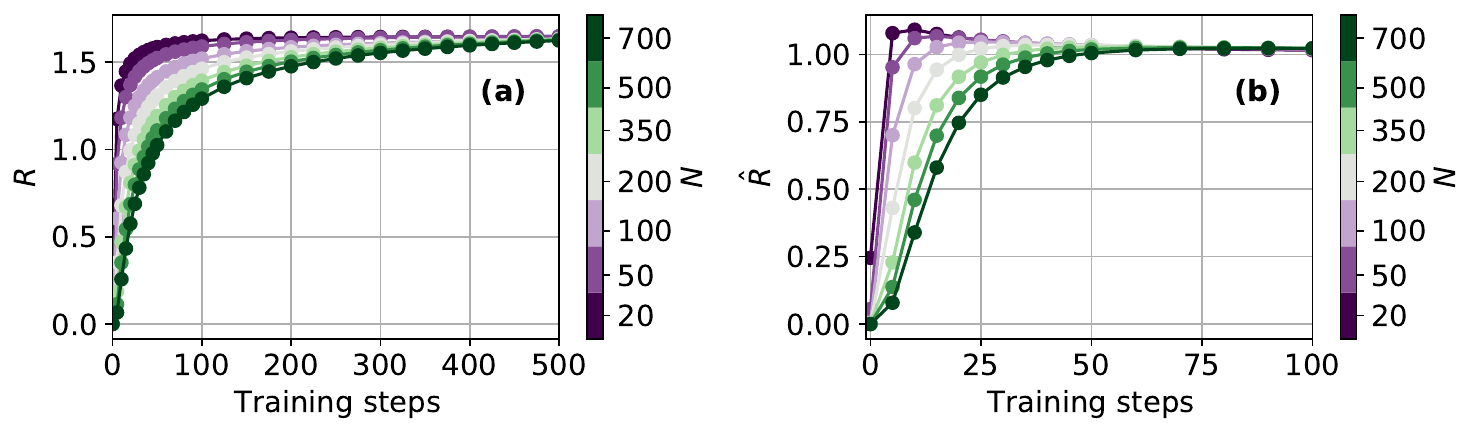}
    \caption{(a) Ratios of the average first passage time $R$ (not taking into account training) and (b) $\hat{R}$ (taking into account training) at $\Delta \beta = b/\sqrt{N}$ with $b = 0.5$. The learning rate is fixed to $\eta = N^{-\frac{3}{2}}$.}
    \label{fig:ratios_trainingtime}
\end{figure}

We plot $R$ at fixed $b=0.5$ as a function of the training time in \figureref{fig:ratios_trainingtime}a. 
From \figureref{fig:FPT_diffB}b, for $b=0.5$ we expect $R_\infty\sim 1.6$ at infinite training time, which is confirmed by \figureref{fig:ratios_trainingtime}a.
We see that, at finite training time, the performance of the \gls{made} alone deteriorates with respect to \gls{mplusl}, i.e., $R<R_\infty$. 
This phenomenon is even more evident in \figureref{fig:ratios_trainingtime}b, where we considered a modification of Eq.~\eqref{eq:R} that takes into account the training time $T_t$ (considering that each epoch takes $\sim N$ steps), i.e., 
the ratio
\begin{equation}
    \hat{R} = \frac{2 \tau_\text{M+L} + T_t}{\tau_\text{M} + T_t} \ .
\end{equation}
Performing \gls{lmmc} helps, because it gives a huge hand when \gls{made} is not trained enough, and even when \gls{made} is good enough to be used alone, the addition of the training time adds an overhead that dominates over the additional cost of performing \gls{lmmc}, so that the ratio remains always close to one or below.

We thus conclude that, if one has equilibrated at the critical temperature and wants
to equilibrate within one of the two states that appear just below it, \gls{mplusl} is generically more efficient than \gls{made} alone.

\subsection{Comparison with local Metropolis Monte Carlo}
\label{sec:comparison_vanilla}

\begin{figure}[t]
    \centering
    \includegraphics[width=1\linewidth]{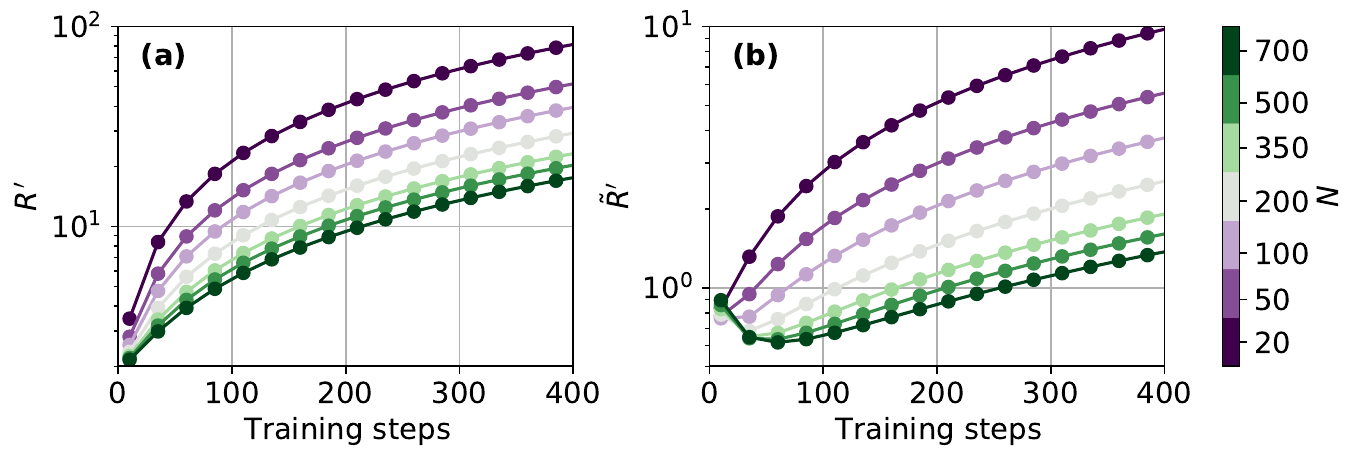}
    \caption{
    (a) Ratio $R'$ of the average first passage time between the \gls{mplusl} (including training time) and the \gls{lmmc} alone, for the absolute value of magnetization, as a function of training time for fixed $\Delta \beta = b/\sqrt{N}$ with $b = 2$.
    (b) Same plot for the ratio
    $\tilde{R}'$ for the signed value of the magnetization. 
    The learning rate is fixed to $\eta = N^{-\frac{3}{2}}$.
    }
    \label{fig:com_vanilla}
\end{figure}

Having assessed that \gls{mplusl} is more efficient than \gls{made} alone, one might wonder whether the \gls{made} is needed at all. To answer this question,
we compare in the same setting the \gls{mplusl} dynamics with that with \gls{lmmc} only. 
The first passage time ratio
\begin{equation}
    R' = \frac{2\tau_\text{M+L} + T_t}{\tau_\text{L}}
\end{equation}
is shown in \figureref{fig:com_vanilla}a and
it turns out that using just \gls{lmmc} performs better, i.e., we always observe that $R'>1$.

This is due to the fact that we are only considering the absolute value of the magnetization:
the addition of the \gls{made} helps in exploring better the energy landscape by allowing sudden jumps between the two states that are present at $T<T_c$. 
This can be seen in \figureref{fig:com_vanilla}b, in which we considered the ratio
\begin{equation}
    \tilde{R}' = \frac{2 \tilde{\tau}_\text{M+L} + T_t}{\tilde{\tau}_\text{L}}
\end{equation}
where $\tilde{\tau}_\text{L}$  and $\tilde{\tau}_\text{M+L}$ are the average first passage times of \gls{lmmc} and \gls{mplusl} for reaching the signed (positive) equilibrium magnetization starting from zero magnetization. In this case, we observe that $\tilde{R}' < 1$, indicating a better efficiency of \gls{mplusl}, when $N$ is sufficiently large and the number of training steps is not too high (otherwise, the computational cost outweighs the gains from using \gls{made}).
The \gls{lmmc} alone has worse performance, because it can end up in the negative state and be stuck there for a long time. The addition of the \gls{made} avoids this problem.
Note that the barrier for \gls{lmmc} to jump from the negative to the positive state scales as $\exp(A N \Delta\beta^2) = \exp(A b^2)$, hence it remains finite with the chosen scaling of $\Delta\beta = b/\sqrt{N}$. When instead $\beta-\beta_c=O(1)$, the \gls{lmmc} needs a time scaling exponentially in $N$ (exponential slowing down, see \sectionref{sec:mh_limitations}), and the gain from using the \gls{made} becomes even more visible.
\new{We expect a similar behavior to hold in the whole ferromagnetic region.} We discuss this point in \sectionref{sec:away_criticality}.

\subsection{Away from criticality}\label{sec:away_criticality}

The above results all come from a \gls{nn} trained at $T_c$ and used just below it. We now discuss what we expect when both the training and the sampling temperatures lie in the paramagnetic or in the ferromagnetic phase.

At $T>T_c$, in the paramagnetic phase, $m^* = 0$, so that the first passage times are trivial and the comparison has to be made in terms of the relaxation times discussed in \appendixref{app:paper_cw}. With a perfectly trained \gls{made}, we expect the M and \gls{mplusl} protocols to perform comparably to local moves. For the imperfectly trained \gls{made}, the additional training required could hinder performance.  In any case, since \gls{lmmc} experiences neither critical nor exponential slowing down above $T_c$, there is no particular utility in using the \gls{nn} in this phase.

At $T<T_c$, in the ferromagnetic phase, \gls{made}-based protocols (in particular \gls{mplusl}, which is effective even with a poorly trained network) will win against local moves for the signed magnetization whether the network is already trained or training needs to be taken into account. Indeed, the cost for training the network is polynomial in $N$, while the cost for jumping the barrier with local moves is exponential. Regarding the M vs \gls{mplusl} protocols, the specific choice will depend on the architecture and on the training procedure. In the case of a single \gls{made} trained with plain \gls{gd}, whose training time scales as $\mathcal{O}(N^2)$, the \gls{mplusl} protocol is expected to be more efficient, because the network remains imperfectly trained unless training times of order $N^2$ are used, and therefore benefits from local moves. Moreover, the additional training time would make the cost of the additional local moves even smaller. The situation might change if different protocols that remove the $\mathcal{O}(N^2)$ training cost, such as the mixture of \glspl{made} described in \sectionref{sec:training_dynamics} or per-weight learning rates as in Eq.~\eqref{eq:prescription_LR}, are used.

\section{Discussion}\label{sec:conclusions_cw}

In this Chapter, we were able to fully describe a generative autoregressive architecture, the shallow \gls{made}, for the study of the \gls{cw} model at finite size $N$. We first characterized the problem in terms of the optimal couplings that can be found in order to approximate the \gls{cw} distribution. We were then able to describe how these couplings are learned during the training process. Interestingly, we found that the system undergoes \gls{csdt} characterized by the same behavior as typical local dynamics, similarly to what we observed in \chapterref{cha:paper_diffusion}. Further work is needed to test whether this is a general result or a peculiarity of these models (see also \chapterref{cha:future_directions} for a more detailed discussion).

We were then able to use these results to benchmark the model performance with and without additional local \gls{mc} steps in the \gls{ga} procedure. We found that using the perfectly trained architecture renders additional local \gls{mc} steps unnecessary, as long as a suitable annealing schedule is chosen (i.e., with small enough $b =\Delta\beta \sqrt{N}$). However, since the cost of training the architecture increases with the model size, one has to resort to using an imperfectly trained machine, which in turn benefits from using additional local \gls{mc} steps. However, we verified that the \gls{nn}-assisted procedure is actually able to outperform that with local moves only because it allows jumping between distinct states that form below the critical temperature, thus showing the improvement coming from the usage of the architecture. In summary, the \gls{nn} role is mostly to allow for efficient sampling of distinct states, while the local moves are mostly needed to efficiently sample within a state.

Based on these results we predict that, in practical applications, the use of generative autoregressive \glspl{nn} is helpful to better simulate the systems of interest whenever more than one state is present. 
However, since in practice one has to compromise between the accuracy and time of training, the addition of \gls{mc} steps will actually improve the results.

We study the application of these intuitions in the next Chapter, for a much harder case, namely the ground state search of spin glasses.

\section*{Code availability}
The code used for this Chapter is the companion code of Ref.~\cite{del2025performance} and is available at the GitHub repository \cite{MonteCarloGA_CW}.

\chapterwithsummary{Global annealing for spin glass optimization}{We compare different classical and machine-learning-assisted annealing algorithms applied to the optimization of spin glasses. Chapter based on \cite{del2025demonstrating}.}\label{cha:paper_optimization}

\section{Introduction}

\begin{rightsummary}[title=Technical summary]
    This Chapter benchmarks the \gls{ml}-assisted \acrfull{ga} algorithm against \acrfull{sa} and \acrfull{pa} on the problem of finding the ground state of three-dimensional Edwards--Anderson spin glasses. We show that local moves are essential for \gls{ga}, and that it outperforms \gls{sa} for $N=10^3$ and becomes more robust than \gls{pa} as the problem hardness and system size increase. For $N=14^3$, \gls{ga} clearly outperforms \gls{pa} without hyperparameter retuning.
\end{rightsummary}

In this Chapter we study the application of the results and intuitions gained in \chapterref{cha:paper_cw} to a more complex case, namely the optimization (i.e., ground state search) of spin glasses, a problem that falls in the broader class of combinatorial optimization.
\subsection{Combinatorial optimization}

Combinatorial optimization problems appear in a variety of real-world applications as well as in fundamental theoretical studies. They consist of finding an optimal state, specified by $N$ discrete variables, that minimizes an objective function over a finite, but exponentially large in $N$, set. They include, but are not limited to, maximum-satisfiability (MAX-\acrshort{sat})~\cite{li2009maxsat}, graph coloring~\cite{jensen1995graph}, MAX-CUT~\cite{goemans1995improved}, maximum independent set~\cite{garey1979computers}, job scheduling~\cite{pinedo2016scheduling}, set cover~\cite{johnson1974approximation, chvatal1979setcover}, and the traveling salesman problem~\cite{lawler1985tsp}.
Many different algorithms have been introduced in the course of the years to study combinatorial optimization. Exact deterministic solvers are available, but their applicability is limited to moderately large sizes \cite{rendl2007maxcut, krislock2017biqcrunch, gusmeroli2022biqbin, CJMM22,gurobi, nakhle2025gta} due to an exponential increase in the computational cost.
Hence, state-of-the-art scalable solvers for combinatorial optimization are instead based on simple {\it local} stochastic rules, in which one or a few variables are updated at each step. Starting from a random assignment of variables, local moves are proposed by some heuristics, and accepted according to the achieved gain in the objective function. A prominent example is the \acrfull{sa} algorithm that we described in \chapterref{cha:classical_sampling}, but other effective heuristics exist \cite{marinari2000effects, boettcher2004extremal, alava2008circumspect, benlic2013breakout, angelini2019monte, bernaschi2021we}. 
Quantum algorithms such as Quantum Annealing \cite{kadowaki1998qa, farhi2001aqc, santoro2002theory, das2008rmp, fioroni2025entanglement} and Quantum Approximate Optimization Algorithms \cite{farhi2014qaoa, brady2024iterative} have also been proposed~\cite{farhi2020needs}. However, these algorithms often fail to find the best solution and can only find approximate ones, often with large relative errors. To date, they do not seem to outperform classical ones~\cite{bapst2013quantum}.

Recently, it has been proposed to use the \gls{ml} methods presented in \chapterref{cha:ml_sampling} as a way to generate better heuristics for stochastic search algorithms, in particular because such methods can propose {\it global} moves in which most of the variables are updated in a single step~\cite{bengio2021mlco, dai2017learnco, kool2019attention, pahng2020predicting, korol2022calculation, fan2023searching, feng2025sequential, krylova2025unsupervised}. 

Yet, until now, most results have been limited to moderately large sizes and do not seem to outperform classical algorithms. 
Claims of superiority~\cite{schuetz2022combinatorial} have been contested \cite{angelini2023modern, boettcher2023inability}. Some works have focused in particular on the task of finding the \gls{mec} of spin glass models~\cite{sanokowski2022one, dobrynin2025nonlocal, korol2022calculation, sanokowski2025scalable}. Also in this case, claims of superiority~\cite{fan2023searching} have been challenged~\cite{boettcher2023deep, fan2023reply}. 
Therefore, it is still unclear whether a novel \gls{ml}-based method can outperform or even perform comparably with state-of-the-art classical algorithms.

\subsection{Main results and organization of the Chapter}

To give a clear answer to this question, in this Chapter we consider a hard benchmark for combinatorial optimization, namely the three-dimensional Edwards--Anderson spin glass model that provides instances of \gls{qubo} problems. We perform a fair comparison of an \gls{ml}-assisted \gls{ga} algorithm with two state-of-the-art solvers, namely \gls{sa} and \gls{pa}. We present robust evidence that an \gls{ml}-assisted algorithm can outperform state-of-the-art solvers under controlled conditions. Additionally, this setting allows us to test numerically, in a challenging setup, the intuition that we gained from studying the \gls{cw} model in \chapterref{cha:paper_cw}.

More specifically, our main results are as follows.

\begin{mainresultsbox}
    \begin{itemize}[leftmargin=*, topsep=0pt]

        \item We show that the \gls{ga} procedure requires a combination of
        \gls{ml}-assisted global moves and simple local moves to be effective
        (\figureref{fig:success_rates_twoinstances}), thus confirming the
        intuition developed in previous theoretical works
        \cite{gabrie2022adaptive} and described in \chapterref{cha:paper_cw}.

        \item We compare the wall-clock runtimes of \gls{sa}, \gls{pa}, and
        \gls{ga}, which can all be implemented within the \texttt{torch}
        environment~\cite{NEURIPS2019_9015}, allowing for a fair computational
        comparison. For systems of $N=10^3$ variables, \gls{ga} consistently
        outperforms \gls{sa}
        (\figureref{fig:success_rates_twoinstances}). Moreover, although it performs worse
        than \gls{pa} on easy instances, it performs comparably or better on
        harder ones, showing greater robustness against instance-to-instance
        fluctuations in problem hardness
        (\figureref{fig:success_vs_time_L10} and
        \figureref{fig:scatter_plot_times}).

        \item For larger systems of $N=14^3=2744$ spins, we show that
        \gls{ga} consistently outperforms \gls{pa}
        (\figureref{fig:success_vs_time_L14}). This result is obtained using the
        same hyperparameters adopted for the $N=10^3$ systems. A further moderate increase of the \gls{pa} population size yields no clear advantage, indicating that
        \gls{ga} is comparatively robust to changes in system size and problem
        specification, at fixed population size (see \sectionref{sec:discussion_opt}). These results are particularly relevant because they reach system sizes close to the limit of
        what can currently be addressed using state-of-the-art algorithms.

    \end{itemize}
\end{mainresultsbox}

We stress once again that our comparison is performed using one of the hardest \gls{qubo} benchmarks, with problems of large size, under comparable implementations, and using wall-clock times. Hence, we believe that our analysis is fair, and we can make a robust claim of the superiority of \gls{ml}-assisted algorithms. 
We also provide some tentative explanations for why \gls{ga} outperforms state-of-the-art solvers by examining how the combinatorial space is explored along the annealing process~(\figureref{fig:Pq}).

The Chapter is organized as follows. In \sectionref{sec:methods_opt} we give a description of the practical implementations of the algorithms used and of the details of our simulations. In \sectionref{sec:results_opt}, we present the main numerical results for our study. In particular, we present extensive results for $N = 10^3$ spins and additional results for $N = 14^3$ spins. Finally, in \sectionref{sec:discussion_opt} we discuss our results and present possible future directions for research.

\section{Methods}\label{sec:methods_opt}

\subsection{General details}

\begin{figure}[t]
    \centering
    \includegraphics[width=0.9\linewidth]{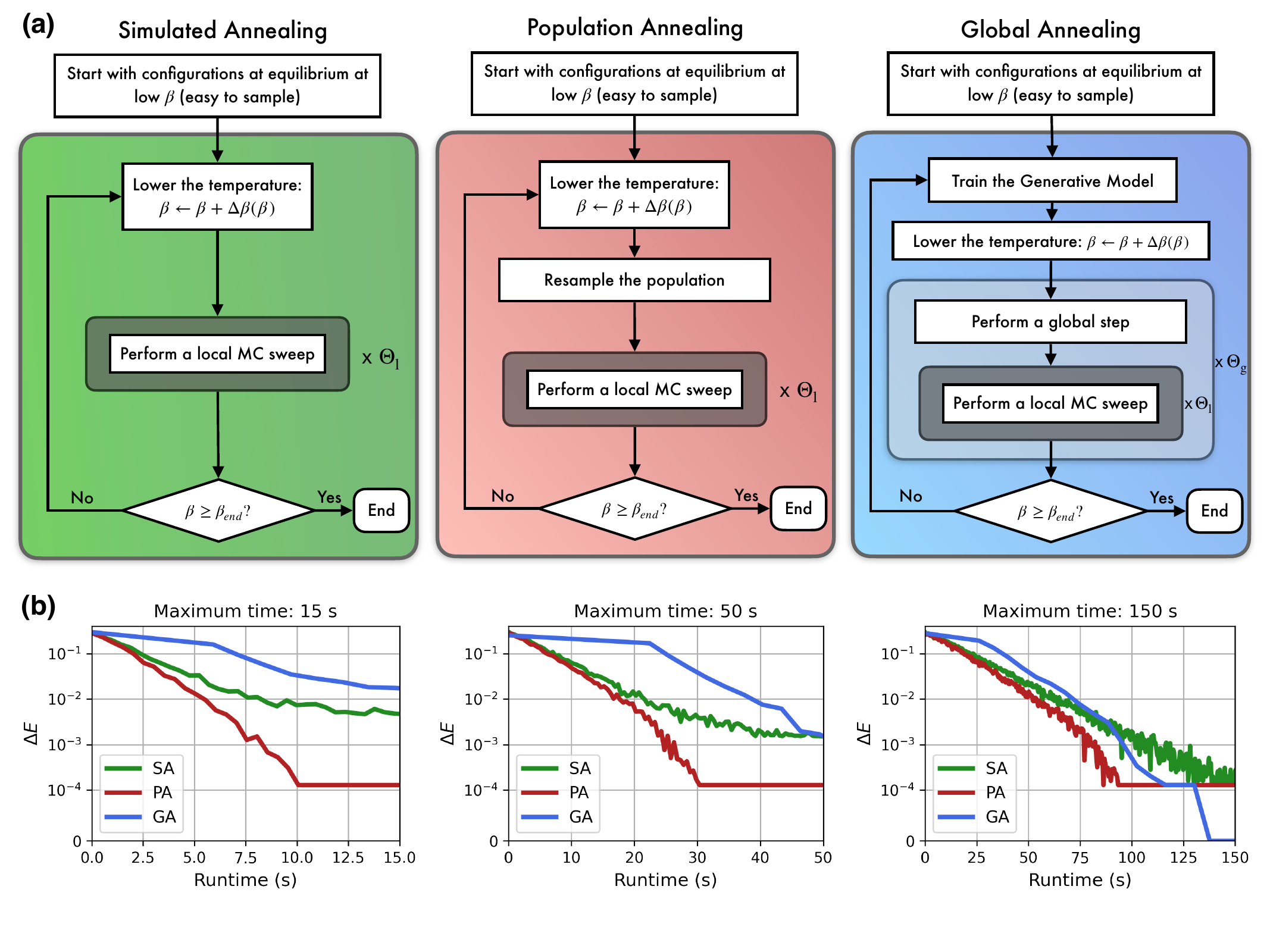}
    \caption{(a) Same as \figureref{fig:algorithms_cropped}: schematic description of the three algorithms considered in this Chapter: the well-known \acrfull{sa} and \acrfull{pa}, and the machine-learning-assisted \acrfull{ga}. $\Theta_l$ and $\Theta_g$ represent the number of local and global steps, respectively. At each annealing step, the temperature is updated according to $\beta \gets \beta + \Delta \beta(\beta)$, where $\Delta \beta(\beta)$ is a (generally not constant) temperature schedule. (b) Example of how the minimum energy decreases during three different runs of various lengths for a given instance of the problem. The difference $\Delta E$ between the minimum energy found by the algorithms and the exact one (here found using the Gurobi solver~\cite{gurobi}) is plotted as a function of the simulation time for a short (15 seconds), a medium (50 seconds), and a long (150 seconds) run. As the running time increases, the three algorithms manage to progressively find lower energy states. The chosen instance is the same \textit{hard instance} used for the \textbf{right panel} of \figureref{fig:success_rates_twoinstances} and has $L = 10$, $N = 10^3$.}
    \label{fig:algorithms}
\end{figure}

In this Chapter we compare the \gls{sa} (\sectionref{sec:classical_sa}), \gls{pa} (\sectionref{sec:classical_pa}) and \gls{ga} (\sectionref{sec:ml_training_methods})---both with and without local moves (\sectionref{sec:mh_localmoves})---algorithms for ground state search of the \gls{ea} model in three dimensions (\sectionref{sec:models_spin_glasses}). For the \gls{ea} we have used the shallow \gls{made} architecture described in \sectionref{sec:autoregressive_architectures}. The three algorithms, together with example runs, are shown in \figureref{fig:algorithms}.

All annealing procedures begin at a high temperature of $T = 1.92$, which is gradually reduced to a low temperature of $T = 0.1$ following a logarithmically spaced schedule. The performance of each algorithm depends on the choice of annealing schedule. A systematic comparison across four schedules---linear in $T$, linear in $\beta$, logarithmic in $T$, and a thermodynamically motivated schedule based on the specific heat---is reported in \appendixref{app:extra_opt} (\figureref{fig:extensive_results_twoinstances} and \figureref{fig:best_k}) for two instances (the same used for the later comparison of \figureref{fig:success_rates_twoinstances}). \gls{sa} seems relatively insensitive to the choice of the temperature schedule. Among the analyzed schedules, the linear-in-$T$ one performs well for \gls{pa} but not for \gls{ga}, while the linear-in-$\beta$ one performs well for \gls{ga} but not for \gls{pa}. The logarithmic-in-$T$ schedule, which we adopt throughout this Chapter, is close to the best one for \gls{pa} on both instances, whereas \gls{ga} performs better with the linear-in-$\beta$ and specific-heat-based schedules. This choice is therefore conservative with respect to \gls{ga}.

Local \gls{mh} updates are carried out in a checkerboard scheme, where spins with odd and even indices are alternately updated in parallel. In this way, a \gls{mcs} is made of a single odd-indices move followed by a single even-indices move, the two moves combined proposing a flip for all the $N$ spins.

Each algorithm is run with a population of $2^{17} = 131072$ configurations and is implemented in \texttt{torch}~\cite{NEURIPS2019_9015}. The initial configurations at $T = 1.92$ are assumed to be provided, and they are thermalized through 200 \gls{mcs}. The runtime of this initial thermalization step is excluded from the reported timings of all algorithms.

Reported runtimes refer to runs on single NVIDIA Tesla V100-SXM2-32GB \glspl{gpu} for all data in this Chapter except for the example data in \figureref{fig:algorithms}, which were obtained on an NVIDIA Tesla V100S-PCIE-32GB.

\subsection{Details on the training procedure}

Training is performed by minimizing the binary cross-entropy loss (i.e., minimizing the direct \gls{kl} divergence), as described in \chapterref{cha:ml_sampling}. The initial training runs for $40$ epochs using the Adam optimizer with learning rate $\eta_0 = 10^{-3}$. We employ an exponential learning-rate schedule that halves the rate every $10$ epochs. Early stopping is applied on the training set solely as a plateau detector for the training objective, with a patience of 10 epochs. Each epoch processes the full set of $2^{17}$ configurations in mini-batches of size $256$. For retraining at lower temperatures, we perform a single epoch per stage without the previously mentioned regularizations.

\subsection{Best estimate of the minimum energy configuration}

We consider instances of the $d=3$ \gls{ea} model with Gaussian couplings $J_{ij}$, for which the solution to \eqref{eq:argminH}, i.e., the \acrlong{mec} or \textit{ground state}, is unique with high probability.
Finding the \gls{mec} may require a time scaling super-polynomially in $N$ (as the problem is NP-hard), but we need a fast and reliable estimate of the \gls{mec} to perform the comparison among algorithms.
For each instance, we define the \gls{mec} ``best estimate'' as the lowest energy state found by \emph{all} the runs of \gls{ga}, \gls{sa}, and \gls{pa} that we have performed.
In many cases, we are confident these algorithms found the exact \gls{mec}, while in other cases, they may have found only a very good approximation to the \gls{mec}.
In any case, the comparison among algorithms is fair and meaningful.

In particular, for the $N = 10^3$ instances shown in \figureref{fig:success_vs_time_L10} and \figureref{fig:scatter_plot_times}, the \gls{mec} has been estimated by performing a set of ten longer runs of \gls{ga}, with 10 global steps, 30 local steps per global step, and roughly 35 temperatures, each run taking approximately 800 seconds.
For the $N = 14^3$ instances shown in \figureref{fig:success_vs_time_L14}, about 60 temperatures have been used, and each run took about 7000 seconds.

\begin{figure}
    \centering
    \includegraphics[width=0.9\linewidth]{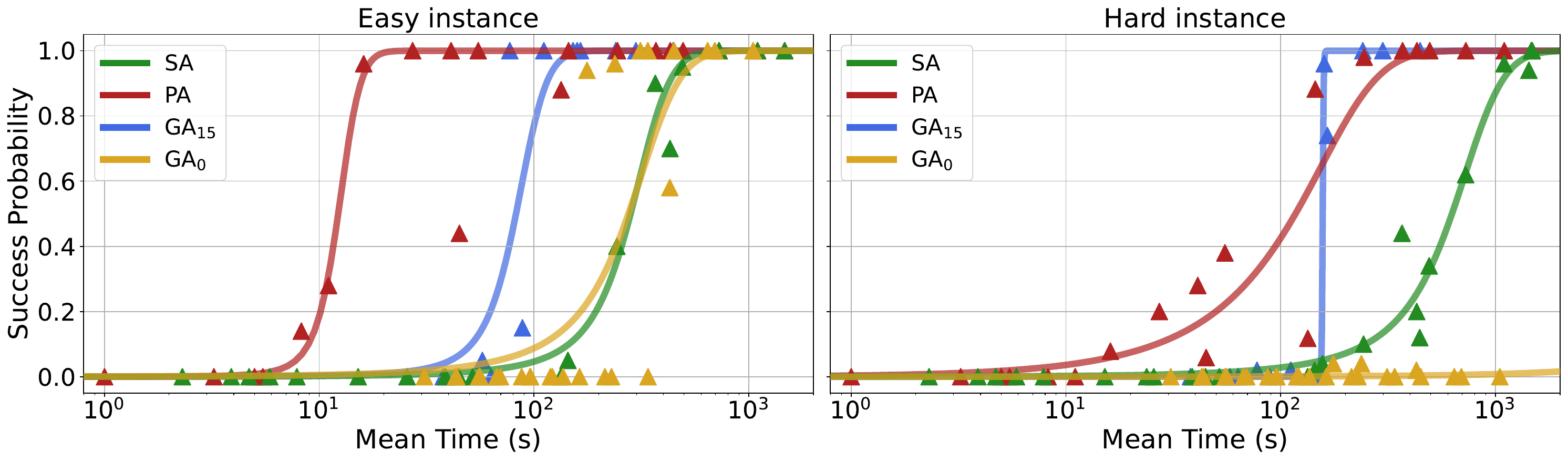}
    \caption{Success probability as a function of the mean running time for \gls{sa}, \gls{pa} and \gls{ga} (with and without local moves), together with sigmoidal fits, for easy and hard realizations of the couplings at $N=10^3$. $\text{GA}_k$ identifies the \gls{ga} algorithm with $k$ local \gls{mcs}s per global move, so that $\text{GA}_0$ identifies the case in which no local moves are performed.}
    \label{fig:success_rates_twoinstances}
\end{figure}

For \figureref{fig:success_rates_twoinstances} and for many of the instances in \figureref{fig:success_vs_time_L10} and \figureref{fig:scatter_plot_times} we checked that the \gls{mec} found with the above criterion coincides with the one obtained by the Gurobi solver~\cite{gurobi}, run with a 0\% gap setting, which guarantees convergence to the exact \gls{mec} at the price of an unfavorable scaling of the running time (typically exponential in the problem size).
As a further test, in the $L = 10$ case, we solved 2500 more instances using the same hyperparameters described above (one run per instance).
The mean ground state energy found across samples, $-1.6977(5)$, is in excellent agreement with the value $-1.6980(3)$ reported in Ref.~\cite{wang2015comparing}.

For the above reasons, and since for long enough annealing times the best-performing algorithms consistently find the same configuration, we are confident that our best estimate for the \gls{mec} is often the exact ground state. We cannot exclude that, in some cases, another lower energy configuration exists, which is never found by any of the algorithms we tested. However, even in these cases, where our best estimate is just a very low energy configuration, the comparison among algorithms is meaningful and fair (which is the aim of the present Chapter).

\section{Results}\label{sec:results_opt}

We present a systematic comparison between the different algorithms when used for \gls{mec} search.
As described in \chapterref{cha:ml_sampling}, in \gls{ga} simulations we employed the properly modified Metropolis acceptance criterion for global moves, which accounts for the probability that the generative model produces a given configuration. We observed that neglecting this correction (as done in other works \cite{bunaiyan2025isingformer}) leads to a severe degradation in \gls{ga} performance. This emphasizes the importance of using generative architectures for which the probability of generating a specific configuration can be efficiently computed.

\subsection{Local moves are essential}

We start by comparing \gls{ga} with and without local moves. We call $\text{GA}_k$ the \gls{ga} algorithm with $k$ local \gls{mcs}s per global move (each sweep being a sequence of $N$ local \gls{mc} moves), so that $\text{GA}_0$ identifies the case in which no local moves are performed.
We consider an easy and a hard\footnote{Here, \textit{easy} and \textit{hard} are loosely defined by simply looking at the time it takes for the different algorithms to find the ground state. Other criteria have been studied in the literature \cite{amey2018analysis}.} realization of the couplings $J_{ij}$ for a $d=3$ \gls{ea} model on a cubic lattice of side $L=10$ with periodic boundary conditions, hence with $N = 10^3$ variables in total.

In \figureref{fig:success_rates_twoinstances} we plot the success probability as a function of the running time for $\text{GA}_0$ and $\text{GA}_{15}$ together with sigmoidal fits.  \textit{Easy} and \textit{hard} are here defined qualitatively, simply based on the time it takes for the algorithms to find the solution. 
The runs use a temperature schedule uniformly spaced in logarithmic scale.
The running time is varied by changing both the number of global moves and the number of temperatures, and the success probability is computed by running 50 independent runs and then checking which fraction reaches the \gls{mec}, estimated as previously discussed.
We note that the same running time can correspond to different pairs of parameters (number of temperatures and number of local/global moves), which explains the incomplete monotonicity of the scatter plot. Some longer runs correspond to choices of parameters that take a long time but are not effective at finding the \gls{mec}.

The figure clearly shows that the addition of local moves is useful in finding the \gls{mec} of the system.
Not including them leads to heavily deteriorated performances, with $\text{GA}_0$ almost always failing to find the \gls{mec} in the hard case. 
We find that while $k=0$ is not a good choice, performance quickly saturates upon increasing $k$, hence $k=15$ is a suitable choice (see 
\appendixref{app:extra_opt}).
\subsection{Instance-to-instance fluctuations}

Having assessed the need for local moves, from now on we discard GA$_0$ and we focus on GA$_{15}$, which we call \gls{ga} for simplicity.
In \figureref{fig:success_rates_twoinstances} we compare \gls{ga} with \gls{sa} and \gls{pa}. We observe that \gls{ga} outperforms \gls{sa} on both instances, hence we will discard \gls{sa} from subsequent discussions.
In contrast, while \gls{ga} is outperformed by \gls{pa} on the easy instance, the two methods achieve comparable performance on the hard instance.
This seems to suggest that, at this system size, \gls{pa} performs better than \gls{ga} on easy instances but on par or worse on harder instances.
Yet, we observe an important difference:
while \gls{pa} starts having a non-zero probability of finding the \gls{mec} before \gls{ga}, it has a much less sharp transition from low to high success probability.  This is a first indication that \gls{ga} is more robust than \gls{pa}, in the sense that its outcome is more reproducible between distinct runs on the same instance (the success probability jumps very sharply from zero to one).
Additional results for other annealing schemes are reported in \appendixref{app:extra_opt}.

\begin{figure}[t]
    \centering
    \includegraphics[width=0.5\linewidth]{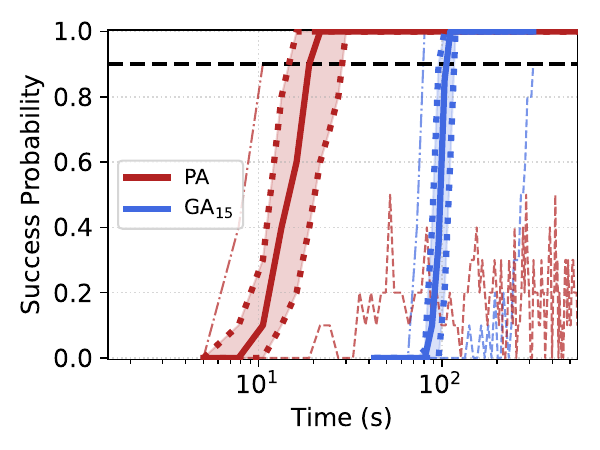}
    \caption{Median success probability (solid lines) over 200 instances for $N = 10^3$ instances as a function of the running time for \gls{pa} (red) and \gls{ga} (blue), together with the 25th and the 75th percentiles (dotted lines, shaded area) and the best (dash-dotted lines) and worst (color dashed) instances. The black dashed line corresponds to a 90\% success probability. To reduce computational cost, instances whose runs achieved a 90\% success rate were terminated, and a 100\% success rate was assumed thereafter for computing the average quantities. While \gls{pa} tends to outperform \gls{ga} on the majority of the runs, there are some instances, like the worst case shown here, in which \gls{pa} performs much worse than \gls{ga}. For \gls{pa}, we have performed 10 \gls{mcs} for every temperature, as in Ref.~\cite{wang2015comparing}. For \gls{ga}, we performed 5 global moves per temperature, and 15 local \gls{mcs} per global move. Both algorithms used a logarithmic spacing of the temperatures during annealing.}
    \label{fig:success_vs_time_L10}
\end{figure}

In order to obtain a more systematic assessment of the performance of \gls{ga} versus \gls{pa}, we consider an ensemble of 200 random independent realizations of the $J_{ij}$ and we repeat the analysis. As we have observed that increasing the number of temperatures improves the performance more than increasing the number of moves performed at each temperature (especially for \gls{pa}), here and in the following we vary the runtime by changing the number of temperatures in the annealing while keeping the other parameters fixed.
Because random instances of the \gls{ea} model at the size we are now considering ($N=10^3$) are typically easy \cite{martinez2025problem}, \gls{pa} tends to outperform \gls{ga} on the majority of cases. This can be observed in \figureref{fig:success_vs_time_L10}, in which the median success rate over 200 realizations of the couplings $J_{ij}$, each estimated on 10 different runs, is plotted as a function of the runtime for \gls{pa} and \gls{ga}. Remarkably, as evidenced by the worst-case curves, \gls{ga} tends to perform better on hard instances.  

\begin{figure}[t]
    \centering
    \includegraphics[width=0.5\linewidth]{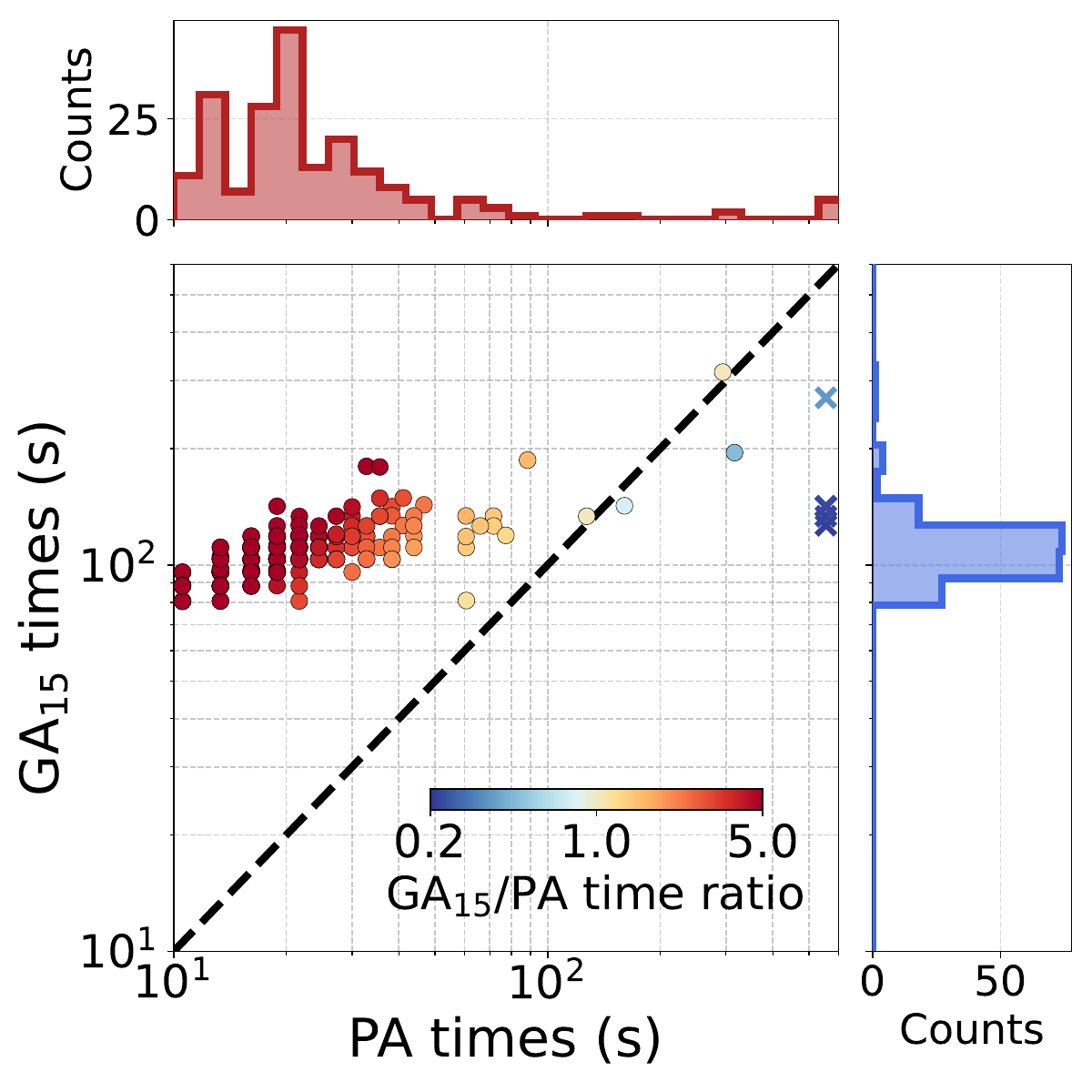}
    \caption{Scatter plot (in log-log scale) of the times it takes on each instance to reach a 90\% success rate with \gls{pa} and $\text{GA}_{15}$, together with the corresponding histograms. Different colors of the datapoints highlight different ratios between the runtimes of the algorithms. The dashed line corresponds to equal times. Crosses are points for which \gls{pa} fails to achieve a 90\% success rate within the time limit of about 550 seconds. Data are the same as those used to obtain \figureref{fig:success_vs_time_L10}.
    }
    \label{fig:scatter_plot_times}
\end{figure}

This intuition is further confirmed by \figureref{fig:scatter_plot_times}, in which we compare the time it takes to reach a success rate equal to or greater than 90\% for the different runs used in \figureref{fig:success_vs_time_L10}. In the majority of instances \gls{pa} outperforms \gls{ga}, mainly due to the cost of training the architecture. However, on some harder instances \gls{pa} is outperformed by \gls{ga} and in some cases even fails completely to reach a 90\% success rate within the given time limit (crosses in \figureref{fig:scatter_plot_times}). This highlights a greater robustness of the \gls{ga} algorithm. Moreover, this result also shows the importance of including the training time of the generative model, which is often non-negligible, to achieve a fair comparison.

\subsection{Scaling to larger sizes}

\begin{figure}[t]
    \centering
    \includegraphics[width=0.5\linewidth]{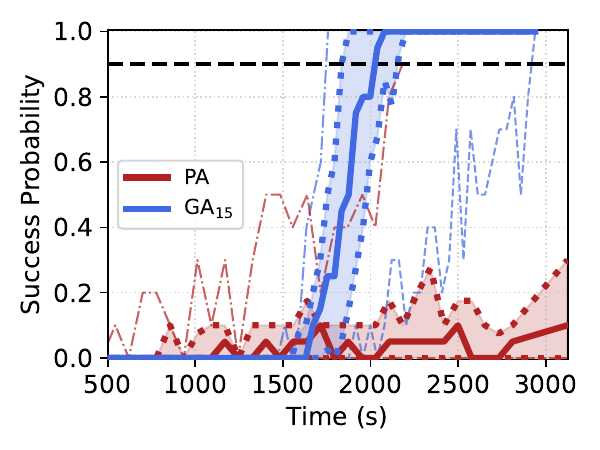}
    \caption{
    Same plot as in \figureref{fig:success_vs_time_L10}, here obtained with 10 instances with $N = 14^3$. The choices of the hyperparameters for both algorithms are the same as in \figureref{fig:success_vs_time_L10}.
    In this case, \gls{ga} outperforms \gls{pa} both in the median and in the best/worst case runs. 
    }
    \label{fig:success_vs_time_L14}
\end{figure}

The previous results seem to indicate a greater robustness of the \gls{ga} algorithm with respect to \gls{pa} when the problem hardness is increased, with the former not requiring tweaks in the hyperparameters. Yet, at $N=10^3$ \gls{pa} remains more efficient in most cases. We thus
tested the two algorithms for larger (and therefore harder) instances with $L=14$, hence $N=14^3=2744$. 
In \figureref{fig:success_vs_time_L14} we consider the success rate as a function of running time for 10 different such instances. We clearly see that in this case \gls{ga} outperforms \gls{pa} when the same hyperparameters of the $N = 10^3$ case are used. While it is known that for \gls{pa} one has to increase the population size when $N$ increases~\cite{machta2010pa}, this result confirms the better robustness of \gls{ga} to changes in the problem specification, at fixed population size $M$. This does not imply that \gls{ga} can avoid larger populations altogether: we discuss possible mechanisms behind this difference in robustness, and their limits, in \sectionref{sec:discussion_opt}. Moreover, additional tests on \gls{pa} with a half-as-big or three-times-bigger population did not seem to yield better performances when the total runtime is taken into account, as decreasing the population decreases the success probability while increasing the population increases the total runtime.

\figureref{fig:success_vs_time_L14} presents clear evidence that an algorithm exploiting machine-learning techniques can be much more effective than state-of-the-art classical algorithms. The difference in performance between \gls{pa} and \gls{ga} is remarkable, with the worst run of \gls{ga} taking less than 3000 seconds, and being not far from the best run of \gls{pa} that takes more than 2000 seconds.

\subsection{Overlap probability distribution}

\begin{figure*}
    \centering
\includegraphics[width=.9\linewidth]{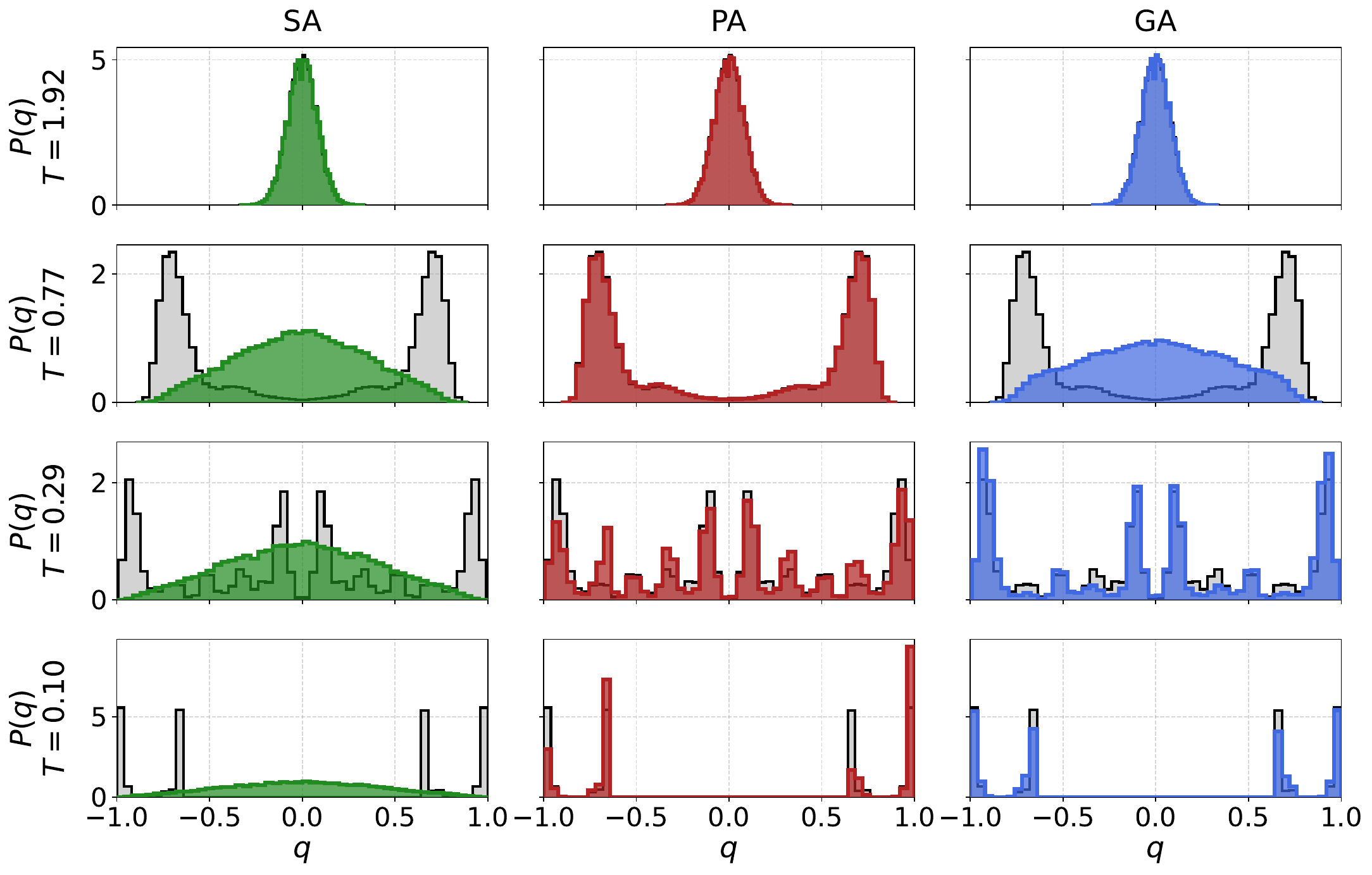}
    \caption{Probability density of the overlap as obtained by \gls{sa}, \gls{pa}, \gls{ga} (green, red and blue, respectively) compared to the one obtained by a much longer \gls{pa} run (gray) at different temperatures for different runs at which the energy minimum is reached. The three different algorithms use runs of different lengths, chosen in order to correspond approximately to the first time at which a 100\% success rate is achieved.}
    \label{fig:Pq}
\end{figure*}

It is interesting to understand the mechanism that allows \gls{sa}, \gls{pa} and \gls{ga} to find the minimum energy. To this aim, for each algorithm we consider one successful run on the hard instance 
of \figureref{fig:success_rates_twoinstances}. At each temperature, we consider the set of $M=2^{17}$ configurations that are annealed in parallel by each algorithm.
The overlap (similarity) between two such configurations $\boldsymbol{\sigma}^1$ and $\boldsymbol{\sigma}^2$ is defined as
\begin{equation}
    q = \frac{1}{N}\boldsymbol{\sigma}^1 \cdot \boldsymbol{\sigma}^2 = \frac{1}{N} \sum_{i = 1}^N \sigma^1_i \sigma^2_i \ ,
\end{equation}
and is a key quantity to verify whether the system has reached thermal equilibrium, i.e., if the distribution over the configurations is given by~\eqref{eq:GB_distribution}.
In \figureref{fig:Pq} we compare the probability density of the overlap for \gls{sa}, \gls{pa}, and \gls{ga} during annealing with the equilibrium distribution obtained from a much longer run of \gls{pa}. 

Interestingly, we observe that \gls{sa} finds the minimum but remains out of equilibrium at all temperatures, producing distributions that differ significantly from the reference equilibrium ones. \gls{pa} follows the correct distribution more closely across most temperatures, but at the lowest temperatures it fails to reproduce the relative weights of the peaks and even breaks the expected symmetry around $q = 0$. \gls{ga} shows the opposite trend: it struggles to match the distribution at intermediate temperatures (mainly due to the large temperature steps and the few training epochs), but at low temperatures it captures the peak weights much more accurately and preserves the symmetry, yielding a closer agreement with the equilibrium reference.

These different mechanisms highlight the distinct ways in which the \gls{mec} is reached. In \gls{sa}, the different elements of the population have no means of communicating with one another. As a result, the ensemble as a whole cannot thermalize efficiently. Finding the minimum then becomes essentially a matter of rare events: by chance, one or a few elements of the population may end up in the correct configuration. In contrast, both \gls{pa} and \gls{ga} include mechanisms that allow information to be exchanged among different elements of the population. In \gls{pa} this occurs through the reweighting step, in which lower-energy configurations are preferentially replicated. In this way, population elements that discover good states effectively share this information with others, leading to improved thermalization and facilitating the discovery of lower-energy configurations.
However, this requires an increasing population size for larger instances, to maintain sufficient diversity. 
In \gls{ga} this information-sharing role is played by the generative model, which extracts information from the entire population and can then propose new moves accordingly (we discuss possible limitations in \sectionref{sec:discussion_opt}).

\section{Discussion}\label{sec:discussion_opt}

In this Chapter, we studied the application of the machine-learning-assisted \glsentrylong{ga} to the optimization of spin glass systems in finite dimension, which provide hard instances in the \gls{qubo} class. Specifically, we tested the capabilities of the algorithm on the NP-hard problem of finding the \glspl{mec} of the \glsentrylong{ea} model in three dimensions. We considered system sizes of $N = 10^3$ and $N = 14^3$, comparable to or larger than those of state-of-the-art studies in the field.

First, we verified the theoretical prediction of \chapterref{cha:paper_cw} that standard local \glsentrylong{mh} moves are needed to improve the performance of \glsentrylong{ga}. An intuitive explanation is as follows. If the generative model proposes moves with the correct \glsentrylong{gb} probability, then global moves become equivalent to temperature-swap moves in \glsentrylong{pt}: indeed, the acceptance probability described in~\eqref{eq:prob} of \chapterref{cha:ml_sampling} reduces to the temperature-swap acceptance probability of \gls{pt}. This establishes a direct analogy between \gls{ga} and \gls{pt}: in \gls{ga}, global moves take the role of temperature swaps, while the entire ladder of replicas in temperature is effectively replaced by a single neural network (a substitution that underlies the potential speed-up of the \gls{ga} approach). A key feature of \gls{pt} is that temperature-swap moves are alternated with local updates. By analogy, this provides a clear motivation for why local moves remain essential in the \gls{ga} procedure. Additionally, this parallelism hints at the reason why \gls{ga} is effective: it substitutes the long (and computationally expensive to run) ladder of temperatures of \gls{pt} with a single generative model.

Moreover, we compared the \gls{ga} technique with two classical algorithms, Simulated Annealing and Population Annealing. Within a comparable \texttt{torch} implementation, we found that \gls{ga} consistently outperforms \gls{sa}.
Instead, the comparison between \gls{ga} and \gls{pa} is less obvious. While we observed that \gls{pa} outperforms \gls{ga} on the majority of the $N = 10^3$ instances, we also noticed that \gls{ga} is extremely robust and its running time depends weakly on the hardness of the instance.
Finally, for some hard $N = 10^3$ instances and for all of the $N = 14^3$ instances, \gls{ga} shows a clear superiority over \gls{pa}, requiring much shorter wall-clock times to reach the energy minimum.
As noted at the beginning of this Chapter, demonstrating the advantage of machine-learning methods over classical algorithms in hard optimization problems has been a long-standing goal. Our results provide clear evidence of this advantage.

While the main focus of this Chapter is to compare \gls{ga} with the state-of-the-art annealing algorithms, it would be interesting to characterize the scaling of resources required by this class of annealing-based algorithms to find the exact minimum energy. This has recently been attempted in optimization problems where the minimum energy is known \cite{angelini2026algorithmic}, but in the general case, much more work is needed, and we leave this open question for future work. In particular, two limitations might arise when increasing the system size. The first regards the scalability and expressivity of the architecture used, a point that we discuss later and then, in more detail, in \chapterref{cha:future_directions}. The second regards the population size used in the annealing. As discussed in this Chapter, the population size $M = 2^{17}$ adopted worked well for \gls{ga} at both $L = 10$ and $L = 14$. This is at variance with \gls{pa}, which is known to require a much larger population when system size is increased. As discussed in \sectionref{sec:annealing_methods}, in \gls{pa}, resampling duplicates some configurations and eliminates others, which progressively reduces the family entropy~\eqref{eq:family_entropy}. Once a family goes extinct at an intermediate temperature, the region of configuration space it was exploring can be lost, which can even break the global spin-flip symmetry, as seen in \figureref{fig:Pq}. Larger populations mitigate this effect~\cite{wang2015population, weigel2021understanding}. In \gls{ga}, instead, information is shared through the \gls{nn}, and none of the $M$ chains is eliminated, thus \gls{ga} does not require an increasing $M$ to preserve the found states.

Still, it is true that the \gls{nn} is not able to learn states it has never seen. While the usage of global moves could help in exploration anyway, for instance because it might have assigned a nonzero probability to an unexplored region of the configuration space due to training and expressivity constraints, exploration might require an increasing number of population elements $M$. However, the fact that elements of the population that find another state are preserved\footnote{This is because either the \gls{nn} has learned them or it is not able to propose moves from that state which can be accepted with non-negligible probability.} and are not at risk of being removed by resampling makes us believe the population scaling is milder for \gls{ga} with respect to \gls{pa}, as suggested by the results of this Chapter. Additionally, other ways of exploring the phase space, such as adding Houdayer moves \cite{houdayer2001cluster,chilin2026cluster}, could help in exploration without the need of increasing $M$.

We stress that all algorithms have been implemented using the \texttt{Python} library \texttt{torch}~\cite{NEURIPS2019_9015} and run on a single \gls{gpu} with the same level of optimization, in order to ensure a fair comparison. Nonetheless, the implementations of all three algorithms could be further improved. For instance, \gls{sa} and \gls{pa} could benefit from implementations in CUDA C~\cite{cuda-c-programming-guide} and from multi-spin coding~\cite{jacobs1981multi}, while \gls{ga} could be accelerated through the use of \texttt{jax}~\cite{jax2018github} or \texttt{torch.compile}, which could reduce the computational cost of training the generative model.

Another natural refinement concerns the choice of temperature schedule, and in particular the use of on-the-fly adaptive temperature steps, which are employed in modern \gls{pa} implementations. These schedules adjust each increment $\Delta\beta$ using information from the current population (e.g., the energy distribution)~\cite{barash2017gpu, weigel2021understanding, amey2018analysis}. In this Chapter, we used predetermined schedules in order for all three algorithms to share the same schedule shape and endpoints, with the total runtime controlled by the number of temperatures. We do not expect self-adaptive step selection to qualitatively alter the comparison between \gls{pa} and \gls{ga}. Indeed, an analogous adaptive rule can be applied at virtually zero overhead to \gls{ga} as well: once proposals are drawn from $P_{\theta_\beta}$, $\Delta\beta$ can be chosen (e.g., via one-dimensional root-finding) to maintain a target global-move acceptance rate in Eq.~\eqref{eq:bg_ga_acceptance}. Such a scheme could be even more beneficial for \gls{ga}, as it would automatically adapt to both thermodynamic bottlenecks and inaccuracies in the training of the \gls{nn} at intermediate temperatures (shown in \figureref{fig:Pq}). Nevertheless, it would be interesting to see whether adaptive temperature schedules have a noticeable impact on the time required to reach the \gls{mec}.

More generally, in this Chapter we have considered only one \gls{ml}-assisted algorithm, Global Annealing, and two classical algorithms, Simulated Annealing and Population Annealing. Many additional methods could be tested and compared. Future work should therefore focus on constructing standardized benchmarks for the systematic comparison of existing algorithms, thereby avoiding unsubstantiated claims of superiority.

In addition, we have used \gls{ga} only for the task of finding the minimum-energy configuration. However, \gls{ga} is more general and can also be employed to sample from Eq.~\eqref{eq:GB_distribution} at any given temperature. Whether \gls{ga} is competitive as a sampling algorithm remains an open question~\cite{mcnaughton2020boosting,ciarella2023machine}. The results shown in \figureref{fig:Pq} suggest that \gls{ga} can find minimum-energy configurations even when the procedure does not accurately reproduce the equilibrium distribution at intermediate temperatures. Indeed, for ground-state search, failing to sample some excited metastable regions is less critical, as long as the ground state itself is eventually reached, possibly by combining local arrangements learned from the population. By contrast, unbiased sampling at finite temperature requires all relevant regions to be represented with the correct weights, and may therefore place stricter requirements on the population size $M$ and on the expressivity of the \gls{nn}. A systematic comparison of its equilibration, or mixing, times with those of state-of-the-art sampling algorithms would therefore be particularly valuable.

Further improvements could also come from the choice of generative architecture. We discuss this point in detail in \chapterref{cha:future_directions}. For now, we comment on the fact that a road to speeding up simulations is making the architecture used lighter. Indeed, the \gls{ga} implementation adopted in this Chapter is based on the shallow \gls{made} architecture described in \chapterref{cha:ml_sampling}. Its number of parameters scales as $N^2=L^6$ in the $d=3$ case, which limits its applicability to progressively larger systems. Improving this scaling is therefore a central direction for future work. In particular, lighter and structurally sparse architectures, such as TwoBo~\cite{biazzo2024sparse} or the three-dimensional HAN~\cite{bialas2025hierarchical}, could be adopted. \chapterref{cha:paper_4N} takes a first step in this direction, by introducing the 4N architecture~\cite{del2025nearest}.

\section*{Code availability}
The code and data for this Chapter are the companion material for Ref.~\cite{del2025demonstrating} and are available at the GitHub repository \cite{github_optim}.

\clearpage

\chapterwithsummary{The nearest-neighbors neural network architecture}{We introduce a physically-inspired, sparse autoregressive architecture for pairwise, locally interacting systems of Ising spins. Chapter based on \cite{del2025nearest}.}\label{cha:paper_4N}
\counterwithout*{figure}{section}
\renewcommand{\thefigure}{\thechapter.\arabic{figure}}

\section{Introduction}

\begin{rightsummary}[title=Technical summary]
    We introduce the \gls{4N} architecture, a local autoregressive architecture for Gibbs--Boltzmann distributions with linear-in-$N$ parameters at finite depth. On the two-dimensional Edwards--Anderson spin glass, \gls{4N} reproduces energies, correlations, and overlap distributions; the depth required for accurate learning is related to the physical correlation length.
\end{rightsummary}

\begin{figure}[t]
    \centering
    \makebox[\textwidth][c]{\includegraphics[width=0.9\textwidth]{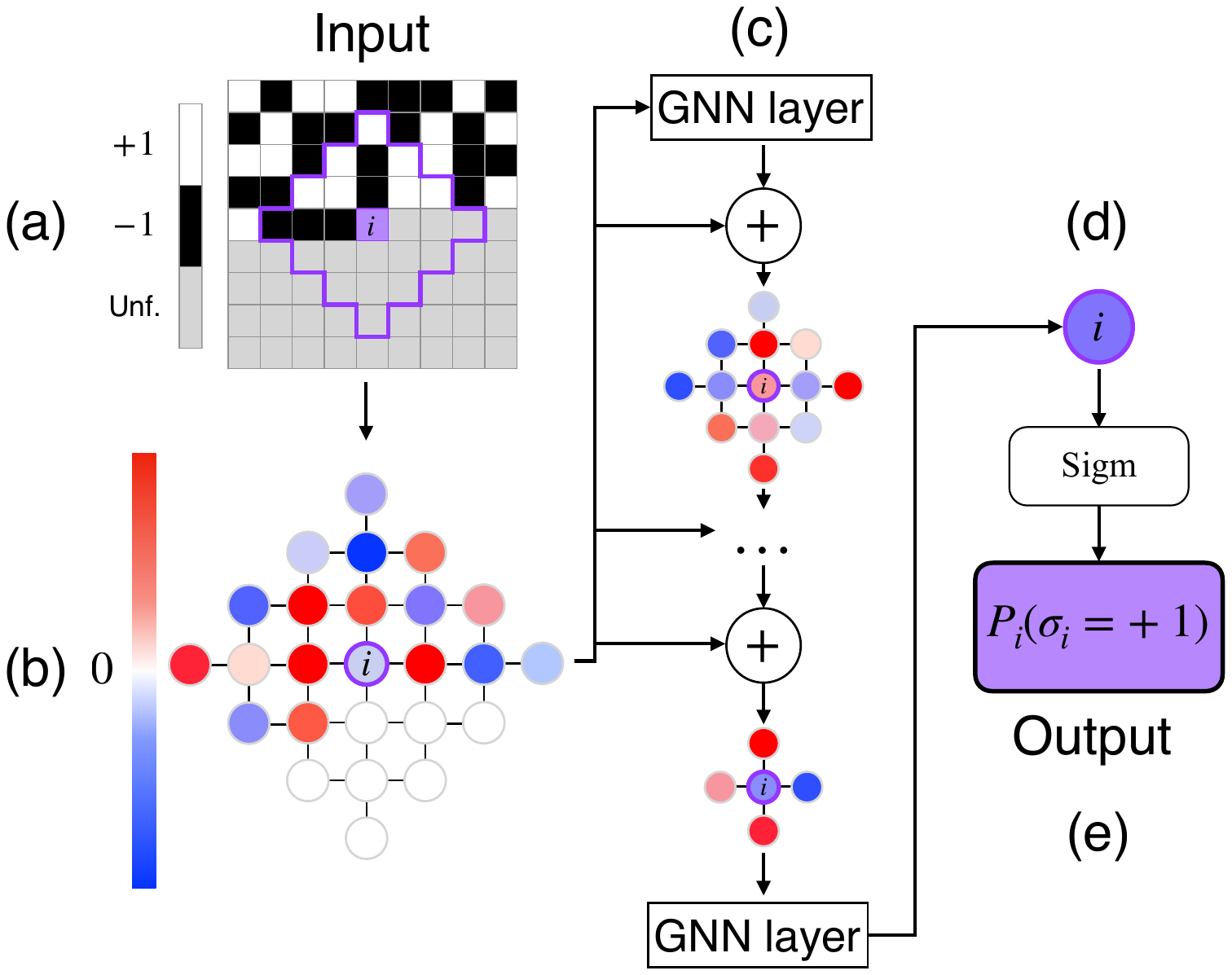}}%
    \caption{Schematic representation of the \gls{4N} architecture implemented on a two-dimensional lattice model with nearest-neighbors interactions.
    (a)~We want to estimate the probability $P(\sigma_i=+1 \mid \bs_{<i})$ that the spin $i$ (in purple) has value $+1$ given the spins $< i$ (in black and white). The spins $> i$ (in grey) have not yet been fixed.
    (b)~We compute the values of the local fields $h_l^{i,(0)}$ as in Eq.~\eqref{eq:hilTB}, for $l$ in a neighborhood of $i$ of size $\ell$, indicated by a purple contour in (a).  Notice that spins $l$ that are not in the neighborhood of one of the fixed spins have $h_l^{i,(0)} = 0$ and are indicated in white in (b). (c)~In the main cycle of the algorithm, we apply a series of $\ell$ \gls{gnn} layers with the addition of skip connections.  (d)~The final \gls{gnn} layer is not followed by a skip connection and yields the final values of the field $h_i^{i,(\ell)}$. (e) $P(\sigma_i=+1 \mid \bs_{<i})$ is estimated by applying a sigmoid function to $h_i^{i,(\ell)}$. Periodic (or other) boundary conditions can be considered, but are not shown here for clarity.}
    \label{fig:N4scheme}
\end{figure}

In this Chapter, we introduce the \acrfull{4N} (schematically depicted in \figureref{fig:N4scheme}), an architecture inspired by \glspl{gnn} that implements an autoregressive scheme to learn the \gls{gb} distribution. As long as the number of layers stays finite, this architecture has a number of parameters scaling linearly in the system size and can sample new configurations in $\mathcal{O}(N)$ time, thus achieving the best possible scaling one could hope for in autoregressive architectures. Indeed, \gls{4N} has a better scaling than the various autoregressive architectures presented in \chapterref{cha:ml_sampling} and used in \chapterref{cha:paper_optimization}. In particular, \gls{4N} is directly inspired by the \gls{twobo} architecture~\cite{biazzo2024sparse} described in \sectionref{sec:autoregressive_architectures}, from which it borrows the input local fields; however, it processes them through a sequence of local \gls{gnn} layers rather than a generic \gls{nn}, as discussed in detail in \sectionref{sec:scaling_4n}. Moreover, \gls{4N} has a straightforward physical interpretation. In particular, the choice of the number of layers can be directly linked to the correlation length of the model under study. Finally, the architecture can easily be applied to essentially any statistical system, such as lattices in higher dimensions or random graphs, and it is thus more general than other \glspl{nn}.
As a proof of concept, we evaluate the \gls{4N} architecture on the two-dimensional \gls{ea} spin glass model described in \chapterref{cha:sm_models} and whose three-dimensional version has been studied in \chapterref{cha:paper_optimization}.
We demonstrate that the model succeeds in accurately learning the \gls{gb} distribution, especially for some of the most challenging model instances. Notably, it precisely captures properties such as energy, the correlation function, and the overlap probability distribution.
The main results are summarized in the box below.

\begin{mainresultsbox}
    \begin{itemize}[leftmargin=*, topsep=0pt]
        \item We introduce the \gls{4N} architecture, a sparse autoregressive model based on local message passing, and show that its number of parameters scales as $(c+1)\ell N$ (where $c$ is the average connectivity of the model's topology and $\ell$ is the number of layers), while generation requires $\mathcal{O}(\mathcal{B}(\ell)N)$ operations (\sectionref{sec:architecture_4n} and \sectionref{sec:scaling_4n}).

        \item We show that \gls{4N} captures more sensitive spin-glass observables, including the overlap distribution (\sectionref{sec:overlap_4n}: \figureref{fig:Pq_4n}).

        \item We show that the number of layers required for accurate learning is controlled by the physical correlation length (\sectionref{sec:entropy_kl_4n}: \figureref{fig:KL}; \sectionref{sec:spatial_correlation_4n}: \figureref{fig:xi_and_KL_diffL}).
    \end{itemize}
\end{mainresultsbox}

This Chapter is organized as follows. In \sectionref{sec:methods_4n} we introduce the technical details of the system used as a benchmark (\sectionref{sec:benchmark_4n}), the \gls{ea} model in two dimensions, and describe the practical implementation of the \gls{4N} architecture. In particular, we detail the local message-passing scheme used to compute the autoregressive probabilities (\sectionref{sec:architecture_4n}), discuss the physical interpretation and scaling of the architecture, together with its relation to \gls{twobo} (\sectionref{sec:scaling_4n}), compare different spin-update orders (\sectionref{sec:spin_update_order_4n}), and describe the training data and training procedure (\sectionref{sec:training_4n}). In \sectionref{sec:testing_4n} we test the accuracy of \gls{4N} by comparing configurations generated by the network with \gls{pt} equilibrium configurations. We first consider the energy (\sectionref{sec:energy_4n}) and the cross-entropy and \gls{kl} divergence (\sectionref{sec:entropy_kl_4n}), and then study more sensitive observables such as the overlap distribution (\sectionref{sec:overlap_4n}) and the spatial correlation function (\sectionref{sec:spatial_correlation_4n}). Finally, in \sectionref{sec:conclusions_4n} we summarize the main results, discuss the connection between the number of layers and the physical correlation length, and outline possible future developments. Additional computational details are collected in \appendixref{app:comp_details}.

\section{Methods}\label{sec:methods_4n}

\subsection{The benchmark Gibbs--Boltzmann distribution}\label{sec:benchmark_4n}

In this Chapter, in order to test the \gls{4N} architecture on a prototypically hard-to-sample problem, we will consider the \gls{ea}
spin glass model (\sectionref{sec:models_spin_glasses}) in dimension $d=2$.
All the results reported in the rest of the Chapter are for a $16\times 16$ square lattice, hence with $N=256$ spins. While this system size is modest, it still guarantees a large enough system to investigate correlations at low temperatures, while keeping the problem tractable.

While this model has no finite-temperature spin glass transition (as $d=2$), sampling it via standard local \gls{mcmc} becomes hard for $\beta\gtrsim 1.5$~\cite{ciarella2023machine}.
To this day, the best options for sampling this system at lower temperatures are the \gls{pt} and \gls{pa} algorithms. We have used the former to construct a sample of $M=2^{16}$ equilibrium configurations for several instances of the model and at several temperatures.
Details are given in \sectionref{sec:training_4n}. The \gls{pt}-generated training set is used to train the \gls{4N} architecture, independently for each instance and each temperature. Remember that the goal here is to test the expressivity of the architecture, which is why we train it in the best possible situation, i.e., by maximizing the likelihood of equilibrium configurations at each temperature.
Once the \gls{4N} model has been trained, we perform several comparisons that are reported in \sectionref{sec:testing_4n}.

\subsection{Details of the 4N architecture}\label{sec:architecture_4n}

The \gls{4N} architecture uses a \gls{gnn} structure to respect the locality of the problem, as illustrated in \figureref{fig:N4scheme}. The input, given by the local fields computed from the already fixed spins, is passed through $\ell$ layers of weights $W_{ij}^k$. Each weight corresponds to a directed nearest neighbor link $i \leftarrow j$ (including $i = j$) and $k = 1, \dots, \ell$, therefore the network has a total number of parameters equal to $(c+1) \times \ell \times N$, i.e., linear in $N$ as long as the number of layers $\ell$ and the model connectivity $c$ remain finite. A showcase of the real wall-clock times required for training and generation with $\ell$-\gls{made}, a closely related variant of the linear \gls{4N} architecture, is shown in \appendixref{app:comp_details}.

The operations performed in order to compute $P(\sigma_i=+1 \mid \bs_{<i})$ are the following:
\begin{enumerate}[leftmargin=0.4cm,label=\arabic*.]
    \item \textbf{initialize} the local fields from the input spins $\bs_{<i}$:
    \begin{equation}\nonumber
    h_l^{i,(0)} = \sum_{f(<i)} J_{lf} \sigma_f \ , \qquad \forall l : |i - l| \leq \ell \ .
    \end{equation}
    \item \textbf{iterate} the \gls{gnn} layers
    $\forall k = 1,\cdots, \ell-1$:
    \begin{equation}\nonumber
    h_l^{i,(k)} = \phi^k \left[ \beta W_{ll}^k h_l^{i,(k-1)} + \sum_{j \in \partial l} \beta J_{lj} W_{lj}^k h_j^{i,(k-1)} \right] + h_l^{i,(0)} \ ,
    \end{equation}
    where the sum over $j\in \partial l$ runs over the neighbors of site $l$. The fields are computed $\forall l : |i - l| \leq \ell-k$, see \figureref{fig:N4scheme}.
    \item \textbf{compute} the field on site $i$ at the final layer, \[ h_i^{i,(\ell)} = \phi^\ell \left[ \beta W_{ii}^\ell h_i^{i,(\ell-1)} + \sum_{j \in \partial i} \beta J_{ij} W_{ij}^\ell h_j^{i,(\ell-1)} \right] \ . \]
    \item \textbf{output} \( P(\sigma_i = +1 \mid \bs_{<i}) = \operatorname{Sigm}[2h_i^{i,(\ell)}] \).
\end{enumerate}
Here $\operatorname{Sigm}(x) = 1/(1+e^{-x})$ is the sigmoid function and $\phi^k(x)$ are layer-specific functions that can be used to introduce non-linearities in the system. The fields $h_l^{i,(0)}$ coincide with the fields $h^i_l$ of the \gls{twobo} architecture (\sectionref{sec:autoregressive_architectures}), Eq.~\eqref{eq:hilTB}. Unlike \gls{twobo}, however, \gls{4N} uses the $h_l^{i,(0)}$ of both fixed and unfixed spins, rather than only those of the spins that have not yet been fixed. A detailed comparison between the two architectures is given in \sectionref{sec:scaling_4n}.

In practice, we have observed that the network with identity functions, i.e., $\phi^k(x) = x$ for all $k$, is sufficiently expressive, and using non-linearities does not seem to improve the results. Moreover, linear functions have the advantage of being easily explainable and faster, therefore we have chosen to use them in this Chapter.

\subsection{Physical interpretation, scaling, and relation to TwoBo}\label{sec:scaling_4n}

As described in the previous Section, the \gls{4N} architecture (\figureref{fig:N4scheme}) computes the probability
$P(\sigma_i=+1 \mid \bs_{<i})$
by propagating the $h_l^i$.
The variable $h_l^i$ is interpreted as the local field induced by the fixed variables $\bs_{<i}$ on spin $l$.
Only the fields in a finite neighborhood of variable $i$ need to be considered, because
the initial values of the fields are propagated through a series of \gls{gnn} layers that take into account the locality of the physical problem.

More precisely,
because \gls{gnn} updates are local, and there are $\ell$ of them, in order to compute the final field on site $i$, hence $P(\sigma_i=+1 \mid \bs_{<i})$, we only need to consider the set of fields corresponding to sites at distance at most $\ell$, hence the number of operations scales proportionally to the number of such sites which we call $\mathcal{B}(\ell)$. Because we need to compute $P(\sigma_i=+1 \mid \bs_{<i})$ for each of the $N$ sites, the generation of a new configuration then requires $\mathcal{O}(\mathcal{B}(\ell) \times N)$ steps.
We recall that in a $d$-dimensional lattice $\mathcal{B}(\ell)\propto \ell^d$, while for random graphs $\mathcal{B}(\ell) \propto c^\ell$. We assess how the number of layers $\ell$ should scale with the system size $N$ in \sectionref{sec:spatial_correlation_4n}.

It is useful to compare \gls{4N} with the \gls{twobo} architecture~\cite{biazzo2024sparse} described in \sectionref{sec:autoregressive_architectures}, which directly inspired it. Both architectures take as input the local fields induced by the fixed spins $\bs_{<i}$, Eq.~\eqref{eq:hilTB}, and both output $P(\sigma_i=+1 \mid \bs_{<i})$ through a sigmoid. They differ in which fields are used and in how these fields are processed.

In \gls{twobo}, the input is the vector $\boldsymbol{h}^i$ of the fields acting on all the spins that have not yet been fixed, $l \geq i$, irrespective of their distance from site $i$. The non-zero entries of this vector correspond to the unfixed spins that interact with at least one fixed spin, i.e., to the spins at the boundary of the region of fixed spins, whose number grows with $N$ as $\mathcal{O}(N^{(d-1)/d})$ on $d$-dimensional lattices and as $\mathcal{O}(N)$ on random graphs. The vector $\boldsymbol{h}^i$ is then passed to a generic \gls{nn}, such as a multilayer perceptron, which approximates the function $\rho_i$ in Eq.~\eqref{eq:twoboP}. Since the number of non-zero inputs grows with $N$, so does the number of parameters needed to process them, yielding $\mathcal{O}(N^{(2d-1)/d})$ parameters on $d$-dimensional lattices and $\mathcal{O}(N^2)$ on random graphs.

In \gls{4N}, instead, the fields are considered for all sites $l$, both fixed and unfixed, but only within distance $\ell$ of site $i$, so that their number $\mathcal{B}(\ell)$ does not depend on $N$. Moreover, these fields are not fed to a generic \gls{nn}: they are propagated through $\ell$ \gls{gnn} layers whose weights $W_{lj}^k$ are attached to the edges of the interaction graph and combined with the couplings $\beta J_{lj}$, so that at each layer information travels only between interacting spins. As a result, the number of parameters is $(c+1)\times\ell\times N$, linear in $N$ for any graph of finite connectivity $c$. Finally, while in \gls{twobo} distant spins at the boundary of the region of fixed spins enter the input on the same footing as nearby ones, in \gls{4N} the number of layers $\ell$ explicitly sets the range over which the fixed spins can influence $\sigma_i$. This is what allows us to relate $\ell$ to the correlation length of the model in \sectionref{sec:spatial_correlation_4n}.

\subsection{Spin update order}\label{sec:spin_update_order_4n}

\begin{figure}[!t]
    \centering
    \begin{minipage}[b]{0.45\textwidth}
        \centering
        \includegraphics[width=\textwidth]{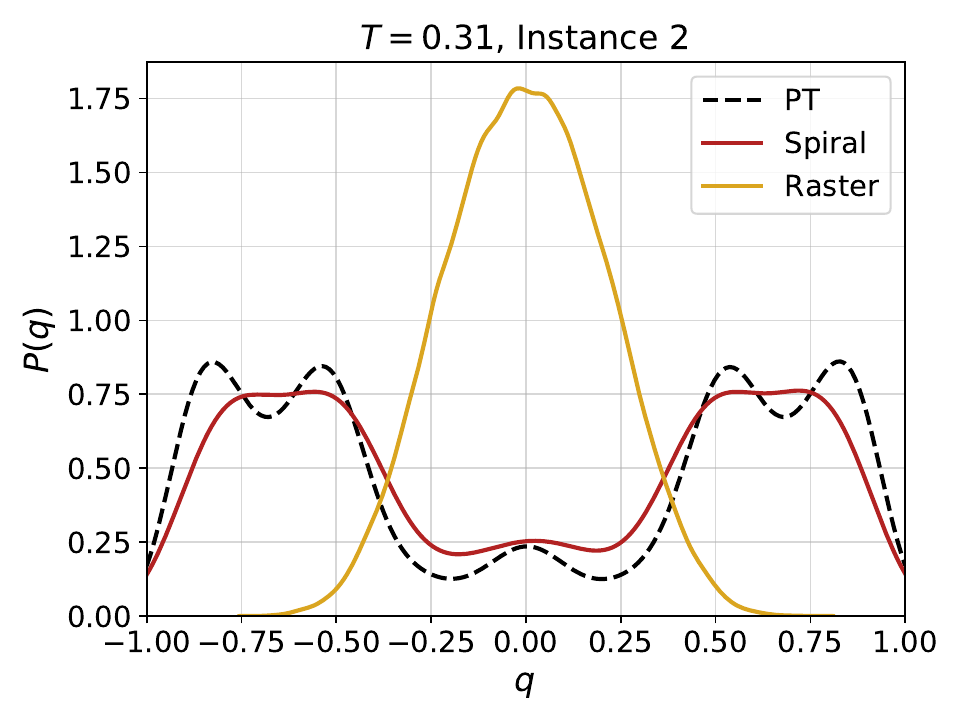}

    \end{minipage}
    \hfill
    \begin{minipage}[b]{0.45\textwidth}
        \centering
        \includegraphics[width=\textwidth]{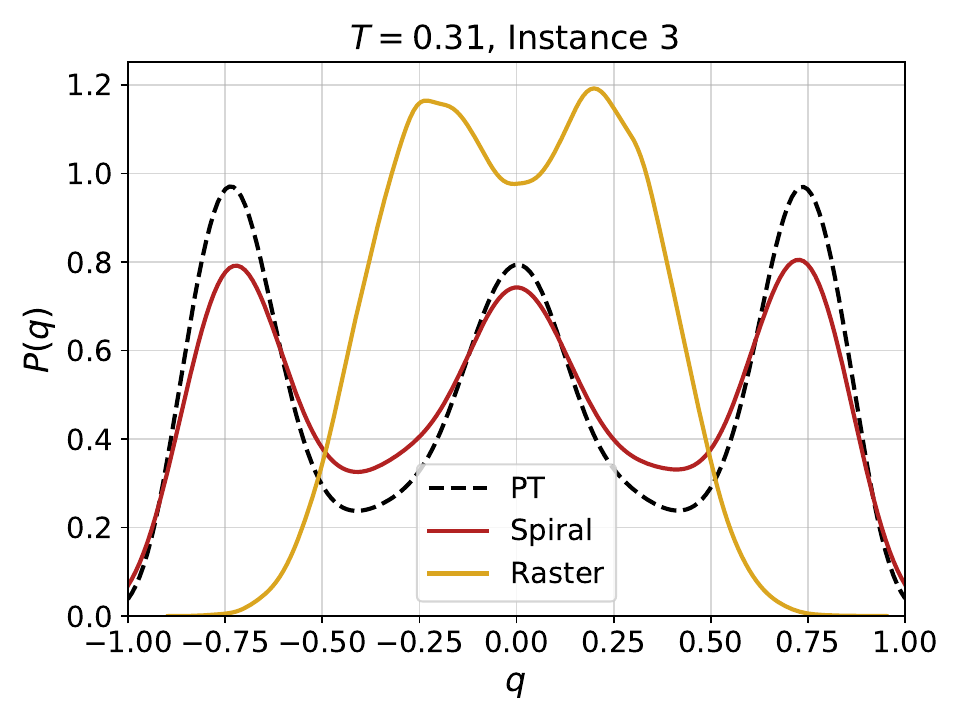}

    \end{minipage}
    \caption{Comparison of the probability distribution of the overlap obtained using different update sequences of the spins for $\ell = 10$. The black dashed line is obtained using data gathered via \gls{pt}, while solid color lines are obtained using \gls{4N} with different update sequences. \textit{Spiral:} spins are updated following a spiral going from the outside to the inside of the lattice. \textit{Raster:} spins are updated \textbf{row by row} \textbf{from left to right}. It appears that the spiral update performs much better than the raster update for the \gls{4N} architecture in equal training conditions, something that is not observed when training, for instance, the \gls{made} architecture. This effect could be related to the locality characteristics of the \gls{4N} architecture.}
    \label{fig:PqSI3}
\end{figure}

Autoregressive models such as \gls{4N} are based on an ordering of spins to implement Eq.~\eqref{eq:factored}.
One can choose a simple raster scan (i.e., from left to right on one row and updating each row from top to bottom sequentially) or any other scheme of choice, see e.g. Refs.~\cite{trinquier2021efficient,teoh2024autoregressive} for a discussion.
In this Chapter, we have adopted a spiral scheme, in which the spins at the edges of the system are updated first, and then one moves in spirals towards the central spins. As shown in \figureref{fig:PqSI3}, it appears that \gls{4N} performs better, for equal training conditions, when the spins are updated following a spiral scheme with respect to, for instance, a raster scheme. For this reason, although better choices of the training hyperparameters could yield better results, we have chosen to use the spiral update in the rest of the Chapter.

\subsection{Model training}\label{sec:training_4n}

The training has been carried out maximizing the likelihood of the data, a procedure which is equivalent to minimizing the \gls{kl} divergence $D_{\mathrm{KL}}(P_{\mathrm{GB}} \parallel P_{\mathrm{NN}})$, with $P_{\mathrm{GB}}$ estimated by the training set.
We used an Adam optimizer with batch size 128 for 80 epochs and a learning rate of 0.001 with exponential decay in time. Training is stopped if the loss has not improved in the last 10 steps, and the lowest-loss model is considered.

We use a training set of $M=2^{16}$ configurations obtained at several temperatures using a \gls{pt} algorithm for different instances of the couplings $J_{ij}$, and for a $16\times 16$ two-dimensional square lattice with open boundary conditions. Data were gathered in runs of $2^{27}$ steps by considering $2^{26}$ steps for thermalization and then taking one configuration every $2^{10}$ steps. Temperature swap moves, in which one swaps two configurations at nearby temperatures, were attempted once every 32 normal Metropolis sweeps.
The choice of $M=2^{16}$ was motivated based on previous studies of the same physical system~\cite{ciarella2023machine}.

\section{Testing the 4N architecture}\label{sec:testing_4n}

\subsection{Energy}\label{sec:energy_4n}

\begin{figure}[!t]
    \centering
\includegraphics[width=0.5
\columnwidth]{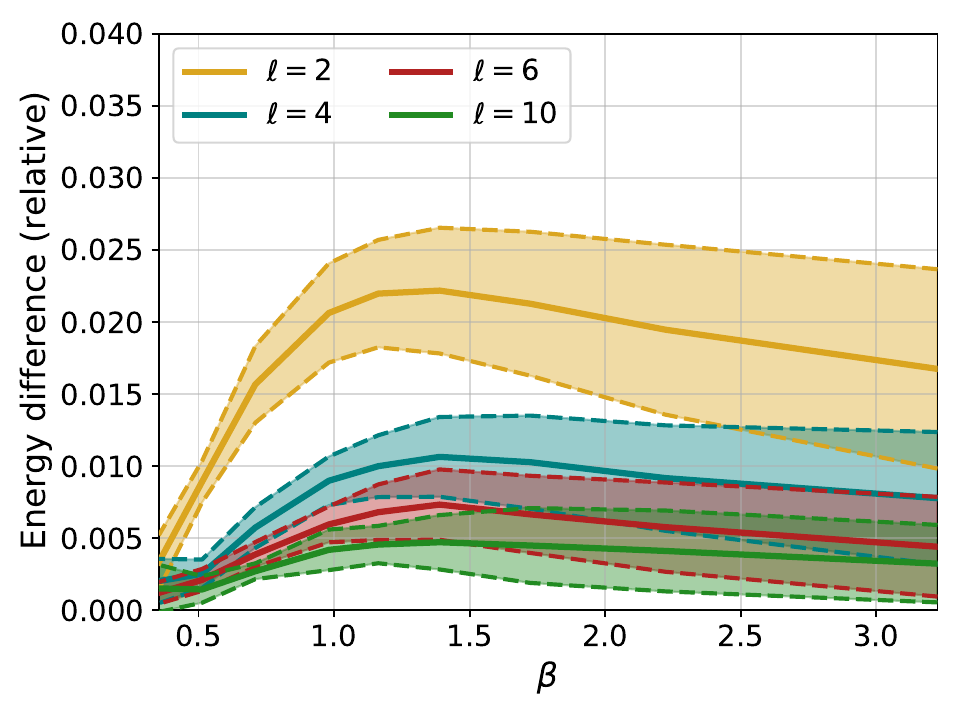}%
    \caption{Relative difference in mean energy between the configurations generated by the \gls{4N} architecture and by \gls{pt}, for different numbers of layers $\ell$ and different values of the inverse temperature $\beta$. Solid lines indicate averages over 10 different instances, while the dashed lines and the colored area identify the region corresponding to plus or minus one standard deviation.}
    \label{fig:energy_diff}
\end{figure}

We begin by comparing the mean energy of the configurations generated by the model with the mean energy of the configurations generated via \gls{pt}, which is important because the energy plays a central role in the \gls{mh} reweighting scheme of Eq.~\eqref{eq:prob}. \figureref{fig:energy_diff} shows the relative energy difference,
as a function of inverse temperature $\beta$ and number of layers $\ell$, averaged over 10 different instances of the disorder.  First, it is clear that adding layers improves results remarkably. We stress that, since the activation functions of our network are linear, adding layers only helps in taking into account spins  that are further away, but does not increase expressivity for already considered spins.\footnote{Additionally, as shown in \chapterref{cha:paper_diffusion}, the addition of more linear layers could also help in speeding up the training procedure. This effect, however, has not been tested in this scenario.} Second, we notice that the relative error found when using 6 layers or more is small for all temperatures considered. Finally, we notice that the behavior of the error is non-monotonic, and indeed appears to decrease for low temperatures even for networks with few layers.

\begin{figure}[t]
    \centering
        \includegraphics[width=.45\textwidth]{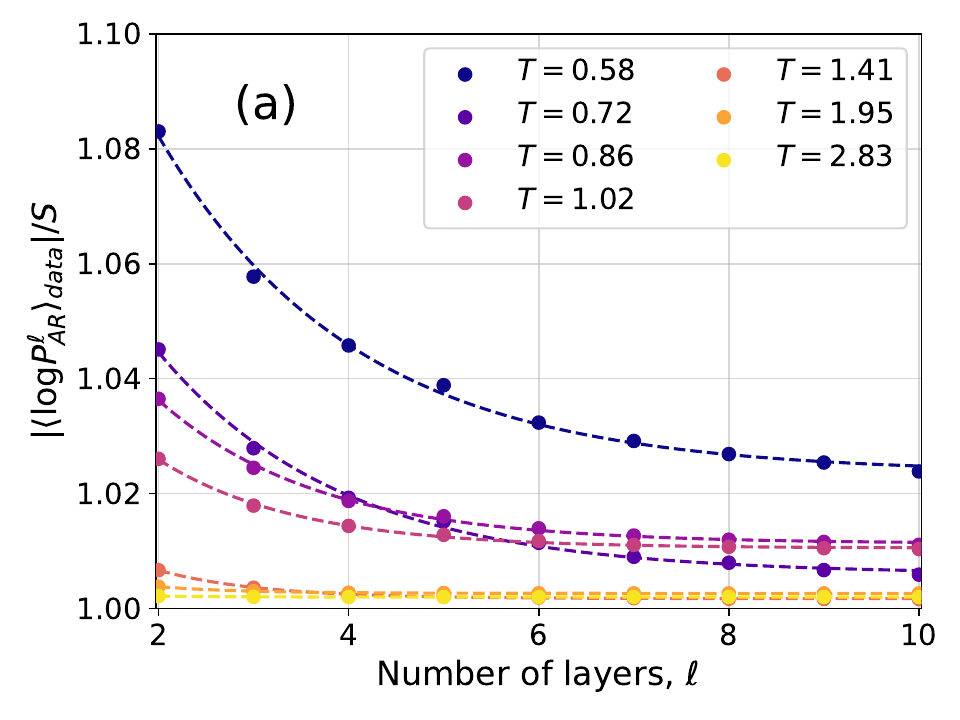}
        \includegraphics[width=.45\textwidth]{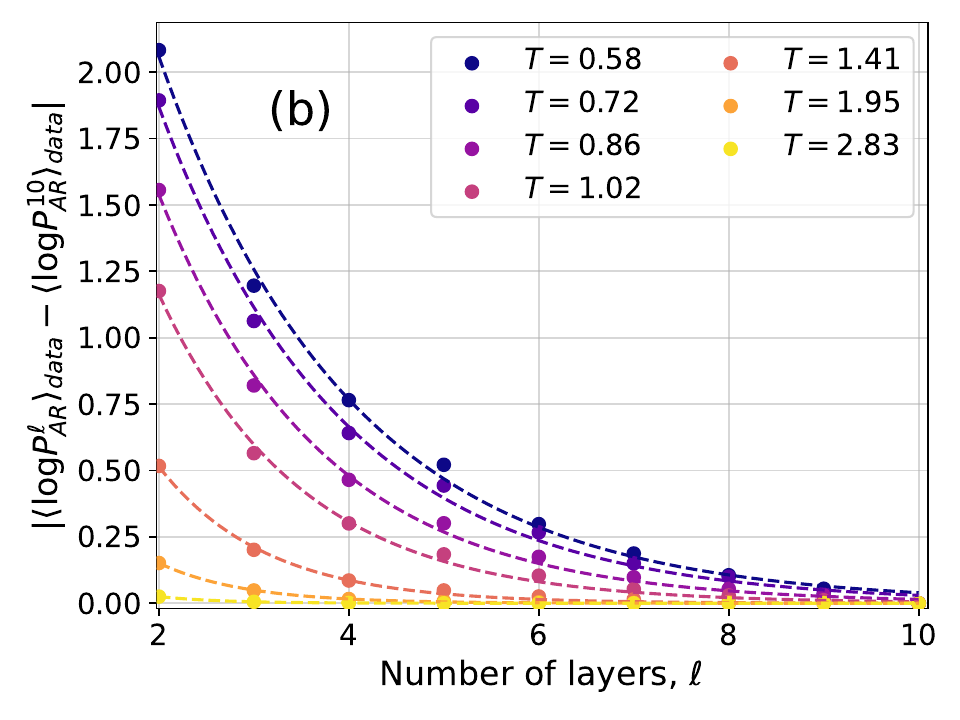}
    \caption{(a) Ratio between the cross-entropy $|\langle \log P^\ell_\mathrm{NN} \rangle_\mathrm{data}|$ and the \gls{gb} entropy $S_\mathrm{GB}$ for different values of the temperature $T$ and of the number of layers $\ell$. Both $|\langle \log P^\ell_\mathrm{NN} \rangle_\mathrm{data}|$ and $S_\mathrm{GB}$ are averaged over 10 samples. Dashed lines are exponential fits in the form $Ae^{-\ell/\overline{\ell}} + C$. (b) Absolute difference between $\langle \log P^\ell_\mathrm{NN} \rangle_\mathrm{data}$ at various $\ell$ and at $\ell = 10$. Dashed lines are exponential fits in the form $Ae^{-\ell/\overline{\ell}}$.
    }
    \label{fig:KL}
\end{figure}

\begin{figure}[t]
    \centering
    \begin{minipage}[b]{0.45\textwidth}
        \centering
        \includegraphics[width=\textwidth]
        {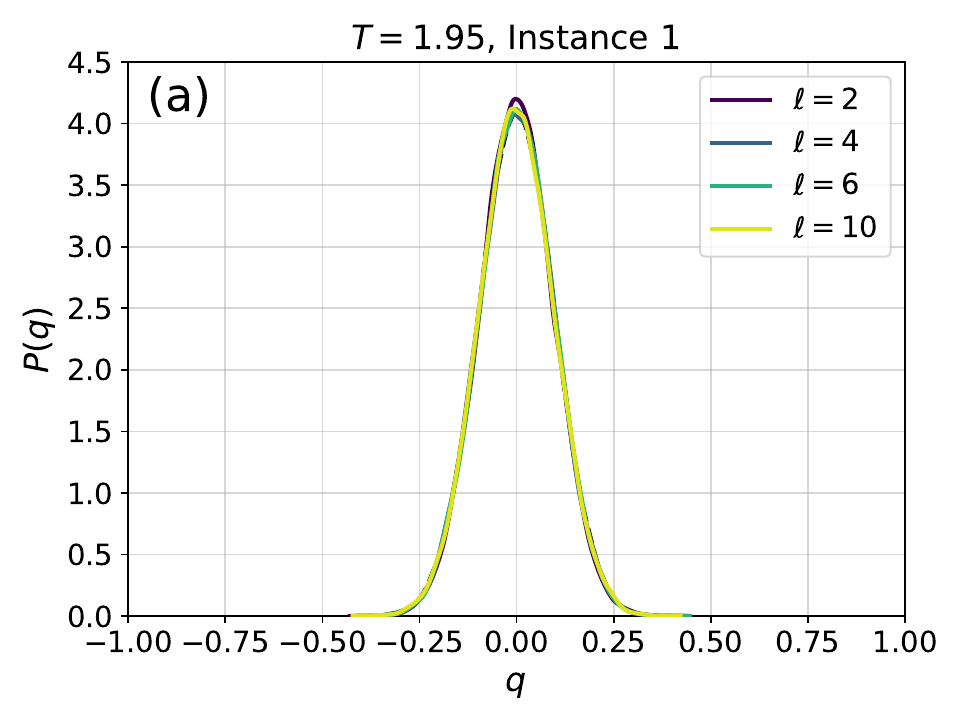}
    \end{minipage}
    \hfill
    \begin{minipage}[b]{0.45\textwidth}
        \centering
        \includegraphics[width=\textwidth]{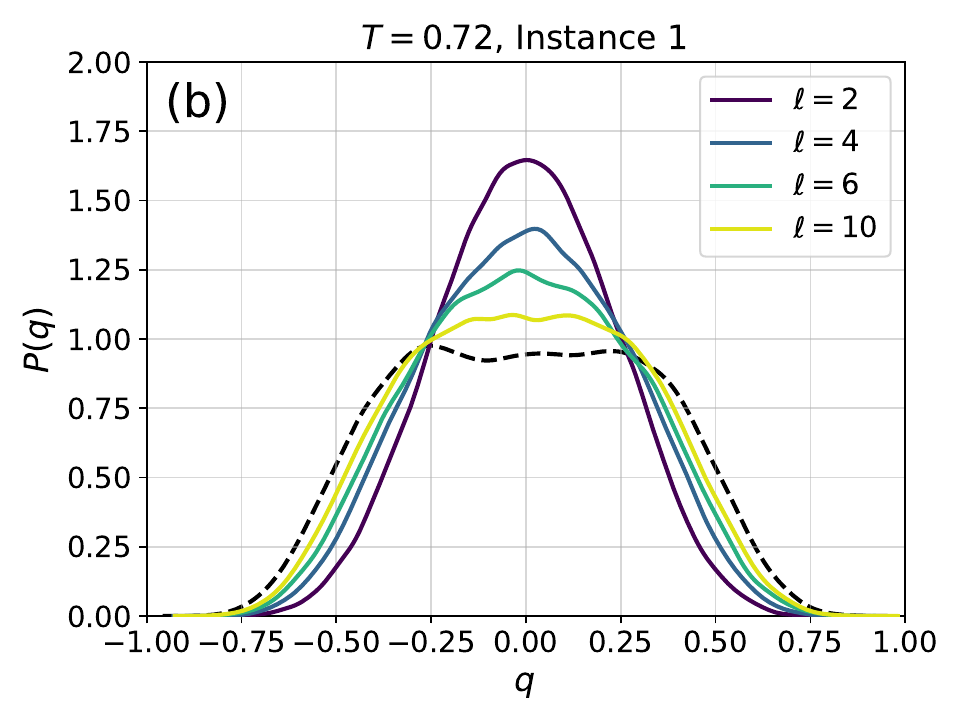}

    \end{minipage}
    \vskip\baselineskip
    \begin{minipage}[b]{0.45\textwidth}
        \centering
        \includegraphics[width=\textwidth]{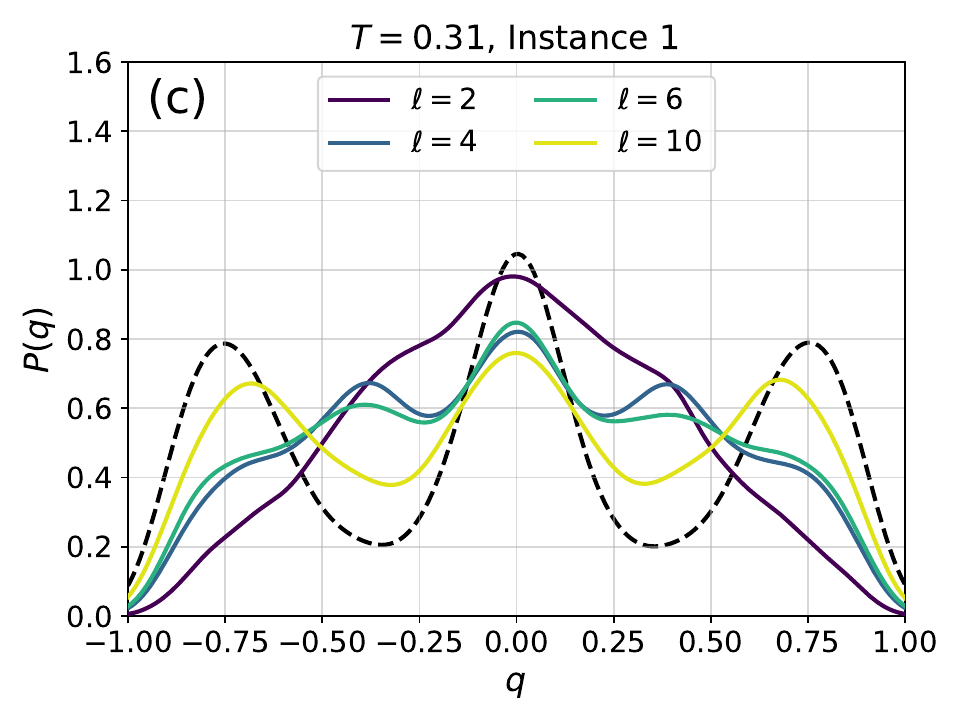}

    \end{minipage}
    \hfill
    \begin{minipage}[b]{0.45\textwidth}
        \centering
        \includegraphics[width=\textwidth]{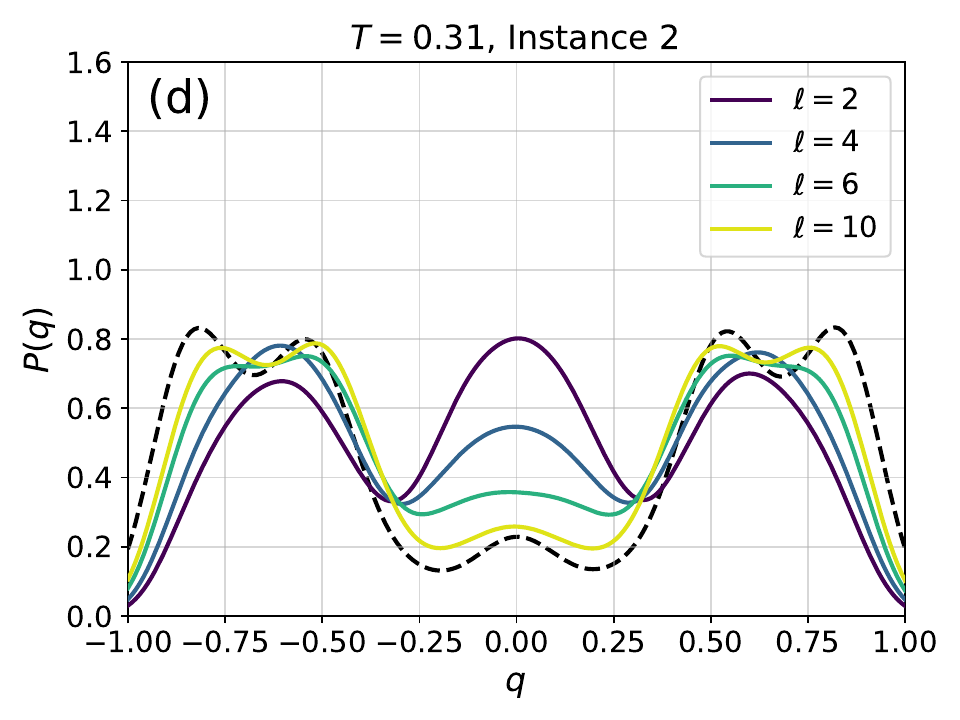}

    \end{minipage}
    \caption{Examples of the probability distribution of the overlap, $P(q)$, for different instances of the disorder and different temperatures. Solid color lines correspond to configurations generated using \gls{4N}, while dashed black lines correspond to the $P(q)$ obtained from equilibrium configurations generated via \gls{pt}. (a)~At high temperature, even a couple of layers are enough to reproduce well the distribution. (b)~At lower temperatures more layers are required, as expected because of the increase of the correlation length and of the complexity of the \gls{gb} distribution.
    (c)~Even lower temperature for the same instance.
    (d)~A test on a more complex instance shows that \gls{4N} is capable of learning even non-trivial forms of $P(q)$.
    }
    \label{fig:Pq_4n}
\end{figure}

\subsection{Entropy and Kullback--Leibler divergence}\label{sec:entropy_kl_4n}

Next, we consider the \gls{kl} divergence between the learned probability distribution $P_\mathrm{NN}$ and the target probability distribution $P_{\mathrm{GB}}$, $D_{\mathrm{KL}}(P_{\mathrm{GB}} \parallel P_{\mathrm{NN}})$.
Indicating with $\<\, \cdot \, \>_\mathrm{GB}$ the average with respect to $P_\mathrm{GB}$, we have
\begin{equation}
    D_{\mathrm{KL}}(P_{\mathrm{GB}} \parallel P_{\mathrm{NN}}) = \< \log P_\mathrm{GB}\>_\mathrm{GB} -\< \log P_\mathrm{NN} \>_\mathrm{GB} \ .
\end{equation}
The first term $\< \log P_\mathrm{GB}\>_\mathrm{GB}=-S_{\mathrm{GB}}(T)$ is minus the entropy of the \gls{gb} distribution and does not depend on $P_\mathrm{NN}$, hence we focus on the cross-entropy $-\< \log P_\mathrm{NN} \>_\mathrm{GB}$ as a function of the number of layers for different temperatures. Minimizing this quantity corresponds to minimizing the \gls{kl} divergence. In the case of perfect learning, i.e., $D_{\mathrm{KL}} = 0$, we have $-\< \log P_\mathrm{NN} \>_\mathrm{GB}=S_{\mathrm{GB}}(T)$. In \figureref{fig:KL} we compare the cross-entropy, estimated
as $-\< \log P_\mathrm{NN} \>_\mathrm{data}$ on the data generated by \gls{pt},
with $S_{\mathrm{GB}}(T)$ computed using thermodynamic integration. We find a good match for large enough $\ell$, indicating an accurate training of the \gls{4N} model that does not suffer from mode collapse.

In order to study more carefully how changing the number of layers affects the accuracy of the training, in \figureref{fig:KL} we have also shown the difference $|\langle \log P^\ell_\mathrm{NN} \rangle_\mathrm{data}- \langle \log P^{10}_\mathrm{NN} \rangle_\mathrm{data}|$ as a function of the number of layers $\ell$ for different temperatures. The plots are compatible with an exponential decay in the form $Ae^{-\ell/\overline{\ell}}$, with $\overline{\ell}$ thus being an estimate of the number of layers above which the \gls{4N} architecture becomes accurate.
We thus need to understand how $\overline{\ell}$ changes with temperature and system size. To do so, we need to introduce appropriate correlation functions, as we do next.

\begin{figure}[t]
    \centering
    \begin{minipage}[b]{0.45\textwidth}
        \centering
        \includegraphics[width=\textwidth]{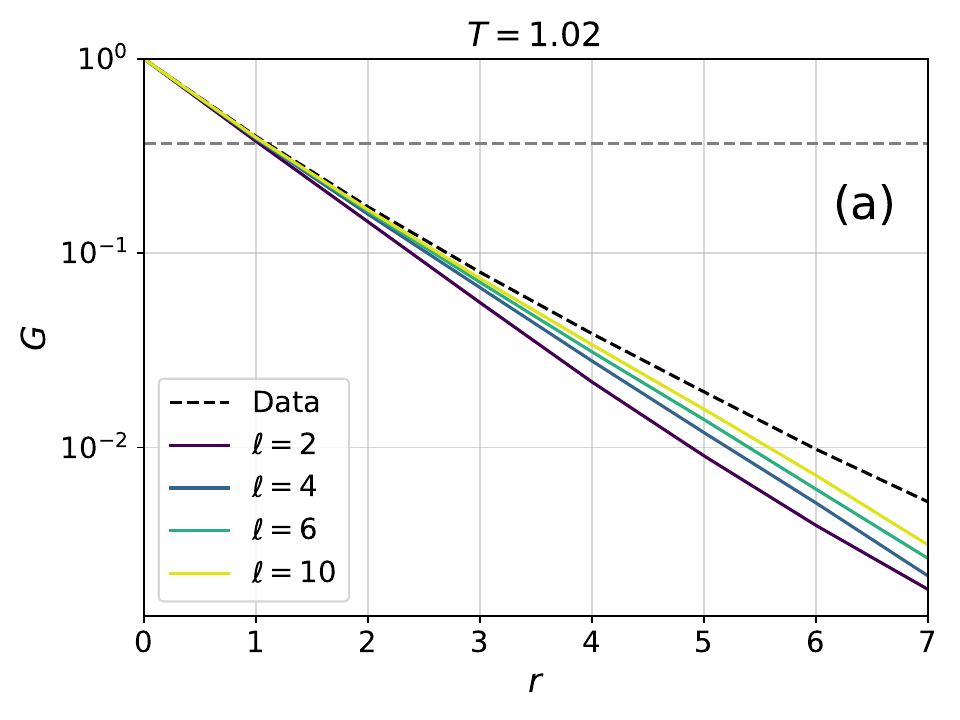}
    \end{minipage}
    \hfill
    \begin{minipage}[b]{0.45\textwidth}
        \centering
        \includegraphics[width=\textwidth]{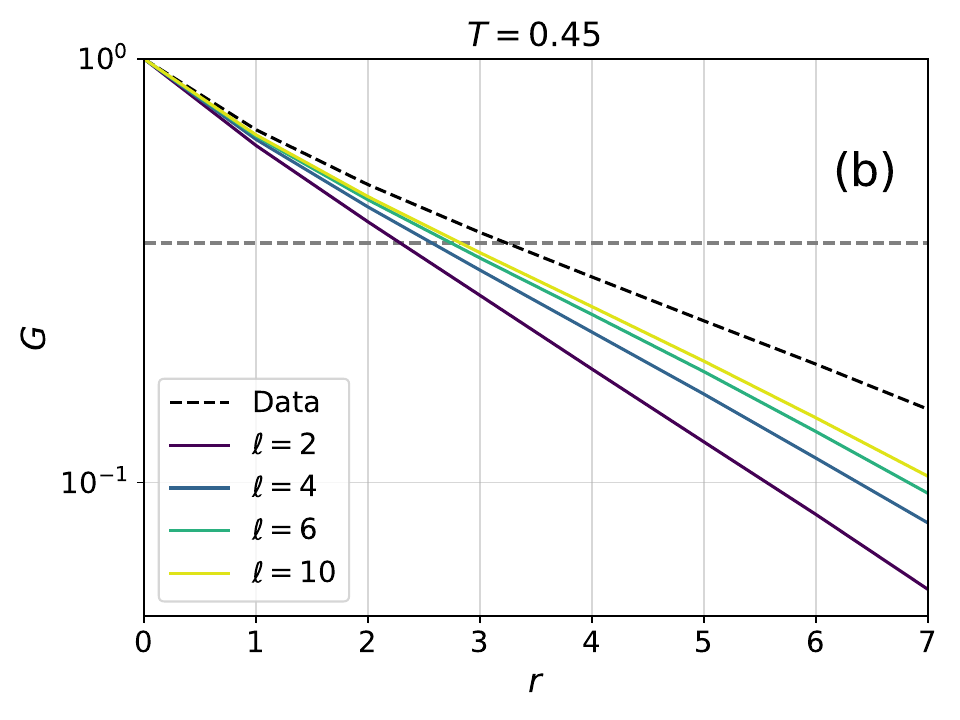}
    \end{minipage}
    \caption{Comparison between the spatial correlation functions obtained from \gls{4N} and those obtained from \gls{pt}, at different high (a) and low (b) temperatures and for different numbers of layers. The grey dashed lines correspond to the value $1/e$ that defines the correlation length $\xi$. Data are averaged over 10 instances.}
    \label{fig:correlation_function}
\end{figure}

\subsection{Overlap distribution function}\label{sec:overlap_4n}

In order to show that the \gls{4N} architecture is able to capture more complex features of the \gls{gb} distribution, we have considered a more sensitive observable:  the probability distribution of the overlap, $P(q)$, which we defined in \sectionref{sec:models_spin_glasses}.

Examples for two different instances at several temperatures are shown in \figureref{fig:Pq_4n}. At high temperatures, even very few layers are able to reproduce the distribution of the overlaps. When going to lower temperatures, and to more complex shapes of $P(q)$, however, the number of layers that is required to have a good approximation of $P(q)$ increases. This result is compatible with the intuitive idea that an increasing number of layers is required to reproduce a system at low temperatures, where the correlation length is large.

As shown in \figureref{fig:PqSI2}, the performance of \gls{4N} is on par with that of other architectures with more parameters.

\begin{figure}[t]
    \centering
    \begin{minipage}[b]{0.32\textwidth}
        \centering
        \includegraphics[width=\textwidth]{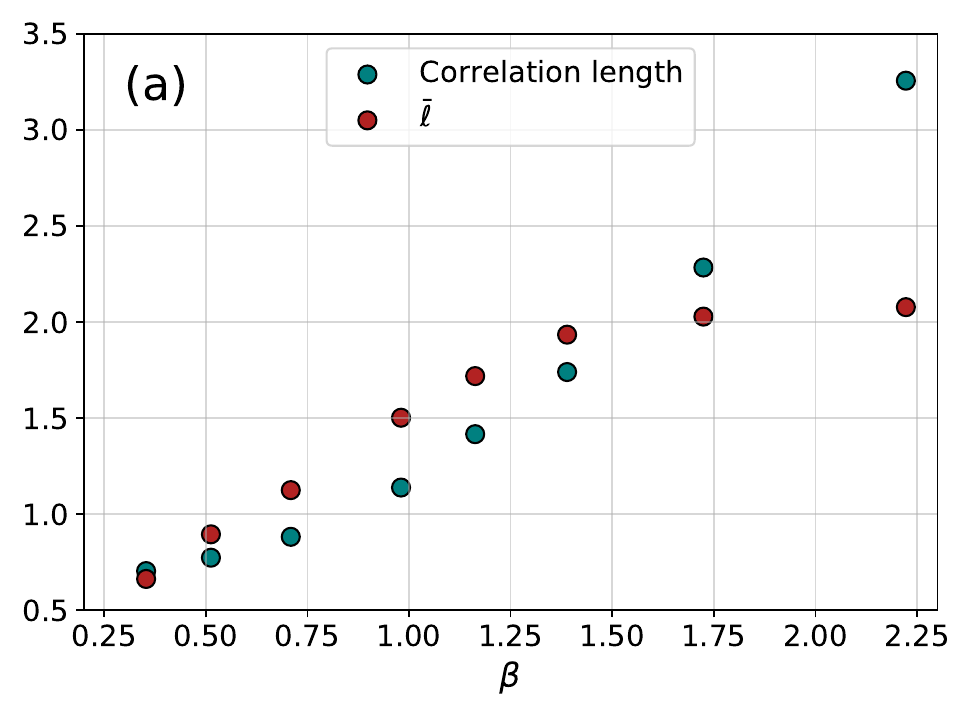}
    \end{minipage}
    \hfill
    \begin{minipage}[b]{0.32\textwidth}
        \centering
        \includegraphics[width=\textwidth]{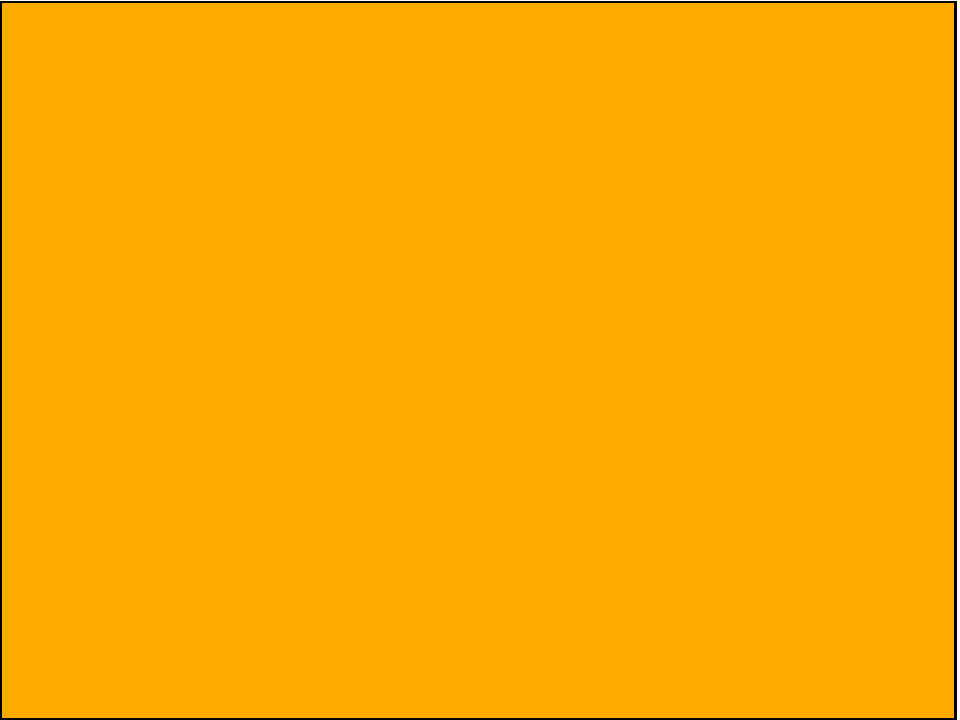}
    \end{minipage}
    \hfill
    \begin{minipage}[b]{0.32\textwidth}
        \centering
        \includegraphics[width=\textwidth]{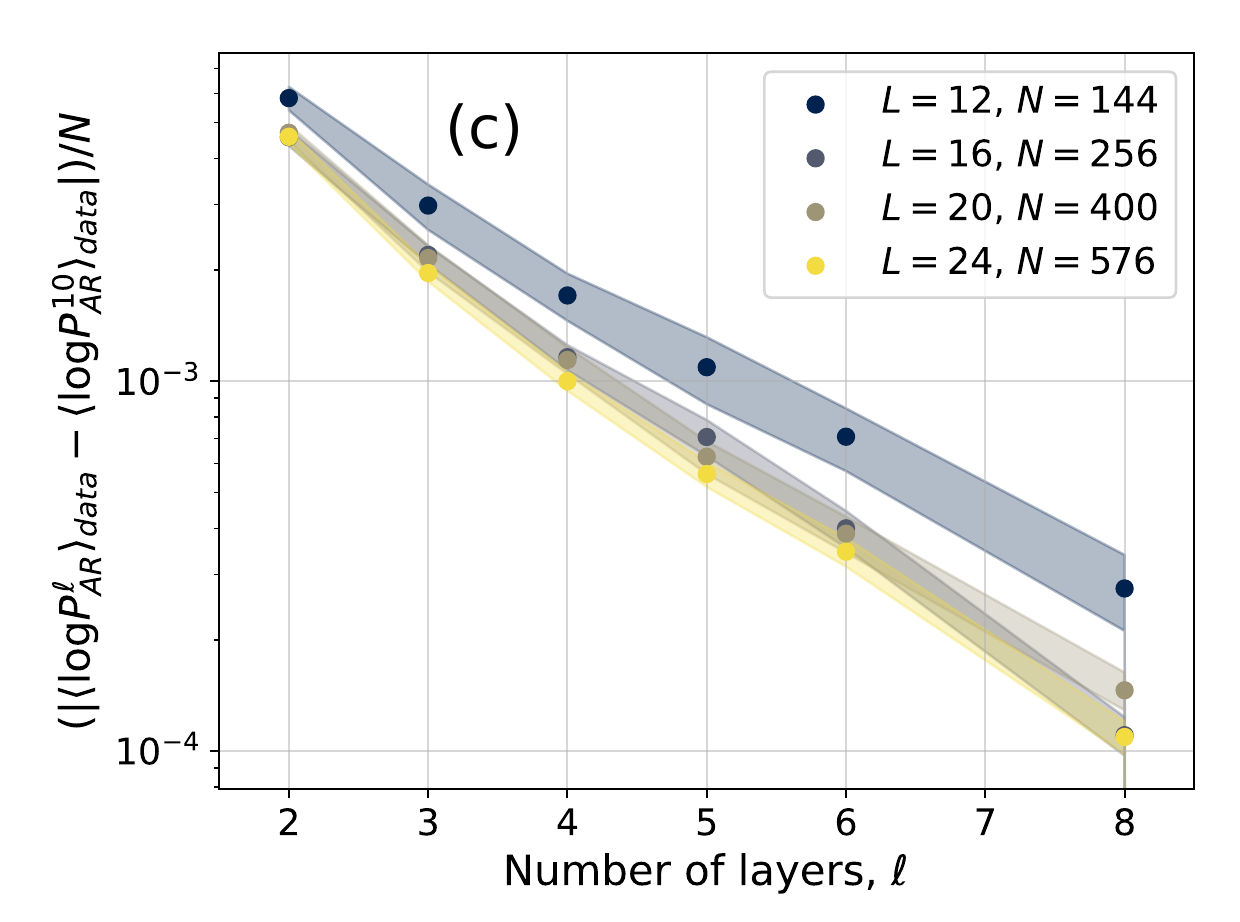}
    \end{minipage}
    \caption{
    (a) Comparison between the correlation length $\xi$ and the decay parameter $\overline{\ell}$ of the exponential fit as a function of the inverse temperature $\beta$. Both data sets are averaged over 10 instances. The data are limited to $T \geq 0.45$ because below that temperature the finite size of the sample prevents us from obtaining a reliable estimate of the correlation length.
    (b) Absolute difference between $\langle \log P^\ell_\mathrm{NN} \rangle_\mathrm{data}$ at various $\ell$ and at $\ell = 10$ for $T = 1.02$ and different system sizes, shown in lin-lin scale.
    (c) Same quantity as in panel (b), shown in log-lin scale. Data are averaged over ten different instances of the disorder and the colored areas identify regions corresponding to plus or minus one standard deviation.
    }
    \label{fig:xi_and_KL_diffL}
\end{figure}

\begin{figure}[!th]
    \centering
    \begin{minipage}[b]{0.45\textwidth}
        \centering
        \includegraphics[width=\textwidth]{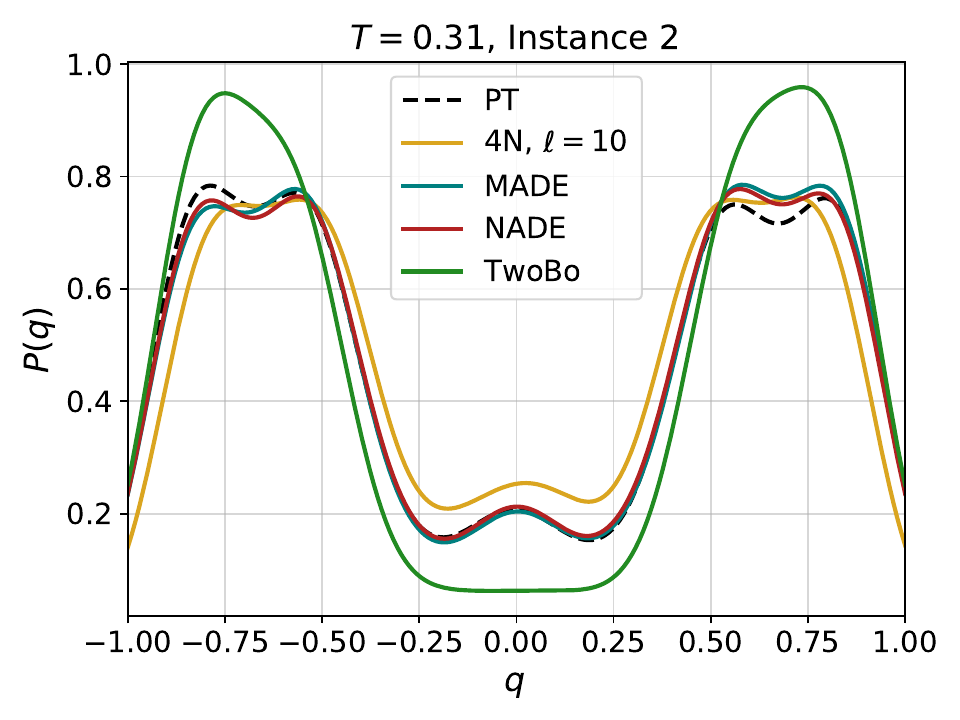}

    \end{minipage}
    \hfill
    \begin{minipage}[b]{0.45\textwidth}
        \centering
        \includegraphics[width=\textwidth]{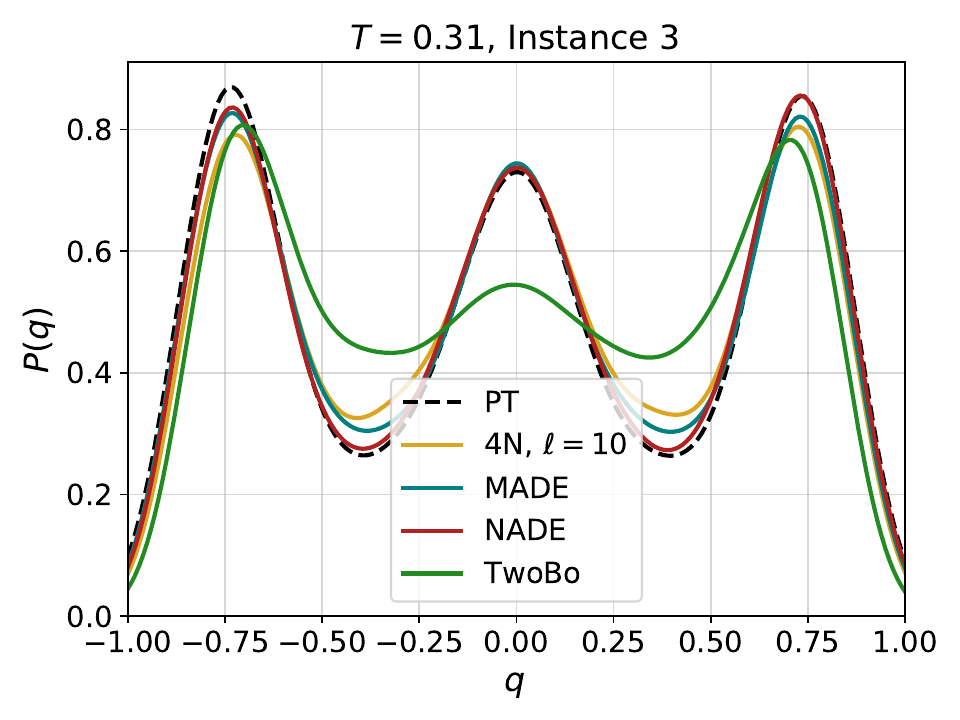}

    \end{minipage}
    \caption{Comparison of the probability distribution of the overlap obtained using different architectures: \gls{4N} with $\ell = 10$ layers (12160 parameters), shallow \gls{made} (32640 parameters), \gls{nade} with $N_h = 64$ (32768 parameters) and \gls{twobo} (4111 parameters). The black dashed line is obtained using data gathered via \gls{pt}, while solid color lines are obtained using the different architectures. From a quick qualitative analysis \gls{4N} performs comparably to \gls{made} and \gls{nade} despite having fewer parameters. Moreover, it also performs better than \gls{twobo}. Despite the latter having fewer parameters in this $N = 256$ case, \gls{4N} has a better scaling when increasing the system size, $\mathcal{O}(N)$ compared to $\mathcal{O}(N^\frac{3}{2})$, as discussed in \sectionref{sec:autoregressive_architectures} and \sectionref{sec:scaling_4n}. The \gls{twobo} implementation was obtained from the authors' GitHub repository~\cite{github_twobo} and slightly modified to support supervised learning (which however could be improved by a different choice of the hyperparameters used for training).}
    \label{fig:PqSI2}
\end{figure}

\subsection{Spatial correlation function}\label{sec:spatial_correlation_4n}

To better quantify spatial correlations,
from the overlap field, a proper
correlation function for a spin glass system can be defined as~\cite{fernandez2016universal}
\begin{equation}
    G(r) = \frac{1}{\mathcal{N}(r)} \sum_{i,j : d_{ij}=r} \overline{\langle q_i q_j \rangle} \ ,
\end{equation}
where $r=d_{ij}$ is the lattice distance of sites $i,j$, ${q_i = \sigma^1_i \sigma^2_i}$ is the local overlap,
$\mathcal{N}(r) = \sum_{i,j: d_{ij}=r} 1$ is the number of pairs of sites at distance $r$, and the overline $\overline{\cdot}$ denotes the average over the disorder configurations.
Note that in this way $G(0)=1$ by construction.
Results for $G(r)$ at various temperatures are shown in \figureref{fig:correlation_function}. It is clear that increasing the number of layers leads to a better agreement at lower temperatures. Interestingly, architectures with a lower number of layers produce a smaller correlation function at any distance, which shows that upon increasing the number of layers the \gls{4N} architecture is effectively learning the correlation of the \gls{gb} measure.

To quantify this intuition, we extract from the exact $G(r)$ of the \gls{ea} model a correlation length $\xi$, from the relation
$G(\xi)=1/e$. Then, we compare $\xi$ with $\overline{\ell}$, i.e., the number of layers above which the model becomes accurate, extracted from \figureref{fig:KL}.
These two quantities
are compared in \figureref{fig:xi_and_KL_diffL} as a function of temperature, showing that they are roughly proportional. Actually $\overline{\ell}$ seems to grow even slower than $\xi$ at low temperatures.
In \figureref{fig:xi_and_KL_diffL} we also reproduce the results of \figureref{fig:KL}b for different sizes of the system. The curves coincide for large enough values of $N$, showing that the value of $\ell$ saturates to a system-independent value when increasing the system size. We are thus able to introduce a physical criterion to fix the optimal number of layers needed for the \gls{4N} architecture to perform well: $\ell$ must be of the order of the correlation length $\xi$ of the model at that temperature.

We recall that the \gls{4N} architecture requires $(c+1) \times \ell \times N$ parameters, where $c$ is the average connectivity of the graph ($c = 2d$ for a $d$-dimensional lattice), and $\mathcal{O}(\mathcal{B}(\ell)\times N)$ operations to generate a new configuration.
We thus conclude that, for a model with a correlation length $\xi$ that remains finite for $N\to\infty$, we can choose $\ell$ proportional to $\xi$, hence achieving the desired linear scaling with system size both for the number of parameters and the number of operations.

\section{Discussion}\label{sec:conclusions_4n}

In this Chapter we have introduced a new, physics-inspired \gls{4N} architecture for the approximation of the \gls{gb} probability distribution of a spin glass system of $N$ spins.
The \gls{4N} architecture is inspired by the previously introduced \gls{twobo}~\cite{biazzo2024sparse}, but it implements explicitly the locality of the physical model via a \gls{gnn} structure.

The \gls{4N} network possesses many desirable properties. (i)~The architecture has a physical interpretation, with the required number of layers being directly linked to the correlation length of the original data. (ii)~As a consequence,
if the correlation length of the model is finite, the required number of parameters for a good fit scales linearly in the number of spins, thus greatly improving the scalability with respect to previous architectures. (iii)~The architecture is very general, and can be applied to lattices in all dimensions as well as arbitrary interaction graphs without losing the good scaling of the number of parameters, as long as the average connectivity remains finite. It can also be generalized to systems with more than two-body interactions by using a factor graph representation in the \gls{gnn} layers.

As a benchmark study,
we have tested that the \gls{4N} architecture is powerful enough to reproduce key properties of the two-dimensional \gls{ea} spin glass model, such as the energy, the correlation function and the probability distribution of the overlap.

There are two main immediate follow-up studies for the \gls{4N} architecture. The first is to check whether, instead of training it by using data from \gls{pt}, it is possible to apply the \gls{ga} procedure studied in the previous Chapters using \gls{4N} as the model of choice instead of the \gls{made} we considered. In particular, in the \gls{4N} case a self-consistent procedure could be applied in which the number of layers changes as the temperature is lowered and the correlation length of the model increases. The second is to implement the architecture efficiently. Indeed, in this Chapter we focused more on designing the architecture and less on implementing it efficiently to make maximal use of its sparsity properties also on parallel hardware like \glspl{gpu}, thus obtaining a model that is slower, in terms of runtimes, than the shallow \gls{made} model considered in the previous Chapters. These two points are crucial to obtain a competitive method. Only once they are addressed will it be possible to assess the performance of \gls{4N} as a sampler in genuinely hard regimes (lower temperatures, larger sizes, three-dimensional lattices) and to compare it quantitatively with other proposals, such as \gls{made}-based \gls{ga}, \gls{twobo}, or \gls{pt} itself.

\section*{Code availability}
The code and data for this Chapter are the companion material for Ref.~\cite{del2025nearest} and are available at the Zenodo repository \cite{zenodo4n}.

\clearpage

\part{Conclusions and perspectives}\label{part:conclusions_perspectives}

\chapterwithsummary{Conclusions}{This chapter summarizes and reframes the main results of the thesis.}\label{cha:conclusions}
In this thesis, we studied the application of machine learning techniques to the simulation of systems in statistical mechanics.

\partref{part:background} was dedicated to describing the background of the thesis. In particular, after briefly introducing the main models taken into consideration (\chapterref{cha:sm_models}) and the main classical algorithms used for sampling (\chapterref{cha:classical_sampling}), in \chapterref{cha:ml_sampling} we described the new field of machine-learning-assisted simulations. We introduced some of the main techniques and architectures used in state-of-the-art approaches, framing the main questions of this thesis: can machine-learning-assisted methods be useful for sampling? And how do they compare with classical algorithms?

We tackled these questions in \partref{part:results}. In particular, in \chapterref{cha:paper_diffusion} we first considered how generative models fare when applied to a situation in which classical algorithms struggle, namely when a phase transition occurs and, in particular, when the \acrlong{csd} phenomenon comes into play. To study this question, we considered a diffusion model applied to the Gaussian model from statistical field theory, seen as the $n \to \infty$ limit of the $O(n)$ model. For this relatively simple system, we were able to characterize analytically the training of the score under gradient flow. This allowed us to identify an interesting phenomenon: when the network architecture matches the form of the exact score, a slowing down appears in the training dynamics, which becomes slower as the critical point is approached. However, the addition of a second layer greatly reduces this slowing down phenomenon. From this simple example, we derive that, although hardness of sampling can sometimes be reflected in the hardness of training a generative model, this property is nonuniversal, and suitable choices of the architecture can, in some cases, help to overcome the \acrlong{csd} that hinders classical numerical simulations.

Having established that generative models can, in some cases, perform on par with or better than classical methods when training data are given, we moved to the much harder question of studying how they can effectively be trained when data are not available. This is indeed the typical setting of sampling in statistical mechanics, in which only the form of the unnormalized probability distribution is known. We therefore considered the \acrlong{ga} procedure, in which the generative model is used to equilibrate the system at progressively lower temperatures while at the same time being retrained on the newly equilibrated configurations. To do this, in \chapterref{cha:paper_cw} we considered the application of the \acrlong{ga} procedure with the \gls{made} architecture to the case of the famous \acrlong{cw} model. Also in this case, we were able to characterize the training dynamics of the model, and we used this characterization to study the \acrlong{ga} procedure. In particular, we found that using local \acrlong{mh} moves alternated with the global moves proposed by the \acrlong{nn} is fundamental for the procedure to work. Additionally, we verified that \acrlong{ga} performs better than a simple \acrlong{mcmc} algorithm with just local moves.

We then applied this newly acquired intuition to the study of a much more complicated problem, namely the optimization (ground state search) of spin glasses. In particular, in \chapterref{cha:paper_optimization} we compared numerically the \acrlong{sa}, \acrlong{pa}, and \acrlong{ga} algorithms for the task of finding the ground state of the \acrlong{ea} model in three dimensions. We first confirmed the intuition of the previous Chapter, showing that the addition of local moves is necessary for the \acrlong{ga} algorithm to work properly. Additionally, we found that \acrlong{ga} tends to be particularly robust in finding the ground state of the problem, outperforming \acrlong{sa} in terms of wall-clock time on both easy and hard instances and \acrlong{pa} on hard, larger instances. These results are a first numerical example of a case in which a machine-learning-based algorithm outperforms a classical state-of-the-art one.

Finally, in \chapterref{cha:paper_4N} we moved to consider more physically inspired and better-scaling architectures with respect to \gls{made}. In particular, we introduced the \acrlong{4N}, a \acrlong{gnn}-inspired architecture whose number of layers is directly connected to the correlation length of the model. This architecture is a first step toward introducing \acrlong{nn} architectures that scale favorably with the size of the system.

\chapterwithsummary{Future directions: where do we go from here?}{This chapter discusses possible continuations of the work, including extensions to finite-temperature sampling, additional systems, and the usage of more advanced architectures.}\label{cha:future_directions}

Many questions still remain open.

First of all, it would be interesting to study in greater depth the interplay between \acrlong{csd} (and general sampling hardness) and the training dynamics of generative models. Indeed, in both \chapterref{cha:paper_diffusion} and \chapterref{cha:paper_cw} we have shown that a phenomenon akin to \acrlong{csd} appears in two different training scenarios: generative diffusion applied to the Gaussian model and a shallow \gls{made} applied to the \acrlong{cw} model. It would be interesting to study how general this phenomenon is, and whether it could appear also in more complicated models. Additionally, in \chapterref{cha:paper_diffusion} we have shown that this phenomenon is architecture-dependent, and suitable choices (e.g. of the number of layers) can greatly reduce the slowing down in training. It would be interesting to have a deeper physical intuition on why this is the case, and what is the interplay between the choice of the architecture and critical behavior. Since, as discussed in \chapterref{cha:paper_diffusion}, this speed-up seems to be linked to some kind of dynamical regularization of the training dynamics, gaining a deeper understanding of this phenomenology would yield two advantages. On the one hand, it would suggest theoretically motivated practical implementation choices that are effective when studying systems at criticality, thus greatly helping machine-learning simulations of such systems. On the other hand, providing an understandable, physically motivated benchmark, it could shed additional light on the mechanism underlying generative models' inner workings. In practice, a first step could be to reproduce the results in \chapterref{cha:paper_diffusion} in the case of the \acrlong{cw} model. Indeed, at variance with the Gaussian case, the \acrlong{cw} model would provide a setup in which a true phase transition can be crossed, while still being simple enough to be treated analytically. This would allow generalizing the results of \chapterref{cha:paper_diffusion} while at the same time studying additional phenomenology, such as the interplay between training and speciation time. Additional models that could be studied, either analytically, perturbatively or numerically, are the $O(n)$ model in the large, but finite, $n$ limit (e.g. by performing a large-$n$ expansion) and the $\varphi^4$ model.

Another question regards the sampling capabilities of machine-learning-assisted schemes. Indeed, in \chapterref{cha:paper_optimization} we have shown the capabilities of \acrlong{ga} to perform the ground state search of spin glasses. However, the (arguably much harder) problem of finite-temperature  sampling is still open. Studying the performance of \acrlong{ga} also in this case, and how it compares with classical, state-of-the-art algorithms, is still an open problem. 

The latter question is linked to two additional ones. The first regards the training and sampling scheme used. In particular, \acrlong{ga} is only one possibility to perform machine-learning-assisted sampling. As mentioned in \chapterref{cha:ml_sampling}, another possibility is variational training, another widely used training technique. While both methods present advantages and disadvantages, a clear and systematic comparison between the two procedures is still missing, and performing it would be a useful addition to the literature, as would a hybrid protocol that mixes the two. Additionally, alternative schemes can be implemented. For instance, inspiration could be drawn from \acrlong{pt} to introduce a machine-learning based \textit{tempering} algorithm, as done in \cite{bereux2026equilibrium} in the case of Boltzmann machines. Preliminary schemes \cite{bunaiyan2025isingformer} that follow this direction include different temperatures evolved at the same time, each associated with its own generative model.

Finally, it is still unclear which architecture is best for sampling. Future experiments could involve more powerful autoregressive networks, such as transformers~\cite{vaswani2017attention} or Mamba~\cite{gu2024mamba}. Although these architectures are likely to be more expressive and may provide a more accurate representation of the target distribution and have recently started to be tested \cite{bunaiyan2025isingformer, zhong2026scalable}, it is not clear whether using them would translate into better overall computational performance. Their training may require orders of magnitude more time, as in the transformer architectures introduced in Refs.~\cite{bunaiyan2025isingformer,zhong2026scalable}, potentially offsetting any gain in sampling or optimization efficiency. More advanced architectures could also incorporate the disorder realization as an additional input, as done, for example, in Ref.~\cite{viteritti2025quantum} in the quantum setting. Such models would not require retraining for every disorder instance and could therefore offer a substantial advantage when many instances of the same problem class must be solved, effectively making training times unimportant. Whether these architectures can be effectively integrated into annealing schemes, and whether their additional expressive power compensates for their larger computational cost, remains to be established. Finally, another road is making the architecture used lighter, following the steps of the \acrlong{4N} architecture introduced in \chapterref{cha:paper_4N}, and corresponding works in the literature \cite{biazzo2024sparse, bialas2025hierarchical}.

In conclusion, the field of machine-learning-assisted simulations is still in full development. It has the potential to revolutionize the way we perform numerical sampling and, much like the introduction of numerical simulations on the first computers in the 1950s, to fundamentally change the way we do science.

\appendix

\cleardoublepage
\phantomsection
\addcontentsline{toc}{part}{Appendices}
\part*{Appendices}

\chapter{Appendix to Chapter 4}\label{app:paper_diffusion}
\section{Details on the analytical computations}
This Appendix details the calculation sketched in \sectionref{sec:theory}.

\subsection{Self-consistent equation for parameter $\Lambda$}\label{app:lambda_eq_derivation}

We start by deriving the explicit form of the mean-field expression for $\Lambda$, which can be written as
\begin{equation}\label{eq:eq_lambda}
\Lambda = \frac{1}{n}\sum_a\langle \varphi_a(\vec{x}) \cdot \varphi_a(\vec{x}) \rangle.
\end{equation}
To proceed with the computation, recall that the real space correlation $\langle \varphi_a(\vec{x}) \, \varphi_a(\vec{x}) \rangle$ can be rewritten in terms of the momentum space correlation $ \langle \tilde{\varphi}_a(\vec{q}) \, \tilde{\varphi}_a(\vec{k}) \rangle$ as
\begin{align}\label{eq:correlation_realspace}
\langle \varphi_a(\vec{x}) \, \varphi_a(\vec{x}) \rangle
&= \int \dd^d \vec{q} \, \dd^d \vec{k} \,
e^{-i (\vec{k} + \vec{q}) \cdot \vec{x}} \langle \tilde{\varphi}_a(\vec{q}) \, \tilde{\varphi}_a(\vec{k}) \rangle,
\end{align}
where the inverse Fourier transform is
\begin{equation}
\varphi_a(\vec{x}) = \int \dd^d \vec{k} \, e^{-i \vec{k} \cdot \vec{x}} \, \tilde{\varphi}_a(\vec{k}).
\end{equation}
To compute $\langle \tilde{\varphi}_a(\vec{q}) \, \tilde{\varphi}_a(\vec{k}) \rangle$, we introduce a source term $J_a(\vec{x})$ to the action in Eq.~\eqref{eq:lambda_action}
\begin{equation}
\begin{gathered}
\mathfrak{S}_\Lambda =
\int \dd^d \vec{x} \left(
\frac{1}{2} \sum_{a,\nu} (\partial_\nu \varphi_a)^2
+ \frac{1}{2} (m^2 + \Lambda g) \sum_a \varphi_a^2
\right)
\\
+ \int \dd^d \vec{x} \sum_a J_a(\vec{x}) \varphi_a(\vec{x}).
\end{gathered}
\end{equation}
and transform to Fourier space
\begin{equation*}
\begin{gathered}
\mathfrak{S}_\Lambda = \int \dd^d \vec{x} \, \frac{1}{2} \Bigg[
\sum_{a, \nu} \Bigg(
    - \int \dd^d \vec{k} \, \dd^d \vec{q} \,
    k_\nu q_\nu \,
    \tilde{\varphi}_a(\vec{k}) \tilde{\varphi}_a(\vec{q}) \,
    e^{-i \vec{x} \cdot (\vec{k} + \vec{q})}
\Bigg)
\\
+ m_\text{eff}^2 \sum_a \int \dd^d \vec{k} \, \dd^d \vec{q} \,
e^{-i \vec{x} \cdot (\vec{k} + \vec{q})}
\tilde{\varphi}_a(\vec{k}) \tilde{\varphi}_a(\vec{q})
\Bigg]
\\
+ \int \dd^d \vec{x} \sum_a \int \dd^d \vec{k} \, \dd^d \vec{q} \,
e^{-i \vec{x} \cdot (\vec{k} + \vec{q})}
\tilde{J}_a(\vec{q}) \tilde{\varphi}_a(\vec{k}).
\end{gathered}
\end{equation*}
Using the delta-function identity
\begin{equation}
\label{eq:deltaidentity}
\int \dd^d \vec{x} \, e^{-i \vec{x} \cdot (\vec{k} + \vec{q})}
= (2\pi)^d \, \delta^{(d)}(\vec{k} + \vec{q}),
\end{equation}
we can write
\begin{widetext}
\begin{equation}
\label{eq:action_fourier}
\begin{gathered}
\mathfrak{S}_\Lambda =
\frac{(2\pi)^d}{2} \int \dd^d \vec{k} \, \dd^d \vec{q} \,
\left(
(\vec{k} \cdot \vec{k} + m^2_\text{eff})
\left(
\sum_a \tilde{\varphi}_a(\vec{k}) \,
\delta^{(d)}(\vec{k} + \vec{q}) \,
\tilde{\varphi}_a(\vec{q})
\right)
\right)
\\
+ (2\pi)^d \int \, \dd^d \vec{k} \,
\sum_a \tilde{\varphi}_a(\vec{k}) \,
\tilde{J}_a(-\vec{k}).
\end{gathered}
\end{equation}
\end{widetext}
The momentum space correlation can then be rewritten in terms of the partition function, $\mathcal{Z} =  \int \mathcal{D}\tilde{\varphi} e^{-\mathfrak{S}_\Lambda}$, as
\begin{equation}
    \frac{1}{(2\pi)^{2d}}
\frac{\delta^2 \log \mathcal{Z}}{\delta \tilde{J}_a(-\vec{k}) \, \delta \tilde{J}_a(-\vec{q})} \biggr\rvert_{\tilde{J} = 0}
=\langle \tilde{\varphi}_a(\vec{k}) \tilde{\varphi}_a(\vec{q}) \rangle.
\end{equation}
Performing the Gaussian integration over $\tilde{\varphi}$ gives
\begin{equation}
\mathcal{Z}
=
\mathcal{Z}(\tilde{J} = 0) \,
\exp\left(
\frac{(2\pi)^d}{2} \sum_a
\int {\dd^d \vec{k} \, \dd^d \vec{q}} \,
\frac{
\tilde{J}_a(\vec{k}) \,
\delta^{(d)}(\vec{k} + \vec{q}) \,
\tilde{J}_a(\vec{q})
}{
\vec{k} \cdot \vec{k} + m^2_\text{eff}
}
\right),
\end{equation}
and, therefore, the correlations in momentum space can be written as
\begin{equation}
\langle \tilde{\varphi}_a(\vec{k}) \tilde{\varphi}_a(\vec{q}) \rangle
= \frac{1}{(2\pi)^{2d}}
\frac{\delta^2 \log \mathcal{Z}}
{\delta \tilde{J}_a(-\vec{k}) \, \delta \tilde{J}_a(-\vec{q})}
=
\frac{1}{(2\pi)^d} \,
\frac{\delta^{(d)}(\vec{k} + \vec{q})}
{\vec{k} \cdot \vec{k} + m^2_\text{eff}}.
\end{equation}
From Eq.~\eqref{eq:correlation_realspace}, we then have that in real space
\begin{align}
\langle \varphi_a(\vec{x}) \, \varphi_a(\vec{x}) \rangle
&= \int \dd^d \vec{q} \, \dd^d \vec{k} \,
e^{-i (\vec{k} + \vec{q}) \cdot \vec{x}} \cdot
\frac{1}{(2\pi)^d} \,
\frac{ \delta^{(d)}(\vec{k} + \vec{q}) }{ \vec{k} \cdot \vec{k} + m^2_\text{eff} }\nonumber \\
&= \frac{1}{(2\pi)^d} \int \dd^d \vec{k} \,
\frac{1}{\vec{k} \cdot \vec{k} + m^2 + \Lambda g}.
\end{align}
Note that the final expression does not depend on the subscript $a$. The self-consistent Eq.~\eqref{eq:eq_lambda} for $\Lambda$ is then
\begin{equation}\label{eq:boxed_lambda}
\boxed{\Lambda = 
\frac{1}{(2\pi)^d} \int \dd^d \vec{k} \,
\frac{1}{\vec{k} \cdot \vec{k} + m^2 + \Lambda g}.
}
\end{equation}
This result matches \cite[Eq.~(17.5)]{Fradkin2021} up to constants in the definition of the action. 

The integral in Eq.~\eqref{eq:boxed_lambda}, however, has a \gls{uv} divergence for $d \geq 2$, which is typically addressed through a renormalization approach. Alternatively, in this case, we can consider a \gls{uv} cutoff $\lambda$ that is consistent with a simulation with discretization in space with steps $a \sim 1/\lambda$:
\begin{equation}
\Lambda
=
\frac{1}{(2\pi)^d} \int \dd^d \vec{k} \,
\frac{1}{\vec{k} \cdot \vec{k} + m^2 + \Lambda g}
=
\frac{1}{(2\pi)^d} \Omega(d) \int_0^\lambda \dd k \,
\frac{k^{d-1}}{k^2 + m^2_\text{eff}}.
\end{equation}
with $\Omega(d)$ the surface of a $d$-dimensional unit sphere. Because $m_\text{eff}^2 = 0$ at criticality, we then have
\begin{equation}
\Lambda = \frac{1}{(2\pi)^d} \, \Omega(d) \int_0^\lambda \dd k \, k^{d-3} =
\begin{cases}
\frac{1}{(2\pi)^d} \, \Omega(d) \, \frac{\lambda^{d-2}}{d-2} & \text{for } d > 2\\
\frac{1}{2\pi} \, \ln \lambda & \text{for } d =2
\end{cases}
\end{equation}

\subsection{Score calculation}\label{app:score_computation}
Consider now a single component of the $n$-dimensional field, dropping the subscript $a$ for notational simplicity. The  score $\mathcal{F}$ is related to the probability distribution of the forward diffusion (noising) process,
\begin{equation}\label{eq:Pt_convolution}
P_t(\varphi) \propto \int \mathcal{D}\psi(\vec{x}) \, \, e^{-\mathfrak{S}_\Lambda(\psi(\vec{x})) - \int \dd^d \vec{x} \, \frac{1}{2}  \frac{\left(\varphi(\vec{x}) - \psi(\vec{x}) e^{-t}\right)^2}{1 - e^{-2t}}},
\end{equation}
as
\begin{equation}
\mathcal{F}(\vec{\varphi}) = \frac{\delta \log P_t(\vec{\varphi})}{\delta \varphi(\vec{x})} .
\end{equation}
To write down the exact score for the model, we consider Eq.~\eqref{eq:Pt_convolution} and again move to Fourier space.

First, we consider the argument of the exponential. The action $\mathfrak{S}_\Lambda$ can be rewritten in momentum space as in Eq.~\eqref{eq:action_fourier}. For the argument of the integral,
\begin{equation}
-\frac{1}{2} \frac{\left( \varphi(\vec{x}) - \psi(\vec{x}) e^{-t} \right)^2}{\Delta{ _t}}
= - \frac{1}{2\Delta{ _t}} \left( \varphi(\vec{x})^2 + \psi(\vec{x})^2 e^{-2t} - 2\varphi(\vec{x})\psi(\vec{x}) e^{-t} \right),
\end{equation}
where $\Delta{ _t} = 1-e^{-2t}$, Fourier transforming gives
\begin{widetext}
\begin{equation}
-\frac{1}{2\Delta{ _t}} \int \dd^d \vec{k} \, \dd^d \vec{q} \left[ \tilde{\varphi}(\vec{k}) \tilde{\varphi}(\vec{q}) + \tilde{\psi}(\vec{k}) \tilde{\psi}(\vec{q}) e^{-2t} - 2 \tilde{\varphi}(\vec{k}) \tilde{\psi}(\vec{q}) e^{-t} \right] e^{-i(\vec{k} + \vec{q}) \cdot \vec{x}},
\end{equation}
and integrating over $\vec{x}$ gives
\begin{equation}\label{eq:exp_arg_fourier}
- \frac{(2\pi)^d}{2\Delta{ _t}} \int \dd^d \vec{k} \, \dd^d \vec{q} \; \delta^d(\vec{k} + \vec{q}) \left[ \tilde{\varphi}(\vec{k}) \tilde{\varphi}(\vec{q}) + \tilde{\psi}(\vec{k}) \tilde{\psi}(\vec{q}) e^{-2t} - 2 \tilde{\varphi}(\vec{k}) \tilde{\psi}(\vec{q}) e^{-t} \right].
\end{equation}
The term $\tilde{\varphi} \tilde{\varphi}$ which will therefore subsist after integrating over $\psi$,
\begin{equation}\label{eq:phi_term}
- \frac{(2\pi)^d}{2\Delta{ _t}} \int \dd^d \vec{k} \, \dd^d \vec{q} \; \tilde{\varphi}(\vec{k}) \tilde{\varphi}(\vec{q}) \delta^d(\vec{k} + \vec{q}).
\end{equation}
Equation \eqref{eq:Pt_convolution} can now be written as
\begin{equation}\label{eq:forward_process_prob_fourier}
\begin{gathered}
P_t = e^{- \frac{(2\pi)^d}{2\Delta{ _t}} \int \dd^d \vec{k} \, \dd^d \vec{q} \; \tilde{\varphi}(\vec{k}) \tilde{\varphi}(\vec{q}) \delta^d(\vec{k} + \vec{q})}
\\
\times \frac{1}{\mathcal{Z}}\int \mathcal{D}\psi(\vec{x}) \, \, e^{-\mathfrak{S}_\Lambda(\psi(\vec{x})) - \frac{(2\pi)^d}{2\Delta{ _t}} \int \dd^d \vec{k} \, \dd^d \vec{q} \; \delta^d(\vec{k} + \vec{q}) \left[  \tilde{\psi}(\vec{k}) \tilde{\psi}(\vec{q}) e^{-2t} - 2 \tilde{\varphi}(\vec{k}) \tilde{\psi}(\vec{q}) e^{-t} \right]},
\end{gathered}
\end{equation}
and therefore the action $\mathfrak{S}_\psi$ for field $\psi$ to be integrated over is
\begin{equation}\label{eq:action_intermediate}
\mathfrak{S}_\psi = \frac{(2\pi)^d}{2} \int \dd^d \vec{k} \, \dd^d \vec{q} \;
\left[
\tilde{\psi}(\vec{k}) \left( \vec{k} \cdot \vec{k} + m_{\text{eff}}^2 + \frac{e^{-2t}}{\Delta{ _t}} \right) \tilde{\psi}(\vec{q})
- \tilde{\varphi}(\vec{k}) \left( 2 \cdot \frac{1}{\Delta{ _t}} \cdot e^{-t} \right) \tilde{\psi}(\vec{q})
\right] \delta^d(\vec{k} + \vec{q}).
\end{equation}
The Gaussian integration yields:
\begin{equation}
\begin{aligned}
&\frac{1}{\mathcal{Z}} \int \mathcal{D}\psi(\vec{x}) \,
\exp \bigg[
    -\mathfrak{S}_\Lambda(\psi(\vec{x}))
    - \frac{(2\pi)^d}{2\Delta{ _t}} \int \dd^d \vec{k} \, \dd^d \vec{q} \;
    \delta^d(\vec{k} + \vec{q}) \\
&\hspace{7em} \times \left(
        \tilde{\psi}(\vec{k}) \tilde{\psi}(\vec{q}) e^{-2t}
        - 2 \tilde{\varphi}(\vec{k}) \tilde{\psi}(\vec{q}) e^{-t}
    \right)
\bigg] \\
&\propto \exp \bigg\{
    \int \dd^d \vec{k} \; \frac{1}{2} (2\pi)^d \,
    \frac{\frac{e^{-2t}}{\Delta{ _t}^2}}{\vec{k} \cdot \vec{k} + m_{\text{eff}}^2 + \frac{e^{-2t}}{\Delta{ _t}}} \,
    \tilde{\varphi}(\vec{k}) \tilde{\varphi}(-\vec{k})
\bigg\} \\
&= \exp \left \{ \frac{(2\pi)^d}{2\Delta{ _t}} \int \dd^d \vec{k} \;
\frac{e^{-2t}}{\Delta{ _t} \left( \vec{k} \cdot \vec{k} + m_{\text{eff}}^2 \right) + e^{-2t}} \;
\tilde{\varphi}(\vec{k}) \tilde{\varphi}(-\vec{k}) \right \} .
\end{aligned}
\end{equation}
Summing this result with Eq.~\eqref{eq:phi_term} gives
\begin{equation}\label{eq:probability_phi}
P_t \propto \exp \left \{ \frac{(2\pi)^d}{2\Delta{ _t}} \int \dd^d \vec{k} \left[
\frac{e^{-2t}}{\Delta{ _t} \left( \vec{k} \cdot \vec{k} + m_{\text{eff}}^2 \right) + e^{-2t}} - 1
\right] \tilde{\varphi}(\vec{k}) \tilde{\varphi}(-\vec{k}) \right \}
\end{equation}
Note that in the limit $t \to 0$, the original Gaussian distribution of the data is recovered.

We can now finally compute the score:
\begin{equation}
\begin{gathered}
\mathcal{F}{ _t} = - \frac{\delta}{\delta \varphi(x)} \left[
\frac{(2\pi)^d}{2\Delta{ _t}} \int \dd^d \vec{k} \,
\frac{\vec{k} \cdot \vec{k} + m_{\text{eff}}^2}{\vec{k} \cdot \vec{k} + m_{\text{eff}}^2 + \frac{e^{-2t}}{\Delta{ _t}}} \,
\tilde{\varphi}(\vec{k}) \tilde{\varphi}(-\vec{k})
\right]\\
= - \frac{\delta}{\delta \varphi(x)} \frac{(2\pi)^d}{2\Delta{ _t}} \int \dd^d \vec{k} \,
\frac{\vec{k} \cdot \vec{k} + m_{\text{eff}}^2}{\vec{k} \cdot \vec{k} + m_{\text{eff}}^2 + \frac{e^{-2t}}{\Delta{ _t}}}
\left[
\int \frac{\dd^d \vec{y}}{(2\pi)^d} \, \frac{\dd^d \vec{z}}{(2\pi)^d} \;
e^{i \vec{k} \cdot (\vec{y} - \vec{z})}
\varphi(\vec{y}) \varphi(\vec{z})
\right]
\\= -\frac{1}{\Delta{ _t}} \int \frac{\dd^d \vec{k}}{(2\pi)^{d}}  \,
\frac{k^2 + m_{\text{eff}}^2}{k^2 + m_{\text{eff}}^2 + \frac{e^{-2t}}{\Delta{ _t}}}
\int \dd^d \vec{y} \; e^{i \vec{k} \cdot (\vec{y} - {\vec{x}})} \varphi(\vec{y})
\\= -\int \dd^d \vec{y} \left[
\frac{1}{\Delta{ _t}} \int \frac{\dd^d \vec{k}}{(2\pi)^{d}} \,
\frac{k^2 + m_{\text{eff}}^2}{k^2 + m_{\text{eff}}^2 + \frac{e^{-2t}}{\Delta{ _t}}} \,
e^{i \vec{k} \cdot (\vec{y} - {\vec{x}})}
\right] \varphi(\vec{y})
\\= -\int \dd^d \vec{y} \; \mathcal{S}{ _t}(x,y) \varphi(\vec{y})
\end{gathered}
\end{equation}
where we have defined:
\begin{equation}
\boxed{\mathcal{S}{ _t}(x, y) =  \int \frac{\dd^d \vec{k}}{(2\pi)^{d}} \,
\frac{1}{\Delta{ _t} + \frac{e^{-2t}}{k^2 + m^2_{\text{eff}}}} \,
e^{i \vec{k} \cdot (\vec{y} - \vec{x})}}.
\end{equation}
As expected, the score is linear and invariant under translation. It also has the right limit $t \rightarrow 0$, in that the inverse Fourier transform of the inverse of the Gaussian propagator is then recovered. 

Because the score is linear, we can compare this result with that from \cite[Eq.~(8)]{BiroliMezard2023}, which in the discrete case reads
\begin{equation}
W = \left[ (1 - e^{-2t}) \mathbb{I} + e^{-2t} C^0 \right]^{-1},
\end{equation}
where $W$ is the weight matrix implementing the linear score, $\mathbb{I}$ is the identity, and $C^0$ is the original covariance matrix of the data. Upon computing the equivalent of $WW^{-1} = \mathbb{I}$ for the continuous case, we indeed find
\begin{equation}
\int \dd^d \vec{y} \; \mathcal{S}_t(\vec{x}, \vec{y}) \left[ \Delta{ _t} \, \delta(\vec{y} - \vec{z}) + e^{-2t} \langle \varphi(\vec{y}) \varphi(\vec{z}) \rangle \right] 
\end{equation}
with the first term
\begin{equation}
\int \dd^d \vec{y} \; \mathcal{S}_t(\vec{x}, \vec{y}) \, \Delta{ _t} \, \delta(\vec{y} - \vec{z}) 
= \Delta{ _t} \, \mathcal{S}_t(\vec{x}, \vec{z})
\end{equation}
and the second term
\begin{equation}
\begin{gathered}
 e^{-2t} \int \dd^d \vec{y} \; \mathcal{S}_t(\vec{x}, \vec{y}) \langle \varphi(\vec{y}) \varphi(\vec{z}) \rangle \\
= e^{-2t} \int \dd^d \vec{y} \int \frac{\dd^d \vec{k}}{(2\pi)^d} \; \frac{1}{\Delta{ _t} + \frac{e^{-2t}}{k^2 + m_{\text{eff}}^2}} \, e^{i \vec{k} \cdot (\vec{x} - \vec{y})}
\cdot \frac{1}{(2\pi)^d} \int \dd^d \vec{q} \; \frac{1}{q^2 + m_{\text{eff}}^2} \, e^{-i \vec{q} \cdot (\vec{y} - \vec{z})}\\
= e^{-2t} \, \int \frac{\dd^d \vec{k}}{(2\pi)^d} \;
\frac{1}{\Delta{ _t} + \frac{e^{-2t}}{k^2 + m_{\text{eff}}^2}} \,
e^{i \vec{k} \cdot (\vec{x} - \vec{z})} \,
\frac{1}{k^2 + m_{\text{eff}}^2}
\end{gathered}
\end{equation}
where we have used the expression for the correlation function obtained in \appendixref{app:lambda_eq_derivation} and the identity in Eq.~\eqref{eq:deltaidentity}.
Summing both terms gives
\begin{equation}
\int \frac{\dd^d \vec{k}}{(2\pi)^d} \; e^{i \vec{k} \cdot (\vec{x} - \vec{z})} \,
\frac{\Delta{ _t} (k^2 + m_{\text{eff}}^2) + e^{-2t}}{\Delta{ _t} (k^2 + m_{\text{eff}}^2) + e^{-2t}} = \int \frac{\dd^d \vec{k}}{(2\pi)^d} \; e^{i \vec{k} \cdot (\vec{x} - \vec{z})} = \delta(\vec{x} - \vec{z}),
\end{equation}
as it should.

\subsection{Saddle point computation}
\label{sec:check_exchange}

In the previous Section, we have computed the score in the case of the Gaussian action, effectively first considering the \(n\to \infty\) limit and then the noising process by taking \(t>0\). We here show that the same result holds if the two operations are inverted, i.e., if we first take \(t>0\) and only then send \(n\to\infty\). In this case, the noised \(\psi\)-action, Eq.~\eqref{eq:action_intermediate}, reads
\begin{equation}\label{eq:noised_full_action}
\begin{gathered}
\mathfrak S_\psi[\psi;\varphi]
=
\frac{{(2\pi)^d}}{2}
\sum_{a=1}^n
\int \dd^d \vec{k}\,
\tilde{\psi}_a(\vec{k})
\left(
\vec{k}^{\,2}+m^2+\frac{e^{-2t}}{\Delta_t}
\right)
\tilde{\psi}_a(-\vec{k})
\\[0.4em]
-
(2\pi)^d \frac{e^{-t}}{\Delta_t}
\sum_{a=1}^n
\int \dd^d \vec{k}\,
\tilde{\varphi}_a(\vec{k})
\tilde{\psi}_a(-\vec{k})
+
\frac{g}{4n}
\int \dd^d \vec{x}
\left(
\sum_{a=1}^n
\psi_a(\vec{x})^2
\right)^2 .
\end{gathered}
\end{equation}
At large \(n\), we introduce the parameter
\begin{equation}
\Lambda(\vec{x})
=
\frac{1}{n}
\sum_{a=1}^n
\psi_a(\vec{x})^2
\end{equation}
by inserting the functional identity
\begin{equation}\label{eq:delta_Lambda}
\begin{gathered}
1
=
\int \mathcal D\Lambda\,
\delta \left (
\Lambda(\vec{x})
-
\frac{1}{n}
\sum_{a=1}^n
\psi_a(\vec{x})^2
\right)
\\[0.4em]
=
\int \mathcal D\Lambda\,\mathcal D\hat{\Lambda}\,
\exp\left\{
\frac{i n}{2}
\int \dd^d \vec{x}\,
\hat{\Lambda}(\vec{x})
\left[
\Lambda(\vec{x})
-
\frac{1}{n}
\sum_{a=1}^n
\psi_a(\vec{x})^2
\right]
\right\},
\end{gathered}
\end{equation}
where \(\hat{\Lambda}(\vec{x})\) is the conjugate field to \(\Lambda(\vec{x})\). Then, the original quartic term in the action in Eq.~\eqref{eq:noised_full_action} is replaced by
\begin{equation}
\frac{g}{4n}
\int \dd^d \vec{x}
\left(
\sum_{a=1}^n
\psi_a(\vec{x})^2
\right)^2
\longrightarrow
\frac{ng}{4}
\int \dd^d \vec{x}\,
\Lambda(\vec{x})^2 ,
\end{equation}
while inserting Eq.~\eqref{eq:delta_Lambda} contributes to the action as
\begin{equation}
-\frac{i n}{2}
\int \dd^d \vec{x}\,
\hat{\Lambda}(\vec{x})\Lambda(\vec{x})
+
\frac{i}{2}
\sum_{a=1}^n
\int \dd^d \vec{x}\,
\hat{\Lambda}(\vec{x})\psi_a(\vec{x})^2 .
\end{equation}

By translational invariance, we impose
\begin{equation}
\Lambda(\vec{x})=\Lambda,
\qquad
\hat{\Lambda}(\vec{x})=\hat{\Lambda},
\end{equation}
(and noting that \(\int_V \dd^d \vec{x}=V\)), and the action then becomes
\begin{equation}
\begin{gathered}
\mathfrak S_\psi[\psi;\varphi,\Lambda,\hat{\Lambda}]
=
nV
\left(
\frac{g}{4}\Lambda^2
-
\frac{i}{2}\hat{\Lambda}\Lambda
\right)
+
\frac{(2\pi)^d}{2}
\sum_{a=1}^n
\int \dd^d \vec{k}\,
\tilde{\psi}_a(\vec{k})
\left(
\vec{k}^{\,2}+m^2+i\hat{\Lambda}+\frac{e^{-2t}}{\Delta_t}
\right)
\tilde{\psi}_a(-\vec{k})
\\[0.4em]
-
(2\pi)^d
\frac{e^{-t}}{\Delta_t}
\sum_{a=1}^n
\int \dd^d \vec{k}\,
\tilde{\varphi}_a(\vec{k})
\tilde{\psi}_a(-\vec{k}).
\end{gathered}
\end{equation}
We can now define
\begin{equation}
K_{\hat{\Lambda}}(\vec{k})
=
\vec{k}^{\,2}+m^2+i\hat{\Lambda}+\frac{e^{-2t}}{\Delta_t}
\end{equation}
and integrate over the \(\psi\) fields. Adding the additional $\varphi$-only quadratic term, $\frac{(2\pi)^d}{2\Delta_t}
\sum_{a=1}^n
\int \dd^d \vec{k}\,
\tilde{\varphi}_a(\vec{k})\tilde{\varphi}_a(-\vec{k})$, then yields the $\varphi$ action
\begin{equation}
\begin{gathered}
S[\varphi,\Lambda,\hat{\Lambda}]
=
nV
\left(
\frac{g}{4}\Lambda^2
-
\frac{i}{2}\hat{\Lambda}\Lambda
\right)
+
\frac{nV}{2}
\frac{1}{(2\pi)^d}
\int \dd^d \vec{k}\,
\log K_{\hat{\Lambda}}(\vec{k})
\\[0.4em]
+
\frac{(2\pi)^d}{2}
\sum_{a=1}^n
\int \dd^d \vec{k}\,
\tilde{\varphi}_a(\vec{k})
\left[
\frac{1}{\Delta_t}
-
\frac{e^{-2t}}{\Delta_t^2}
\frac{1}{K_{\hat{\Lambda}}(\vec{k})}
\right]
\tilde{\varphi}_a(-\vec{k}).
\end{gathered}
\end{equation}

We now introduce
\begin{equation}
I(\vec{k})
=
\frac{(2\pi)^{2d}}{nV}
\sum_{a=1}^n
\tilde{\varphi}_a(\vec{k})\tilde{\varphi}_a(-\vec{k})
=
\frac{(2\pi)^{2d}}{nV}
\sum_{a=1}^n
|\tilde{\varphi}_a(\vec{k})|^2,
\end{equation}
(where the factor $(2\pi)^{2d}/V$ removes the factors in $\langle \tilde{\varphi}(\vec{k})\tilde{\varphi}(-\vec{k})\rangle = \delta^{(d)}(\vec{0})\,\tilde{C}(\vec{k})/(2\pi)^d = V\,\tilde{C}(\vec{k})/(2\pi)^{2d}$, using $(2\pi)^d\delta^{(d)}(\vec{0})=V$) by inserting

\begin{equation}
\begin{gathered}
1
=
\int \mathcal D I\,
\delta\left (
I(\vec{k})
-
\frac{(2\pi)^{2d}}{nV}
\sum_{a=1}^n
\tilde{\varphi}_a(\vec{k})\tilde{\varphi}_a(-\vec{k})
\right )
\\[0.4em]
=
\int \mathcal D I\,\mathcal D\hat I\,
\exp\left\{
i n V
\frac{1}{(2\pi)^d}
\int \dd^d \vec{k}\,
\hat I(\vec{k})
\left[
I(\vec{k})
-
\frac{(2\pi)^{2d}}{nV}
\sum_{a=1}^n
\tilde{\varphi}_a(\vec{k})\tilde{\varphi}_a(-\vec{k})
\right]
\right\}
\\[0.4em]
=
\int \mathcal D I\,\mathcal D\hat I\,
\exp\left\{
i n V
\frac{1}{(2\pi)^d}
\int \dd^d \vec{k}\,
\hat I(\vec{k})I(\vec{k})
-
i (2\pi)^{d}
\sum_{a=1}^n
\int \dd^d \vec{k}\,
\hat I(\vec{k})
\tilde{\varphi}_a(\vec{k})\tilde{\varphi}_a(-\vec{k})
\right\}.
\end{gathered}
\end{equation}
After this insertion, the partition function becomes
\begin{equation}
\mathcal{Z}
=
\int
\mathcal D\varphi\ \mathcal  D I\,\mathcal D\hat I\,
\mathcal D\Lambda\,\mathcal D\hat{\Lambda}
\exp\left\{
-
S[\varphi, I,\hat I,\Lambda,\hat{\Lambda}]
\right\},
\end{equation}
where
\begin{equation}
\begin{gathered}
S[\varphi, I,\hat I,\Lambda,\hat{\Lambda}]
\\ =
nV
\left(
\frac{g}{4}\Lambda^2
-
\frac{i}{2}\hat{\Lambda}\Lambda
\right)
+
\frac{nV}{2}
\frac{1}{(2\pi)^d}
\int \dd^d \vec{k}\,
\log K_{\hat{\Lambda}}(\vec{k})
+
\frac{nV}{2}
\frac{1}{(2\pi)^d}
\int \dd^d \vec{k}\,
I(\vec{k})
\left[
\frac{1}{\Delta_t}
-
\frac{e^{-2t}}{\Delta_t^2}
\frac{1}{K_{\hat{\Lambda}}(\vec{k})}
\right]
\\[0.4em]
-
i n V
\frac{1}{(2\pi)^d}
\int \dd^d \vec{k}\,
\hat I(\vec{k})I(\vec{k})
+
i (2\pi)^d
\sum_{a=1}^n
\int \dd^d \vec{k}\,
\hat I(\vec{k})
\tilde{\varphi}_a(\vec{k})\tilde{\varphi}_a(-\vec{k}) .
\end{gathered}
\end{equation}

The integral over the $\varphi$ fields then yields:
\begin{equation}
\begin{gathered}
\int \mathcal D\varphi\,
\exp\left[
-
i (2\pi)^d
\sum_{a=1}^n
\int \dd^d \vec{k}\,
\hat I(\vec{k})
\tilde{\varphi}_a(\vec{k})\tilde{\varphi}_a(-\vec{k})
\right]
\propto
\exp\left[
-\frac{nV}{2}
\frac{1}{(2\pi)^d}
\int \dd^d \vec{k}\,
\log\left(i\hat I(\vec{k})\right)
\right].
\end{gathered}
\end{equation}
Therefore,
\begin{equation}
\hat{\mathcal{Z}}
=
\int
\mathcal D I\,\mathcal D\hat I\,
\mathcal D\Lambda\,\mathcal D\hat{\Lambda}\,
\exp\left[
-nV\,s[I,\hat I,\Lambda,\hat{\Lambda}]
\right],
\end{equation}
with
\begin{equation}
\begin{gathered}
s[I,\hat I,\Lambda,\hat{\Lambda}]
=
\frac{g}{4}\Lambda^2
-
\frac{i}{2}\hat{\Lambda}\Lambda
+
\frac{1}{2}
\frac{1}{(2\pi)^d}
\int \dd^d \vec{k}\,
\log K_{\hat{\Lambda}}(\vec{k})
+
\frac{1}{2}
\frac{1}{(2\pi)^d}
\int \dd^d \vec{k}\,
I(\vec{k})
\left[
\frac{1}{\Delta_t}
-
\frac{e^{-2t}}{\Delta_t^2}
\frac{1}{K_{\hat{\Lambda}}(\vec{k})}
\right]
\\[0.4em]
-
i
\frac{1}{(2\pi)^d}
\int \dd^d \vec{k}\,
\hat I(\vec{k})I(\vec{k})
+
\frac{1}{2}
\frac{1}{(2\pi)^d}
\int \dd^d \vec{k}\,
\log\left(i\hat I(\vec{k})\right).
\end{gathered}
\end{equation}
\end{widetext}
We now take the saddle point with respect to \(I(\vec{k})\), \(\hat I(\vec{k})\), \(\Lambda\), and \(\hat{\Lambda}\), denoting with $\star$ the parameter values at the saddle point. Variation with respect to \(\hat I(\vec{k})\) gives
\begin{equation}
\label{eq:I_hatI_relation}
I_\star(\vec{k})
=
\frac{1}{2i\hat I_\star(\vec{k})},
\end{equation}
and variation with respect to \(I(\vec{k})\) gives
\begin{equation}
\label{eq:I_hat_saddle}
2i\hat I_\star(\vec{k})
=
\frac{1}{\Delta_t}
-
\frac{e^{-2t}}{\Delta_t^2}
\frac{1}{K_{\hat{\Lambda}_\star}(\vec{k})}.
\end{equation}
Combining Eq.~\eqref{eq:I_hatI_relation} and Eq.~\eqref{eq:I_hat_saddle}, we find
\begin{equation}\label{eq:I_star_Ct_hatLambda}
I_\star(\vec{k})
=
\frac{1}{
\frac{1}{\Delta_t}
-
\frac{e^{-2t}}{\Delta_t^2}
\frac{1}{K_{\hat{\Lambda}_\star}(\vec{k})}
}
=
\Delta_t
+
\frac{e^{-2t}}{
\vec{k}^{\,2}+m^2+i\hat{\Lambda}_\star
},
\end{equation}
which has the same form as Eq.~\eqref{eq:solution_score}. To determine \(\hat{\Lambda}_\star\), we solve the last two saddle point equations. Variation with respect to \(\Lambda\) gives
\begin{equation}\label{eq:lambda_lambdahat} 
i\hat{\Lambda}_\star=g\Lambda_\star, 
\end{equation}
while variation with respect to \(\hat{\Lambda}\) gives
\begin{equation}
\label{eq:Lambda_hatLambda_saddle}
\Lambda_\star
=
\frac{1}{(2\pi)^d}
\int \dd^d \vec{k}\,
\frac{1}{K_{\hat{\Lambda}_\star}(\vec{k})}
+
\frac{1}{(2\pi)^d}
\int \dd^d \vec{k}\,
I_\star(\vec{k})
\frac{e^{-2t}}{\Delta_t^2}
\frac{1}{K_{\hat{\Lambda}_\star}(\vec{k})^2}.
\end{equation}
At the saddle, using Eq.~\eqref{eq:I_star_Ct_hatLambda} and Eq.~\eqref{eq:lambda_lambdahat}, one finds
\begin{equation}
\label{eq:gap_hatLambda}
\Lambda_\star
=
\frac{1}{(2\pi)^d}
\int \dd^d \vec{k}\,
\frac{1}{\vec{k}^{\,2}+m^2+i\hat{\Lambda}_\star}
=
\frac{1}{(2\pi)^d}
\int \dd^d \vec{k}\,
\frac{1}{\vec{k}^{\,2}+m^2+g\Lambda_\star},
\end{equation}
which is the same gap equation found when considering the target, \(t=0\), model; see Eq.~\eqref{eq:lambdadefinition}. We conclude that considering first the noised action and then the \(n \to \infty\) limit yields the same results as those presented in the main text.

\subsection{SDE version}\label{app:SDE_treatment}

In the main text, the generation dynamics is considered under the deterministic ordinary differential equation, Eq.~\eqref{eq:ode}. A similar computation is possible for its stochastic counterpart,
\begin{equation}\label{eq:SDE_backward_diffusion}
-\partial_t \varphi(\vec{x}, t) = \varphi(\vec{x}, t) + 2\mathcal{F}[\varphi(\vec{x}, t)] + \zeta(\vec{x}, t),
\end{equation}
where $\zeta(\vec{x}, t)$ is a Gaussian white noise term.
One can indeed write the Fokker--Planck equation associated to the backward diffusion (denoising) process in Fourier space as:
\begin{equation}
\frac{\partial P_t(\ff(\vec{k}))}{\partial t}
=
-\frac{\delta}{\delta \ff(\vec{k})}\Bigl[
P_t(\ff(\vec{k}))\,(2\tilde{\mathcal{S}}_t(\vec{k})-1)\,\ff(\vec{k})
\Bigr]
- \frac{1}{(2\pi)^d}\frac{\delta^2}{\delta \ff(\vec{k})^2}\Bigl[
P_t(\ff(\vec{k}))
\Bigr].
\end{equation}
For $P(\ff)$, one can make a Gaussian ansatz, which holds if fields are Gaussianly distributed at the beginning of the denoising process,
\begin{equation}
P_t(\ff(\vec{k})) \propto
\frac{1}{\sqrt{\sigma_{\vec{k}}^2}}
\exp\Bigl[
-\frac{\ff(\vec{k})\ff(-\vec{k})}{2\sigma_{\vec{k}}^2}
\Bigr].
\end{equation}
The Fokker--Planck equation then reduces to an expression for the time evolution of the variance,
\begin{equation}\label{eq:var_sde}
    \frac{\partial \sigma^2_{\vec{k}}}{\partial t} = -2\left [\frac{1}{(2\pi)^d}-(2\tilde{\mathcal{S}}_t(\vec{k})-1)\sigma_{\vec{k}}^2 \right].
\end{equation}
One easily verifies that the variance found during the forward diffusion (noising) process,
\begin{equation}
   \sigma^2_\vk = \frac{1}{(2\pi)^d}\frac{\Delta_t(k^2+m_\mathrm{eff}^2)+ e^{-2t}}{(k^2+m_\mathrm{eff}^2)},
\end{equation}
is indeed the solution to Eq.~\eqref{eq:var_sde} with initial condition $\sigma^2_{\vec{k}}(t=0) = 1/[(2 \pi)^d(k^2+m_\mathrm{eff}^2)]$.

\section{Dependence of the error on discretization}\label{app:discretizations}
In this Appendix, we consider the impact of a finite dataset size and of numerical discretization on the diffusion process.

\subsection{Finite training dataset}

To investigate the dependence of the training on the number of data samples $M$, we consider a discretization of space, such that a configuration of the system is given in terms of $N$ variables. Using the linearity of the score, we get that the best approximation $S_t$ of the exact score kernel $\mathcal{S}_t$ is obtained by estimating the empirical correlation matrix $\hat{C}_0$ and then using 
\cite[Eq.~(8)]{BiroliMezard2023}:
\begin{equation}\label{eq:exact_linear_score}
S_t = \left[ (1 - e^{-2t}) \mathbb{I} + e^{-2t} \hat{C}_0 \right]^{-1},
\end{equation}
thus effectively considering the training time $\bar{t} \to \infty$. 

\begin{figure}[t]
    \centering
    \includegraphics[width=0.85\linewidth]{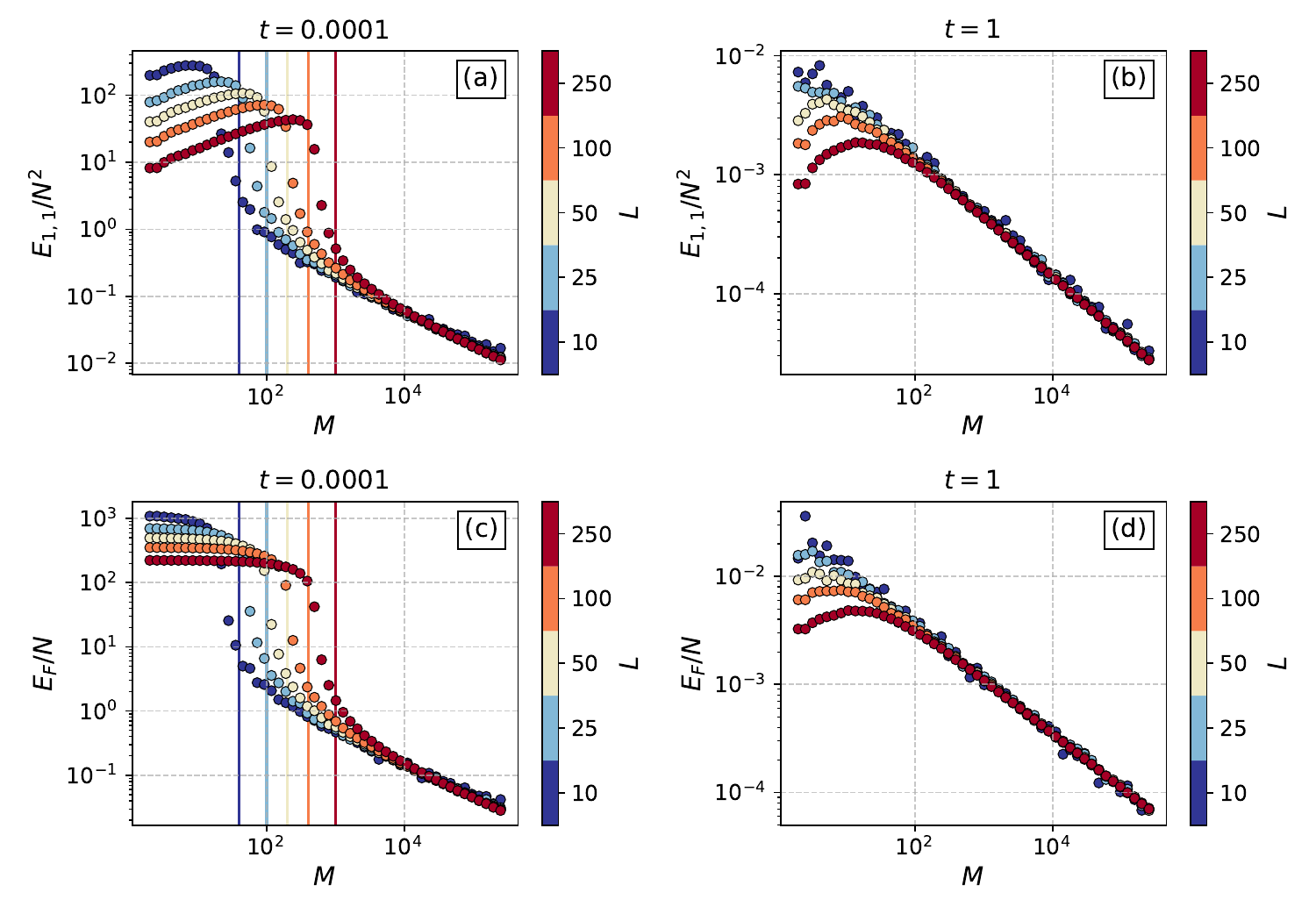}
    \caption{Error of the trained real-space score as a function of the training dataset size $M$ (points) for different forward diffusion times $t$: $L_{1,1}$ norm, Eq.~\eqref{eq:EL11}, for (a) $t=10^{-4}$ and (b) $t=1$; Frobenius norm, Eq.~\eqref{eq:EF} for (c) $t=10^{-4}$ and (d) $t=1$.  The inferred $S_t$ is obtained by estimating the empirical correlation matrix and then using Eq.~\eqref{eq:exact_linear_score} (effectively considering the training time $\bar{t}\to\infty$). Full vertical lines denote $M=N$, where $N=2L/a$ is the number of points that discretize the space. \textbf{Setting:} $d=1$, $a=0.5$, and $m_\mathrm{eff}=1$.}
    \label{fig:data_comparison}
\end{figure}

The problem then becomes one of estimating an $N \times N$ matrix starting from $M$ data points. First, we note that in the regime $N > M$, the correlation matrix is non-invertible, so Eq.~\eqref{eq:exact_linear_score} relies on the diagonal term $(1-e^{-2t})\mathbb{I}$ in order not to cause problems. {A similar behavior has also been observed in Ref.~\cite{maillard2026memorisationconvergencegeneralisationgenerative}.} This leads to huge errors in the estimation of $\mathcal{S}_t$ when $t \simeq 0$. In the $M>N$ regime, the error on the single element of the matrix is $\mathcal{O} \left ({\frac{1}{\sqrt{M}}} \right )$. The total error then depends on $N$ and on the type of error measure chosen. For instance, the $L_{1,1}$ norm, which corresponds to the sum of the absolute errors on the single entries
\begin{equation}
\label{eq:EL11}
    E_{1,1} =||S_t-\mathcal{S}_t||_{L_{1,1}} = \sum_{x,y}|S_t(x,y)-\mathcal{S}_t(x,y)|,
\end{equation}
yields a behavior of the form
\begin{equation}
    E_{1,1} \sim \frac{N^2}{\sqrt{M}},
\end{equation}
while the Frobenius norm
\begin{equation}
\label{eq:EF}
    E_F =||S_t-\mathcal{S}_t||_{F} = \sqrt{\sum_{x,y}|S_t(x,y)-\mathcal{S}_t(x,y)|^2}
\end{equation}
yields
\begin{equation}
    E_{F} \sim \frac{N}{\sqrt{M}}.
\end{equation}
These behaviors are depicted in \figureref{fig:data_comparison}.

\begin{figure}[t]
    \centering
    \includegraphics[width=0.85\linewidth]{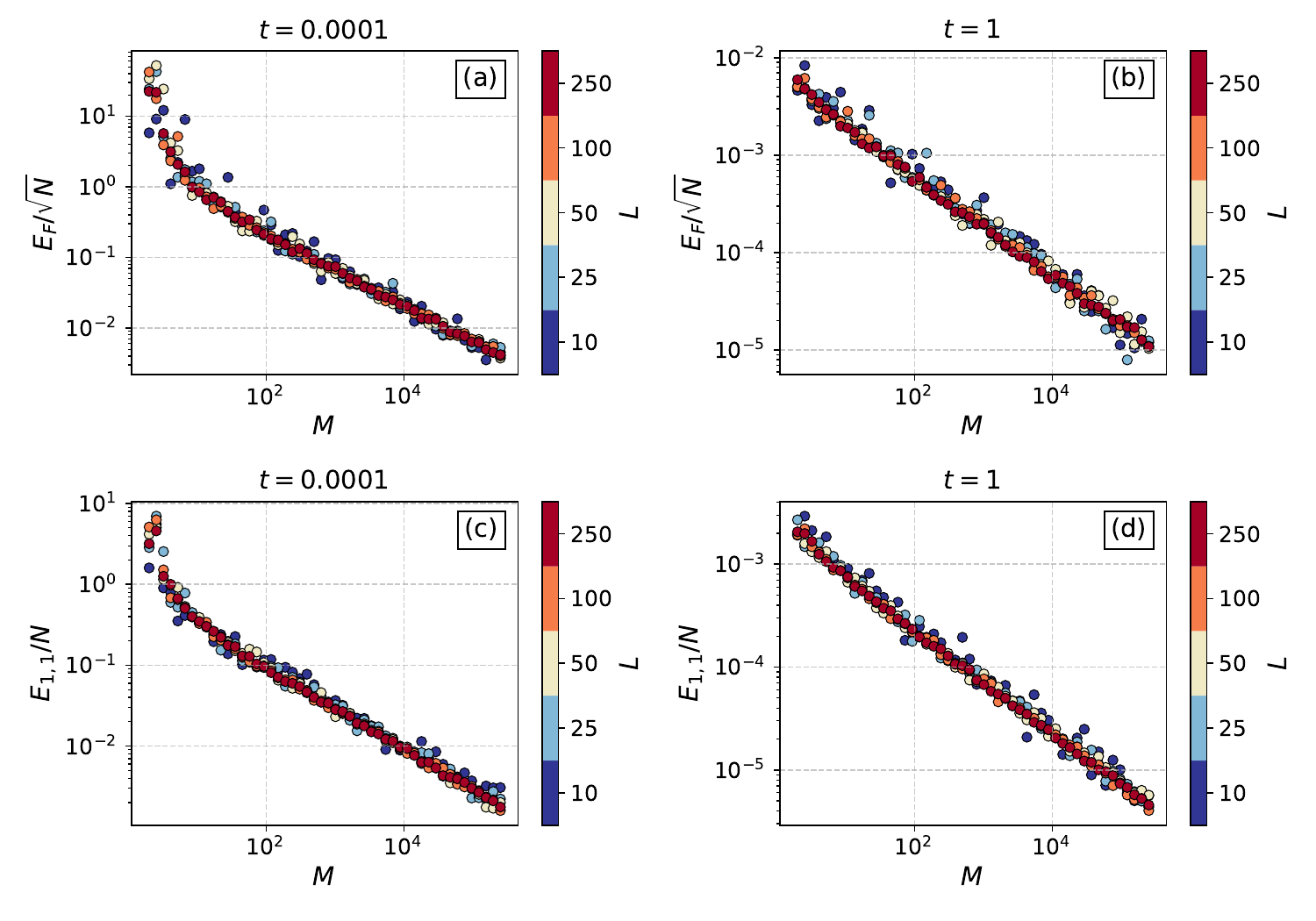}
    \caption{Error of the trained momentum-space score as a function of the training dataset size $M$ (points) for different forward diffusion times $t$: $L_{1,1}$ norm, Eq.~\eqref{eq:EL11}, for (a) $t=10^{-4}$ and (b) $t=1$; Frobenius norm, Eq.~\eqref{eq:EF} for (c) $t=10^{-4}$ and (d) $t=1$.  The inferred $S_t$ is obtained by estimating the empirical correlation matrix and then using Eq.~\eqref{eq:exact_linear_score} (effectively considering the training time $\bar{t}\to\infty$). \textbf{Setting:} $d=1$, $m_\mathrm{eff}=1$, and $a=0.5$.}
    \label{fig:data_comparison_momentum}
\end{figure}

Real-space translational invariance makes the diffusion kernel $\tilde{\mathcal{S}}$ diagonal in momentum space. One can then simply train a diagonal kernel $\tilde{S}_t$, thus reducing the number of training parameters from $N^2$ to $\mathcal{O}(N)$. (The precise number varies slightly if one considers the $k\leftrightarrow -k$ symmetry.) The errors are then of the form:
\begin{equation}
    E_{1,1} \sim \frac{N}{\sqrt{M}}
\end{equation}
and
\begin{equation}
    E_{F} \sim \sqrt\frac{N}{M}.
\end{equation}
Moreover, the problems arising from a non-invertible correlation matrix in the $M < N$ regime then disappear. Examples are shown in \figureref{fig:data_comparison_momentum}. The above reasoning also applies when one tries to learn a translationally invariant score kernel, for which, therefore, the relative error at fixed $M$ does not depend on the size of the system.

\subsection{Backward diffusion (denoising) process}

\begin{figure}[t!]
    \centering
    \includegraphics[width=0.75\linewidth]{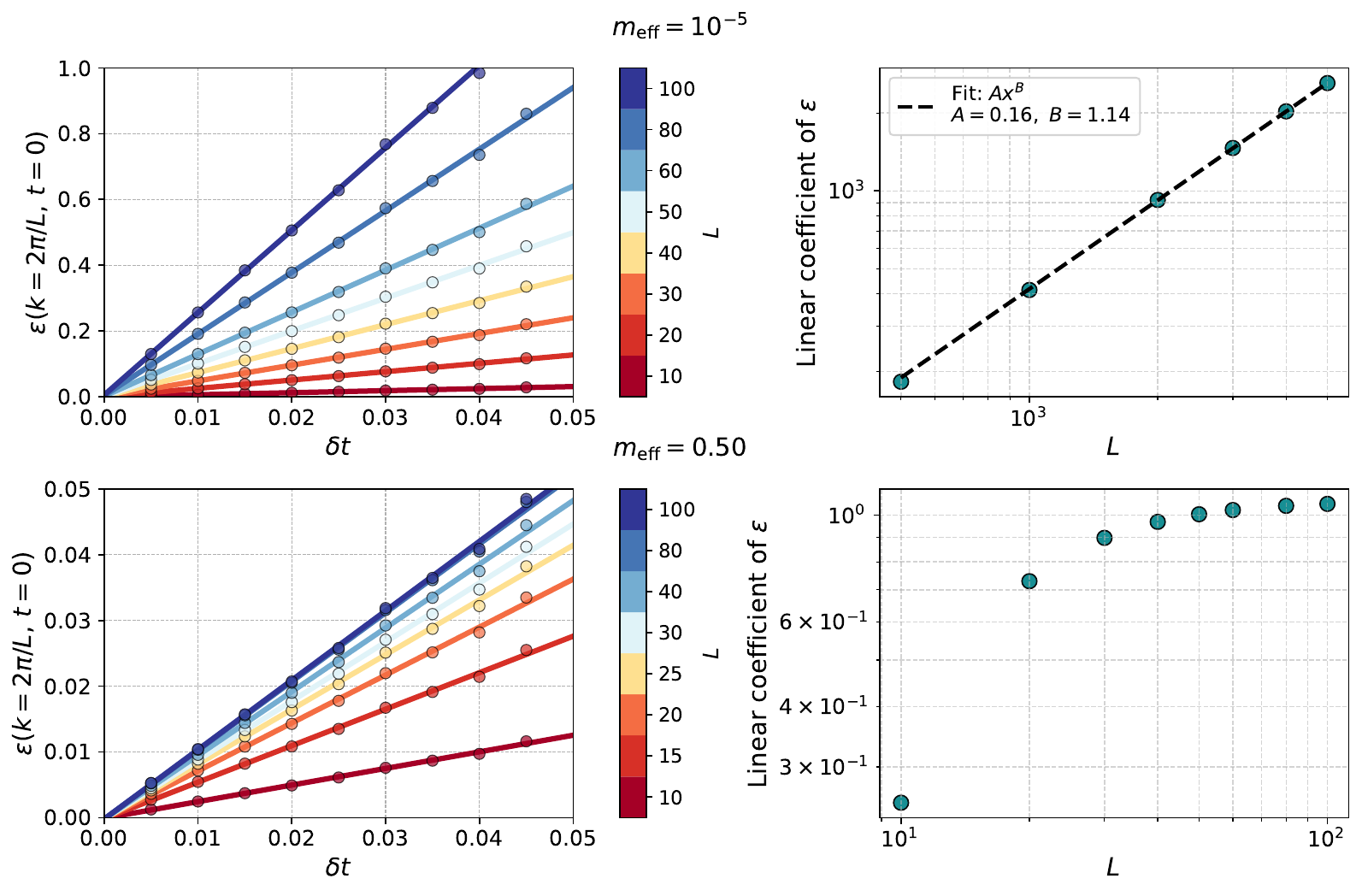}
    \caption{Discretization error for the standard deviation estimate of the $k=2\pi/L$ mode of a $d=1$ system at $t=0$, $\varepsilon(t)=\sigma_\mathrm{dis}(2\pi/L,0)-\sigma_\mathrm{ex}(2\pi/L,0)$. \textbf{Left column:} error behavior for different linear sizes $L$. \textbf{Right column:} linear coefficients of the fits from the left panel (for a larger set of $L$) as a function of $L$. \textbf{Top row}: $m_\mathrm{eff}=10^{-5}$. \textbf{Bottom row}: $m_\mathrm{eff}=0.5$. In the top right plot a power-law fit highlights that the error scales as $L$, while in the bottom right plot the error saturates given the relatively large value of the mass. \textbf{Setting:} $a=1$ and $t_\mathrm{max}\simeq 10$ (adjusted to be a nearby multiple of $\delta t$). }
    \label{fig:disc_error_LandM}
\end{figure}

We now consider the error made by approximating the continuous \gls{ode} for the backward diffusion (denoising) process in Eq.~\eqref{eq:diffusion_ode_exact} by a discrete dynamical process. Consider a simple Euler integration scheme of step $\delta t$ and the perfect score given by Eq.~\eqref{eq:sigma}. The total error is then $\mathcal{O}(\delta t)$. A higher precision is possible by considering the \gls{ode} in momentum space discretized as
\begin{equation}
    \frac{\tilde{\varphi}(\vec{k}, t-\delta t)-\tilde{\varphi}(\vec{k}, t)}{\delta t} = \tilde{\varphi}(\vec{k}, t) - \tilde{\varphi}(\vec{k}, t)\tilde{\mathcal{S}}_t(\vec{k}).
\end{equation}
This equation can be rewritten as a dynamical system
\begin{equation}\label{eq:discretized_ODE_mometumspace}
    \tilde{\varphi}(\vec{k}, t-\delta t) = \tilde{\varphi}(\vec{k}, t) \left[ 1+ \delta t \left(1-\tilde{\mathcal{S}}_t(\vec{k})\right) \right].
\end{equation}
Because the fields are originally Gaussian and all operations are linear, fields remain Gaussian at all times; the backward diffusion (denoising) process only changes their variance. Because of the discretization, however, this variance differs from the exact one obtained by solving explicitly the continuous \gls{ode} as done in \sectionref{sec:generation_exact_score}. 
We can write down an explicit recursive equation for the error in the standard deviation (either of the real or the imaginary part) $\varepsilon(t) = \sigma_\mathrm{dis}(\vec{k}, t)-\sigma_\mathrm{ex}(\vec{k}, t)$, where $\sigma_\mathrm{dis}(\vec{k}, t)$ and $\sigma_\mathrm{ex}(\vec{k}, t)$ are the standard deviations of the fields in momentum space obtained via the discretized and the exact backward diffusion (denoising) process, respectively. We find
\begin{widetext}
\begin{equation}\label{eq:ds_error_discretization}
\begin{gathered}
\varepsilon(\vec{k}, t - \delta t) = 
- \sigma_{\text{ex}}(\vec{k}, t - \delta t) +
\sigma_{\text{ex}}(\vec{k}, t)
\left[ 
1 + \delta t \left( 1 - \tilde{\mathcal{S}}_t(\vec{k}) 
\right)
\right]
\\
+
\varepsilon(\vec{k},t)
\left[ 
1 + \delta t \left( 1 - \tilde{\mathcal{S}}_t(\vec{k})
\right)
\right].
\end{gathered}
\end{equation}
which can then be solved numerically to obtain the error as a function of diffusion time $t$. 
\end{widetext}
In \figureref{fig:disc_error_LandM} the final generation error $\varepsilon(k = 2\pi/L, t = 0)$ (for a $d=1$ system) is shown as a function of the discretization step $\delta t$ for different linear system size $L$ and effective mass $m_\mathrm{eff}$. As expected, the final error is $\mathcal{O}(\delta t)$. At fixed $\delta t$, when the minimum momentum is controlled by the system size, i.e., $|\vec{k}| \sim 1/L$, the error grows---for large enough $L$ and sufficiently small masses---linearly in $L$ (top row). For $m_\mathrm{eff} \gg 1/L$, the error becomes independent of the system size (bottom row). 

This error can be made still smaller by using higher-order integration schemes. For instance, the  4th-order Runge-Kutta algorithm used in \figureref{fig:complete} requires a discretization step that scales as $L^{-1/4}$, while only requiring 4 times more calls to the score. Higher-order schemes can further reduce the error \cite{hairer2015runge}. Therefore, as long as an integration scheme is available, the scaling with $L$ can be made arbitrarily small while the number of calls to the score is multiplied by a factor that does not scale with $L$. Adaptive schemes could also be considered to further decrease the integration error.

\section{Non-local score assessment}\label{app:local_score}

As discussed at the end of \sectionref{sec:twolayers} and the beginning of \sectionref{sec:fourier}, standard convolutional layers whose kernel spans the whole system have a forward pass complexity of $N^2$. It might therefore be tempting to reduce their complexity by introducing a \textit{local} score, whose kernel does not scale as the system size. Indeed, the role of locality in diffusion models has recently begun to be studied \cite{lukoianov2026locality}, particularly in connection with generalization properties \cite{kamb2025an} and even more recently in statistical-physics settings, in relation with the  $k$-\gls{sat} and $k$-\gls{unsat} problems~\cite{bhatt2026generating}. This approach indeed works for finite values of the effective mass $m_\mathrm{eff}$, for which the correlation length stays finite, but fails when $m_\mathrm{eff} \to 0$. Interestingly one can still have a finite error in the total score while experiencing this failure, because the effect only impacts the score at small momenta. In this Appendix, we first show that a (moderately growing) local score is sufficient to control the point-wise total error in the estimated score, and then show that such a local score nevertheless fails to capture the critical behavior of the physical system. We conclude that looking solely at the standard error on the score is a poor diagnostic for the critical behavior of the generated configurations. 

\subsection{Single site total error}

\subsubsection{Error analysis}
\begin{figure}
    \centering
    \includegraphics[width=0.85\linewidth]{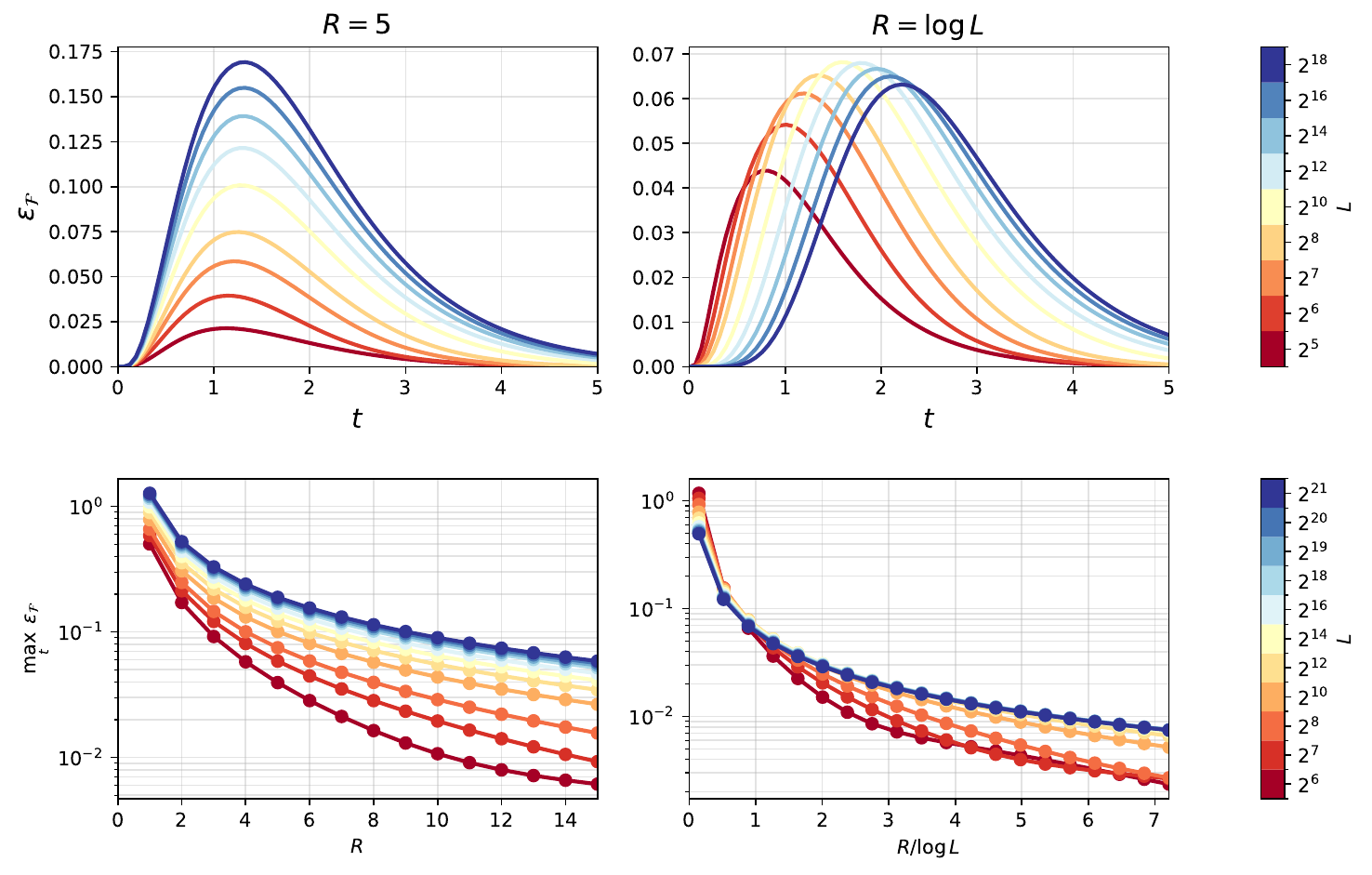}
    \caption{\textbf{Top row:} backward diffusion (denoising) time evolution of the relative error $\varepsilon_\mathcal{F}$, Eq.~\eqref{eq:epsilonF}, for different system sizes $L$ with (\textbf{left}) fixed kernel size cutoff radius $R = 5$ and (\textbf{right}) $R \sim \log L$. For $R = 5$, the relative error increases with $L$; for $R = \log L$ it saturates at sufficiently large $L$. \textbf{Bottom row:} peak error of $\varepsilon_\mathcal{F}(t)$ (for $t \in [0.02, 5]$) for different $L$, as a function of (\textbf{left}) the cutoff radius $R$ and (\textbf{right}) the rescaled cutoff radius $R/\log L$. \textbf{Setting:} $d=2$, $m_\mathrm{eff} = 0$, and $a =1$.}
    \label{fig:analytical_relative_error_local}
\end{figure}
Note that, from the definition of the action in  Eq.~\eqref{eq:lambda_action}, the score kernel in real space is local at $t = 0$,  $\mathcal{S}_0(\vec{x},\vec{y})=-\nabla^2 + m_\mathrm{eff}^2$, because the Laplacian is a local operator; it is also local at $t = \infty$, because it is then proportional to the identity matrix. The truncation difficulties therefore take place at intermediate times. We here specifically consider approximating the score with a (local) kernel that vanishes for {$|\vec{x}-\vec{y}|>\mathcal{K}/2$ (where we define as $\mathcal{K}$ the total size of the kernel window)}.\footnote{For a discretized version of the system and with its $k=0$ component removed, the score kernel acquires (for $m_\mathrm{eff}\neq 0$) a non-local component. The total contribution is nevertheless independent of $L$. Removing the zero mode introduces an error $\mathcal{O}(1/L^d)$ on each of the score kernel weights, and a local score kernel would neglect $\mathcal{O}(L^d)$ of these elements. Therefore, the total contribution of the neglected elements remains finite as $L$ grows.}

We first approximate the score  with the same form as Eq.~\eqref{eq:exact_score}, but with a score kernel that is Eq.~\eqref{eq:sigma} for $|\vec{x}-\vec{y}|<R = \mathcal{K}/2$  and 0 otherwise. The error in the score for a given field configuration $\varphi_t$ and a given site (without loss of generality, chosen at the origin, $\vec{x} = 0$) is then
\begin{equation}\label{eq:error_deltaF}
    \delta \mathcal{F}_t^{(R)}
    =
    \mathcal{F}_t-\mathcal{F}_{t}^{(R)}
    =
    -\int_{|\vec y|>R} \dd^2 \vec y \, \mathcal{S}_t(0,\vec y)\,\varphi_t(\vec y).
\end{equation}
For $\varphi_t \sim P_t(\varphi)$, the error is then a Gaussian random variable of zero mean and variance:
\begin{equation}\label{eq:integral_variance}
\begin{gathered}
    \mathrm{Var}\!\left[\delta \mathcal{F}_t^{(R)}\right]
    =
    \iint_{|\vec y|>R,\,|\vec y'|>R}
    \!\!\!\!\!\!\!\!\!\!\!\!\!\!\!\!\!\!\!\!\!\!\!\!\!\!\!\dd^2 \vec y\, \dd^2 \vec y'\,
    \mathcal{S}_t(0,\vec y)\,
    C_t(|\vec y-\vec y'|)\,
    \mathcal{S}_t(0,\vec y').
\end{gathered}
\end{equation}
where $C_t$ is the covariance of $P_t$.

A crude scaling argument starting from Eq.~\eqref{eq:integral_variance} offers a solution for general $d$. Introducing the adimensional quantities $\vec{\xi} = \vec{y}/R$ and $\vec{\xi}' = \vec{y}'/R$ gives
\begin{equation}\label{eq:real_space_variance_analysis}
\begin{gathered}
\mathrm{Var}\!\left[\delta \mathcal{F}_t^{(R)}\right]
\simeq
\iint_{|\vec \xi|>1,\,|\vec \xi'|>1}\!\!\!\!\!\!\!\!\!\!\!\!\!\!\!\!\!\!\!\!\!\!\!\!
\dd^d \vec \xi\, \dd^d \vec \xi'\,
g_d(|\vec \xi|)\,
C_t\!\bigl(R|\vec \xi-\vec \xi'|\bigr)\,
g_d(|\vec \xi'|),
\end{gathered}
\end{equation}
where $\mathcal{S}_t\sim R^{-d}g_d(|\vec y|/R)$ with
\begin{equation}
g_d(\rho)
=
\frac{1}{(2\pi)^{d/2}}
\left(\frac{M_tR}{\rho}\right)^{\frac d2-1}
K_{\frac d2-1}(M_tR \rho).
\end{equation}
For $d \geq 3$, $C_t(R|\vec{\xi}-\vec{\xi'}|) \sim R^{-d}|\vec{\xi}-\vec{\xi'}|^{-(d-2)}$ and Eq.~\eqref{eq:real_space_variance_analysis} gives:
\begin{equation}
\mathrm{Var}\!\left[\delta \mathcal{F}_t^{(R)}\right]
\sim
R^{-d},
\end{equation}
with no leading $L$ dependence. For $d = 2$, $C_t(R|\vec{\xi}-\vec{\xi'}|) \sim R^{-2}\log\!\left(\frac{L}{R|\vec{\xi}-\vec{\xi'}|}\right)$, and therefore the error scales as 
\begin{equation}
\mathrm{Var}\!\left[\delta \mathcal{F}_t^{(R)}\right]
\sim
\frac{\log(L)}{R^2}.
\end{equation}
Finally, for $d = 1$, $C_t(R|\vec{\xi}-\vec{\xi'}|) \sim \frac{L}{R^2}$, so that
\begin{equation}
\mathrm{Var}\!\left[\delta \mathcal{F}_t^{(R)}\right]
\sim
\frac{L}{R^2}.
\end{equation}
In summary, a local score kernel that grows at most weakly with system size suffices to control the error \eqref{eq:error_deltaF}.

The above argument can be refined to facilitate its numerical validation. For instance, in $d=2$ Eq.~\eqref{eq:error_deltaF} becomes
\begin{equation}
    \delta \mathcal{F}_t^{(R)}
    =
    \frac{e^{-2t}}{2\pi \Delta_t^2}
    \int_{|\vec y|>R} \dd^2 \vec y \,
    K_0\!\left(M_t |\vec y|\right)\,\varphi_t(\vec y),
\end{equation}
where we have used the explicit form of the kernel,
\begin{equation}
    \mathcal{S}_t(0,\vec y)
    =
    \frac{1}{\Delta_t}\,\delta^{(2)}(\vec y)
    -
    \frac{e^{-2t}}{2\pi \Delta_t^2}
    K_0\!\left(M_t |\vec y|\right).
\end{equation}
This expression can be simplified, yielding---after introducing infrared $k_{\min}= 2\pi/L$ and \gls{uv} $k_{\max}= \pi/a$ cutoffs
\begin{equation}\label{eq:variance}
\begin{gathered}
    \mathrm{Var}\!\left[\delta \mathcal{F}_t^{(R)}\right]
    =\\
    \frac{e^{-4t}}{\Delta_t^4}
    \int_0^\infty \frac{k\,\dd k}{2\pi}\,
    \widetilde C_t(k)\,
    \left[
    \int_R^\infty \dd r\, r\, J_0(kr)\,K_0(M_t r)
    \right]^2,\\
    =    \frac{e^{-4t}}{\Delta_t^4}
    \int_{k_{\min}}^{k_{\max}} \frac{k\,\dd k}{2\pi}\,
    \tilde{C}_t(k)
    I^2(R,t).
\end{gathered}
\end{equation}
where $J_\nu$ is the ordinary Bessel function of the first kind of order $\nu$ and its integration gives \begin{equation}\label{eq:integral_for_variance}
    I(R,t) = \frac{R}{k^2+M_t^2}
    \left [ M_t K_1(M_tR)J_0(kR)-kK_0(M_tR)J_1(kR)\right ].
\end{equation}
The relative error at diffusion time $t$ is then
\begin{equation}
    \varepsilon_\mathcal{F} = \left ( \frac{\mathrm{Var}\!\left[\delta \mathcal{F}_t^{(R)}\right]}{\mathrm{Var}\!\left[\mathcal{F}_t\right]} \right )^\frac{1}{2},
\end{equation}
with
\begin{equation}
\mathrm{Var}\!\left[\mathcal{F}_t\right]
=
\int_{k_{\min}}^{k_{\max}} \frac{k\,\dd k}{2\pi}\,
\frac{k^2+m_\mathrm{eff}^2}{\Delta_t\!\left(k^2+m_\mathrm{eff}^2\right)+e^{-2t}}.
\end{equation}

\begin{figure}
    \centering
    \includegraphics[width=1.0\linewidth]{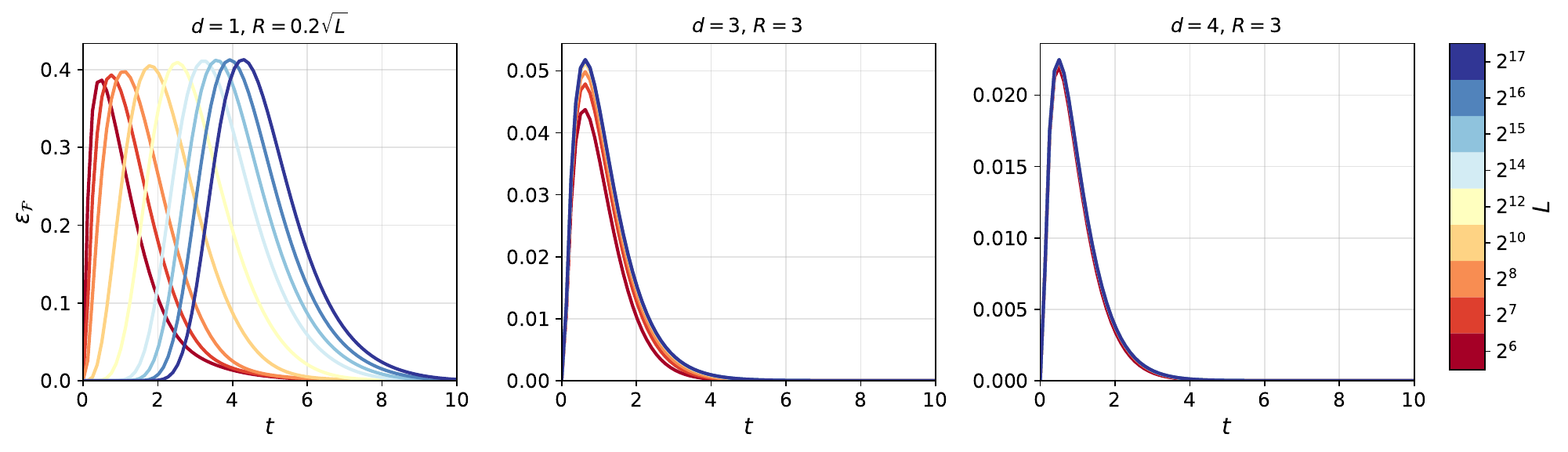}
    \caption{Relative error $\varepsilon_\mathcal{F}$ as a function of time for different system sizes $L$ and varying cutoff radius $R = 0.2\sqrt{L}$, $d = 1$ for (\textbf{left}), fixed cutoff radius $R = 3$ for (\textbf{center}) $d = 3$ and (\textbf{right}) $d=4$. For a one-dimensional system, the kernel size should grow as $\sqrt{L} $ in order for the error to remain bounded for increasing system sizes. For $d \geq 3$, even if the kernel size remains constant the relative error does not increase with system size. \textbf{Setting:} $m_\mathrm{eff} = 0$ and $a =1$.}
    \label{fig:d1_analytical}
\end{figure}

As expected from the general scaling argument, taking $R = O(1)$ gives a maximum error that increases with $L$ (see top left panel \figureref{fig:analytical_relative_error_local}), while taking $R \sim \log L$  controls the error (see top right panel of \figureref{fig:analytical_relative_error_local}). In particular, the maximum of the error in diffusion time $t$ of the different curves (bottom left panel of \figureref{fig:analytical_relative_error_local}) collapses when plotted as a function of $R/\log L$. A logarithmic scaling of the kernel size therefore controls the error. Repeating this analysis gives that $R$ should grow as $\sqrt{L}$ in $d = 1$ and stay finite in $d \geq 3$ to control the error (see \figureref{fig:d1_analytical}). Additionally, the above argument can be reproduced as a momentum space analysis. Indeed, in $d$ dimensions, Eqs.~\eqref{eq:variance} and \eqref{eq:integral_for_variance} become
\begin{align}\label{eq:general_d_variance}
\mathrm{Var}\!\left[\delta \mathcal{F}_t^{(R)}\right]
&=\frac{e^{-4t}}{\Delta_t^4}\,
\frac{M_t^{\,d-2}}{2^{\,d-1}\pi^{d/2}\Gamma(d/2)}\times\\
&
\int_{k_{\min}}^{k_{\max}} \dd k\, k\,\widetilde C_t(k)\,
\left[
I_{\frac d2-1}(R,t;k)
\right]^2\nonumber
\end{align}
and
\begin{equation}
I_{\frac d2-1}(R,t;k)
=\frac{R}{k^2+M_t^2}
\left[
M_t K_{\frac d2}(M_tR)\,J_{\frac d2-1}(kR)
-
k K_{\frac d2-1}(M_tR)\,J_{\frac d2}(kR)
\right],
\end{equation}
respectively. The $L$-dependence in the integral in Eq.~\eqref{eq:general_d_variance} then comes from the low-$k$ behavior for $R \ll L$, such that $kR \ll 1$ and $RM_{t^*} = \mathcal{O}(1)$. For the time $t^*$ at which the error is maximal, one finds that the relative error scales as
\begin{equation}
    \mathrm{Var}\!\left[\delta \mathcal{F}^{(R)}_t(0)\right] \simeq R^{-2}\int_{2\pi/L}^{c/R} \dd k\, k^{d-3} + \tilde{c}(R), 
\end{equation}
where $c$ is a suitably chosen constant and $\tilde{c}(R)$ is an $L$-independent function that decreases as $R$ increases.
Moreover, $\mathrm{Var}\!\left[\mathcal{F}_t\right]$ does not depend on $L$ nor $R$ at leading order. From this result, one gets that to bound the error:
\begin{itemize}
    \item for $d = 1$, one needs $R \sim \sqrt{L}$;
    \item for $d = 2$, one needs a power of $\log L$---the precise power cannot be obtained from this analysis;
    \item for $d \geq 3$, $R$ need not grow with $L$.
\end{itemize}

\begin{figure}
    \centering
    \includegraphics[width=1.0\linewidth]{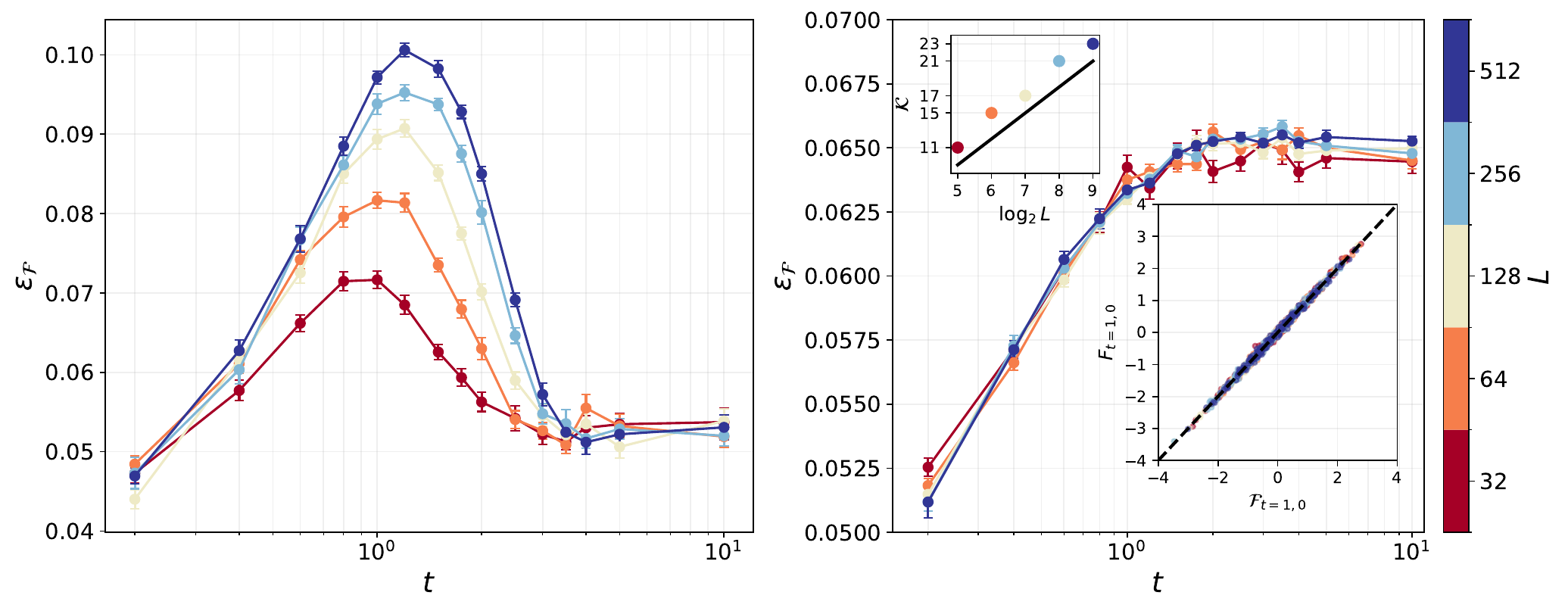}
    \caption{Backward diffusion (denoising) time evolution of the relative error $\varepsilon_\mathcal{F}$, Eq.~\eqref{eq:epsilonF}, for a neural network (see text for architectural details) trained on systems of different size $L$ with (\textbf{left}) a fixed kernel size $\mathcal{K}= 3$ and \textbf{(right)} a logarithmically growing kernel, $\mathcal{K}= 2\lfloor 3/2\log_2 L - 2 \rfloor+1$, i.e., an odd integer.       For the former, the peak error around $t \simeq 1$ grows with $L$; for the latter, $\varepsilon_\mathcal{F}$ is essentially independent of $L$. The error is controlled and relatively small, even though the training is only performed with a small (10) number of epochs. Error bars denote $\pm 1$ standard deviation. \textbf{Top inset}: Scaling of the kernel size with increasing system size $L$ (scatter points) together with the logarithmic trend line $\sim \log L$. \textbf{Bottom inset}: First component of the trained score $F_{t=1; 1}$ at time $t=1$ plotted against the first component of the exact score $\mathcal{F}_{t=1;1}$ for different system sizes. The correlation is nearly perfect. \textbf{Setting:} $d=2$, $m_\mathrm{eff} = 0$, and $a =1$. {Training was performed for 10 epochs on 1024 configurations with batch size 256 and learning rate $\eta = 0.13$.}}   
    \label{fig:error_score_multinetwork}
\end{figure}

\subsubsection{Numerical analysis} 
We test the above analysis in $d=2$ using a network with three linear convolutional layers and four channels, all with circular padding. As in the main text, we use a different model (e.g. a different set of parameters) for each diffusion time $t$.
\figureref{fig:error_score_multinetwork} shows the relative error of the real-space score kernel
\begin{equation}
\label{eq:epsilonF}
\varepsilon_{\mathcal F}
=
\left(
\frac{\overline{\|F-\mathcal{F}\|_2^2}}
{\overline{\|\mathcal{F}\|_2^2}}
\right)^{1/2},
\end{equation}
where $\|\cdot\|_2$ denotes the Euclidean norm over all lattice sites, with slight notational abuse. As expected, fixing the kernel size for all $L$, results in a growing peak height---and hence relative error---with $L$, but taking $\mathcal{K} \sim \log L$  fully controls the relative error. 

This analysis shows that one can control the error on the score, as characterized by the variance associated to the corresponding random variable, by a moderately small kernel. However, this does not imply that all the modes are learned correctly, as shown next.

\subsection{Effects of the score truncation}

\begin{figure}
    \centering
    \includegraphics[width=1\linewidth]{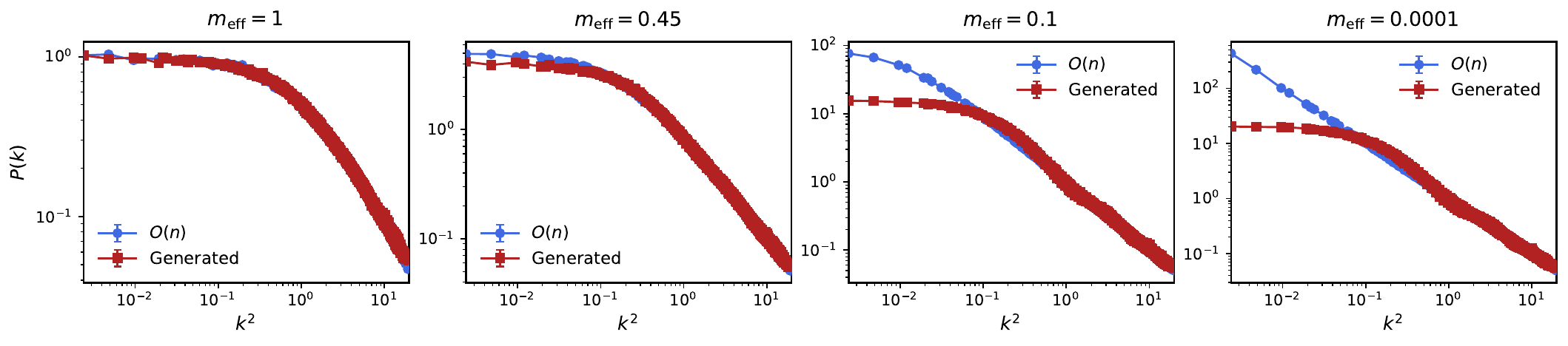}
    \caption{Comparison between the power spectra $P(k)$ computed on exact (blue) and generated (red) configurations, for $L = 128$ and different values of $m_\mathrm{eff}$. The generated configurations are produced using a kernel $\mathcal{K} = 9$. As long as $m_\mathrm{eff}$ is large enough, the generated configurations have the same power spectrum as the target, but the two start to differ at low $k$ when the effective mass is decreased, thus highlighting the non-locality of the score kernel near criticality. All the spectra have been estimated using 1000 configurations. Lines are just a guide for the eye.}
    \label{fig:cropped}
\end{figure}

We show here what is the effect of truncating the score. We consider the exact score \eqref{eq:exact_score} in $d = 2$, but set it to zero when $|\vec{x}-\vec{y}| > \mathcal{K}/2$. We use this cropped score to produce configurations by numerically integrating the backward \gls{ode}, as done in the main text (\sectionref{sec:fourier}). We then plot the corresponding power spectrum $P(k)$ \eqref{eq:powerspectrum} and compare it with the correct one. As shown in \figureref{fig:cropped}, the effect of introducing a cutoff is similar to using a finite effective mass, and therefore a finite correlation length. In particular, as long as $m_\mathrm{eff}$ is large enough, and correspondingly the correlation length is small enough, the cropped score suffices to produce configurations whose $P(k)$ matches the exact one. However, as the effective mass is decreased, the discrepancy between the real and the generated curves increases more. A local kernel, therefore, although sufficient to capture the physics for finite effective masses, is incapable of correctly reproducing the critical behavior of the model.

\clearpage
\FloatBarrier

\section{Additional figures}\label{app:addit_figures}

Finally, we present some additional plots that complement the ones presented in \chapterref{cha:paper_diffusion}.

\subsection{{Non-convergence of Adam and Adagrad in the one layer linear setting}}

\begin{figure}[ht]
    \centering
    \includegraphics[width=1\linewidth]{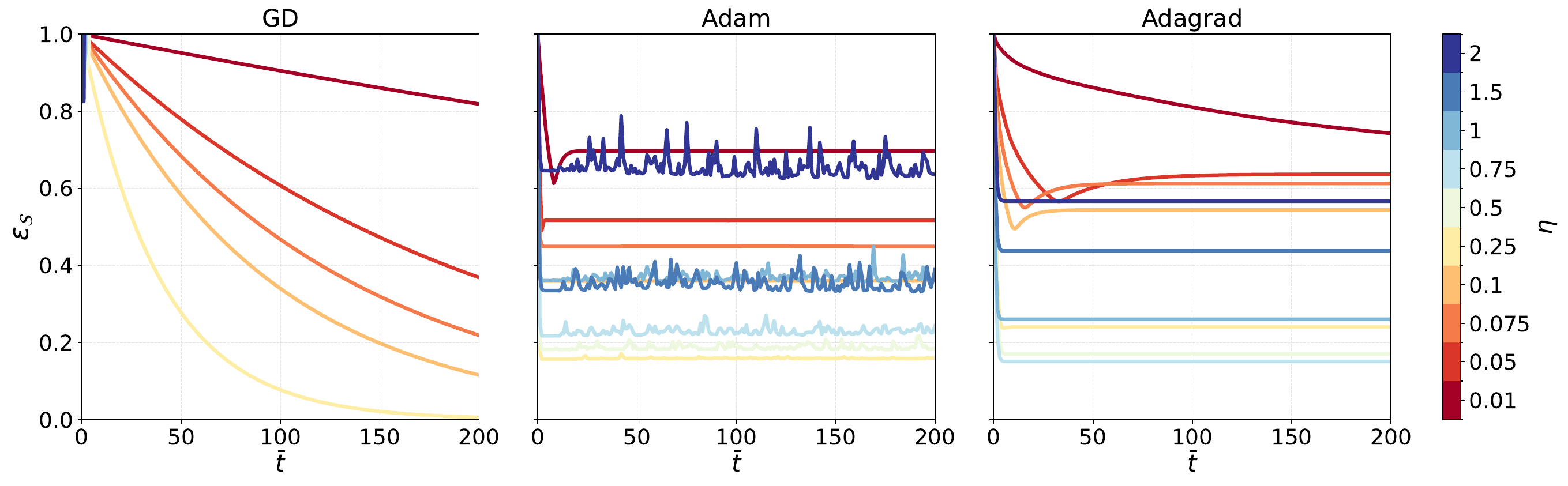}
    \caption{{Relative error in the score kernel ${\varepsilon_{\mathcal{S}}}$ as a function of the training epoch $\bar{t}$ for three optimization algorithms: \gls{gd} (\textbf{left}), Adam (\textbf{center}), and Adagrad (\textbf{right}). The different curves correspond to different learning rates $\eta$. \Gls{gd} converges to the optimum, corresponding to zero error, exponentially fast, as long as the learning rate is small enough to guarantee convergence. On the other hand, both Adam and Adagrad plateau to non-zero values. \textbf{Setting}: $d = 1$, $a=1$, $t = 10^{-4}$, $m_{\mathrm{eff}}=0.05$. $M=5000$ training configurations were used, together with a batch size equal to 5000 for \gls{gd} and to 100 for Adam and Adagrad. Both Adam and Adagrad use the default \texttt{PyTorch} hyperparameters.}}
    \label{fig:nonconvergence}
\end{figure}

{In \figureref{fig:nonconvergence}, we plot the error in the score kernel ${\varepsilon_{\mathcal{S}}}$ as a function of the number of training epochs for \gls{gd}, Adam and Adagrad. As can be observed from the figure, both Adam and Adagrad plateau to a non-zero error ${\varepsilon_{\mathcal{S}}}$ in the score kernel. On the other hand, \gls{gd} converges exponentially fast, as long as the learning rate is small enough to guarantee convergence.}

\subsection{Critical slowing down in configuration generation: Wasserstein error}

\begin{figure}[ht]
    \centering
    \includegraphics[width=0.95\columnwidth]{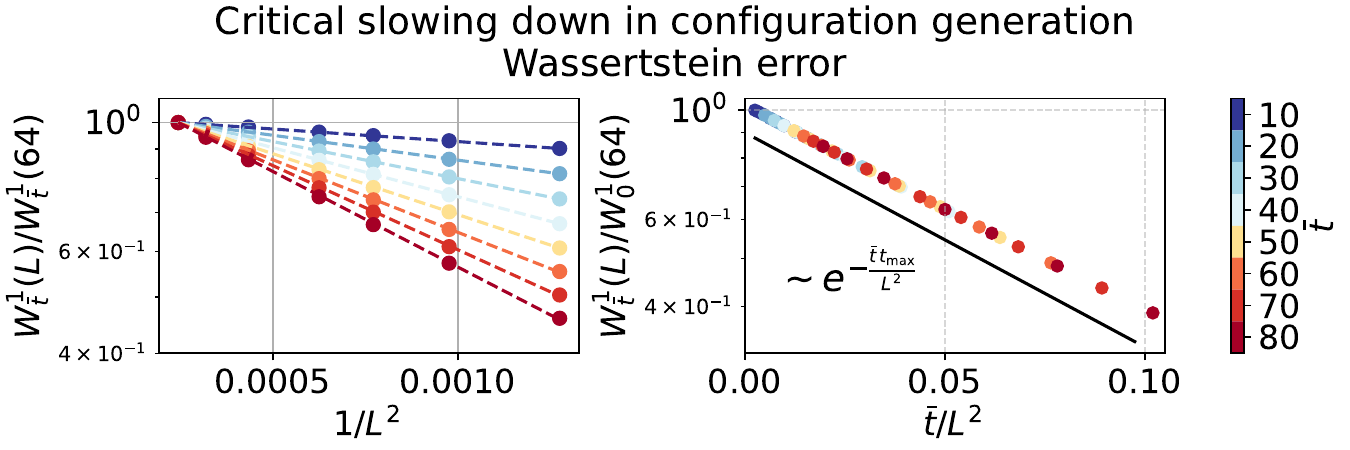}
    \caption{Same as \figureref{fig:curves_frob_analytical}, but using the Wasserstein error $W^1$ instead of the Frobenius error in the covariance matrix.  \textbf{Left:} System size evolution of the $W^1$ error for different training times rescaled by the result for the point ($L = 64$). Results are fitted to the form $Ae^{-C/L^2}$ (dashed line). \textbf{Right}: Same  results (but now rescaled by the $L = 64$, $\bar{t} = 10$ point) as a function of $\bar{t}/L^2$. The ensuing collapse follows the predicted scaling $\sim e^{-\frac{\bar{t}\, t_{\mathrm{max}}}{L^2}}$ (black curve). Small discrepancies are due to the various approximations. \textbf{Setting:} $d=2$, $m_\mathrm{eff} = 10^{-5}$, $t_\mathrm{max} = 10$, and $a = 1$.}
    \label{fig:curves_wasserstein_analytical}
\end{figure}

In this Section, we consider the Wasserstein error $W_1$ (\figureref{fig:curves_wasserstein_analytical}) for the same systems as in \figureref{fig:curves_frob_analytical}. As expected, the two quantities behave qualitatively similarly.

\subsection{Training results for the same layer repeated twice}

\begin{figure}[ht]
    \centering
    \includegraphics[width=0.95\columnwidth]{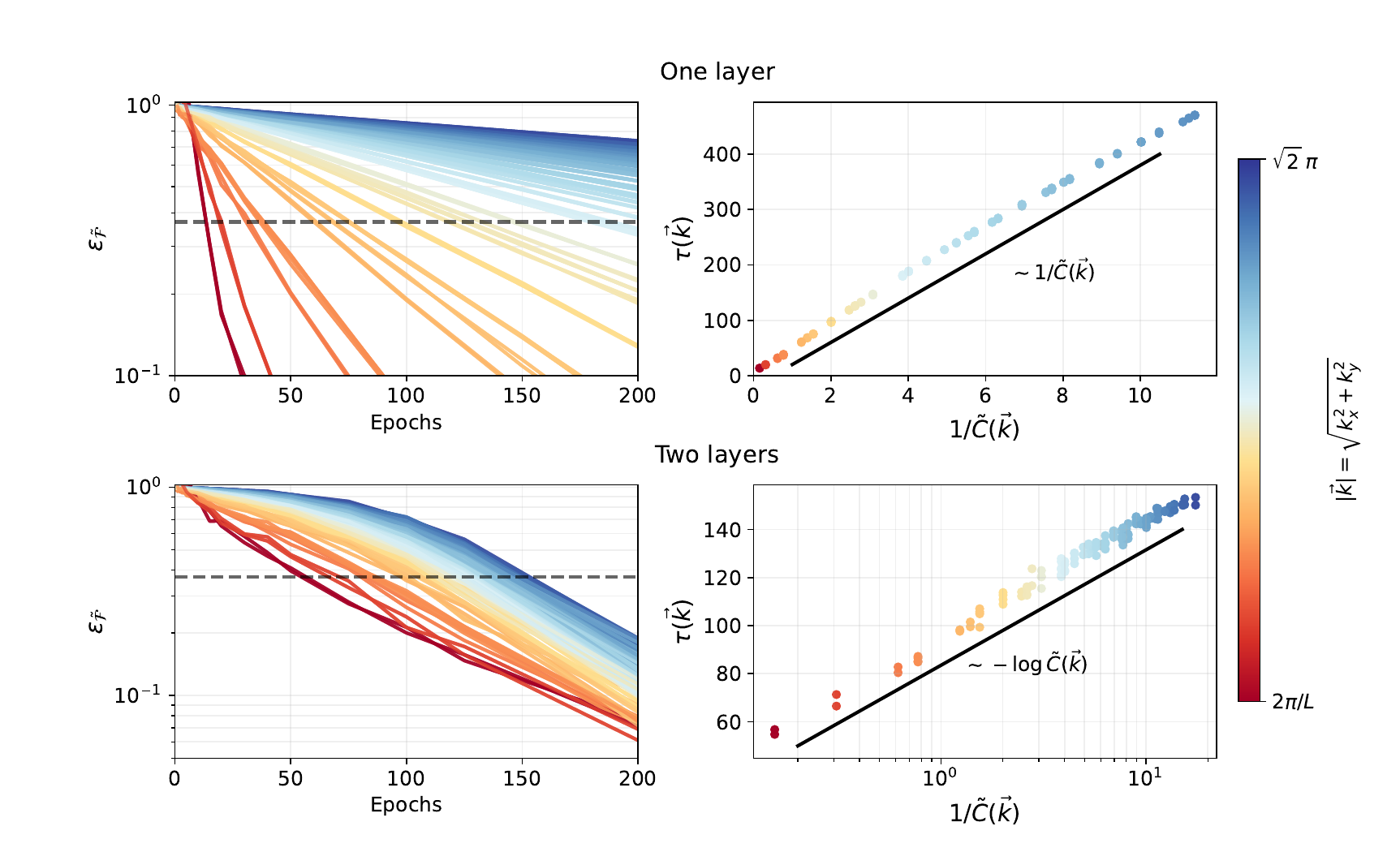}
    \caption{{Error analysis for the one-layer network architecture (\textbf{top row}) and the architecture with a single layer repeated twice (\textbf{bottom row})}. \textbf{Left column:} relative error in the real part of the score, $\varepsilon_{\widetilde{\mathcal F}}(\vec{k})$ (Eq. \eqref{eq:fourier_score_error}), for different Fourier modes as a function of training time. {The dashed black lines correspond to an error $e^{-1} \simeq 0.37$.}  \textbf{Right column:} Characteristic decay time $\tau(\vec{k})$ of the covariance eigenvalue for different modes, $\widetilde C(\vec{k}) = 1/k^{2}$. In the one-layer case, the decay time scales linearly with the inverse covariance eigenvalue; in the two-layer case, that scaling is logarithmic, {(as evidenced by the reference full black lines)}. \textbf{Setting:} $d=2$, $t = 0.01$, $L = 16$, and (top) $\eta = 0.01$ and (bottom) $\eta = 0.005$. Optimization is performed using gradient descent over 1024 training configurations, and the average is taken over 500 simulations.}
    \label{fig:1vs2layers_sim_app}
\end{figure}

In this Section, we consider the case in which the neural network architecture consists of a single layer repeated twice (\figureref{fig:1vs2layers_sim_app}), instead of two distinct layers (\figureref{fig:1vs2layers_sim}). As expected, the two models behave qualitatively similarly.

\FloatBarrier

\chapter{Appendix to Chapter 5}\label{app:paper_cw}

In \chapterref{cha:paper_cw}, we compared the different \gls{mc} schemes in terms of the average first passage times needed to reach the equilibrium magnetization. As discussed in \sectionref{sec:first_passage_times_analysis}, these are closely related to the quantity relevant for \gls{ga}, namely the time needed to reach the new equilibrium state starting from configurations equilibrated at the previous temperature. In this Appendix, we complement that analysis by computing the other relaxation times introduced in \sectionref{sec:markov}: the equilibration time $\tau_\mathrm{eq} = \tau_2$, determined by the second largest eigenvalue of the transition matrix, and the integrated autocorrelation times $\tau_{\mathfrak{O}}$ of some observables of interest.

In general, these quantities are hard to compute, because the transition matrix of a system of $N$ Ising spins has size $2^N \times 2^N$. In the \gls{cw} model, however, all the dynamics considered in \chapterref{cha:paper_cw} can be written as Markov chains over the $N+1$ possible values of the magnetization. The full spectrum of the transition matrices is therefore accessible, and equilibration and autocorrelation times can be computed exactly at a cost $\mathcal{O}(N^3)$.

We consider the same setting as in \sectionref{sec:results_cw}: a \gls{made} trained (perfectly or partially) at the critical temperature $\beta_c = 1$ is used to sample at $\beta = \beta_c + \Delta\beta$, with $\Delta\beta = b/\sqrt{N}$. As in \chapterref{cha:paper_cw}, we measure times in number of steps of each dynamics, a step being one global \gls{made} move, one \gls{lmmc} sweep, or one of each for \gls{mplusl}. Since the first two have approximately the same computational cost, the times of \gls{mplusl} are multiplied by two when comparing the dynamics, as in Eq.~\eqref{eq:R}. Following the structure of \chapterref{cha:paper_cw}, we first describe how the relaxation times are computed (\sectionref{app:cw_computation}), and then present the results for a perfectly trained \gls{made} (\sectionref{app:cw_perfect}), for a partially trained one (\sectionref{app:cw_partial}), and for the comparison with \gls{lmmc} alone (\sectionref{app:cw_vanilla}).

\section{Computation of the relaxation times}\label{app:cw_computation}

We work with the signed magnetization $m \in \{-1, -1 + 2/N, \dots, 1\}$. The transition matrix $\mathfrak{W}_\text{L}$ of the single-spin-flip Metropolis dynamics is the one for signed magnetizations given in \sectionref{sec:first_passage_times_analysis}, so that one \gls{lmmc} sweep corresponds to $\mathfrak{W}_\text{L}^N$. The transition matrix $\mathfrak{W}_\text{M}$ of the \gls{made} is the signed version of Eq.~\eqref{eq:MarkovChainGlobal}, and that of the \gls{mplusl} dynamics is $\mathfrak{W}_\text{M+L} = \mathfrak{W}_\text{M}\mathfrak{W}_\text{L}^N$.\footnote{Since all the dynamics are symmetric under $m \to -m$, the chains for the absolute magnetization $|m|$, used in \sectionref{sec:perfectly_trained} and \sectionref{sec:non_perfectly_trained}, are obtained by merging the states $m$ and $-m$. In these chains, the slow mode associated with the jumps between the positive and the negative state is absent.} All three chains have as stationary distribution the \gls{gb} distribution of the magnetization,
\begin{equation}\label{eq:app_cw_Pm}
    \mathfrak{P}(m) = P_\text{GB}(m) = \frac{1}{\mathcal{Z}(\beta)} \binom{N}{\frac{N(1+m)}{2}} e^{\frac{\beta N}{2} m^2} \ .
\end{equation}

\subsection{Equilibration time}

As discussed in \sectionref{sec:markov}, the equilibration time $\tau_2$ is given in terms of the second-largest eigenvalue, $\lambda_2$, of the transition matrix. We compute it by direct diagonalization, and obtain
\begin{equation}\label{eq:app_cw_tau2}
    \tau_2 = -\frac{1}{\ln|\lambda_2|} \ .
\end{equation}

\subsection{Integrated autocorrelation times}

We now describe how to compute the autocorrelation time (\sectionref{sec:markov}). Let $\mathfrak{O}(m)$ be an observable, $\delta\mathfrak{O}(m) = \mathfrak{O}(m) - \langle \mathfrak{O} \rangle$ its fluctuation around the equilibrium average, and $\langle f, g \rangle_\text{GB} = \sum_m P_\text{GB}(m) f(m) g(m)$. At equilibrium, the autocorrelation function of Eq.~\eqref{eq:autocorrelation_mc_stationary} reads $\mathfrak{C}(t) = \langle \delta\mathfrak{O}, \mathfrak{W}^t \delta\mathfrak{O} \rangle_\text{GB}$, where $(\mathfrak{W}^t \delta\mathfrak{O})(m) = \sum_{m'} \mathfrak{W}^t(m \to m') \delta\mathfrak{O}(m')$. The sum over $t$ necessary to compute $\tau_\mathfrak{O}$ can be carried out explicitly, as we now show.

Let $\Pi = \mathbf{1}\mathfrak{P}^\top$ be the matrix whose rows are all equal to $\mathfrak{P}$. Since the rows of $\mathfrak{W}$ are normalized, $\mathfrak{W}\mathbf{1} = \mathbf{1}$, since $P_\text{GB}$ is normalized, $\mathfrak{P}^\top\mathbf{1} = 1$, and since it is stationary, $\mathfrak{P}^\top\mathfrak{W} = \mathfrak{P}^\top$. Therefore, we have $\mathfrak{W}\Pi = \Pi\mathfrak{W} = \Pi^2 = \Pi$, and hence, by induction, $(\mathfrak{W} - \Pi)^t = \mathfrak{W}^t - \Pi$ for $t \geq 1$. The eigenvalues of $\mathfrak{W} - \Pi$ are those of $\mathfrak{W}$, with the eigenvalue one replaced by zero, so that its spectral radius is $|\lambda_2| < 1$ and the geometric series converges:
\begin{equation}
    \mathfrak{Z} \equiv \left(\mathbb{I} - \mathfrak{W} + \Pi\right)^{-1} = \sum_{t \geq 0} (\mathfrak{W} - \Pi)^t = \mathbb{I} + \sum_{t \geq 1}\left(\mathfrak{W}^t - \Pi\right) \ .
\end{equation}
The matrix $\mathfrak{Z}$ is the fundamental matrix of the chain \cite{kemeny1960finite, hunter2018computation}. Since $\delta\mathfrak{O}$ has zero average, $\Pi \delta\mathfrak{O} = \mathbf{1}\,(\mathfrak{P}^\top \delta\mathfrak{O}) = 0$, and therefore
\begin{equation}
    \mathfrak{Z}\, \delta\mathfrak{O} = \sum_{t \geq 0} \mathfrak{W}^t \delta\mathfrak{O} \ .
\end{equation}
It follows that $\sum_{t \geq 0}\mathfrak{C}(t) = \langle \delta\mathfrak{O}, \mathfrak{Z}\, \delta\mathfrak{O}\rangle_\text{GB}$, while $\mathfrak{C}(0) = \langle \delta\mathfrak{O}, \delta\mathfrak{O}\rangle_\text{GB}$. Writing Eq.~\eqref{eq:tau_int} as $\tau_\mathfrak{O} = \sum_{t \geq 0}\mathfrak{C}(t)/\mathfrak{C}(0) - 1/2$, we obtain
\begin{equation}\label{eq:app_cw_tauint}
    \tau_{\mathfrak{O}} = \frac{\langle \delta\mathfrak{O}, \mathfrak{Z}\, \delta\mathfrak{O} \rangle_\text{GB}}{\langle \delta\mathfrak{O}, \delta\mathfrak{O} \rangle_\text{GB}} - \frac{1}{2} \ ,
\end{equation}
which only requires solving the linear system $(\mathbb{I} - \mathfrak{W} + \Pi)\,x = \delta\mathfrak{O}$ for $x = \mathfrak{Z}\,\delta\mathfrak{O}$.

We consider two observables: the energy, $E = -N m^2/2$ up to an additive constant ($\tau_E$), and the magnetization ($\tau_m$). Note that the energy is even under $m \to -m$, hence its autocorrelation time is the same for the signed and the absolute chains.

\subsection{Global moves alone}

Besides the procedure described in the previous Sections, the relaxation times of the global \gls{made} dynamics can be computed in another way, leveraging the fact that it is an \textit{independence} \gls{mh} sampler: the proposed configuration does not depend on the current one. For this class of algorithms, the spectrum of the transition matrix is known exactly \cite{liu1996metropolized}.

Let us order the magnetizations $m_1, \dots, m_{N+1}$ by decreasing importance weight $w(m) = P_\text{GB}(m)/p_\text{MADE}(m)$, so that $w_1 \geq w_2 \geq \dots \geq w_{N+1}$, with $w_k = w(m_k)$. Then, the eigenvalues of $\mathfrak{W}_\text{M}$ are $\lambda_1 = 1$ and
\begin{equation}\label{eq:app_cw_liu}
    \lambda_{k+1} = 1 - \sum_{j < k} p_\text{MADE}(m_j) - \frac{1}{w_k}\sum_{j \geq k} P_\text{GB}(m_j) \ , \qquad k = 1, \dots, N \ ,
\end{equation}
with right eigenvectors $v_{k+1}$ whose components $(v_{k+1})_j$ vanish for $j < k$, are equal to $\sum_{i > k} P_\text{GB}(m_i)$ for $j = k$, and to $-P_\text{GB}(m_k)$ for $j > k$. The eigenvalues are ordered, $\lambda_2 \geq \lambda_3 \geq \dots \geq \lambda_{N+1} \geq 0$, so that the second largest eigenvalue of $\mathfrak{W}_\text{M}$ is $\lambda_2 = 1 - 1/w_1 = 1 - 1/w_\mathrm{max}$, with $w_\mathrm{max} = \max_m w(m)$, and
\begin{equation}\label{eq:app_cw_tau2_made}
    \tau_2^\text{M} = -\frac{1}{\ln\left(1 - 1/w_\mathrm{max}\right)} \simeq w_\mathrm{max} \qquad \text{for } w_\mathrm{max} \gg 1 \ .
\end{equation}
The equilibration time of the global dynamics is therefore set by the magnetization that the \gls{made} under-represents the most with respect to the target distribution. This is typically a magnetization in the tails of the distribution, which has a negligible weight at equilibrium. A chain started from such a magnetization remains stuck there for a time of order $w_\mathrm{max}$, because almost all the proposed moves are rejected. Hence, $\tau_2^\text{M}$ can be very large even when the first passage times starting from typical configurations are short. Since we are more interested in typical initial conditions, this behavior of $\tau_2^\text{M}$ motivates our preference for using the first passage times of the magnetization in \chapterref{cha:paper_cw}.

The eigenvectors also give the autocorrelation times. Expanding $\delta\mathfrak{O}$ on their basis, which is orthogonal with respect to $\langle \cdot, \cdot \rangle_\text{GB}$, gives
\begin{equation}
    \frac{\mathfrak{C}(t)}{\mathfrak{C}(0)} = \sum_{n \geq 2} a_n \lambda_n^t \ , \qquad a_n = \frac{\langle \delta\mathfrak{O}, v_n \rangle_\text{GB}^2}{\langle v_n, v_n\rangle_\text{GB}\,\langle \delta\mathfrak{O}, \delta\mathfrak{O}\rangle_\text{GB}} \ ,
\end{equation}
with $\sum_{n \geq 2} a_n = 1$. Summing the geometric series in Eq.~\eqref{eq:tau_int}, we obtain
\begin{equation}\label{eq:app_cw_tauint_made}
    \tau_\mathfrak{O} = \frac{1}{2} + \sum_{n \geq 2} a_n \frac{\lambda_n}{1 - \lambda_n} = \sum_{n \geq 2} a_n \frac{1 + \lambda_n}{2\left(1 - \lambda_n\right)} \ .
\end{equation}
Eq.~\eqref{eq:app_cw_tauint_made} can be evaluated with cumulative sums in $\mathcal{O}(N\log N)$ operations, instead of the $\mathcal{O}(N^3)$ required by Eq.~\eqref{eq:app_cw_tauint}. Additionally, it is more stable numerically. We therefore use it for the \gls{made}-only dynamics.

\section{Perfectly trained MADE}\label{app:cw_perfect}

We first consider the setting of \sectionref{sec:perfectly_trained}, in which the weights of the \gls{made} are the optimal ones at $\beta_c$, obtained from Eq.~\eqref{eq:optimal_weights}. In \hyperref[tab:app_cw_perfect]{Table~\ref*{tab:app_cw_perfect}} we report the relaxation times of the three dynamics for $N = 400$ and different values of $b$.

\begin{table}[t]
    \centering
    \setlength{\aboverulesep}{0pt}\setlength{\belowrulesep}{0pt}\renewcommand{\arraystretch}{1.2}
    \begin{tabular}{|c|ccc|ccc|ccc|}
        \toprule
        \multirow{2}{*}{$b$} & \multicolumn{3}{c|}{$\tau_2$} & \multicolumn{3}{c|}{$\tau_E$} & \multicolumn{3}{c|}{$\tau_m$} \\
        \cmidrule(lr){2-4} \cmidrule(lr){5-7} \cmidrule(lr){8-10}
        & L & M & M+L & L & M & M+L & L & M & M+L \\
        \midrule
        0   & 14.7 & 0.53 & 0.87 & 4.98 & 0.57 & 1.11 & 14.7 & 0.61 & 1.20 \\
        0.5 & 23.2 & 1.38 & 2.08 & 5.98 & 1.21 & 2.03 & 23.0 & 1.11 & 2.08 \\
        1   & 41.2 & 4.39 & 4.71 & 6.82 & 3.18 & 3.91 & 40.4 & 2.59 & 4.28 \\
        2   & 217  & 114  & 18.0 & 6.41 & 29.8 & 7.71 & 210  & 20.7 & 17.5 \\
        3   & 2950 & $3.3 \cdot 10^4$ & 69.1 & 4.12 & 453 & 7.29 & 2890 & 236 & 69.0 \\
        \bottomrule
    \end{tabular}
    \caption{Equilibration time $\tau_2$ and integrated autocorrelation times of the energy, $\tau_E$, and of the magnetization, $\tau_m$, for \gls{lmmc} (L), the perfectly trained \gls{made} (M) and \gls{mplusl}, computed for the signed magnetization at $\beta = \beta_c + b/\sqrt{N}$, with $N = 400$. Times are measured in number of steps of each dynamics; those of \gls{mplusl} are multiplied by two, to take into account the doubled cost of each step.}
    \label{tab:app_cw_perfect}
\end{table}

For \gls{lmmc}, the equilibration time practically coincides with $\tau_m$ and grows rapidly with $b$: the slowest mode corresponds to the jumps between the two states with magnetization $\pm m^*$ that appear above $\beta_c$, and this is the timescale required for thermalization. On the other hand, the energy is an even function of $m$, insensitive to the sign of the magnetization, and therefore its autocorrelation time, $\tau_E$, remains small.

For the perfectly trained \gls{made}, $\tau_m$ remains smaller than for \gls{lmmc}, as expected from the exponential slowing down of the local dynamics, consistently with the first passage times of the signed magnetization discussed in \sectionref{sec:comparison_vanilla}. Additionally, $\tau_E$ is also smaller, as long as $b$ is not too large. This confirms again that the temperature step must not be too large for the \gls{made} alone to remain effective. The same applies to thermalization, as measured by $\tau_2$, which is much faster for the \gls{made} alone for $b \lesssim 1$. The equilibration time, however, grows very rapidly with $b$, as it is dominated by the large magnetizations that become relevant at lower temperatures and that the \gls{made} under-represents, as discussed after Eq.~\eqref{eq:app_cw_tau2_made}.

Finally, the \gls{mplusl} dynamics is not the fastest at small $b$, but it remains efficient at larger values of $b$, keeping all the times moderate, which neither of the other two dynamics achieves.

\begin{figure}[t]
    \centering
    \includegraphics[width=1\linewidth]{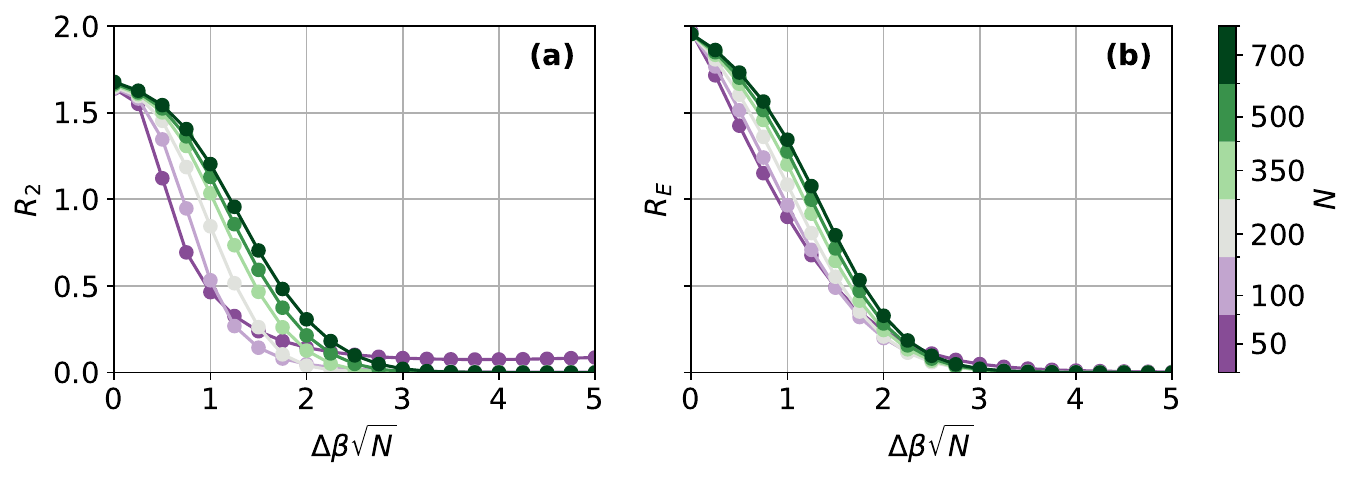}
    \caption{Ratios of the equilibration times \textbf{(a)} and of the integrated autocorrelation times of the energy \textbf{(b)} between \gls{mplusl} and the perfectly trained \gls{made} alone, as a function of $\Delta\beta\sqrt{N}$.}
    \label{fig:app_cw_perfect}
\end{figure}

In analogy with Eq.~\eqref{eq:R}, in \figureref{fig:app_cw_perfect} we compare \gls{mplusl} with the \gls{made} alone using the ratios
\begin{equation}
    R_2 = \frac{2\tau_2^\text{M+L}}{\tau_2^\text{M}} \ , \qquad R_E = \frac{2\tau_E^\text{M+L}}{\tau_E^\text{M}}.
\end{equation}
 $R_E$ starts from two at $b = 0$, as $R$, while $R_2$ starts slightly lower.\footnote{At variance with first passage times, $\tau_2$ can be smaller than one.} Although neither ratio collapses when plotted as a function of $\Delta\beta\sqrt{N}$, the picture is the same as in \chapterref{cha:paper_cw}: for sufficiently small temperature steps (small $b$), a perfectly trained \gls{made} does not need local moves, which become beneficial only for larger temperature steps.

\section{Partially trained MADE}\label{app:cw_partial}

We now turn to the setting of \sectionref{sec:non_perfectly_trained}: the weights are initialized to zero and evolve according to Eq.~\eqref{eq:training_solution}, with learning rate $\eta = N^{-3/2}$, and we fix $b = 0.5$. Besides $R_2$, we consider, in analogy with $\hat{R}$, the ratio
\begin{equation}
    \hat{R}_2 = \frac{T_t + 2\tau_2^\text{M+L}}{T_t + \tau_2^\text{M}} \ ,
\end{equation}
which takes into account the training time $T_t$: since $\tau_2$ is (as the first passage times) a time to reach equilibrium, $T_t + \tau_2$ is the total cost to be paid before equilibrium configurations can be collected. In this setting, we do not consider the ratios of the integrated autocorrelation times, which can be computed in a similar way. These usually measure the cost of each independent sample once equilibrium has been reached, which does not include the training cost, paid only once. Their ratios therefore simply reflect the progressive improvement of the \gls{made} during the training, and do not add information to those of the equilibration times.

\begin{figure}[t]
    \centering
    \includegraphics[width=1\linewidth]{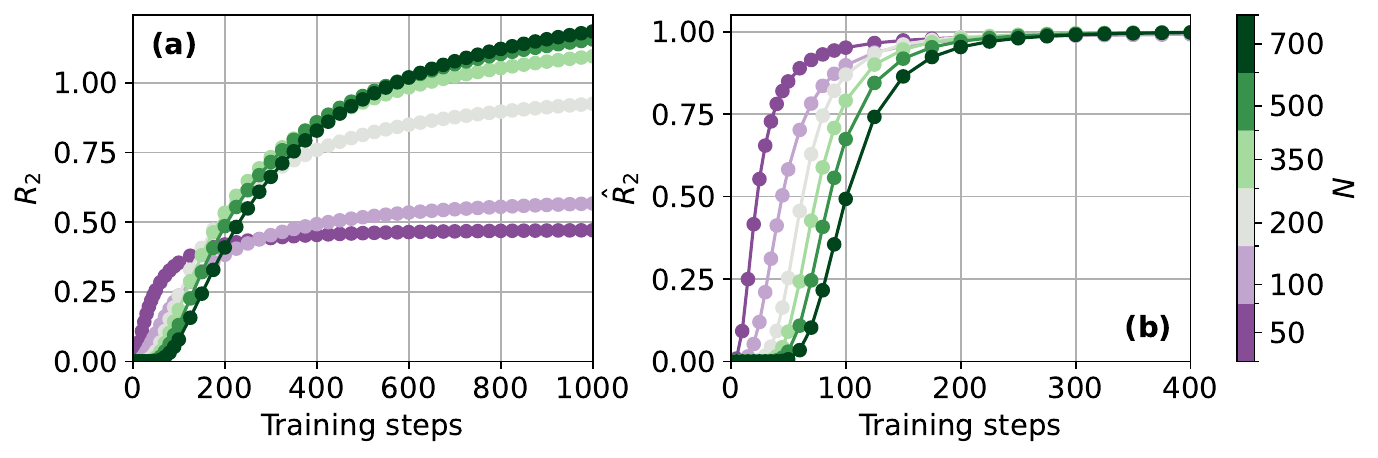}
    \caption{Ratios between the equilibration times of \gls{mplusl} and of the partially trained \gls{made} alone, as a function of the training time, at $\Delta\beta = b/\sqrt{N}$ with $b = 0.5$. \textbf{(a)} Equilibration times, $R_2$. \textbf{(b)} Equilibration times including the training time, $\hat{R}_2$. The learning rate is fixed to $\eta = N^{-3/2}$.}
    \label{fig:app_cw_partial}
\end{figure}

The results are shown in \figureref{fig:app_cw_partial}, which confirms the picture of \chapterref{cha:paper_cw}. At small training times, the global moves alone are extremely inefficient, and they improve with training: $R_2$ grows, and becomes larger than one for the largest sizes ($N \geq 350$) after about 600 training steps. However, when the training time is taken into account, $\hat{R}_2$ never exceeds one, showing that the training cost dominates and that the additional cost of the local moves does not change the picture much. One difference with respect to \chapterref{cha:paper_cw} is that, in terms of equilibration times, local moves remain beneficial for much longer than in terms of first passage times: $R$ becomes larger than one after about 5--50 training steps, while $R_2$ does so only after several hundred steps, and not within $t = 1000$ for $N \leq 200$.

\section{Comparison with local Metropolis Monte Carlo}\label{app:cw_vanilla}

\begin{figure}[t]
    \centering
    \includegraphics[width=1\linewidth]{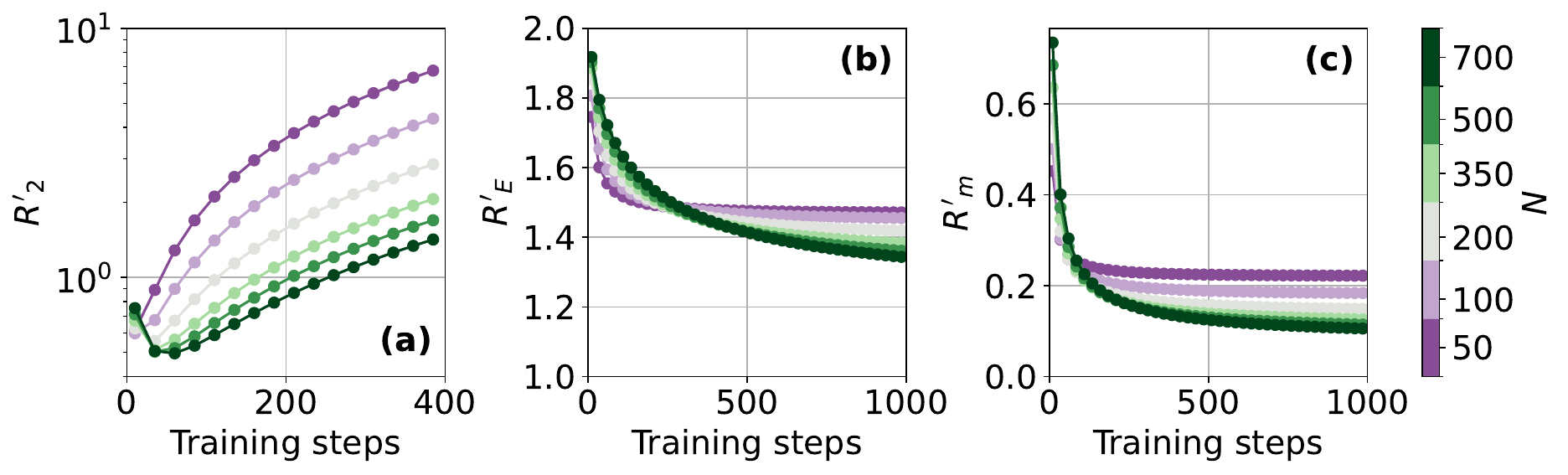}
    \caption{Ratios between the relaxation times of \gls{mplusl} and of \gls{lmmc} alone, as a function of the training time, at $\Delta\beta = b/\sqrt{N}$ with $b = 2$. \textbf{(a)} Equilibration times, including the training time, $R'_2$. \textbf{(b)} Integrated autocorrelation times of the energy, $R'_E$. \textbf{(c)} Integrated autocorrelation times of the magnetization, $R'_m$. All quantities are computed for the signed magnetization. The learning rate is fixed to $\eta = N^{-3/2}$.}
    \label{fig:app_cw_vanilla}
\end{figure}

Finally, we compare \gls{mplusl} with \gls{lmmc} alone, in the setting of \sectionref{sec:comparison_vanilla} ($b = 2$, partially trained \gls{made}). Since we are interested in the jumps between the two states, here we only consider the signed magnetization, through the ratios
\begin{equation}
    R'_2 = \frac{T_t + 2\tau_2^\text{M+L}}{\tau_2^\text{L}} \ , \qquad R'_E = \frac{2\tau_E^\text{M+L}}{\tau_E^\text{L}} \ , \qquad R'_m = \frac{2\tau_m^\text{M+L}}{\tau_m^\text{L}} \ .
\end{equation}
The results are shown in \figureref{fig:app_cw_vanilla}.

For the signed magnetization, the slowest relaxation is given by the jumps between the two states, the global moves are crucial, and the overall picture is similar to that of \figureref{fig:com_vanilla}b: $R'_2 < 1$ at intermediate training times, in a window that widens as $N$ increases. From $\tau_m$, when the training time is not included (again, highlighting that this is the time linked to getting new samples, once the \gls{nn} has been trained), $R'_m < 1$ for all training times. On the other hand, the energy is insensitive to the sign of the magnetization, and therefore \gls{lmmc} alone is more efficient ($R'_E > 1$), in agreement with the behavior of $R'$ in \figureref{fig:com_vanilla}a.

\section{Summary}\label{app:cw_discussion}

In this Appendix, we extended the analysis of \chapterref{cha:paper_cw} to the equilibration and autocorrelation times. Overall, these confirm the picture obtained in \chapterref{cha:paper_cw} from the first passage times, showing that our conclusions do not depend on the specific measure of efficiency. In particular, a perfectly trained \gls{made} does not require local moves as long as $b$ is small, local moves become beneficial when the temperature step is larger or the \gls{made} is not fully trained, and the global moves are essential to jump between the two states that appear below the critical temperature.

The main new element is the role of the worst-represented magnetizations, which set the equilibration time of the global dynamics, Eq.~\eqref{eq:app_cw_tau2_made}. This is also why, for \gls{ga}, first passage times starting from configurations equilibrated at the previous temperature are the most relevant measure of efficiency: the equilibration time is determined by initial conditions that, in practice, are rarely encountered. The same effect makes local moves useful for a longer portion of the training, and provides an additional argument in favor of the \gls{mplusl} scheme: since $\mathfrak{W}_\text{M}$ and $\mathfrak{W}_\text{L}^N$ both satisfy detailed balance, $|\lambda_2(\mathfrak{W}_\text{M+L})| \leq |\lambda_2(\mathfrak{W}_\text{M})|\,|\lambda_2(\mathfrak{W}_\text{L}^N)|$, so that, in number of steps, $\tau_2^\text{M+L} \leq \min(\tau_2^\text{M}, \tau_2^\text{L})$. Since a step of \gls{mplusl} costs twice as much, adding local moves can never slow down the slowest relaxation mode by more than the cost of the additional sweeps.

\chapter{Appendix to Chapter 6}\label{app:extra_opt}
\begin{figure}[b]
    \centering
    \includegraphics[width=0.8\linewidth]{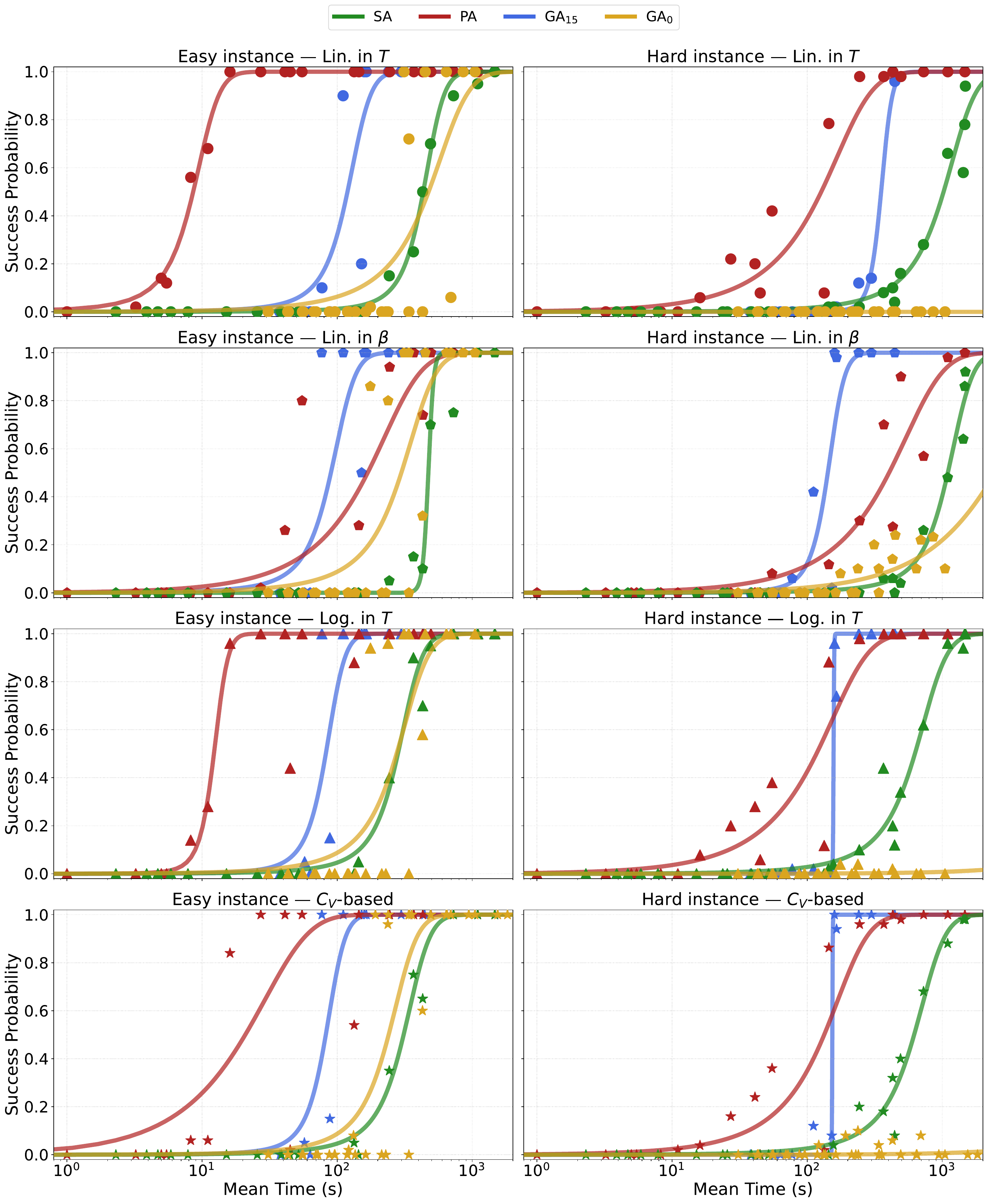}
    \caption{Same results as in \figureref{fig:success_rates_twoinstances}, but considering more temperature schedules for both the easy instance (\textbf{left column}) and the hard instance (\textbf{right column}). The temperature schedules are (\textbf{from top to bottom}) linear in temperature ($\Delta T = \text{const} \implies \Delta \beta \propto \beta^2$), linear in the inverse temperature ($\Delta \beta = \text{const}$), logarithmic in temperature ($\Delta\beta \propto \beta$) and based on the specific heat of the system ($\Delta \beta \propto C_V^{-1/2}$).}
    \label{fig:extensive_results_twoinstances}
\end{figure}

In \figureref{fig:extensive_results_twoinstances} we show the same plots as in \figureref{fig:success_rates_twoinstances}, but considering more temperature schedules in addition to the logarithmically spaced one: namely, linear in temperature, linear in the inverse temperature, and based on the specific heat of the system (as detailed in the caption). 
To approximate the heat capacity of the model, we use the following empirical expression that fits well the numerical data at equilibrium
\begin{equation}
C_V(T,N) \;=\; N \,\frac{34.19\, T^{2}}{\bigl(10.36 + T^{3}\bigr)^{2}}\,.
\end{equation}
The $C_V$-based temperature schedule follows from the well-known criterion for parallel tempering that neighboring replicas should be spaced in temperature according to $\Delta \beta \propto 1/\sqrt{C_V}$ to ensure a roughly uniform swap rate \cite{pelissetto2014large}. Note that this choice satisfies the requirement $\Delta \beta \propto 1/\sqrt{N}$, which, as shown in \chapterref{cha:paper_cw}, is a good temperature schedule for Global Annealing.
\new{For completeness, we point out that even more advanced schedules, such as the one presented in \cite{amey2018analysis}, can be used (but we do not expect our result to change)}.

\begin{figure}[t]
    \centering
    \includegraphics[width=0.5\linewidth]{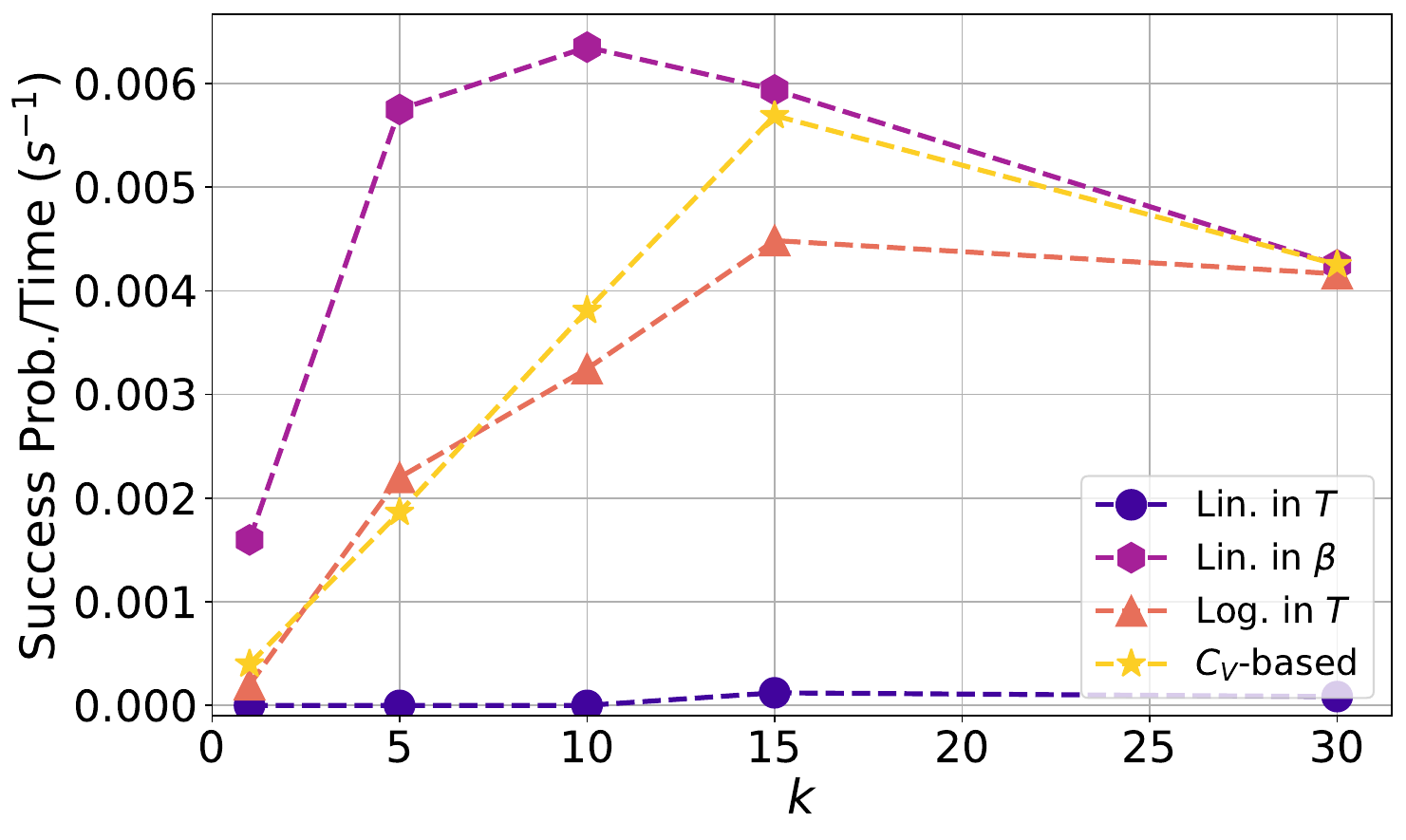}
    \caption{Success probability over runtime as a function of the number $k$ of local steps per global step for the \gls{ga} algorithm.}
    \label{fig:best_k}
\end{figure}

Additionally, in \figureref{fig:best_k} we plot the success probability divided by runtime for different values of the number $k$ of local steps per global step in the $\text{GA}_k$ algorithm. The optimal $k$ value for the logarithmic schedule is 15, which is the one used in \chapterref{cha:paper_optimization} for the comparisons between \gls{ga} and \gls{pa}.

The reader may be surprised to notice that other schedules (linear in $\beta$ and $C_V$-based) have better performances. We opted for the logarithmic schedule because it is close to the best schedule for \gls{pa} on both instances, while it is good but not optimal for \gls{ga}, so that our choice does not give any unfair advantage to \gls{ga}. However, when using \gls{ga} in practice, we advise opting for the optimal schedule.

\chapter{Appendix to Chapter 7}\label{app:comp_details}
We now introduce an easy way to generate data efficiently using the \gls{4N} architecture. As long as the activation functions $\phi^k$ of the different layers of \gls{4N} are linear, all the intermediate message passing layers can be substituted with a single matrix multiplication. Indeed, let us consider, as in \sectionref{sec:architecture_4n}, identity activation functions. In this case, we can rewrite the matrix implementing the $t$-th layer, $\underline{\underline{A}}^t$, as $\underline{\underline{A}}^t = \beta(\underline{\underline{J}} + \underline{\underline{I}})\odot \underline{\underline{W}}^t$, where $\beta$ is the inverse temperature, $\underline{\underline{J}}$ is the coupling matrix, $\underline{\underline{I}}$ is the identity matrix, and $\underline{\underline{W}}^t$ is the $t$-th layer weight matrix. Here,  $\odot$ is the elementwise multiplication. Now we observe that (in \gls{4N} we put skip connections after all but the last layer)
\begin{align}
\boldsymbol{h}^t &= \underline{\underline{A}}^t \boldsymbol{h}^{t-1} = \underline{\underline{A}}^t (\underline{\underline{A}}^{t-1} \boldsymbol{h}^{t-2} +\boldsymbol{h}^0) = \dots \nonumber \\
&= (\underline{\underline{A}}^t \underline{\underline{A}}^{t-1}\dots \underline{\underline{A}}^1 + \underline{\underline{A}}^t \underline{\underline{A}}^{t-1}\dots \underline{\underline{A}}^2 + \dots + \underline{\underline{A}}^t \underline{\underline{A}}^{t-1} + \underline{\underline{A}}^t) \boldsymbol{h}^0.
\end{align}
Now, remembering that, if the input configuration $\bs$ is properly masked, we have $\boldsymbol{h}^0 = \underline{\underline{J}}\bs$, it follows that
\begin{align}
\boldsymbol{h}^t = (\underline{\underline{A}}^t \underline{\underline{A}}^{t-1}\dots \underline{\underline{A}}^1 + \underline{\underline{A}}^t \underline{\underline{A}}^{t-1}\dots \underline{\underline{A}}^2 + \dots + \underline{\underline{A}}^t \underline{\underline{A}}^{t-1} + \underline{\underline{A}}^t) \underline{\underline{J}}\bs,
\end{align}
which can be rewritten in matrix form as $\boldsymbol{h}^t = \underline{\underline{M}}\bs$ by defining
\begin{align}
    \underline{\underline{M}} = (\underline{\underline{A}}^t \underline{\underline{A}}^{t-1}\dots \underline{\underline{A}}^1 + \underline{\underline{A}}^t \underline{\underline{A}}^{t-1}\dots \underline{\underline{A}}^2 + \dots + \underline{\underline{A}}^t \underline{\underline{A}}^{t-1} + \underline{\underline{A}}^t) \underline{\underline{J}},
\end{align}
and the final output is obtained simply by taking the elementwise sigmoidal of $\boldsymbol{h}^t$. Notice that the $i$-th row of the matrix $\underline{\underline{M}}$ has zeroes in all columns corresponding to spins at distance larger than $\ell + 1$ from the spin $i$, that is, the number of non-zero elements is constant with system size as long as $\ell$ is kept fixed. Therefore, generation can simply be implemented as a series of vector products, each considering only the nonzero elements of the matrix $\underline{\underline{M}}$. This allows one to compute the $i$-th element of vector $\boldsymbol{h}^t$ in a time $\mathcal{O}(1)$ in system size, therefore keeping generation procedures $\mathcal{O}(N)$. Moreover, the training time scales as $\mathcal{O}(N)$.

We point out that we can train directly the whole matrix $\underline{\underline{M}}$, with the additional constraint of setting to zero the elements corresponding to spins at distance larger than $\ell+1$. Conceptually, this approach can be interpreted as a reduced \gls{made}, in which the weight matrix is not only triangular but has additional zeros. We will refer to this approach as $\ell$-\gls{made} in the following. This method is easier to implement and can be faster in the training and generation processes, but has the disadvantage of requiring more parameters than the standard \gls{4N} approach, e.g. $\mathcal{O}(\ell^d N)$ for a $d$-dimensional lattice against the $(c+1)\ell N$ of \gls{4N}. Moreover, it loses the physical interpretation of \gls{4N}, as it can no longer be interpreted as a series of fields propagating on the lattice.

\begin{figure}[ht]
    \centering
    \begin{minipage}[b]{0.45\textwidth}
        \centering
        \includegraphics[width=\textwidth]{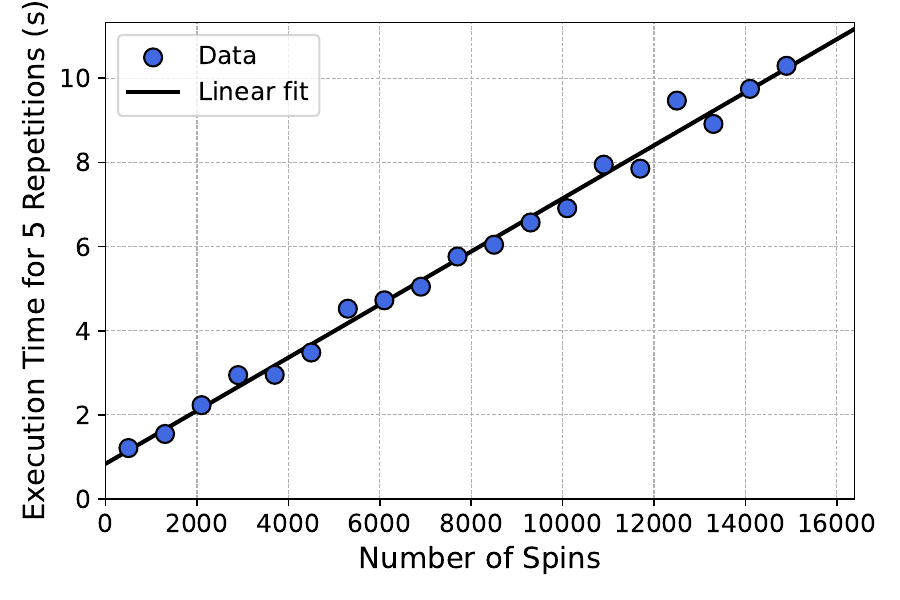}

    \end{minipage}
    \hfill
    \begin{minipage}[b]{0.45\textwidth}
        \centering
        \includegraphics[width=\textwidth]{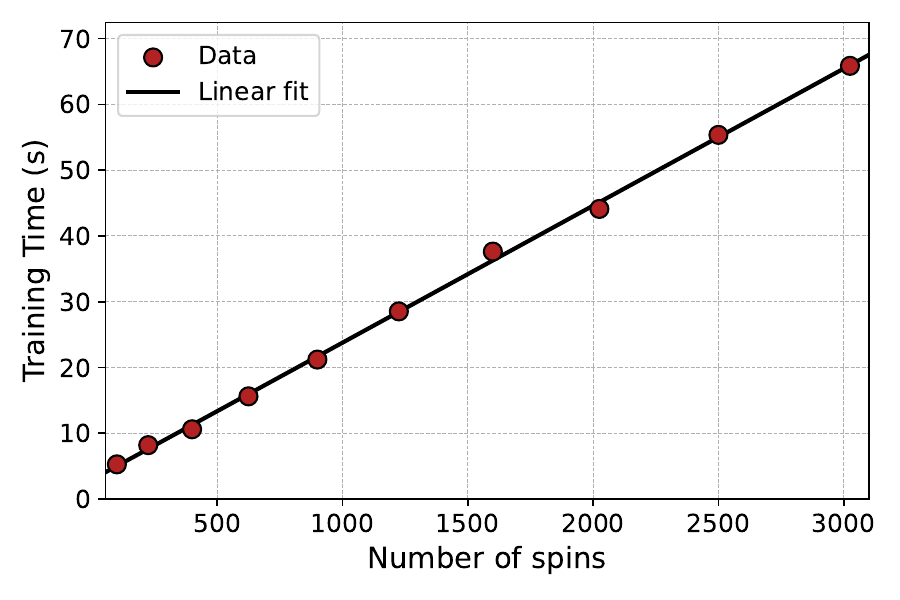}

    \end{minipage}
    \caption{Scatter plots of the generation (\textbf{left}) and training (\textbf{right}) elapsed real times at different system sizes for $\ell$-\gls{made}. Both training and generations have been performed using dummy data (and therefore $N$ need not be the square of an integer). For generation, we generate 10000 configurations of $N$ spins five times. For training, we train a model with $\ell = 2$ for 40 epochs using an Adam optimizer once for each value of $N$. In both cases, elapsed times scale linearly with the system size, as further evidenced by the linear fits (black lines).
    }
    \label{fig:SIwallclock}
\end{figure}

\begin{figure}[ht]
    \centering
    \begin{minipage}[b]{0.45\textwidth}
        \centering
        \includegraphics[width=\textwidth]{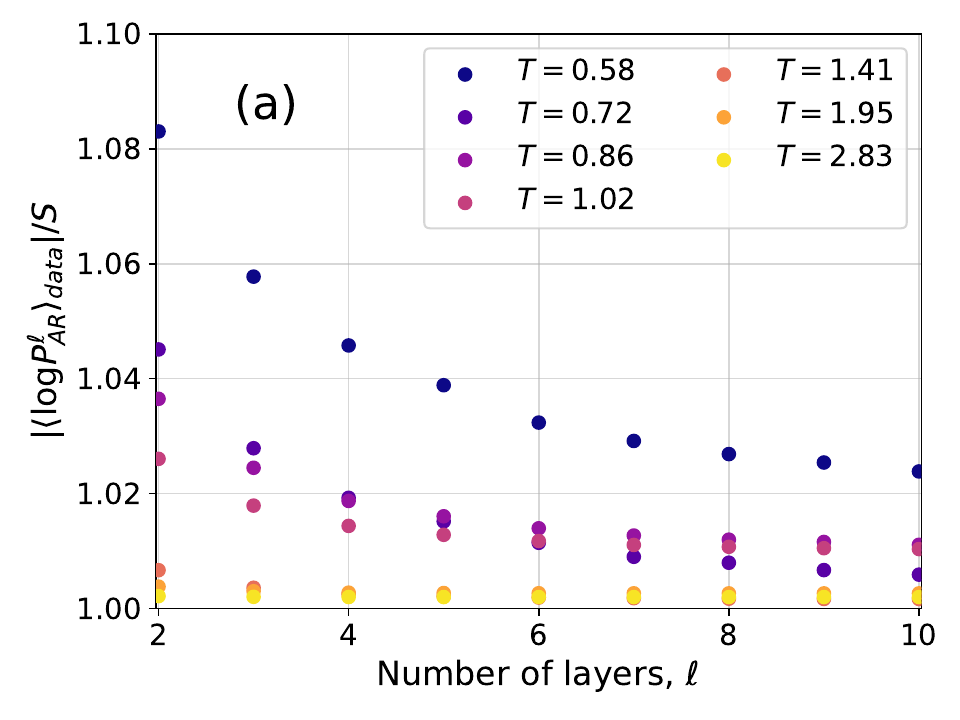}

    \end{minipage}
    \hfill
    \begin{minipage}[b]{0.45\textwidth}
        \centering
        \includegraphics[width=\textwidth]{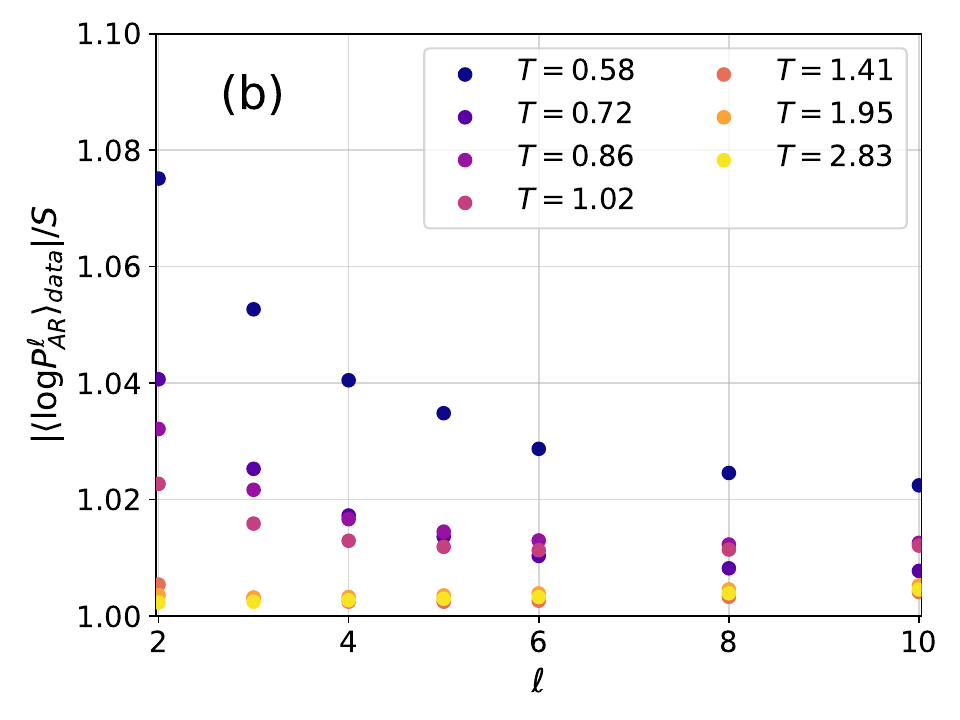}

    \end{minipage}
    \caption{Ratio between the cross-entropy $|\langle \log P^\ell_\mathrm{NN} \rangle_\mathrm{data}|$ and the \acrlong{gb} entropy $S_\mathrm{GB}$ for different values of the temperature $T$ and of the parameter $\ell$ for \gls{4N} (a, \textbf{left}) and $\ell$-\gls{made} (b, \textbf{right}). Both $|\langle \log P^\ell_\mathrm{NN} \rangle_\mathrm{data}|$ and $S_\mathrm{GB}$ are averaged over 10 samples.
    }
    \label{fig:ellMADE_comparison}
\end{figure}

Wall-clock generation and training times are shown in \figureref{fig:SIwallclock}. Comparison between \figureref{fig:KL}a obtained using \gls{4N} and the analogue obtained using $\ell$-\gls{made} is shown in \figureref{fig:ellMADE_comparison}.

\backmatter

\cleardoublepage
\phantomsection
\addcontentsline{toc}{chapter}{\bibname}

\bibliographystyle{sapthesis}
\bibliography{references_thesis}

\end{document}